\documentclass[11pt,a4paper]{article}
\pdfoutput=1
\PassOptionsToPackage{pagebackref}{hyperref}%
\usepackage{jheppub}

\usepackage[english]{babel}
\usepackage[babel]{csquotes}
\usepackage{amsfonts}
\usepackage{array, tabularx}
\usepackage{mathtools}
\usepackage{amsthm}
\usepackage{url}
\usepackage{multicol, multirow}
\usepackage{emptypage}
\usepackage{verbatim}
\usepackage{dsfont}
\usepackage{float}
\usepackage{hyperref}

\renewcommand*{\backref}[1]{}
\renewcommand*{\backrefalt}[4]{%
  \ifcase #1 %
  \or {\scriptsize\,[p.~#2]}%
  \else {\scriptsize\,[pp.~#2]}%
  \fi}
\usepackage{amsmath}
\usepackage{amssymb,tikz}
\usepackage{verbatim}
\usepackage{xspace}
\usepackage{tensor}
\usepackage{youngtab}
\usepackage{colortbl}
\usepackage{tensor}

\usepackage{mathrsfs}

\DeclareMathOperator{\tr}{Tr}
\DeclareMathOperator{\disc}{disc}
\newcommand{\de}{\partial}
\DeclareMathOperator*{\res}{Res}

\usepackage[font=small,labelfont={sf,bf}]{caption}

\makeatother

\usepackage{bm}

\title{The self-consistent rho\\[3pt] {\Large Vector meson scattering at large $\boldsymbol N$}}

\author[a]{Jan Albert,}
\author[b]{Johan Henriksson,}
\author[c]{Leonardo Rastelli,}
\author[d]{Alessandro Vichi}

\affiliation[a]{Princeton Center for Theoretical Science, Princeton University,\newline Princeton, NJ 08544-0708, U.S.A.}
\affiliation[b]{Theoretical Physics Department, CERN, 1211, Geneva, Switzerland}
\affiliation[c]{C. N. Yang Institute for Theoretical Physics, Stony Brook University,\newline Stony Brook, NY 11794-3840, U.S.A.}
\affiliation[d]{Department of Physics, University of Pisa and INFN, section of Pisa.\newline Largo Pontecorvo 3, I-56127 Pisa, Italy}

\abstract{
We extend the bootstrap program for large $N$ QCD to the scattering of rho mesons, particles of spin one and the lightest mesons above the Goldstone-boson pions. In contrast with pion scattering, mesons of all quantum numbers appear as intermediate states. Moreover, the exchanges of the rho and of the pion violate, by themselves, the Regge behavior required of the full amplitude, which forces heavier states to appear. From crossing symmetry, unitarity and the Regge bound, we derive bounds on the cubic couplings of the rho to itself and to the pion. The rho must exchange itself: its magnetic coupling is bounded from below as well as from above. The solution with the largest magnetic coupling is distinguished. It has a single rho, its states organize themselves into Regge trajectories, and it is stable when the mass gap is raised, up to the mass of its own spin-two state. Its leading trajectory has a slope that agrees with the one set by the string tension of large $N$ QCD, as measured on the lattice. A second trajectory, that of the $b_1$, and the first daughters are present as well, at masses that are not yet settled. This leads us to ask whether maximizing the magnetic coupling is the principle that selects large $N$ QCD, with our truncated four-rho system a first approximation to it. We discuss the evidence and how the question can be settled. 
}

\begin{document}
\maketitle

\section{Introduction and summary}
\label{sec:intro}

Quantum chromodynamics (QCD) simplifies when the number of colors $N$ is large~\cite{tHooft:1973alw,Witten:1979kh}. Solving the theory in this limit remains a classic open problem. What is known is the form of the answer. At infinite $N$ the theory describes infinitely many stable mesons and glueballs. Their interactions are of order $1/N$,  captured at leading order by tree-level scattering amplitudes: meromorphic functions whose only singularities are poles at the masses of single hadrons. Large $N$ QCD is, in other words, a weakly coupled theory of hadrons, conjecturally a string theory with coupling $g_s \sim 1/N$. What is not known, beyond a very limited set of numerical results from lattice simulations~\cite{Bali:2013kia,Perez:2020vbn,Bonanno:2025hzr}, is its dynamical content: masses, spins and couplings
of the infinite towers of hadrons. 

The ambitious program to which this paper belongs~\cite{Albert:2022oes,Albert:2023jtd,Albert:2023seb,Albert:2026ff} aims to determine that content from consistency alone. The tree-level amplitudes of such a theory are far from arbitrary. They must be crossing symmetric, their residues must satisfy the positivity conditions that unitarity imposes, and at high energy they must be bounded in the way that Regge theory prescribes. Since every meson appears both as an external state and as an exchanged one, these requirements tie the whole spectrum together, in an infinite system of equations whose unknowns are the masses and the on-shell couplings of all the hadrons.

These equations share a strong formal similarity with those of the conformal bootstrap. In both cases the unknowns are the spectrum and the set of cubic couplings, the constraints are crossing symmetry and positivity, and the same semidefinite programming methods apply.\footnote{One structural difference is that the large $N$ equations are homogeneous in the spectral densities, whereas in a CFT the identity operator fixes the normalization of the OPE coefficients. As a consequence, in the large $N$ bootstrap only ratios of couplings can be bounded.} Physical expectations, however, are very different. Conformal field theories are typically isolated (as befits critical universality) and with minimal physical input the bootstrap can often confine a given theory to a tiny island in parameter space~\cite{Kos:2014bka,Kos:2016ysd}. The large $N$ equations, by contrast, are expected to have many continuous families of solutions, because confining large $N$ gauge theories form a vast and continuous landscape. 
One may still hope that special, ``minimal'' theories, of which large $N$ QCD is the foremost example, correspond to extremal solutions of the bootstrap equations, at the boundary of the allowed region, once sufficient physical input is provided. Exactly which  input is part of the question.

The technical framework is well established. Dispersion relations convert crossing into linear sum rules for the spectral densities, which unitarity constrains to be positive semidefinite~\cite{Caron-Huot:2020cmc,Bellazzini:2020cot,Tolley:2020gtv,Sinha:2020win,Arkani-Hamed:2020blm},\footnote{The relation between QCD sum rules and positivity, however, is older \cite{Pham:1985cr, Pennington:1994kc,  Ananthanarayan:1994hf, Comellas:1995hq, Dita:1998mh, Adams:2006sv,Alvarez:2021kpq}.}  and semidefinite programming converts the sum rules into rigorous bounds. So far this pure bootstrap approach has been applied to the lightest mesons, in a series of papers of which the present one is the next. For the scattering of pions it gives two-sided bounds on the coefficients of the chiral Lagrangian, in units of the mass of the rho~\cite{Albert:2022oes,Fernandez:2022kzi,Li:2023qzs}. With photons as external probes, the coefficient of the chiral anomaly enters the bounds, and its known value can be used as input~\cite{Albert:2023jtd,Ma:2023vgc}. When a spin-two meson is required to exist above the rho, an extremal solution appears whose states lie on a Regge trajectory in surprisingly good agreement with the leading trajectory of the real world~\cite{Albert:2023seb}. The bounds on pion scattering have also been approached from the primal side, by constructing amplitudes that fill most of the allowed region~\cite{Bocchi:2026bv}, and the bootstrap has been extended to massive pions and to glueballs~\cite{Bocchi:2026bg}.\footnote{Positivity and the S-matrix bootstrap have been applied in many other related settings. A partial list includes pion scattering and the chiral Lagrangian~\cite{Manohar:2008tc,Wang:2020jxr,Guerrieri:2018uew,Guerrieri:2020bto,Guerrieri:2024jkn,Cheung:2026lpv}, other Goldstone bosons and pseudoscalars with anomalous couplings~\cite{Acanfora:2023axz,Dong:2025dpy}, glueballs and confining flux tubes~\cite{Guerrieri:2023qbg,EliasMiro:2019kyf,EliasMiro:2021nul,Guerrieri:2024ckc,Gaikwad:2023hof,Albert:2026fqj}, particles with spin~\cite{deRham:2017zjm,deRham:2018qqo,Hebbar:2020ukp,Henriksson:2021ymi,Henriksson:2022oeu,Haring:2022sdp}, and tree-level amplitudes with towers of higher-spin states and their Regge trajectories~\cite{Caron-Huot:2016icg,Berman:2023jys,Haring:2023zwu,Eckner:2024ggx,Albert:2024yap,Berman:2024wyt,Berman:2024kdh,Berman:2024eid,Berman:2025owb,Huang:2025icl,Boisvert:2026sfh,deRham:2026lvc,Shao:2026akl,Berman:2026jkx}. For general developments of the method see~\cite{Paulos:2017fhb,deRham:2017avq,Bellazzini:2021oaj,EliasMiro:2022xaa,McPeak:2023wmq,Beadle:2024hqg,Cheung:2025nhw,deRham:2025vaq,Kremminger:2026edr,Ferretti:2026iij,Rodina:2026eji,Bocchia:2026yfo}.}

The method is completely general. Nothing in the constraints refers to the microscopic QCD Lagrangian; indeed, they hold for every confining large $N$ gauge theory with the same pattern of chiral symmetry breaking. What physical input, then, distinguishes QCD? There are two complementary strategies. The first is to inject the defining property of QCD directly: asymptotic freedom, which fixes the short-distance behavior of form factors through factorization~\cite{Sterman:1997sx}, and of correlators of local operators through the OPE~\cite{Shifman:1978bx,Shifman:1978by}.\footnote{See \cite{Zamolodchikov:1990bk} for a discussion of the OPE in conformal perturbation theory, and \cite{Albert:2026utu} for a modern review.} This approach was first advocated by He and Kruczenski~\cite{He:2023lyy,He:2024nwd,He:2025gws}, and it was adapted to our large $N$ bootstrap philosophy in~\cite{Albert:2026ff}, for the pion form factor and the two-point function of the vector current. It yields for instance a bound on the pion decay constant in units of the rho mass. It has a rather different flavor from the rest of the program, and the resulting bounds are of a more phenomenological nature.

The second strategy stays within the pure bootstrap, and it is to enlarge the system of amplitudes. By itself, this adds no input that is specific to QCD. A massive vector meson is a generic feature of confining gauge theories, and its existence was already part of our assumptions when the rho appeared as an exchanged state. What the larger system offers is constraining power. Each new external state brings new amplitudes, new conditions that tie its couplings to the rest of the spectrum, and access to exchanged states that were invisible before. With a large enough part of the spectrum under control, one may hope that large $N$ QCD begins to stand out as an extremal solution. In this paper we take the first step in this direction, and we promote the lightest massive meson, the rho,\footnote{We work with a general number of flavors $N_f$, and we call ``rho'' the entire multiplet of lightest vector mesons, which at large $N$ fills the adjoint representation of $U(N_f)$; for $N_f=2$ these are the rho and the $\omega$. Likewise, ``pion'' stands for the adjoint multiplet of Goldstone bosons, $\eta'$ included. In this language the coupling $\lambda_{\pi\rho\rho}$ contains, for $N_f=2$, the familiar $\omega\rho\pi$ vertex.} to an external state.

\subsection*{A self-consistent rho}

The rho is more than the next state in the spectrum. The idea that it might in some sense determine itself, the rho exchanged in one channel being responsible for the rho that appears in the other, is as old as the rho itself, and it was the prototype of the hadronic bootstrap~\cite{Chew:1961vsq,Zachariasen:1961zz}. In the 1960s it was pursued through unitarity: the rho was a resonance in the scattering of two pions, produced by the attraction that the exchange of a rho generates between them, and its mass and coupling were to be fixed by demanding that input and output agree. At large $N$ this mechanism is switched off, because the iteration of two-pion scattering that was to produce the rho is subleading in $1/N$. Self-consistency survives in the form that duality gave it a few years later~\cite{Dolen:1967jr,Veneziano:1968yb}: the exchange of a single meson is not acceptable at high energy by itself, and the other mesons must conspire to repair it.

The old idea has a sharp counterpart among our results. We show that a rho cannot scatter consistently by exchanging other mesons only. For every allowed ratio of its two cubic self-couplings, which we introduce below, we find a strictly positive lower bound on their overall magnitude: the rho must exchange itself. The only assumptions are the ones that we make throughout, and they are safe for large $N$ QCD: below the two-rho threshold there are no parity-odd states other than the rho and the pion, and no states of spin larger than four. Nor is this only a numerical statement. In the Yang--Mills direction, where the non-minimal coupling is absent, it is certified by an explicit functional with rational coefficients, which gives $94\%$ of the numerical bound.

Self-consistency in its dual form is at work throughout the paper. The lesson of~\cite{Albert:2023seb} was that a bound becomes informative when one maximizes the coupling of a state whose exchange, taken alone, grows faster than the Regge bound allows. The heavier states are then obliged to cancel the growth, and they do so by lining up along a trajectory. In pion scattering the offending state, a spin-two meson, had to be postulated, with its mass as an input. In rho scattering no postulate is needed.

The rho has two cubic self-couplings, the one of Yang--Mills theory, $\lambda^{(1)}_{\rho\rho\rho}$, and a non-minimal one with two more derivatives, $\lambda^{(2)}_{\rho\rho\rho}$. On shell, it is natural to use the combinations
\[
  \lambda_1\equiv\tfrac12\big(\lambda^{(1)}_{\rho\rho\rho}
                -m_\rho^2\lambda^{(2)}_{\rho\rho\rho}\big)\,,
  \qquad
  \lambda_2\equiv m_\rho^2\lambda^{(2)}_{\rho\rho\rho}\,.
\]
We call $\lambda_1$ the \emph{magnetic coupling}, since it multiplies the Yang--Mills structure of the on-shell cubic amplitude and, up to a normalization, is the residue of the magnetic form factor of the rho at the rho pole (section~\ref{sec:rhoSelfExchange}).\footnote{This coupling should not be confused with the gyromagnetic ratio of the rho, which also receives contributions from heavier vector mesons. Relating the two directly requires additional assumptions, such as vector meson dominance, which we do not make.}

In addition to exchanging themselves, two rhos can exchange a pion, through the coupling $\lambda_\pi\equiv\lambda_{\pi\rho\rho}$. No exchange in this system is compatible with the Regge bound by itself, and what distinguishes one from another is what it takes to complete it (section~\ref{sec:targets}). With the Yang--Mills coupling alone, the exchange of the rho can be completed by states that are infinitely heavy, and nothing new has to appear at finite mass. For the exchange proportional to $\lambda_2$ and for the exchange of the pion this is impossible: they require states of finite mass and of higher spin. The couplings $\lambda_2$ and $\lambda_\pi$ are therefore the natural quantities to maximize, and the bootstrap responds by producing Regge trajectories. As we shall see, however, the most interesting solution comes from maximizing the magnetic coupling $\lambda_1$, which by itself would require none.

The spin of the rho greatly enlarges the spectrum accessible to us. Two pions couple only to states of natural parity, $P=(-1)^J$, with $C=(-1)^J$: the vectors $1^{--}$, the tensors $2^{++}$, and so on. Two rhos couple to nearly every $J^{PC}$. To describe these states we follow the standard nomenclature, in which the name of a meson is fixed by its parity and charge conjugation, and its spin appears as a subscript: $\rho_J$ for $J^{--}$, $a_J$ or $f_J$ for $J^{++}$, $\pi_J$ for $J^{-+}$, and $b_J$ for $J^{+-}$.\footnote{The isovector and isoscalar members of each multiplet are degenerate at large $N$, and we use a single name for each spin: $f_J$ for the even spins of $J^{++}$ and $a_J$ for the odd ones.} The ordinary mesons, those with the quantum numbers of a quark-antiquark pair, then fall into three families, which we name after their lightest members: $\rho$--$f$, $\pi$--$b$ and $a_1$--$\rho_2$. Only the first family is accessible in pion scattering. The other two have unnatural parity, $P=-(-1)^J$, and are new; one of them begins with the pion itself, which two rhos exchange:
\[
\begin{array}{l@{\qquad}lllll}
  \rho\text{--}f     & \rho & f_2 & \rho_3 & f_4 & \ldots\\
  \pi\text{--}b      & \pi  & b_1 & \pi_2  & b_3 & \ldots\\
  a_1\text{--}\rho_2 & a_1  & \rho_2 & a_3 & \rho_4 & \ldots
\end{array}
\]
There is evidently room for a fourth family, with quantum numbers $1^{-+}$, $2^{+-}$, $3^{-+}$, $4^{+-}$, and so on. These are exotic, in the sense that they cannot be realized by a quark-antiquark pair. There is nothing, however, to prevent two rhos from coupling to them.

Each family can form a single Regge trajectory, on which states of even and odd spin, with opposite $P$ and $C$, alternate. This is not automatic. A Regge trajectory has in general a definite signature, and contributes only to even or only to odd spins. The even and odd trajectories coincide, a property known as exchange degeneracy, when one of the crossed channels has no poles, and at large $N$ this is guaranteed by the single-trace structure of the amplitude. The physical mesons in each family are listed in~\eqref{eq:trajectories} and displayed in figure~\ref{fig:ChewFrautschi}.

The designation ``exotic'' deserves a comment. In the quark model, a quark-antiquark pair with orbital angular momentum $L$ and spin $S$ has $P=(-1)^{L+1}$ and $C=(-1)^{L+S}$, so that the quantum numbers $0^{--}$, $\text{even}^{+-}$ and $\text{odd}^{-+}$ cannot occur. These are known as exotic quantum numbers, and we refer to all the others as ordinary. The name reflects the quark model, and also the fact that such mesons are hardly seen in the real world, where the best established candidate is the $\pi_1(1600)$, with $J^{PC}=1^{-+}$~\cite{JPAC:2018zyd,COMPASS:2021ogp}. It is nevertheless somewhat misleading. At large $N$ hybrid states, with constituent gluons, are as narrow as ordinary mesons~\cite{Cohen:1998jb}, and there is no conceptual reason to exclude them. We shall see below that they are in fact mandatory: under a physically motivated assumption on the gaps, the bootstrap equations have no solution at all without them. And yet they contribute very little to the extremal solutions, for a reason that we explain below.

The spin of the rho also complicates the kinematics considerably. With three polarization states for each of the four external rhos, and several ways for each exchanged state to couple to two of them, every step of the analysis becomes more laborious than for pions.

How one should choose among the many extremal solutions that the method produces, and how close the resulting Regge trajectories come to the spectrum of large $N$ QCD, are the two main questions of this paper.

\subsection*{The setup and its challenges}

As in our earlier work, we parametrize the amplitude, expand it in partial waves, write dispersion relations, and extract from them sum rules and null constraints. For massive particles with spin, however, each of these steps is considerably more involved than for pions, beginning with the very choice of variables in which to write the amplitude.

The four-rho amplitude carries flavor and polarization indices. Flavor is dealt with as for pions. At large $N$ only diagrams with the topology of a disk contribute, and the flavor dependence enters through single traces of $U(N_f)$ generators. Spin is another matter. Ignoring flavor, there are $3^4=81$ helicity amplitudes to begin with. Parity and the symmetries of the disk amplitude reduce them to seventeen independent components, which we describe covariantly with the tensor structures of~\cite{Bertucci:2024qzt}, and a careful treatment of crossing reduces these in turn to ten functions of the Mandelstam invariants, in terms of which crossing symmetry is manifest (section~\ref{sec:spin}).

It is convenient to go back and forth between the two descriptions. Crossing acts very simply on the ten functions, whereas unitarity and the Regge bound take their familiar form for the helicity amplitudes. Unitarity is imposed through the partial wave expansion. The exchanged states are labeled by $J^{PC}$, and we include throughout the exotic sectors discussed above. For $J\geq2$ there are nine independent vertices between a state of spin $J$ and two rhos, distributed among the different $J^{PC}$ sectors. Since even a state of given $J^{PC}$ can couple in several ways, the partial waves and the spectral densities are matrices, and positivity is a statement about matrices. We construct the partial waves covariantly, by gluing three-point vertices as in~\cite{Albert:2023jtd,Caron-Huot:2022jli}. Large $N$ enters through the selection rule that only mesons in the adjoint representation of $U(N_f)$ are exchanged (section~\ref{sec:sectors}).

As in pion scattering, the amplitude grows more slowly than $s$ in the Regge limit, and dispersion relations with one subtraction are valid (section~\ref{sec:Regge}). What is new is that this statement concerns the physical amplitude, and it has to be translated into bounds for combinations of the ten functions with polarization-dependent prefactors. From the resulting dispersion relations we obtain sum rules for the low-energy coefficients, which we can eliminate to derive the null constraints, sum rules involving only the masses and cubic couplings of the exchanged mesons. In our numerical analysis we use 389 combinations of the first 398 null constraints (section~\ref{sec:dispersion} and appendix~\ref{app:numerics}).

Three features of the problem have no counterpart in our previous work on large $N$ QCD. The first is that the external particles are massive. The physical region starts at $s=4m_\rho^2$, and some of the most interesting states, among them the rho itself, are exchanged below it. The spectral densities contain powers of the center-of-mass momentum, whose square changes sign at threshold. As a result, parity-odd states below threshold contribute with the wrong sign to the sum rule that we use as normalization (section~\ref{sec:polesBelowThreshold}). This is the reason why our spectral assumptions treat the two parities differently, with a gap at the two-rho threshold for all parity-odd states other than the rho and the pion. This assumption is both technically convenient and safe for large $N$ QCD. On the lattice, the next states in the $0^{-+}$ and $1^{--}$ channels have $m^2\simeq4.1$--$4.9$ and $m^2\simeq5.8$ in units of $m_\rho^2$, above the threshold at $4$~\cite{Bali:2013kia,Bonanno:2025hzr}, although in the real world they are lighter. Moreover, an additional $0^{-+}$ state below threshold leaves the upper bounds unchanged, and allowing one additional $1^{--}$ state below threshold has very little effect near the maximum of the magnetic coupling (section~\ref{sec:signsBelowThreshold}). The second is that one of the exchanged states, the pion, is massless. Its poles complicate the elimination of the low-energy coefficients in the construction of the null constraints. In disentangling the contribution of the pion we obtain, as a by-product, a sum rule for $\lambda_\pi^2$ itself. The third is that the rho pole carries a $2\times2$ matrix of residues, built from its two self-couplings. For a single rho this matrix is the outer product of the vector $(\lambda_1,\lambda_2)$ with itself and therefore has rank one. To describe a single rho, and not a pair of degenerate states, we must impose this rank condition, which turns out to change the results qualitatively.

\subsection*{Summary of results}

All our bounds concern couplings normalized by a positive sum rule $g_1$, to which every exchanged state contributes, with the sole exception of the massless pion, whose pole drops out in the forward limit. The sum rule is a sum of forward dispersion integrals, with the sign of the rho contribution reversed so that it adds to those of the heavier states (section~\ref{sec:normalization}). We set $m_\rho=1$ and treat the pion and the rho as isolated poles. Our bounds rest on one family of spectral assumptions (table~\ref{tab:res-assumptions}): parity-even states with $J\leq4$ lie above a cutoff $M^2$, which we vary, and for all other states above the rho, in particular the parity-odd ones, we take $s\geq\max(M^2,4.01)$. The number $4.01$ puts us just clear of the two-rho threshold. No mass above the rho and no Regge slope is ever used as input.

We can now make quantitative the statement that the rho must exchange itself. Even allowing for several degenerate rhos, we find
\[
  \frac{\lambda_1^2}{g_1}\geq0.0051\qquad\text{at}\quad M^2=1.001\,,
\]
where the numerator stands in this case for the sum of their squared magnetic couplings. Raising the cutoff can only strengthen the bound.

We turn to the exotic sectors. In an early stage of this work we left them out, and we found that the bootstrap equations then have no solution at all, as soon as the parity-odd states other than the rho and the pion are required to lie above the two-rho threshold (section~\ref{sec:results-exotics}). They are mandatory and yet almost invisible: in the extremal solutions they carry a minute part of the normalization, less than $10^{-6}$ in the solution singled out below.

The two facts have a common explanation, which we give in appendix~\ref{app:exotics-theorem}. For a single rho with $\lambda_1(2\lambda_1+3\lambda_2)>0$, a condition satisfied throughout the allowed region, the Regge bound requires exotic states of arbitrarily high spin. In the Yang--Mills direction they must supply fully half the tail of rho exchange at large impact parameter, where, however, the tail itself is exponentially small. The argument is silent on the existence of light exotic mesons such as the $\pi_1(1600)$.

Consider now the two exchanges for which states at infinity do not suffice, leaving for the moment the rank of the rho residue free. The upper bounds on $\lambda_2^2/g_1$ and on $\lambda_\pi^2/g_1$ are almost independent of the cutoff up to $M^2\simeq2.4$--$2.5$, where they bend sharply and begin to fall. A kink at this position, just below the physical $f_2$ at $m^2\simeq2.7$, invites the obvious reading. Has the bootstrap found the $f_2$? It has not. For $\lambda_2$ we can follow the mechanism step by step. The extremal solution puts its lightest spin-three state on the parity-odd gap and its $f_2$ close to halfway, in mass squared, between that state and the rho, and the kink occurs when the cutoff reaches this $f_2$. If we allow a single lighter $3^{--}$ state, the $f_2$ follows it, each time settling close to the new midpoint, and the slope of the trajectory and the bound itself move with it. The kink is a record of what we assumed about parity-odd states, and its proximity to the physical $f_2$ is an accident of the number $4.01$. For $\lambda_\pi$ we have not repeated this test, but its kink sits at the same place.

\begin{figure}[t]
\centering
\includegraphics[width=0.8\textwidth]{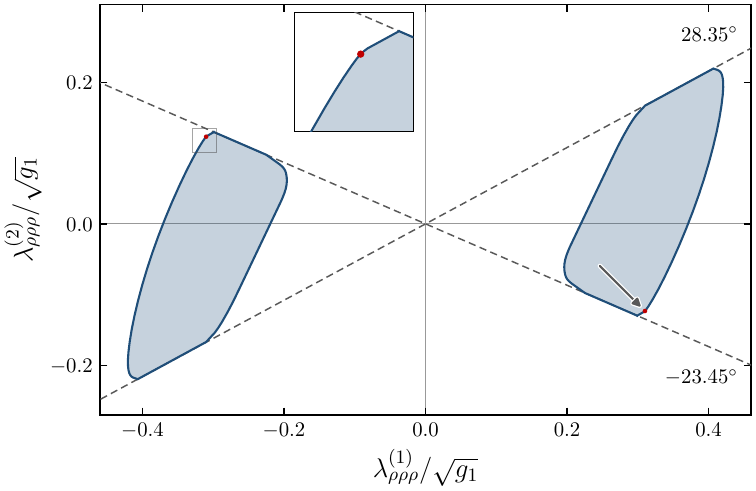}
\caption{Allowed region (shaded) for the two self-couplings of a single rho at $M^2=1.001$, in units $m_\rho=1$. In each direction of the plane the coupling lies between a lower bound (inner curve) and an upper bound (outer curve). The region appears twice, since opposite couplings describe the same rho. The dashed lines mark the last allowed directions of our scan, at the angles $\theta$ shown, with $\tan\theta=m_\rho^2\lambda^{(2)}_{\rho\rho\rho}/\lambda^{(1)}_{\rho\rho\rho}$. The next directions scanned, $\theta=-23.8^\circ$ and $28.7^\circ$, are excluded. The red dots are the solution with the largest $\lambda_1^2/g_1$ when the residue of the rho is unconstrained; its residue turns out to have rank one. The arrow points in the direction of increasing magnetic coupling $\lambda_1=\tfrac12(\lambda^{(1)}_{\rho\rho\rho}-\lambda^{(2)}_{\rho\rho\rho})$. The inset enlarges the corner of the region near the red dot of the copy with $\lambda^{(1)}_{\rho\rho\rho}<0$: the dot lies on the upper bound, just inside the wedge.
}
\label{fig:intro}
\end{figure}

The solutions that saturate these two bounds have a second defect. The residue at the rho pole has rank two, which means two degenerate vector mesons with different ratios of self-couplings. We therefore require a single rho,
\[
  \bigl(\lambda^{(1)}_{\rho\rho\rho},m_\rho^2\lambda^{(2)}_{\rho\rho\rho}\bigr)
  =|\lambda|\,(\cos\theta,\sin\theta)\,,
\]
and we bound $|\lambda|^2/g_1$ for each value of $\theta$. Only the wedge $-23.4^\circ\lesssim\theta\lesssim28.4^\circ$ is allowed (figure~\ref{fig:intro}). A rho with the Yang--Mills coupling only, $\theta=0$, is consistent; a rho with the non-minimal coupling only is not. This is a constraint of a kind that pion scattering could not give: it restricts the ratio of two on-shell couplings of one particle through the consistency of its own scattering.

Inside the wedge the coupling is confined to a band. At each angle $|\lambda|^2/g_1$ lies between an upper and a lower bound. For a single rho, the statement that the rho must exchange itself thus takes a sharper form: the lower bound is nowhere smaller than about $0.04$. The rho pole accounts for at least about $30\%$ of $g_1$ throughout the allowed region. The solutions that saturate the lower bound are not candidates for large $N$ QCD. Their pion coupling vanishes, and their largest component after the rho, with about $40\%$ of $g_1$, is a scalar that sits on the parity-even cutoff, almost degenerate with the rho.

We now turn to the solutions that saturate the upper bound, the outer curve of figure~\ref{fig:intro}. It is important to distinguish the status of the bounds from that of the extremal spectra. A functional positive on the whole allowed spectrum gives a rigorous bound, irrespective of how many null constraints were used to construct it. The spectrum read off from the optimal functional, on the other hand, belongs to that particular extremal solution and settles down more slowly than the bound as constraints are added. With this caveat, we find Regge trajectories almost everywhere, although none is assumed (figures~\ref{fig:res-angle-spectra}, \ref{fig:res-lambda2-spectra} and~\ref{fig:res-lambdapi-spectra}). Their slopes change with the parameters, and for some values of the parameters no trajectory forms at all.

The two sides of the wedge are different in kind (figures~\ref{fig:res-angle} and~\ref{fig:res-angle-spectra}). Near its upper edge, $\theta\simeq28^\circ$, we find much the same spectrum as when we maximized $\lambda_2$. Here too the solution is held in place by the gaps: states sit on them, and allowing a single lighter $3^{--}$ state raises the bound on $|\lambda|$ by five percent. On the lower side of the wedge, at negative~$\theta$, the states on the gaps carry negligible weight, and the same test changes the bound by at most a few parts in a thousand.

On the lower side of the wedge the spectrum is sparse and orderly (figure~\ref{fig:res-masses-lower} and the right panel of figure~\ref{fig:res-angle-spectra}). The $\rho$--$f$ family consists of the rho followed by an $f_2$, a $\rho_3$, an $f_4$, a $\rho_5$ and an $f_6$. Up to spin four its average slope is $\Delta J/\Delta m^2\simeq0.45$--$0.48$, to be compared with the string value $\alpha' m_\rho^2=0.447(18)$~\cite{Perez:2020vbn}, and its $\rho_3$ lies at or slightly above the physical one. Its $f_2$ is heavier than the physical one, $m^2\simeq3.0$--$3.1$ against $2.7$; its mass at large $N$ has not been measured. The $\pi$--$b$ family is present as a single sequence, $b_1$, $\pi_2$, $b_3$, $\pi_4$, but the whole sequence is displaced upward. The mass of the $b_1$ varies appreciably with the angle, remaining above the lattice value $m^2\simeq3.2$--$3.6$. The exotic sectors are almost empty.

\subsection*{A distinguished solution}

We now return to the question raised at the beginning. The expectation was that large $N$ QCD corresponds to an extremal solution, once sufficient physical input is provided. But extremal solutions are not scarce. There is one for every quantity that one may choose to maximize and for every choice of the gaps, and the history of the $\lambda_2$ bound shows that a kink can be manufactured by an assumption, and moves when the assumption moves. Which quantity, then, should one maximize?

Of the three couplings, the magnetic coupling $\lambda_1$ might at first sight seem the least promising. Indeed, while the exchanges proportional to $\lambda_2$ and to $\lambda_\pi$ require new states of finite mass, the exchange of the rho with the Yang--Mills coupling alone can be completed by states at infinity. An example is the softened Higgs model of section~\ref{sec:allowed}. We start with Yang--Mills theory with a Higgs field and soften its high-energy behavior in much the same way as for the rho between pions~\cite{Albert:2022oes} (section~\ref{sec:rhoPions}). The resulting planar amplitude, which we can write in closed form, contains the rho, one scalar of arbitrary mass, and an infinite tower of states at infinite mass, the Regge tail of rho exchange. It solves all our sum rules exactly, with $\lambda_1^2/g_1\leq4/147\simeq0.027$. There are no Regge trajectories at finite mass.

We now ask how large the magnetic coupling $\lambda_1$ can be when $\lambda_2$ is left free. As is clear from figure~\ref{fig:intro}, we can increase $\lambda_1$ also by making $\lambda^{(2)}_{\rho\rho\rho}$ negative. What we gain in this way we might well lose again, since we are then obliged to introduce a tower of states of finite mass, each of which takes its share of $g_1$. In fact we find
\[
  \frac{\lambda_1^2}{g_1}\leq0.0467\,,\footnotemark
\]
\footnotetext{This is the bound with 542 null constraints. The figures, and the description of the solution that follows, refer to 389 null constraints, for which the bound is $0.0469$. The two are compared in section~\ref{sec:results-selection}.}about $1.7$ times the largest value of the softened Higgs model. As in maximizing $\lambda_2$ and $\lambda_\pi$, we have imposed no condition on the rank of the residue. Remarkably, this time it comes out to have rank one, the smaller eigenvalue vanishing within the accuracy of the solver. We thus find a single rho, with the non-minimal coupling switched on, $\lambda_2/\lambda_1\simeq-0.57$, or, in terms of the couplings of the Lagrangian, $m_\rho^2\lambda^{(2)}_{\rho\rho\rho}/\lambda^{(1)}_{\rho\rho\rho}\simeq-0.40$. This puts us at $\theta\simeq-21.7^\circ$, a little way in from the lower edge of the wedge, at the red dot in figure~\ref{fig:intro}. The pion coupling too is nonzero, $\lambda_\pi^2/g_1\simeq0.054$. We shall refer to this solution as the \emph{maximal solution}.

\begin{figure}[t]
\centering
\includegraphics[width=0.92\textwidth]{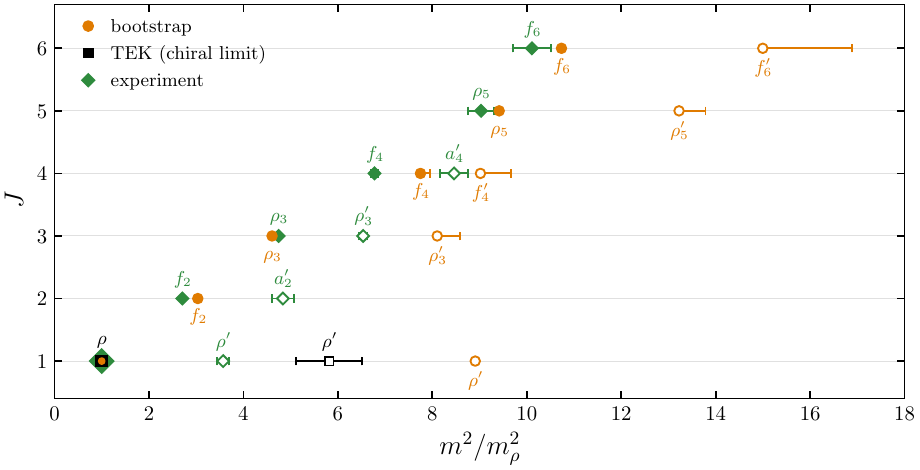}\\[2mm]
\includegraphics[width=0.92\textwidth]{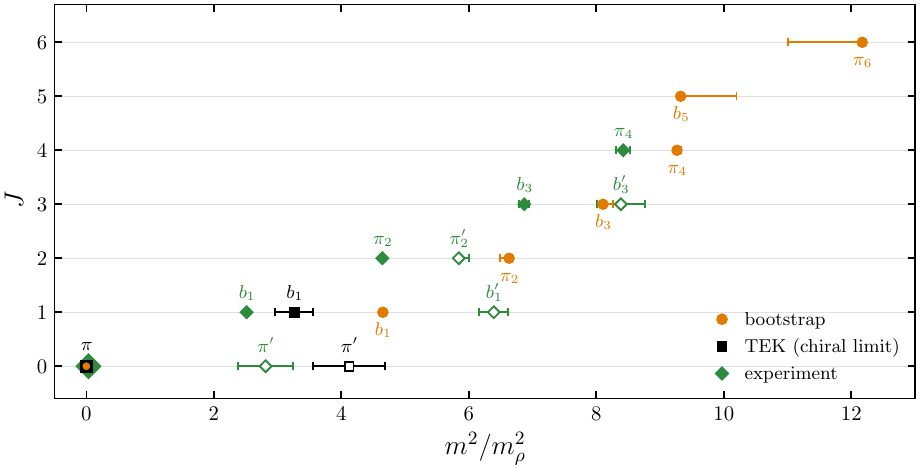}
\caption{Leading (filled) and second (open) states of each spin in the $\rho$--$f$ family (top) and in the $\pi$--$b$ family (bottom). Orange circles: the solution with the largest $\lambda_1$, at $M^2=1.001$. The bars show how far the states move when $M^2$ is raised to $3$. They are not uncertainties: they include neither the dependence on the parity-odd gaps, of a few percent, nor the truncation of the null constraints. Black squares: large $N$ lattice in the chiral limit~\cite{Bonanno:2025hzr}. Green diamonds: experiment~\cite{ParticleDataGroup:2020ssz}. The rho sets the units, and the massless pion is an input of the bootstrap. For the bootstrap, the two states (filled and open circles) are the strongest ones, and the second is shown only if it carries at least $4\%$ of the strength of the leading one at every cutoff; for $J=1$ in the top panel, it is the strongest $1^{--}$ state above the rho. For the lattice and for experiment, they are the lightest ones. The second experimental states are the isovectors $\rho(1450)$, $a_2(1700)$, $\rho_3(1990)$, $a_4(2255)$, $\pi(1300)$, $b_1(1960)$, $\pi_2(1880)$ and $b_3(2245)$, several of which are not firmly established.}
\label{fig:intro-spectrum}
\end{figure}

We can understand rather precisely where the factor of $1.7$ comes from. For a given magnetic coupling, the contribution of the rho itself to $g_1$ is smaller at the angle selected by the maximization than in the Yang--Mills direction, by a factor of $1.35$ (section~\ref{sec:rhoAlone}). The tower of mesons at finite mass does here what the states at infinity do in the softened Higgs model. What is perhaps more surprising is that it takes less of the normalization, leaving $89\%$ to the rho against $69\%$ in the softened Higgs model, a further factor of $1.28$.

The upper bound on $\lambda_1^2/g_1$ has a plateau which ends at an $f_2$, much as we found for $\lambda_2$. We have some reason by now to be suspicious of this $f_2$. In the case of $\lambda_2$ it was the $3^{--}$ state sitting on the parity-odd gap that fixed the mass of the $f_2$. Here the $f_2$ is at $3.03$ and the $\rho_3$ is at $4.61$, above the gap at $4.01$. As $M^2$ is raised from $1.001$ to $3$ the bound changes by about $0.02\%$, the angle and the pion coupling stay where they are, the $b_1$ does not move, and the other leading states move by less than three percent. In particular, no scalar is needed. We can raise the cutoff well past the mass of the lightest scalar seen on the lattice, $m^2\simeq1.43$~\cite{Bonanno:2025hzr}, with hardly any effect on the bound. Indeed, the $0^{++}$ channel is empty for $M^2$ between $1.5$ and $3$ (at $M^2=1.001$ it is not resolved).

In figure~\ref{fig:intro-spectrum} we compare the spectrum of the maximal solution with experiment and with the lattice. In the upper panel we can follow the $\rho$--$f$ trajectory from the rho through the $f_2$ at $3.03$, the $\rho_3$ at $4.61$, the $f_4$ at $7.75$ and the $\rho_5$ at $9.42$ to the $f_6$ at $10.73$. Its slope through spin four is $0.45$, in striking agreement with the value $0.447(18)$ inferred from the large $N$ string tension. Of these states the $\rho_3$ is the most sensitive to the parity-odd gap. In the test at the neighboring angle $\theta\simeq-21.3^\circ$ it moves onto the gap when the latter is raised to $4.5$ (section~\ref{sec:results-selection}). Leaving it out of the fit, we find a slope of $0.44$ from the rho, the $f_2$ and the $f_4$ alone.

In our previous study of pion scattering~\cite{Albert:2023seb} we found a single Regge trajectory, with no sign of the daughter trajectories that a dual amplitude must have~\cite{Eckner:2024pqt}. The situation here is rather different. As can be seen in the upper panel of figure~\ref{fig:intro-spectrum}, at every cutoff of the plateau the $\rho$--$f$ family has a second state at each spin from three to six, with between $5$ and $40$ percent of the strength of the leading one, and a second $1^{--}$ state at $m^2\simeq8.9$. The second $\rho_3$, $\rho_5$ and $f_6$ lie on a line roughly parallel to the leading trajectory (section~\ref{sec:results-spectrum}). We interpret these states as the first daughters. They persist when the number of null constraints is increased, although their masses are not yet settled: some of the squared masses move by as much as $32\%$, and a different set of three states is aligned (section~\ref{sec:results-selection}).

The contrast with the other extremal problems is instructive. Maximizing $\lambda_2$ gives a residue of rank two and a kink produced by the gaps. Minimizing $\lambda_1$ gives a single rho at the opposite corner of the wedge, in a solution that leans on the gaps and drifts as soon as they are moved. The solution that maximizes $\lambda_1$, on the other hand, is insensitive to the parity-even cutoff. Its dependence on the parity-odd gaps is more appreciable, but still quite mild. In our tests at the neighboring angle $\theta\simeq-21.3^\circ$, raising these gaps together from $4.01$ to $4.5$ lowers the bound by about half a percent and moves the leading masses by a few percent (section~\ref{sec:results-selection}).

\medskip
\noindent
This raises a sharp question: is the four-rho amplitude of large $N$ QCD the one that maximizes the magnetic coupling of the rho, in units of the normalization $g_1$?

\medskip
\noindent
The best evidence for a positive answer comes from the leading trajectory. Nothing in the problem was tuned to QCD: no mass above the rho and no Regge slope was used as input, and the single rho, the trajectories and the stability of the solution all emerged without being imposed. The slope that comes out, $0.45$, agrees with that of the large $N$ string, $0.447(18)$. This is the fit through spin four. Including the $\rho_5$ and the $f_6$ gives $0.49$. The $f_2$ of the solution is twelve percent heavier in $m^2$ than the physical one, but the mass of the $f_2$ at large $N$ has not been measured, and we do not know whether this is a defect of the solution or an effect of finite $N$.

The second trajectory is not yet settled. The $\pi$--$b$ family is a clean sequence, stable under the cutoff, but it is displaced upward, with a $b_1$ at $4.65$ where the lattice finds $3.2$--$3.6$, and it is still moving as null constraints are added; the $a_1$--$\rho_2$ family is not yet orderly.

One may ask whether the $b_1$ can be brought down without spoiling the leading trajectory. For a single rho at the angle of the maximal solution, $\theta\simeq-21.7^\circ$, we map the whole allowed region in the plane of $|\lambda|^2$ and $\lambda_\pi^2$ (appendix~\ref{sec:results-slice}). The largest self-coupling is reached, to within $0.03\%$, for an entire interval of values of $\lambda_\pi^2$, zero included. Conversely, by giving up only $0.6\%$ in $|\lambda|^2/g_1$ we can increase $\lambda_\pi^2/g_1$ by $17\%$, bringing the $b_1$ down to $4.13$. But a $1^{--}$ state now sits on the gap at $m^2=4.01$, whereas on the lattice the lightest $1^{--}$ state above the rho is at $m^2\simeq5.8$. Further along the boundary the $b_1$ comes down into the lattice range, but the $\rho_3$ leaves the trajectory through the rho (figure~\ref{fig:res-slice-spectra}). On this slice, no extremal solution has both a clean $\rho$--$f$ trajectory and a light $b_1$.

There are two truncations in our calculation, either of which could account for the mismatch in the second trajectory. We have imposed only finitely many null constraints, and the families of unnatural parity, which carry a small fraction of the normalization, may not yet be well resolved. Raising the number of constraints from 389 to 542 brings the $b_1$ down to $4.44$, in the direction of the lattice. Over the same range the magnetic bound moves from $0.0469$ to $0.0467$, the angle from $-21.7^\circ$ to $-21.5^\circ$ and the slope through spin four from $0.45$ to $0.44$ (section~\ref{sec:results-selection}).

We have also restricted ourselves to the four-rho amplitude. In the mixed system of pions and rhos the $a_1$ and the $b_1$ can be exchanged between a pion and a rho. Whether the four-rho system, solved exactly, would by itself put these families in place, or whether this requires progressively larger systems of external mesons, is part of what we would like to learn. The study of the mixed system is in progress.

The question can also be put to a test that does not involve the spectrum. The maximal solution fixes the ratio of the two self-couplings of the rho,
\[
  \frac{\lambda_2}{\lambda_1}\simeq-0.57\,,
\]
which a lattice computation at large $N$ could determine from the residues of the form factors of the rho at the rho pole (section~\ref{sec:rhoSelfExchange}). By~\eqref{eq:rhoFormFactors} this ratio has a curious consequence. The residue of the quadrupole form factor is unusually small, about $-0.07$ in units of the residue of the magnetic form factor, against $-1/2$ for the Yang--Mills coupling.

\medskip
\noindent
Our other results do not depend on the answer. The rho must exchange itself. The ratio of its two self-couplings is confined to a wedge around the Yang--Mills value. And the consistency of rho scattering, with the spectrum above the rho left free, requires new states of finite mass and higher spin as soon as the non-minimal coupling of the rho or the pion coupling is switched on. In the extremal solutions we see them line up along Regge trajectories in more than one channel at a time. A short account of the main results is given in a companion letter~\cite{Albert:2026letter}.

\bigskip
\noindent
The paper is organized as follows. In section~\ref{sec:parametrization} we parametrize the four-rho amplitude, in flavor and in spin, and we implement crossing. Section~\ref{sec:EFT} describes the amplitude at low energies in terms of the effective theory of pions and rhos, and section~\ref{sec:PW} its decomposition into partial waves, the $J^{PC}$ sectors and the Regge behavior. In section~\ref{sec:dispersion} we derive the dispersion relations, the null constraints and the positive sum rule that sets our normalization. Section~\ref{sec:targets} explains how each exchange violates the Regge bound and which exchanges can be completed by states at infinity, and introduces the softened Higgs model. Section~\ref{sec:BootstrapProblem} formulates the bootstrap problem and describes its numerical implementation. Our results are collected in section~\ref{sec:results}: the bounds on $\lambda_2$ and $\lambda_\pi$ and the origin of their kinks, the single-rho wedge, and the solution with the largest magnetic coupling. We conclude in section~\ref{sec:discussion}. The appendices contain the kinematics (appendix~\ref{app:kinematics}), the meson data used for comparison (\ref{app:mesons}), a gallery of exchange amplitudes (\ref{app:gallery}), the construction of the partial waves (\ref{app:PW}), the Regge combinations and the null constraints (\ref{app:ReggeCombinations}), the normalization of the states at infinity (\ref{app:infinity}), the analytic argument for exotic mesons (\ref{app:exotics-theorem}), the numerical implementation (\ref{app:numerics}), the spectra of the extremal solutions (\ref{app:spectra}) and additional results (\ref{app:extra}).

\section{Parametrization of the amplitude}
\label{sec:parametrization}

In this work we study the $2\to 2$ scattering of the lightest massive meson of large~$N$ QCD in the chiral limit: the rho. It is a massive meson of spin one which, like all mesons at large~$N$, transforms in the adjoint representation of the $U(N_f)$ unbroken flavor symmetry. For $N_f=2$, this amounts to the isospin triplet $\rho^0,\rho^{\pm}$ accompanied by the isospin singlet~$\omega$. At large $N$ they are all degenerate, and we will denote them collectively by $\rho^a$ with $a=0,...,N_f^2-1$. The rho is further charged under parity and charge conjugation symmetries. In the standard notation  $J^{PC}$ for the quantum numbers it corresponds to $1^{--}$. For reference, the pion is a $0^{-+}$ meson.

The $\rho \rho \to \rho\rho$ scattering amplitude $\mathcal T_{abcd}^{\lambda_1\lambda_2\lambda_3\lambda_4}$ therefore depends on the flavor indices of the mesons as well as their polarization $\lambda_i = +,0,-$. The flavor dependence is analogous to that of the pion amplitude \cite{Albert:2022oes}, we will handle the spin dependence with the methods developed in \cite{Albert:2023jtd,Bertucci:2024qzt}.

\subsection{Flavor}
\label{sec:flavor}

At large~$N$, the only QCD diagrams contributing to meson scattering amplitudes have the topology of a disk, with a quark loop running along the boundary to which mesons attach \cite{tHooft:1973alw,Witten:1979kh}. Mesons can therefore be regarded as open string states of a putative dual confining string theory. As in \cite{Albert:2022oes}, we will only use kinematic consequences of this observation. The first one is that the flavor dependence of the four-rho amplitude can only enter through single traces of $U(N_f)$ generators.

\begin{figure}[htb]
\centering
\includegraphics[scale=0.4]{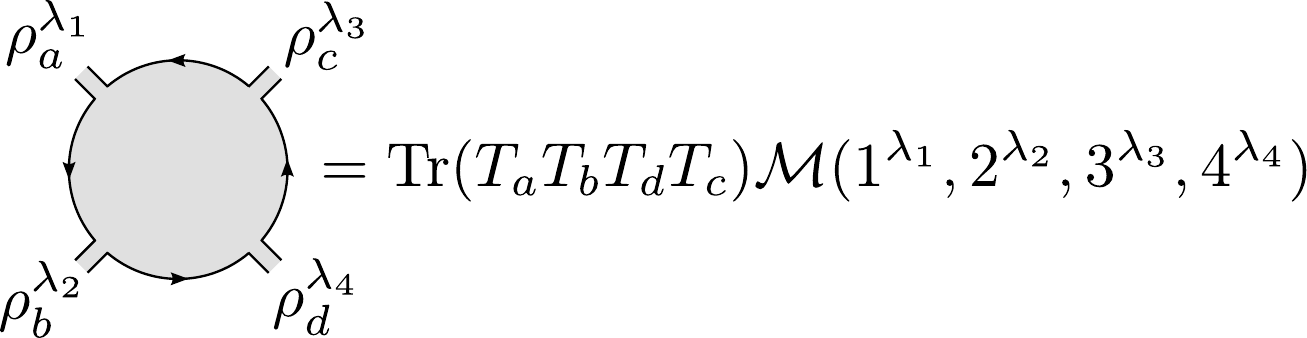}
\caption{Schematic representation of the disk amplitude for four-rho scattering at large $N$.}
\label{fig:4rho}
\end{figure}

This lets us write the full amplitude as
\begin{align} \label{eq:T4rho}
{\cal T}_{abcd}^{\lambda_1\lambda_2\lambda_3\lambda_4}  &= \, 
 4\mathcal M(1^{\lambda_1},2^{\lambda_2},3^{\lambda_3},4^{\lambda_4})\left[\tr \left(T_aT_bT_dT_c\right)+\tr\left(T_aT_cT_dT_b\right)\right] \nonumber \\
& \quad +4\mathcal M(1^{\lambda_1},2^{\lambda_2},4^{\lambda_4},3^{\lambda_3})\left[\tr\left(T_aT_bT_cT_d\right)+\tr\left(T_aT_dT_cT_b\right)\right] \nonumber \\
&\quad +4\mathcal M(1^{\lambda_1},3^{\lambda_3},4^{\lambda_4},2^{\lambda_2})\left[\tr\left(T_aT_cT_bT_d\right)+\tr\left(T_aT_dT_bT_c\right)\right] \,,
\end{align}
where $T_a$ are the $\mathfrak{su}(N_f)$ generators in the fundamental representation, supplemented by $T_0\equiv \frac{1}{\sqrt{2N_f}}\mathds{1}_{N_f}$, and normalized as $\tr\left(T_aT_b\right)=\frac12\delta_{ab}$.\footnote{\label{foot:d-f}They satisfy
\begin{equation*}
    T_a T_b = \frac{1}{2}\sum_{c=0}^{N_f^2-1}(if_{abc} + d_{abc})T_c\,, \quad \text{where}\quad        d_{abc} \equiv 2\tr\left(T_a\{T_b,T_c\}\right)\,, \;\;
    f_{abc} \equiv \frac{2}{i}\tr\left(T_a[T_b,T_c]\right)\,,
\end{equation*}
with $d_{abc}$ totally symmetric and $f_{abc}$ totally antisymmetric.}
The function $\mathcal M(1^{\lambda_1},2^{\lambda_2},3^{\lambda_3},4^{\lambda_4})$, depending only on momenta and polarizations, is the basic disk (or flavor-ordered) amplitude depicted in figure~\ref{fig:4rho}. By performing cuts on the diagram in the usual way, we learn that it only contains single-meson exchanges in the $s$ and $t$ channels (defined as $12\to 34$ and $13\to 24$ in the figure). The absence of exchanges in the $u$ channel can be regarded as a manifestation of the OZI rule \cite{Okubo:1963fa,Zweig:1964jf,Iizuka}.

Each trace in \eqref{eq:T4rho} appears together with its reverse as a consequence of charge conjugation symmetry $C$. On a meson field $\Phi=\Phi^aT_a$ built from a quark bilinear, $C$ acts as $\Phi\mapsto\eta_C\,\Phi^\intercal$, where $\eta_C$ is the $C$-eigenvalue of the neutral members of the multiplet; for the rho, $\eta_C=-1$.\footnote{As is customary, the $C$ label in $J^{PC}$ refers to the neutral members of a flavor multiplet; the transposition maps the charged members into each other, e.g.\ $\rho^+\leftrightarrow\rho^-$.} Acting on \eqref{eq:T4rho}, the four signs cancel, while transposition reverses the order inside each trace, $\tr\left(T_a^\intercal T_b^\intercal T_d^\intercal T_c^\intercal\right)=\tr\left(T_aT_cT_dT_b\right)$. Invariance under $C$ then implies
\begin{equation}\label{eq:reflection}
\mathcal M(1^{\lambda_1},2^{\lambda_2},3^{\lambda_3},4^{\lambda_4})=\mathcal M(1^{\lambda_1},3^{\lambda_3},2^{\lambda_2},4^{\lambda_4})\,,
\end{equation}
i.e.\ the disk amplitude is invariant under reflections of the disk. Bose symmetry then requires that the same function, with permuted arguments, multiplies the remaining traces.

\subsection{Spin}
\label{sec:spin}

We now turn to the dependence of the disk amplitude on the polarizations of the external states. Each rho, being a massive spin-one particle, is described by its momentum $p_i$ and a polarization vector $\epsilon_i^{\lambda_i}$ subject to the transversality condition $p_i\cdot\epsilon_i^{\lambda_i}=0$. This leaves three physical polarizations.
The two \emph{transverse} polarizations, $\lambda_i=\pm1$, are orthogonal to the spatial momentum of the particle, while the \emph{longitudinal} one, $\lambda_i=0$, is aligned with it. The longitudinal mode has no counterpart for massless vectors, and its nonzero components grow with the energy as $\sqrt s/(2m_\rho)$ in the center-of-mass frame. Explicit expressions for all polarization vectors in that frame are collected in appendix~\ref{app:COM}.

At fixed kinematics, the disk amplitude $\mathcal M(1^{\lambda_1},2^{\lambda_2},3^{\lambda_3},4^{\lambda_4})$ therefore has $3^4=81$ helicity components. Rather than working with them directly, we follow~\cite{Chowdhury:2019kaq,Albert:2023jtd,Bertucci:2024qzt} and adopt a covariant description in which the amplitude is expanded as
\begin{equation}\label{eq:covExpans}
    \mathcal M(1^{\lambda_1},2^{\lambda_2},3^{\lambda_3},4^{\lambda_4})=\sum_k M^{(k)}(s,t)\,E_k^{\lambda_1,\lambda_2,\lambda_3,\lambda_4}\,.
\end{equation}
Here the tensor structures $E_k$ are covariant tensors built out of the momenta $p_i$ and the polarization vectors $\epsilon_i$. Little-group covariance requires them to be homogeneous polynomials of degree one in each $\epsilon_i$~\cite{Elvang:2013cua}. The \emph{reduced amplitudes} $M^{(k)}(s,t)$, on the other hand, are functions only of the Mandelstam invariants, which we define as\footnote{Note that in this paper we use all-incoming conventions, $\sum_i p_i=0$, and the metric $(-,+,+,+)$.}
\begin{equation}\label{eq:mandelstam}
    s=-(p_1+p_2)^2\,,\qquad t=-(p_1+p_3)^2\,,\qquad u=-(p_1+p_4)^2\,,\qquad s+t+u=4m_\rho^2\,.
\end{equation}

The symmetries of the problem restrict the allowed structures. First, parity forbids the $E_k$ from involving the Levi-Civita tensor $\varepsilon^{\mu\nu\rho\sigma}$. Second, the Bose symmetry (or crossing) of $\mathcal T$, together with~\eqref{eq:reflection}, implies that $\mathcal M(1^{\lambda_1},2^{\lambda_2},3^{\lambda_3},4^{\lambda_4})$ is invariant under the dihedral group $\mathrm D_8$ of symmetries of the square in figure~\ref{fig:4rho}.\footnote{This is the symmetry group of four-point open string amplitudes. Closed string amplitudes enjoy instead invariance under the full permutation group $\mathrm S_4$.} This group is generated by the two \emph{double exchanges}
\begin{equation}\label{eq:doubleExch}
    (1^{\lambda_1},2^{\lambda_2})\leftrightarrow(3^{\lambda_3},4^{\lambda_4})\,,\qquad
    (1^{\lambda_1},3^{\lambda_3})\leftrightarrow(2^{\lambda_2},4^{\lambda_4})\,,
\end{equation}
together with the reflection $2^{\lambda_2}\leftrightarrow3^{\lambda_3}$ of~\eqref{eq:reflection}. These transformations play rather different roles. The double exchanges generate a $\mathbb Z_2\times\mathbb Z_2$ subgroup that leaves all Mandelstam invariants unchanged: we can thus require each tensor structure $E_k$ to be invariant under it, and no condition on the reduced amplitudes follows. The reflection, instead, swaps $s\leftrightarrow t$ while keeping $u$ fixed, and it constrains the reduced amplitudes themselves.

In four dimensions, there are seventeen independent parity-even structures invariant under the double exchanges. A complete basis was given in~\cite{Bertucci:2024qzt}. We list the structures in \eqref{eq:locMod} of appendix~\ref{app:structures}, in a form that keeps track of their properties under the reflection $2\leftrightarrow3$. Seven pairs of structures, denoted $E_{i,s}$ and $E_{i,t}$ with $i\in\{1,3,5,6,7,8,10\}$, are exchanged with each other, whereas the remaining three, $E_{j,u}$ with $j\in\{2,4,9\}$, are mapped into themselves. Expanding the disk amplitude in this basis and imposing the crossing relation~\eqref{eq:reflection}, we arrive at
\begin{equation}\label{eq:Mexpansion}
\begin{split}
    \mathcal M(1^{\lambda_1},2^{\lambda_2},3^{\lambda_3},4^{\lambda_4})={}&
    \sum_{i\in\{1,3,5,6,7,8,10\}}\Big(\bar M^{(i)}(s,t)\,E_{i,s} + \bar M^{(i)}(t,s)\,E_{i,t}\Big)\\
    &+\sum_{j\in\{2,4,9\}}M^{(j)}(s,t)\,E_{j,u}\,.
\end{split}
\end{equation}
Crossing forces the three reduced amplitudes in the second line to be $s\leftrightarrow t$ symmetric, i.e.\
\begin{equation}\label{eq:Msym}
    M^{(j)}(s,t)=M^{(j)}(t,s)\,,\qquad j=2,4,9\,.
\end{equation}
For the seven reduced amplitudes in the first line, $\bar M^{(i)}$, crossing imposes no constraints: it merely fixes the coefficient of $E_{i,t}$ in terms of that of $E_{i,s}$. We dress these functions with a bar, as a reminder that they have no definite symmetry. The disk amplitude $\mathcal M(1^{\lambda_1},2^{\lambda_2},3^{\lambda_3},4^{\lambda_4})$ is thus encoded in ten reduced amplitudes.

\subsection{Crossing and helicity amplitudes}
\label{sec:crossing}

The ten reduced amplitudes introduced above are enough to parametrize the full amplitude~\eqref{eq:T4rho}. Disk amplitudes with other leg orderings follow from the crossed versions of the same reduced amplitudes: $\mathcal M(1^{\lambda_1},2^{\lambda_2},4^{\lambda_4},3^{\lambda_3})$ is obtained by exchanging particles $3$ and $4$, which swaps $t\leftrightarrow u$,\footnote{Note that this involves nontrivial crossing relations between the tensor structures in \eqref{eq:Mexpansion}. They are given explicitly in table~\ref{tab:crossingE}.} while $\mathcal M(1^{\lambda_1},3^{\lambda_3},4^{\lambda_4},2^{\lambda_2})$ is obtained by the cyclic relabeling $2\to3\to4\to2$, which maps $(s,t,u)\mapsto(t,u,s)$. Crossing symmetry is thus built into our parametrization. Any ten functions $\bar M^{(i)}$ and $M^{(j)}$, with the latter subject only to~\eqref{eq:Msym}, yield a full amplitude that is invariant under all permutations of the external rhos.

For practical applications, we collect all the independent crossed versions of the reduced amplitudes $\bar M^{(i)}, M^{(j)}$ in a list $M_i(s,t)$, $i=1,\ldots,51$,\footnote{The counting 51 comes from $7\times 6$ independent crossed versions of amplitudes $\bar M^{(i)}$ with no symmetry properties, and $3\times 3$ independent crossed versions of $s\leftrightarrow t$ symmetric amplitudes $M^{(j)}$.} in an order that we fix once and for all.\footnote{The first seventeen are the coefficients of the tensor structures in~\eqref{eq:Mexpansion}, in the order in which the structures are listed in~\eqref{eq:locMod}: each $\bar M^{(i)}$ contributes the pair $\bar M^{(i)}(s,t)$, $\bar M^{(i)}(t,s)$, and each $M^{(j)}$ the single entry $M^{(j)}(s,t)$. Thus $M_1(s,t)=\bar M^{(1)}(s,t)$, $M_2(s,t)=\bar M^{(1)}(t,s)$, $M_3(s,t)=M^{(2)}(s,t)$, and so on up to $M_{17}(s,t)=\bar M^{(10)}(t,s)$. The remaining ones follow by cyclic permutations of the Mandelstam invariants, $M_{i+17}(s,t)=M_i(u,s)$ and $M_{i+34}(s,t)=M_i(t,u)$ for $i=1,\ldots,17$. For instance, $M_{18}(s,t)=\bar M^{(1)}(u,s)$, $M_{19}(s,t)=\bar M^{(1)}(s,u)$ and $M_{51}(s,t)=\bar M^{(10)}(u,t)$.}
On these functions, crossing acts in the simplest possible way: exchanging two Mandelstam invariants merely reshuffles them. Hence 
\begin{equation}\label{eq:CsuCst}
    M_i(t,s)=\sum_j X^{st}_{ij}\,M_j(s,t)\,,\quad
    M_i(s,t)=\sum_j X^{su}_{ij}\,M_j(u,t)\,,\quad
    M_i(s,t)=\sum_j X^{tu}_{ij}\,M_j(s,u)\,,
\end{equation}
where $u=4m_\rho^2-s-t$, and $X^{st}$, $X^{su}$ and $X^{tu}$ are constant permutation matrices. For instance, $X^{st}$ exchanges $M_1$ with $M_2$, while it leaves $M_3$ untouched.

Crossing acts simply on these functions, but it is not the only constraint. Unitarity, and the Regge behavior (to be discussed in section~\ref{sec:PW}), are most naturally formulated in terms of \textit{physical} amplitudes, which carry definite helicities and definite quantum numbers in a given channel. Reduced amplitudes have neither. To construct such amplitudes, we first organize the flavor dependence according to the $s$-channel. With standard trace identities for the $U(N_f)$ generators of footnote~\ref{foot:d-f}, \eqref{eq:T4rho} can be recast as\footnote{With this choice, our definitions of $S$, $P$ and $D$ match the isospin channels $I=0$, $I=1$ and $I=2$ for $N_f=2$ as introduced in \cite{Albert:2022oes}.}
\begin{equation}\label{eq:TSPD}
\begin{split}
    \mathcal T_{abcd}^{\lambda_1\lambda_2\lambda_3\lambda_4}={}&\frac13d\indices{_{ab}^e}d_{cde}\,\mathcal A_S^{\lambda_1\lambda_2\lambda_3\lambda_4}(s,t)
    +\frac12f\indices{_{ab}^e}f_{cde}\,\mathcal A_P^{\lambda_1\lambda_2\lambda_3\lambda_4}(s,t)\\
    &+\left(\frac16d\indices{_{ab}^e}d_{cde}+2\left[\tr\big(T_aT_cT_bT_d\big)+\tr\big(T_aT_dT_bT_c\big)\right] \right)\mathcal A_D^{\lambda_1\lambda_2\lambda_3\lambda_4}(s,t)\,,
\end{split}
\end{equation}
where
\begin{align}
\nonumber  \mathcal A_S^{\lambda_1\lambda_2\lambda_3\lambda_4}(s,t)&=3\mathcal M(1^{\lambda_1},2^{\lambda_2},3^{\lambda_3},4^{\lambda_4})+3\mathcal M(1^{\lambda_1},2^{\lambda_2},4^{\lambda_4},3^{\lambda_3})-\mathcal M(1^{\lambda_1},3^{\lambda_3},4^{\lambda_4},2^{\lambda_2})\,,\\
    \mathcal A_P^{\lambda_1\lambda_2\lambda_3\lambda_4}(s,t)&=2\mathcal M(1^{\lambda_1},2^{\lambda_2},3^{\lambda_3},4^{\lambda_4})-2\mathcal M(1^{\lambda_1},2^{\lambda_2},4^{\lambda_4},3^{\lambda_3})\,,\label{eq:ASPD}\\
 \nonumber   \mathcal A_D^{\lambda_1\lambda_2\lambda_3\lambda_4}(s,t)&=2\mathcal M(1^{\lambda_1},3^{\lambda_3},4^{\lambda_4},2^{\lambda_2})\,.
\end{align}
Each of these channels has a transparent physical meaning. In $\mathcal A_S$, particles $1$ and $2$ are coupled through $d_{abc}$, so that only mesons with $C=+$ are exchanged in the $s$-channel; in $\mathcal A_P$ the coupling is $f_{abc}$, and the exchanged mesons have $C=-$ (see section~\ref{sec:sectors}). In $\mathcal A_D$, particles $1$ and $2$ are not adjacent on the disk: this amplitude has no $s$-channel poles, and at large $N$ its $s$-channel imaginary part vanishes identically. The labels are reminiscent of the isospin channels of $N_f=2$.\footnote{For $N_f=2$, restricting the flavor indices to the isovector rho, one finds $\mathcal T^{(I=0)}=3\mathcal A_S-\mathcal A_D$, $\mathcal T^{(I=1)}=2\mathcal A_P$ and $\mathcal T^{(I=2)}=2\mathcal A_D$, where $\mathcal T^{(I)}$ is the coefficient of the projector onto isospin $I$. Thus $\mathcal A_P$ and $\mathcal A_D$ are the isospin-one and isospin-two amplitudes, while the isosinglet receives contributions from both $\mathcal A_S$ and $\mathcal A_D$.}

We now turn to helicities. The three flavor structures in~\eqref{eq:TSPD} are invariant under the double exchanges~\eqref{eq:doubleExch}, and so are the amplitudes $\mathcal A_S$, $\mathcal A_P$ and $\mathcal A_D$. Parity, followed by a rotation by $\pi$ about the axis orthogonal to the scattering plane, leaves all momenta unchanged and flips all helicities, implying $\mathcal A_I^{-\lambda_1-\lambda_2-\lambda_3-\lambda_4} = \mathcal A_I^{\lambda_1\lambda_2\lambda_3\lambda_4}$. Combining parity with the double exchanges reduces the number of independent helicity combinations to 17 for each flavor projection, adding up to the total 51.
We collect them in another list $\mathcal A_i(s,t)$, $i=1,\ldots,51$, where each value of $i$ stands for a flavor channel and a set of helicities, as in $\mathcal A_S^{0000}$. We refer to them as \emph{helicity amplitudes}. They provide an alternative basis to the reduced amplitudes to parametrize the full amplitude \eqref{eq:T4rho}.

Clearly, the two bases are related by a linear transformation,
\begin{equation}\label{eq:AIintermsofMI}
    \mathcal A_i(s,t)=\sum_j E_{ij}(s,t)\,M_j(s,t)\,.
\end{equation}
It can be worked out explicitly by evaluating~\eqref{eq:Mexpansion} and its relabelings on the center-of-mass polarizations of appendix~\ref{app:COM}, and comparing to the helicity amplitudes. This produces the change-of-basis matrix $E_{ij}$, a matrix of dimension $51\times51$ whose entries are linear combinations of the tensor structures~\eqref{eq:locMod}, evaluated in the center-of-mass frame.
They depend on $s$ and $t$ through $\omega$, $k$ and $\theta$, and they are not rational, since they involve square roots of the kinematic variables (see appendix~\ref{app:COM}). At generic kinematics, $E_{ij}$ is invertible, as the counting suggests; we have verified this explicitly.

Combining~\eqref{eq:CsuCst} and~\eqref{eq:AIintermsofMI}, we can also write down how crossing acts on the helicity amplitudes,
\begin{equation}\label{eq:crossingA}
    \mathcal A_i(t,s)=\sum_{j,k,l}E_{ij}(t,s)\,X^{st}_{jk}\,(E^{-1})_{kl}(s,t)\,\mathcal A_l(s,t)\,,
\end{equation}
and similarly for $t\leftrightarrow u$. Unlike in~\eqref{eq:CsuCst}, the crossing matrix now depends on the kinematics, and it mixes all helicities and all flavor channels.  The two descriptions are therefore complementary. Crossing is trivial for the reduced amplitudes, and it is precisely for this reason that we parametrize the amplitude in terms of them. Unitarity, on the other hand, takes its most familiar form for the helicity amplitudes, which admit a partial wave expansion in Wigner $d$-functions, and so does the requirement of bounded growth at high energies. We will come back to these points in section \ref{sec:PW}. The matrix $E_{ij}$ translates the physical requirements from one basis to the other.

\section{Low energies: the pion-rho EFT}
\label{sec:EFT}

Having discussed the general parametrization of the large $N$ four-rho amplitude, we now turn to its low-energy limit. We introduce a cutoff $M$ higher than the mass of the rho, representing the mass of the next meson in the spectrum, and focus on energies below that cutoff. At those scales, we can use an effective description where all the mesons with mass $m\geq M$ have been integrated out, leaving an EFT of pions and rhos. We describe it with the most general Lagrangian of a pion $\pi^a$ and a rho meson $\rho_{\mu}^a$ compatible with the $U(N_f)$ flavor symmetry and the discrete $P$ and $C$ symmetries.

The first few terms read\footnote{One can easily see that these interactions are compatible with $P$ and $C$ by noting that under $P$ we have $\pi\to -\pi$ but $\rho_\mu \to \rho_\mu$, while under $C$, $\pi\to \pi$ but $\rho_\mu \to -\rho_\mu$. As far as invariant tensors go, the epsilon symbol is odd under $P$, and from footnote \ref{foot:d-f} it follows that $f_{abc}$ is odd under $C$ but $d_{abc}$ is even.}
\begin{align}\label{eq:pi-rhoEFT}
    \mathcal L =&\, -\frac{1}{2} \partial_\mu \pi^a \partial^\mu \pi_a
    - \frac{1}{4} F_{\mu\nu}^a F^{\mu\nu}_a - \frac{1}{2} m_\rho^2 \rho_\mu^a \rho^\mu_a \\
    &\, -\lambda_{\pi\pi\rho} f_{abc}\pi^a \partial^\mu \pi^b \rho^c_\mu
    - \frac12\lambda_{\pi\rho\rho} d_{abc} \varepsilon^{\mu\nu\sigma\tau}F_{\mu\nu}^aF_{\sigma\tau}^b\pi^c \nonumber\\
    &\, -\frac{1}{2}\lambda_{\rho\rho\rho}^{(1)}f_{abc}\,\rho_\mu^a \rho_\nu^b F^{c,\mu\nu}
    -\frac{1}{3}\lambda_{\rho\rho\rho}^{(2)} f_{abc} F^{a,\nu}_\mu F^{b,\sigma}_\nu F^{c,\mu}_\sigma + \cdots \,,\nonumber
\end{align}
where we have defined $F_{\mu\nu}^a \equiv \partial_\mu \rho^a_\nu - \partial_\nu \rho_\mu^a$. Here we have only included kinetic terms and three-point couplings. The ``$\cdots$'' stand for higher-point couplings between pions and rhos coming from having integrated out the heavier mesons in the spectrum. We will discuss these terms below. For now, we note that the coupling $\lambda_{\pi\pi\rho}$ enters the $\pi\pi \to \pi\pi$ amplitude studied in \cite{Albert:2022oes,Albert:2023seb}, where bootstrap bounds were derived for it. The pion coupling $\lambda_{\pi\rho\rho}$ and the rho self-couplings $\lambda_{\rho\rho\rho}^{(i)}$ are new to the $\rho\rho\to\rho\rho$ amplitude.\footnote{To assist the reader, we note that the couplings in our conventions have the following mass dimensions: $[\lambda_{\pi\pi\rho}]=0$, $[\lambda_{\pi\rho\rho}]=-1$, $[\lambda_{\rho\rho\rho}^{(1)}]=0$, $[\lambda_{\rho\rho\rho}^{(2)}]=-2$.} They will be the main targets of this paper.

We should note that in writing \eqref{eq:pi-rhoEFT} we ignored the spontaneously broken chiral symmetry. That is, while we ensured that it is compatible with the preserved diagonal $U(N_f)_V$, we did not require invariance under the full $U(N_f)_L\times U(N_f)_R$. This is to be contrasted with the familiar chiral Lagrangian for pions alone,
\begin{align} \label{eq:Lchiral}
    \mathcal{L}_\text{Ch} = &\,
    -\frac{f_\pi^2}{4}
    \tr\left(\partial_\mu U \partial^\mu U^\dagger\right)+\cdots\,,
\end{align}
where $U(x) = \exp\left[i\frac{ 2 }{f_\pi }T_a \pi^a( x ) \right]$ transforms as $U\to LUR^\dagger$ under $L,R\in U(N_f)_{L,R}$. One can introduce the rho meson into this Lagrangian while keeping full $U(N_f)_L\times U(N_f)_R$ invariance using the CCWZ formalism \cite{Coleman:1969sm,Callan:1969sn} (see \cite{Georgi:1984zwz} for a pedagogical introduction). This would impose additional relations between Wilson coefficients compared to the most general action of pions and rho mesons. However, since it does not affect the on-shell three-point couplings listed in \eqref{eq:pi-rhoEFT}, only higher-point contact terms, we will not keep track of these additional constraints.

It is also useful to note that there exist phenomenological models that make additional assumptions beyond the general action \eqref{eq:pi-rhoEFT}. A well-known one \cite{Bando:1984ej,Bando:1987br} (see e.g.\ \cite{Komargodski:2010mc} for a review) is based on identifying a certain ``hidden local symmetry'' (HLS) of the chiral Lagrangian and introducing the rho meson as a gauge field for it. As a result, the various couplings in \eqref{eq:pi-rhoEFT} are related to a single gauge coupling $g$ and one additional parameter $a$, and so is the mass, which is generated \`a la Higgs: $\lambda_{\rho\rho\rho}^{(1)}=g$, $\lambda_{\rho\rho\rho}^{(2)}=0$, $\lambda_{\pi\pi\rho}=\tfrac a2\,g$ and $m_\rho^2=a\,g^2f_\pi^2$ (see~\cite{Harada:2003jx} for a review). For $a=2$ the rho couples universally, $\lambda_{\pi\pi\rho}=\lambda_{\rho\rho\rho}^{(1)}$, and one recovers the KSRF relation $m_\rho^2=2\lambda_{\pi\pi\rho}^2f_\pi^2$. The coupling $\lambda_{\pi\rho\rho}$ belongs to the anomalous sector of the model, and is not fixed without further assumptions. At the level of four-rho scattering, with which we are concerned here, the only implications of the HLS model are that $\lambda_{\rho\rho\rho}^{(1)}$ is nonzero but $\lambda_{\rho\rho\rho}^{(2)}=0$, as befits a non-Abelian gauge field with a Yang--Mills action. Needless to say, we will not adopt any such models.

In the remainder of this section, we discuss how these parameters enter the four-rho amplitude at low energies through the exchange of an internal pion and a rho. We also discuss contact terms.

\subsection{Pion exchange}
The first contribution to the four-rho amplitude is the massless pion exchange. In the full amplitude, it reads 
\begin{equation}
    \mathcal T^{\lambda_1\lambda_2\lambda_3\lambda_4}_{abcd} = -16 \lambda_{\pi\rho\rho}^2 d\indices{_{ab}^e}d_{cde} \frac{1}{s}\varepsilon(p_1,\epsilon_1,p_2,\epsilon_2)\varepsilon(p_3,\epsilon_3,p_4,\epsilon_4) + (t\text{-ch}) + (u\text{-ch})\,,
\end{equation}
where we have defined $\varepsilon(v,w,r,s)\equiv \varepsilon^{\mu\nu\rho\sigma} v_\mu w_\nu r_\rho s_\sigma $.
Comparing to the general parametrization \eqref{eq:T4rho} we obtain the corresponding contribution to the disk amplitude,
\begin{equation}
    \mathcal M(1^{\lambda_1},2^{\lambda_2},3^{\lambda_3},4^{\lambda_4})
    = -8 \lambda_{\pi\rho\rho}^2 \left( \frac{1}{s}\varepsilon(p_1,\epsilon_1,p_2,\epsilon_2)\varepsilon(p_3,\epsilon_3,p_4,\epsilon_4) + (t\text{-ch}) \right).
\end{equation}
Notice how it enjoys the full $\mathrm D_8$ symmetry of double exchanges and the single exchange $2^{\lambda_2} \leftrightarrow 3^{\lambda_3}$ that we discussed in section \ref{sec:spin}.

By expanding the disk amplitude in the basis of tensor structures as in \eqref{eq:Mexpansion},\footnote{This can be done e.g.\ by passing to the so-called bare module of \cite{Chowdhury:2019kaq}, as discussed in \cite{Albert:2023jtd,Bertucci:2024qzt}.} we obtain the pion contribution to the reduced amplitudes:
\begin{alignat}{2}\label{eq:pionpole}
    \bar M_{\text{pion}}^{(1)}(s,t) &= 2 \lambda_{\pi\rho\rho}^2(u-s) \,,\qquad 
    &M_\text{pion}^{(2)}(s,t) &= 2 \lambda_{\pi\rho\rho}^2(s+t-2u) \,, \nonumber\\
    \bar M_\text{pion}^{(3)}(s,t) &= -4 \lambda_{\pi\rho\rho}^2 \,, \qquad
    &M_\text{pion}^{(4)}(s,t) &= -8 \lambda_{\pi\rho\rho}^2 \,,\nonumber\\
    \bar M_\text{pion}^{(5)}(s,t) &= 2 \lambda_{\pi\rho\rho}^2 \frac{s+t-u}{t}\,,\qquad
    &\bar M_\text{pion}^{(6)}(s,t) &= -4 \lambda_{\pi\rho\rho}^2 \,,\\
    \bar M_\text{pion}^{(7)}(s,t) &= -2 \lambda_{\pi\rho\rho}^2 \frac{s+t-u}{s} \,,\qquad
    &\bar M_\text{pion}^{(8)}(s,t) &= 8 \lambda_{\pi\rho\rho}^2\frac{1}{t} \,,\nonumber\\
    M_\text{pion}^{(9)}(s,t) &= 8 \lambda_{\pi\rho\rho}^2\frac{s+t}{st} \,,\qquad
    &\bar M_\text{pion}^{(10)}(s,t) &= -8\lambda_{\pi\rho\rho}^2 \frac{1}{s} \,.\nonumber
\end{alignat}
Notice that the unbarred amplitudes have the $s\leftrightarrow t$ symmetry anticipated in \eqref{eq:Msym}. It is also interesting to point out that at the level of the reduced amplitudes the pion does not always contribute as a pole. Since it couples derivatively to the rho as $\sim FF\pi$, and the polarization structures $E_k$ listed in appendix~\ref{app:structures} take away different powers of momenta, the massless pole becomes a polynomial in some of the reduced amplitudes.

Despite the explicit poles in \eqref{eq:pionpole}, all physical (helicity) amplitudes, evaluated in the center-of-mass frame, are free from massless poles at $s=0$, $t=0$ or $u=0$. For instance, we find
\begin{equation}
    \mathcal A^{++++}_S=8(s-6m_\rho^2)\lambda_{\pi\rho\rho}^2, \quad \mathcal A^{+++0}_S=0, \quad \ldots\,.
\end{equation}
Some of them have kinematic poles at $s=4m_\rho^2$, for instance $\mathcal A^{+0+0}_S=\frac{8tm_\rho^2}{4m_\rho^2-s}\lambda_{\pi\rho\rho}^2$. This is in contrast to the exchange of a generic, massive, parity-odd scalar $\alpha$. Using the expressions in appendix~\ref{app:gallery}, we have for instance
\begin{align}
     \mathcal A^{++++}_S=\left(\frac{12M_\alpha^2(4m_\rho^2-M_\alpha^2)}{M_\alpha^2-s}-
     \frac{4M_\alpha^4s(t+u-2M_\alpha^2)}{(M_\alpha^2-t)(M_\alpha^2-u)(4m^2_\rho-s)}-\frac{32M_\alpha^2m_\rho^2}{4m_\rho^2-s}
     \right)c_\alpha^2+\text{reg.},
\end{align}
where all poles vanish in the limit $M^2_\alpha\to0$.

\subsection{Rho self-exchanges}
\label{sec:rhoSelfExchange}

After the pion exchange, the next contribution to the low-energy amplitude comes from the rho self-exchange. Since there are two independent self-couplings, we have contributions proportional to $(\lambda_{\rho\rho\rho}^{(1)})^2$, $\lambda_{\rho\rho\rho}^{(1)}\lambda_{\rho\rho\rho}^{(2)}$ and $(\lambda_{\rho\rho\rho}^{(2)})^2$. They are listed below:
\begingroup
\allowdisplaybreaks
\begin{align}
\bar M_{\text{rho}}^{(1)}(s,t) &=\left(\frac{2 t-3 m_\rho^2}{m_\rho^2-s}-1\right) \frac{(\lambda_{\rho\rho\rho}^{(1)}-m_\rho^2\lambda_{\rho\rho\rho}^{(2)})^2}{2}
+
\frac{s(3m_\rho^2-s)(\lambda_{\rho\rho\rho}^{(1)}-m_\rho^2\lambda_{\rho\rho\rho}^{(2)})\lambda_{\rho\rho\rho}^{(2)}}{m_\rho^2-t}
\nonumber\\
&\quad+\frac{(s^2+2 s t-4 s u+t^2-u^2)\lambda_{\rho\rho\rho}^{(1)}\lambda_{\rho\rho\rho}^{(2)}}{4m_\rho^2}-\frac{(2 s^2+7 s t-11 s u+t^2-u^2)(\lambda_{\rho\rho\rho}^{(2)})^2}8
\,,\nonumber\\
M_{\text{rho}}^{(2)}(s,t) &=\frac{stu(s+t-u)(\lambda_{\rho\rho\rho}^{(1)}-m_\rho^2\lambda_{\rho\rho\rho}^{(2)})\lambda_{\rho\rho\rho}^{(2)}}{2m_\rho^2(m_\rho^2-s)(m_\rho^2-t)}
\,,\nonumber\\
\bar M_{\text{rho}}^{(3)}(s,t) &=\frac{1}{4m_\rho^2(m_\rho^2-s)(m_\rho^2-t)}\bigg(
(16 m_\rho^6+s t^2-4 m_\rho^4 (s+2 t)-4 s t u+t^3+t^2 u)\lambda_{\rho\rho\rho}^{(1)}\lambda_{\rho\rho\rho}^{(2)}
\nonumber\\&\quad\qquad
-m_\rho^2(16 m_\rho^4(s+t)-s^3-4 s^2 t-s^2 u-11 s t u-t^3-t^2 u)(\lambda_{\rho\rho\rho}^{(2)})^2\bigg)
\,,\nonumber\\
M_{\text{rho}}^{(4)}(s,t) &=\frac{s t(s + t - u)(\lambda_{\rho\rho\rho}^{(1)}-m_\rho^2\lambda_{\rho\rho\rho}^{(2)})\lambda_{\rho\rho\rho}^{(2)}}{2m_\rho^2(m_\rho^2-s)(m_\rho^2-t)}
\,,\nonumber\\
\bar M_{\text{rho}}^{(5)}(s,t) &=-\frac{2(\lambda_{\rho\rho\rho}^{(1)}-m_\rho^2\lambda_{\rho\rho\rho}^{(2)})^2}{m_\rho^2-s}
\nonumber\\
&\quad +(\lambda_{\rho\rho\rho}^{(1)}-m_\rho^2\lambda_{\rho\rho\rho}^{(2)})\frac{-4m_\rho^2\lambda_{\rho\rho\rho}^{(1)}+(s (t-2 u)+t (t+u))\lambda_{\rho\rho\rho}^{(2)}}{2m_\rho^2(m_\rho^2-t)}
\,,\nonumber\\
\bar M_{\text{rho}}^{(6)}(s,t) &=\frac{2(\lambda_{\rho\rho\rho}^{(1)}-m_\rho^2\lambda_{\rho\rho\rho}^{(2)})^2}{m_\rho^2-s}-\left(\frac{st}{m_\rho^2(m_\rho^2-t)}-2\right)(\lambda_{\rho\rho\rho}^{(1)}-m_\rho^2\lambda_{\rho\rho\rho}^{(2)})\lambda_{\rho\rho\rho}^{(2)}
\,,\nonumber\\
\bar M_{\text{rho}}^{(7)}(s,t) &=
\frac{t(s-3t+5u)(\lambda_{\rho\rho\rho}^{(1)}-m_\rho^2\lambda_{\rho\rho\rho}^{(2)})\lambda_{\rho\rho\rho}^{(2)}}{4m_\rho^2(m_\rho^2-t)}
\nonumber\\
&\quad +
\frac{(\lambda_{\rho\rho\rho}^{(1)}-m_\rho^2\lambda_{\rho\rho\rho}^{(2)})(2m_\rho^2\lambda_{\rho\rho\rho}^{(1)}-(m_\rho^2-t)(2m_\rho^2-t)\lambda_{\rho\rho\rho}^{(2)})}{m_\rho^2(m_\rho^2-s)}
\,,\nonumber\\
\bar M_{\text{rho}}^{(8)}(s,t) &=\frac{(s-t-u)(\lambda_{\rho\rho\rho}^{(1)}-m_\rho^2\lambda_{\rho\rho\rho}^{(2)})\lambda_{\rho\rho\rho}^{(2)}}{m_\rho^2(m_\rho^2-t)}
\,,\nonumber\\
M_{\text{rho}}^{(9)}(s,t) &=-\frac{(s+t-u)^2(\lambda_{\rho\rho\rho}^{(1)}-m_\rho^2\lambda_{\rho\rho\rho}^{(2)})\lambda_{\rho\rho\rho}^{(2)}}{2m_\rho^2(m_\rho^2-s)(m_\rho^2-t)}
\,,\nonumber\\
\bar M_{\text{rho}}^{(10)}(s,t) &=\frac{2 (t-u) (\lambda_{\rho\rho\rho}^{(2)})^2}{m_\rho^2-s}
\,.
\label{eq:rhoExchangeMain}
\end{align}
\endgroup
Although we present this exchange as part of the low-energy EFT, in practice, it will be convenient to treat the $s=m_\rho^2$ pole as a ``high-energy'' exchange in dispersion relations. We will come back to this point below.

The two self-couplings have a simple meaning on shell. When the three rhos are on shell, the cubic amplitude contains only two tensor structures, the one of Yang--Mills theory, $(\epsilon_1\cdot\epsilon_2)\,\epsilon_3\cdot(p_1-p_2)+\text{cyclic}$, and $(\epsilon_1\cdot p_2)(\epsilon_2\cdot p_3)(\epsilon_3\cdot p_1)$. Their coefficients are proportional to
\begin{equation}\label{eq:magneticCoupling}
    \lambda_1\equiv\tfrac12\big(\lambda^{(1)}_{\rho\rho\rho}-m_\rho^2\lambda^{(2)}_{\rho\rho\rho}\big)\,,\qquad
    \lambda_2\equiv m_\rho^2\lambda^{(2)}_{\rho\rho\rho}\,,
\end{equation}
respectively: since the rhos are massive, the operator with three field strengths also contributes to the first structure, in proportion to $m_\rho^2$. These are the two combinations that appear in the residues of~\eqref{eq:rhoExchangeMain}.

The same two numbers can be read as form factors. The matrix element of the isospin current between two rhos is described by a charge, a magnetic dipole and an electric quadrupole form factor, $G_C(q^2)$, $G_M(q^2)$ and $G_Q(q^2)$.\footnote{We use the standard decomposition of the vertex of a particle of spin one, normalized so that the vertex of Yang--Mills theory has $G_C=1$, $G_M=2$ and $G_Q=-1$ at $q^2=0$, in units of the gauge coupling.} At large $N$ each of them is a sum of poles at the masses of the vector mesons, and the residue at $q^2=m_\rho^2$ is the on-shell amplitude of three rhos, times the decay constant of the rho. In units of the latter,
\begin{equation}\label{eq:rhoFormFactors}
    \res_{q^2=m_\rho^2}G_M=4\lambda_1\,,\qquad
    \res_{q^2=m_\rho^2}G_Q=-\big(2\lambda_1+3\lambda_2\big)\,,\qquad
    \res_{q^2=m_\rho^2}G_C=\tfrac73\lambda_1+\tfrac12\lambda_2\,.
\end{equation}
The magnetic form factor is the only one whose residue involves $\lambda_1$ alone. We call $\lambda_1$ the \emph{magnetic coupling} of the rho: it is the part of the magnetic form factor of the rho that is due to the rho itself. It will play a central role in section~\ref{sec:results}.

A historical remark is in order. In the literature on vector meson dominance the sum over poles is truncated to the rho, and the vertex of~\eqref{eq:pi-rhoEFT} is continued to $q^2=0$. There $G_C(0)=\lambda^{(1)}_{\rho\rho\rho}$, while $G_M$ and $G_Q$ keep the values~\eqref{eq:rhoFormFactors}, so that $\lambda^{(1)}_{\rho\rho\rho}$ plays the role of the charge and the angle of the couplings becomes a gyromagnetic ratio, together with a quadrupole moment,
\begin{equation}\label{eq:gyromagnetic}
    g\equiv\frac{G_M(0)}{G_C(0)}=2-\frac{2m_\rho^2\lambda^{(2)}_{\rho\rho\rho}}{\lambda^{(1)}_{\rho\rho\rho}}\,,\qquad
    \frac{G_Q(0)}{G_C(0)}=-1-\frac{2m_\rho^2\lambda^{(2)}_{\rho\rho\rho}}{\lambda^{(1)}_{\rho\rho\rho}}\,,
\end{equation}
equal to $2$ and $-1$ for the Yang--Mills coupling. We do not make the assumption of vector meson dominance. The continuation to $q^2=0$ depends on the choice of fields, and in large $N$ QCD the magnetic moment of the rho receives contributions from all vector mesons. On shell, Bose symmetry ties the charge and the dipole structures of the three-rho vertex in the ratio of Yang--Mills theory, whatever the value of $\lambda_2$. The rho therefore contributes to its own gyromagnetic ratio exactly as a Yang--Mills field would, and any departure from $g=2$ is due to the excited vector mesons. The moments of the rho are observables of its form factors, not of the scattering of four rhos; they could be studied by extending the form factor bootstrap of~\cite{Albert:2026ff} to the rho.

\subsection{Contact terms}
The final contribution to the low-energy four-rho amplitude comes from four-point contact terms. At large $N$, they take the form of a single trace, $\tr\left(\rho\rho\rho\rho\right)$, where the rho is a matrix in the adjoint of $U(N_f)$, with any number of derivatives sprinkled among the rhos. The essential feature of our decomposition in polarization structures~\eqref{eq:Mexpansion} is that these contact terms contribute as polynomials in $s,t$ to the reduced amplitudes $\bar M^{(i)}(s,t)$, $M^{(j)}(s,t)$.\footnote{In the language of~\cite{Chowdhury:2019kaq}, this is the statement that we are using a \textit{local module}.} Indeed, one can check that the following ten interactions generate a constant term in the ten independent reduced amplitudes,
\begin{equation}
    \begin{gathered}
\tr\left(\rho_\mu\rho^\mu\rho_\nu\rho^\nu\right)
\,,\quad
\tr\left(\rho_\mu\rho_\nu\rho^\mu\rho^\nu\right)
\,,\quad 
\tr\left(
  \rho_\mu\rho^\mu(\partial_\beta\rho^\alpha)(\partial_\alpha\rho^\beta)
\right)\,,\\
\tr\left(
  \rho_\mu(\partial_\beta\rho^\alpha)\rho^\mu(\partial_\alpha\rho^\beta)
\right)\,,
\quad
\tr\left(
  (\partial_\alpha\rho_\mu)\rho^\alpha\rho^\beta(\partial_\beta\rho^\mu)
\right)\,,\quad
\tr\left(
  (\partial_\alpha\rho_\mu)(\partial_\beta\rho^\mu)\rho^\alpha\rho^\beta
\right)\,,\\
\tr\left(
  (\partial_\alpha\rho_\mu)\rho^\alpha(\partial_\beta\rho^\mu)\rho^\beta
\right)
+
\tr\left(
  \rho^\beta(\partial_\beta\rho^\mu)\rho^\alpha(\partial_\alpha\rho_\mu)
\right)\,,
\\
\tr\left(
  (\partial_\delta\rho^\alpha)(\partial_\gamma\rho^\beta)
  (\partial_\alpha\rho^\gamma)(\partial_\beta\rho^\delta)
\right)\,,\quad
\tr\left(
  (\partial_\delta\rho^\alpha)(\partial_\gamma\rho^\beta)
  (\partial_\beta\rho^\gamma)(\partial_\alpha\rho^\delta)
\right)\,,
\\
\tr\left(
  (\partial_\beta\rho^\alpha)(\partial_\gamma\rho^\beta)
  (\partial_\delta\rho^\gamma)(\partial_\alpha\rho^\delta)
\right)
+
\tr\left(
  (\partial_\alpha\rho^\delta)(\partial_\delta\rho^\gamma)
  (\partial_\gamma\rho^\beta)(\partial_\beta\rho^\alpha)
\right)\,.
\end{gathered}
\end{equation}
Any additional contracted pair of derivatives, $\partial_\alpha\partial^\alpha$, contributes $\sim p_i\cdot p_j$ to the amplitude, which translates into a polynomial in $s$ and $t$.

The expansion of the reduced amplitudes around $s,t\sim 0$ therefore takes the form
\begin{subequations}
\begin{align}
    \bar M_\text{low}^{(i)}(s,t)&\approx \bar M_\text{pion}^{(i)}(s,t) + \sum_{n=0}^\infty\sum_{\ell=0}^{n} g^{(i)}_{n,\ell} s^{n-\ell}t^\ell\,,\qquad\;\; (i=1,3,5,6,7,8,10)\\
    M_\text{low}^{(i)}(s,t)&\approx M_\text{pion}^{(i)}(s,t) + \sum_{n=0}^\infty\sum_{\ell=0}^{[n/2]} g^{(i)}_{n,\ell} (s^{n-\ell}t^\ell + t^{n-\ell}s^\ell)\,. \qquad (i=2,4,9)
\end{align}
\end{subequations}
Note that the pion contribution \eqref{eq:pionpole} is polluted by contact terms in the reduced amplitudes $M^{(i)}$ for $i=1,2,3,4,6$ because it contributes polynomially. The pion coupling squared $\lambda_{\pi\rho\rho}^2$ is safe from contact term ambiguities in the remaining amplitudes in the cases where it enters as a residue of a massless pole.

\section{High energies: partial waves and Regge behavior}
\label{sec:PW}

Our constraints on the amplitude will stem from two principles: crossing symmetry, discussed in section~\ref{sec:spin}, and unitarity, to which we now turn. Unitarity is best expressed in terms of a partial wave expansion. For external particles carrying spin and flavor, this expansion is considerably more involved than for scalars, and we construct it using the covariant formalism of~\cite{Albert:2023jtd}, which extends that of~\cite{Caron-Huot:2022jli} to external states with flavor indices.

The idea is to expand the amplitude over all the states that can be exchanged in a given channel, say the $s$-channel. This yields a sum over spins $J$ and representations $\mathcal R$ of $U(N_f)$,
\begin{equation}\label{eq:PWexp}
    \mathcal T=\sum_{\mathcal R,J}n_J^{\mathcal R}\sum_{i,j}\big(a_J^{\mathcal R}(s)\big)_{ji}\big(\pi_J^{\mathcal R}\big)^{ij}\,.
\end{equation}
Here $n_J^{\mathcal R}$ are normalization constants, whose values play no role in what follows. The partial waves $\pi_J^{\mathcal R}$ generalize the Legendre polynomials of scalar scattering, and $a_J^{\mathcal R}(s)$ are the corresponding partial wave coefficients. Both are matrices, because a state with given quantum numbers can in general couple to the external particles in several independent ways. Unitarity then implies that the spectral densities are positive semidefinite,
\begin{equation}\label{eq:positivity}
    \rho_J^{\mathcal R}(s)\equiv\operatorname{Im}a_J^{\mathcal R}(s)\succcurlyeq0\,, \qquad s\geq 4m_\rho^2\,.
\end{equation}
Full unitarity would impose further, non-linear constraints. At large $N$, however, these become trivial, since $a_J^{\mathcal R}$ is of order $1/N$ and the non-linear terms are suppressed by an additional power of $1/N$.

The partial waves themselves follow from factorization. Exchanging a state of spin $J$ in the representation $\mathcal R$ means that, close to the corresponding pole, the amplitude factorizes into two three-point vertices, contracted over the indices of the exchanged state. The partial waves are therefore obtained by gluing invariant tensors,
\begin{equation}\label{eq:gluing}
    \big(\pi_J^{\mathcal R}\big)^{ij}=\overline{v^{i,\alpha,A}(3,4)}\,g_{\alpha\beta}\,g_{AB}\,v^{j,\beta,B}(1,2)\,,
\end{equation}
where $v^{j,\beta,B}(1,2)$ is a three-point vertex between particles $1,2$ and the exchanged state, $\beta$ is an index in the spin-$J$ representation of the little group $SO(3)$, $B$ is an index in $\mathcal R$, and $g_{\alpha\beta}$, $g_{AB}$ are the corresponding invariant metrics. The labels $i,j$ run over the independent vertices. Constructing the partial waves thus requires two steps: first we classify all the vertices, then we glue them. We describe both steps in detail in appendix~\ref{app:PW}. Here we focus on their main outcome, namely the set of independent sectors that appear in the sum~\eqref{eq:PWexp}.

\subsection{Decomposition into sectors}
\label{sec:sectors}

The sum over representations in \eqref{eq:PWexp} may appear daunting at first, but it simplifies in two ways for large $N$ meson scattering. The first simplification comes from the discrete symmetries $P$ and $C$. They restrict the allowed three-point vertices, and they split the sum~\eqref{eq:PWexp} into independent sectors labeled by $J^{PC}$, whose spectral densities must be positive semidefinite separately. The second simplification, which is specific to large $N$, is that the only exchanges in meson amplitudes are single-meson states. Traditionally, this is taken to mean that the quark model becomes exact at large $N$ and that one should exclude meson quantum numbers that are not compatible with a pure $q\bar q$ bound state. In the literature, such mesons, dubbed \textit{exotic}, come in two kinds:
\begin{itemize}
    \item \textit{Exotic mesons of the first kind:} their representation $\mathcal R$ is not the adjoint of $U(N_f)$.
    \item \textit{Exotic mesons of the second kind:} they have $J^{PC}=\text{even}^{+-}$, $ \text{odd}^{-+}$, or $0^{--}$.
\end{itemize}
The exclusion of these quantum numbers from the sum in \eqref{eq:PWexp} gives rise to what were dubbed \textit{large~$N$ selection rules} in \cite{Albert:2023jtd}.

As it turns out, these exclusions are too restrictive, and they yield bootstrap bounds that rule out all parameter space! We will see this explicitly in section~\ref{sec:results-exotics}. The resolution is that exotic mesons of the second kind are not actually suppressed at large~$N$~\cite{Cohen:1998jb}. Indeed, it is true that at large $N$ mesons contain no quarks beyond one $q\bar q$ pair, but they can contain any number of gluons. Since only the quarks carry flavor, all mesons carry the representation $\mathcal R = \text{fund}\otimes\overline{\text{fund}}=\text{adj}$ of $U(N_f)$, forbidding exotics of the first kind. This is purely a constraint from large $N$ \textit{kinematics}. In contrast, the argument against exotics of the second kind adopts \textit{dynamics} of the quark model. Namely, it assumes a quark and an antiquark orbiting each other with orbital angular momentum $L$ and total spin~$S$, giving quantum numbers $P=(-1)^{L+1}$ and $C=(-1)^{L+S}$, which can realize neither $0^{--}$, $\text{even}^{+-}$ nor $\text{odd}^{-+}$. As noted above, even at large $N$, mesons can have an arbitrary number of gluons bound together with the quarks. This richer system can attain any quantum numbers $J^{PC}$, so exotic mesons of the second kind ought not to be excluded.

To summarize, the sum in \eqref{eq:PWexp} is organized in independent $J^{PC}$ sectors (with $J,P,C$ spanning all possibilities), and restricted to the representation $\mathcal R = \text{adj}$ of $U(N_f)$. We now discuss which vertices $v^{j,\beta,B}(1,2)$ populate each sector in four-rho scattering. The flavor part of a vertex between two rhos and an adjoint meson is $d_{abc}$ or $f_{abc}$, respectively corresponding to an exchanged state with $C=+$ or $C=-$. The little-group part is built out of the momenta and polarizations of the two rhos. For $J\geq2$ there are nine independent structures $v^{i}$ (as many as the $3\times3$ polarizations of the rhos), each of them with a definite parity. They are reported explicitly in~\eqref{eq:lgPW}. Fewer structures survive for $J=0,1$. Finally, Bose symmetry under the exchange of the two rhos fixes which little-group structures combine with $d_{abc}$ and which with $f_{abc}$.

The detailed construction of the structures $v^i$, together with their parity and their behavior under the exchange of the two rhos, is given in appendix~\ref{app:vertices}. The result is summarized in table~\ref{tab:sectors}. Each cell of the table defines an independent sector, and the number of vertices it contains is the size of the corresponding partial wave matrix $\pi_J^{PC}$, which is obtained by gluing the vertices as described in appendix~\ref{app:gluing}. For instance, the rho itself is exchanged in the $1^{--}$ sector,\footnote{The vertices of table~\ref{tab:sectors} describe the exchange of generic massive mesons with given quantum numbers. The exchange of a rho itself requires more care. The table allows in principle three vertices, $v^1$, $v^5$ and $v^{6+}$. In this case, however, the exchanged particle is identical to the external ones, and crossing symmetry imposes an additional constraint: once contracted with the on-shell polarization vector $\epsilon_3$ of the exchanged rho, the vertex must be invariant under the exchange of any two of the three rhos. Only two combinations survive, namely $v^5$ and $v^{6+}-\frac12v^1$, which are in one-to-one correspondence with the three-rho couplings associated to $\lambda_{\rho\rho\rho}^{(1)}$ and $\lambda_{\rho\rho\rho}^{(2)}$ defined in section~\ref{sec:EFT}.} and the pion in the $0^{-+}$ one.

\begin{table}[htb]
\centering
\renewcommand{\arraystretch}{1.2}
\begin{tabular}{c||c|c|c|c||c|c|c|c|}
& \multicolumn{4}{c||}{$C=+$} & \multicolumn{4}{c|}{$C=-$}\\
\hline
& $J=0$ & $J=\text{even}$ & $J=1$ & $J=\text{odd}$ & $J=0$ & $J=\text{even}$ & \multicolumn{2}{c|}{$J=1,\text{odd}$}\\
\cline{2-9}
$P=+$
& $\begin{array}{c} v^1 \\ v^5\end{array}$
& $\begin{array}{c} v^1 \\ v^2 \\ v^5 \\ v^{6+}\end{array}$
& $v^{7+}$
& $\begin{array}{c} v^4 \\ v^{7+}\end{array}$
&
---
&
$v^{6-}$
& \multicolumn{2}{c|}{$\begin{array}{c} v^3 \\ v^{7-}\end{array}$}\\
\hline
& $J=0$ & $J=\text{even}$ & \multicolumn{2}{c||}{$J=1,\text{odd}$} & $J=0$ & $J=\text{even}$ & $J=1$ & $J=\text{odd}$\\
\cline{2-9}
$P=-$
& $v^3$
& $\begin{array}{c} v^3 \\ v^{7-}\end{array}$
& \multicolumn{2}{c||}{
$v^{6-}$}
&
---
& $\begin{array}{c} v^4 \\ v^{7+}\end{array}$
& $\begin{array}{c} v^1 \\ v^5 \\ v^{6+}\end{array}$
& $\begin{array}{c} v^1 \\ v^2 \\ v^5 \\ v^{6+}\end{array}$\\
\hline
\end{tabular}
\caption{Three-point vertices between two rhos and a meson with quantum numbers $J^{PC}$, at large~$N$. Here $J=\text{even}$ and $J=\text{odd}$ exclude $J=0$ and $J=1$, respectively. The little-group parts $v^i$ are given in~\eqref{eq:lgPW}, while the flavor part is $d_{abc}$ for $C=+$ and $f_{abc}$ for $C=-$. Each cell defines an independent sector, with a partial wave matrix $\pi_J^{PC}$ obtained by gluing the vertices it contains.
}
\label{tab:sectors}
\end{table}

The sectors of table~\ref{tab:sectors} are populated by well-known families of mesons. In the standard nomenclature~\cite{ParticleDataGroup:2020ssz}, the name of a meson is fixed by its $J^{PC}$ quantum numbers and by its isospin, while the spin appears as a subscript (omitted for famous light mesons like $\pi,\eta,\rho,\omega,\ldots$). The different families fill the quadrants of table~\ref{tab:sectors}:
\begin{equation}\label{eq:families}
\begin{aligned}
    J^{++}&:\quad a_J,\ f_J\,, &\qquad& J\geq0\,,\\
    J^{+-}&:\quad b_J,\ h_J\,, && J\ \text{odd}\,,\quad  &&(\text{exotic }J\ \text{even})\\
    J^{-+}&:\quad \pi_J,\ \eta_J\,, && J\ \text{even}\,,\quad  &&(\text{exotic }J\ \text{odd})\\
    J^{--}&:\quad \rho_J,\ \omega_J,\ \phi_J\,, && J\geq1\,, \quad  &&(\text{exotic }J=0)\,.
\end{aligned}
\end{equation}
In each line, the first state is an isovector, while the others are isoscalars, the $\phi_J$ being mostly made of strange quarks. Of course, at large~$N$ all isospin projections are degenerate and we will treat the different names of each family interchangeably.

In turn, the mesons in these families are organized in \emph{Regge trajectories}, with their squared masses growing approximately linearly with spin, see e.g.~\cite{Chen:2021kfw} for a recent survey. In general Regge theory, trajectories for even and odd spins are independent. At large $N$, however, they coalesce into a single trajectory through a phenomenon known in the literature as exchange degeneracy \cite{Phillips:875552}.\footnote{This phenomenon can be traced back to the absence of poles in the $u$-channel, the so-called OZI rule \cite{Okubo:1963fa,Zweig:1964jf,Iizuka}. See e.g.\ \cite[App.\,A]{Albert:2023jtd} for a review of Regge theory and of this fact.} A given trajectory then contains states of fixed products $P(-1)^J$ and $PC$, so that both $P$ and $C$ flip whenever the spin increases by one unit. The leading trajectory, which contains the rho itself, alternates between $J^{--}$ at odd $J$ and $J^{++}$ at even $J$. The same pattern pairs the $J^{++}$ states at odd $J$ with the $J^{--}$ states at even $J$, and the $J^{-+}$ states at even $J$ with the $J^{+-}$ states at odd $J$. The remaining combination ($J^{-+}$ at odd $J$ with $J^{+-}$ at even $J$) corresponds to trajectories of exotic mesons.
Real-world experimental examples of the resulting trajectories are\footnote{We note that some of the heavier states listed below are not yet firmly established~\cite{ParticleDataGroup:2020ssz}. Similarly, experimental data for exotic mesons are still scarce, with $\pi_1(1600)$ being the best established one~\cite{JPAC:2018zyd,COMPASS:2021ogp}.
}
\begin{equation}\label{eq:trajectories}
\begin{alignedat}{2}
    &\text{odd}^{--}/\text{even}^{++}:&\quad& \rho(770),\ f_2(1270),\ \rho_3(1690),\ f_4(2050),\ \rho_5(2350),\ f_6(2510),\ \ldots\\
    &\text{odd}^{++}/\text{even}^{--}:&& a_1(1260),\ \rho_2(1940),\ a_3(1875),\ \rho_4(2230),\ \ldots\\
    &\text{even}^{-+}/\text{odd}^{+-}:&& \pi,\ b_1(1235),\ \pi_2(1670),\ b_3(2030),\ \pi_4(2250),\ \ldots
    \\
    &\text{even}^{+-}/\text{odd}^{-+}:&& \pi_1(1600),\ \ldots \ ? \qquad \qquad \qquad \qquad \qquad \qquad\qquad\qquad \text{(exotic)\,.}
\end{alignedat}
\end{equation}
These experimental trajectories, together with the available lattice determinations at large $N$, are displayed in the Chew--Frautschi plot of figure~\ref{fig:ChewFrautschi}. The data are collected in appendix~\ref{app:mesons}, where we also recall which of the observed states are expected at large $N$.

\begin{figure}[htb]
\centering
\includegraphics[width=\textwidth]{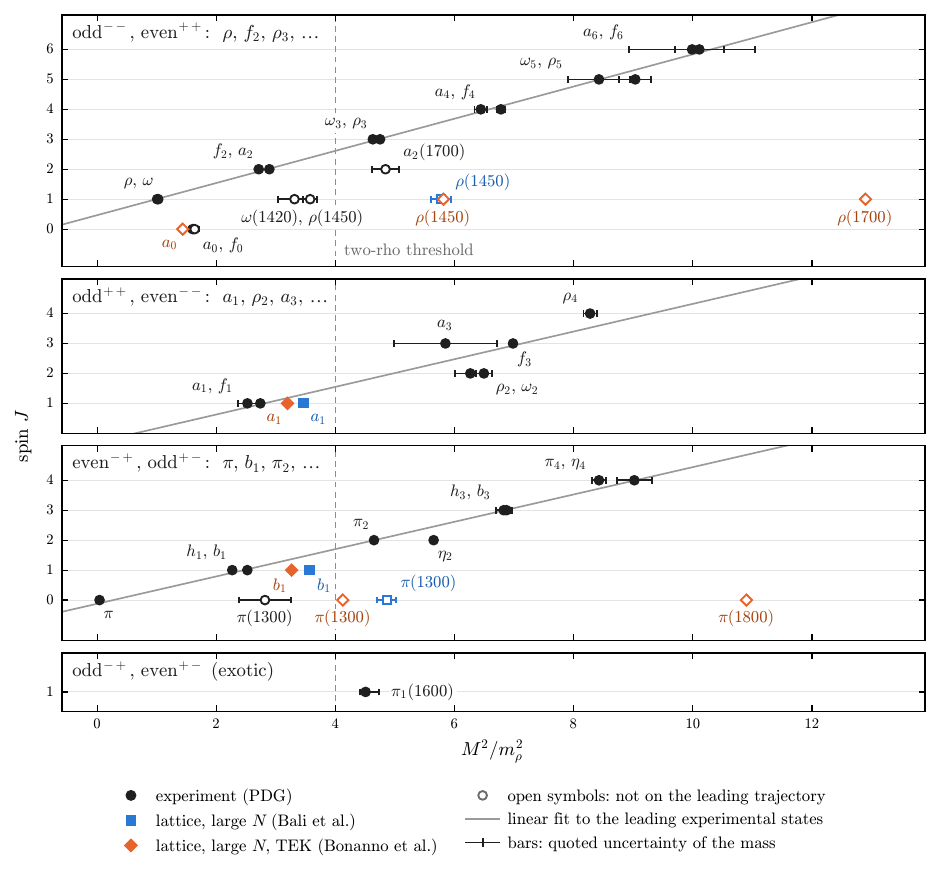}
\caption{Light non-strange mesons in the Chew--Frautschi plane, with masses in units of $m_\rho$. Each row shows one of the families of~\eqref{eq:trajectories}. Circles: experiment~\cite{ParticleDataGroup:2020ssz}; squares: large $N$ lattice~\cite{Bali:2013kia}; diamonds: large $N$ lattice with twisted Eguchi--Kawai reduction (TEK)~\cite{Bonanno:2025hzr}, both in units of their own $m_\rho$. Filled symbols are the states on the leading trajectory of each family, open symbols the other states with the same quantum numbers. The horizontal bars are the quoted uncertainties of the masses; for~\cite{Bonanno:2025hzr} only the central values are shown. The lines are linear fits to the leading experimental states, with slopes $0.54$, $0.46$ and $0.46$ in units of $m_\rho^{-2}$. The dashed vertical line is the two-rho threshold, $m^2=4m_\rho^2$. The data are listed in appendix~\ref{app:mesons}.}
\label{fig:ChewFrautschi}
\end{figure}

\subsection{Partial waves}

The partial waves $\pi_J^{\mathcal R}$ of \eqref{eq:PWexp} can be evaluated in two equivalent ways. Both start from the vertices of table~\ref{tab:sectors}, and they differ only in how the polarizations of the external rhos are described. The first route is covariant and leads to the reduced amplitudes $M_i$, while the second works directly in the center-of-mass frame and leads to the helicity amplitudes $\mathcal A_i$. We describe them in turn and then explain how one passes from one to the other.

Gluing two vertices as in~\eqref{eq:gluing} yields a function of the momenta and polarizations of all four rhos. Its flavor part is fixed by the charge conjugation of the sector: it is $d\indices{_{ab}^e}d_{cde}$ for $C=+$ and $f\indices{_{ab}^e}f_{cde}$ for $C=-$. Comparing with~\eqref{eq:TSPD}, we see that sectors with $C=+$ contribute only to $\mathcal A_S$, and those with $C=-$ only to $\mathcal A_P$. The amplitude $\mathcal A_D$ receives no contribution at all, consistently with its lack of $s$-channel poles. The little-group part, in turn, is a Lorentz scalar that is linear in each polarization vector and even under parity. Once contracted with the spectral density, which is a symmetric matrix, it is also invariant under the double exchanges~\eqref{eq:doubleExch}, and it can therefore be expanded in the seventeen tensor structures of~\eqref{eq:locMod},
\begin{equation}\label{eq:PWstructures}
    \tr\Big(\rho_J^{PC}(s)\,\pi_J^{PC}\Big)=\sum_k\tr\Big(\rho_J^{PC}(s)\,\big[\pi_J^{PC}\big]_k(s,t)\Big)\,E_k\,.
\end{equation}
The coefficients $[\pi_J^{PC}]_k$ are matrices in the space of vertices in table~\ref{tab:sectors}. Matching~\eqref{eq:PWstructures} with~\eqref{eq:Mexpansion}, and with its relabelings entering~\eqref{eq:ASPD}, gives the contribution of each sector to every $M_i$, which is the expansion~\eqref{eq:redPW} described in appendix~\ref{app:gluing}.

The second route bypasses the tensor structures altogether. In the center-of-mass frame, two rhos with helicities $\lambda_1$ and $\lambda_2$ carry angular momentum $\lambda_{12}=\lambda_1-\lambda_2$ along the collision axis. A vertex with an exchanged state of spin $J$ is then fully specified by one coupling $c_{\lambda_1\lambda_2}$ for each pair $(\lambda_1,\lambda_2)$ with $|\lambda_{12}|\leq J$~\cite{Jacob:1959at}. Parity and Bose symmetry relate these couplings in pairs. In the conventions of~\cite{Jacob:1959at}, a vertex with quantum numbers $J^{PC}$ satisfies
\begin{equation}\label{eq:helVertices}
    c_{-\lambda_1,-\lambda_2}=P\,(-1)^J\,c_{\lambda_1\lambda_2}\,,\qquad
    c_{\lambda_2\lambda_1}=C\,(-1)^J\,c_{\lambda_1\lambda_2}\,,
\end{equation}
where the second condition combines the exchange of the two rhos with the symmetry of $d_{abc}$, or the antisymmetry of $f_{abc}$. In each sector, we choose an orthonormal basis of solutions $c^i_{\lambda_1\lambda_2}$, with $\sum_{\lambda_1,\lambda_2}\overline{c^i_{\lambda_1\lambda_2}}\,c^j_{\lambda_1\lambda_2}=\delta^{ij}$. Its size equals the number of covariant vertices in the corresponding cell of table~\ref{tab:sectors}. For instance, $c_{00}$ can be nonzero only if $P=C=(-1)^J$, which is precisely where $v^5$ appears. Gluing two such vertices is straightforward. The outgoing pair carries angular momentum $\lambda_{43}$ along its own axis, and the rotation by $\theta$ that relates the two axes produces a Wigner $d$-function. The result is~\cite{Henriksson:2022oeu,Bertucci:2024qzt}
\begin{equation}\label{eq:helicityPW}
    \operatorname{Im}_s\mathcal A_{S,P}^{\lambda_1\lambda_2\lambda_3\lambda_4}(s,t)=\sum_{J,P}n_J^{PC}\,\tr\Big(\hat\rho_J^{PC}(s)\,\Gamma_{J,PC}^{\lambda_1\lambda_2\lambda_3\lambda_4}\Big)\,d^J_{\lambda_{12},\lambda_{43}}(\theta)\,,
\end{equation}
with $C=+$ for $\mathcal A_S$ and $C=-$ for $\mathcal A_P$, and with the $d$-functions given in~\eqref{eq:wignerD}. In analogy with~\eqref{eq:gluing}, the matrices $\Gamma$ are products of the two vertices,
\begin{equation}\label{eq:Gamma}
    \big(\Gamma_{J,PC}^{\lambda_1\lambda_2\lambda_3\lambda_4}\big)^{ij}=\overline{c^i_{\lambda_4\lambda_3}}\;c^j_{\lambda_1\lambda_2}\,,
\end{equation}
where the outgoing pair is labeled as in $v(3,4)$, namely with $1\to4$ and $2\to3$. They are constant: they depend only on the helicities and on the quantum numbers of the sector, not on the kinematics. Each helicity amplitude thus receives, from each spin, a single angular function. No tensor algebra is required, and arbitrarily high spins come at no extra cost.

The two routes are related by a simple change of basis. Indeed, since $E_{ij}$ in \eqref{eq:AIintermsofMI} has no discontinuity for $s>4m_\rho^2$, it can be taken out of the imaginary part, and it follows that
\begin{equation}\label{eq:ImAfromImM}
    \operatorname{Im}_s\mathcal A_i(s,t)=\sum_j E_{ij}(s,t)\,\operatorname{Im}_sM_j(s,t)\,.
\end{equation}
In practice, the two routes are complementary. The covariant one makes Lorentz invariance manifest and directly produces the partial wave expansion of the reduced amplitudes, on which crossing acts naturally. The Wigner-$d$'s of the helicity amplitudes are much faster to evaluate, so we use them in intermediate steps of our numerical implementation.

\subsection{Unitarity and poles below threshold}\label{sec:polesBelowThreshold}

To summarize the above subsections, the partial wave expansion \eqref{eq:PWexp} decomposes into sectors $J^{PC}$ with independent spectral densities $\rho_J^{PC}(s)$. Each of these densities is a matrix of products of three-point couplings associated to the vertices listed in table~\ref{tab:sectors}. As matrices, they thus have the following dimensions:
\begin{center}
\begin{tabular}{ r | c c c c c c }
  $J^{PC}$ & $0^{++}$ & $\text{even}^{++}$ & $1^{++}$ & $\text{odd}^{++}$ 
  & $\text{even}^{+-}$ & $(1,\text{odd})^{+-}$ \\
  $\text{dim}\; \rho_J^{PC}$& $2\times 2$ & $4\times 4$ & $1\times 1$ & $2\times 2$ 
  & $1\times 1$ & $2\times 2$ \\
  \hline
  \hline
  & $0^{-+}$ & $\text{even}^{-+}$ & $(1,\text{odd})^{-+}$
  & $\text{even}^{--}$ & $1^{--}$ & $\text{odd}^{--}$ \\
  & $1\times 1$ & $2\times 2$ & $1\times 1$ & $2\times 2$ 
  & $3\times 3$ & $4\times 4$  
\end{tabular}
\end{center}

Unitarity requires each of these matrices to be separately positive semidefinite,
\begin{equation}
    \rho_J^{PC}(s)\succcurlyeq0\,, \qquad s\geq 4m_\rho^2\,.
\end{equation}
This inequality follows in the usual way from $S^\dagger S = 1$ for energies above the \textit{two-rho threshold} $s\geq 4m_\rho^2$. This is the place where the two-particle cut opens in general finite-coupling scattering. At large~$N$, however, the four-rho amplitude is meromorphic all the way, as explained above. From the analyticity perspective, therefore, the point $s=4m_\rho^2$ is not special; we have poles above and poles below it. Does the unitarity condition continue to hold below threshold?

Let us consider a toy model of a massive complex scalar $\phi$ to address this. It couples to a real spin-$J$ particle $X_{\mu_1\dots \mu_J}$ through
\begin{equation}
    \mathcal L_\text{int} = i^J \lambda X^{\mu_1 \dots \mu_J}\phi^\dagger
\overleftrightarrow{\partial}_{\mu_1}
\cdots
\overleftrightarrow{\partial}_{\mu_J}\phi\,.
\end{equation}
In a unitary theory, the Lagrangian must be Hermitian, which implies reality of the coupling constant, $\lambda \in \mathbb R$, irrespective of the mass$^2$ of $X$ relative to $4m^2_\phi$. The $s$-channel exchange $\phi\phi^\dagger \to X \to \phi\phi^\dagger$ takes the form
\begin{equation}
    \sim\lambda^2 \frac{(s-4m^2_\phi)^J}{m^2_X-s}P_J\left(1+\frac{2t}{s-4m_\phi^2}\right)\,,
\end{equation}
where we absorbed some inconsequential (positive) combinatorial factors in $\lambda^2$. Notice that, since the Legendre $P_J$ is a polynomial of order $J$, the prefactor $(s-4m^2_\phi)^J$ makes the numerator polynomial in momenta, as one expects for local interactions.

In the usual definition of the spectral density $\rho_J(s)$ multiplying the Legendre polynomials, we absorb $\lambda^2$ together with the factor $(s-4m^2_\phi)^J$. For poles above threshold, this prefactor is positive, and from $\lambda^2\geq 0$ it then follows that $\rho_J(s)\geq 0$. For poles below threshold, $\lambda^2\geq 0$ continues to give a sign-definite contribution, but we see that the sign flips for odd spins, leading to $(-1)^J\rho_J(s) \geq 0$ (for $0\leq s< 4m^2_\phi$). This extends the unitarity condition to poles below threshold, in a tree-level version of what is known as \textit{extended unitarity} \cite{Mandelstam:1960zz,Boyling:1964,Homrich:2019cbt,Correia:2022dcu}.

The same phenomenon occurs in four-rho scattering. The gluing of vertices \eqref{eq:gluing} produces polynomial residues analogous to $(s-4m_\phi^2)^J P_J(1+2t/(s-4m_\phi^2))$, so the spectral densities $\rho_J^{PC}(s)$ are only proportional to the coupling constants squared and remain positive below threshold. When using Wigner-$d$'s as in \eqref{eq:helicityPW}, instead, one absorbs factors of $(s-4m_\rho^2)$ into the definition of the corresponding spectral density $\hat \rho_J^{PC}(s)$, which can then change sign below threshold. By comparing the covariant partial waves $\pi_J^{PC}$ to the Wigner-$d$'s $d_{\lambda_{12},\lambda_{43}}^J$ with \eqref{eq:ImAfromImM}, we determine that it is only the $P=-$ sectors which pick up a sign below threshold in their spectral densities.\footnote{Note that this is also true for the massive scalar toy model above, where the parity of the exchanged state $X$ is $(-1)^J$.} We conclude that, in the Wigner-$d$ basis of partial waves, the unitarity condition reads
\begin{equation}
    \begin{cases}
        \hat \rho_J^{PC}(s)\succcurlyeq 0  & s\geq 4m_\rho^2\,,\\
        P\,\hat \rho_J^{PC}(s)\succcurlyeq 0  & 0\leq s< 4m_\rho^2\,.
    \end{cases}
\end{equation}
We will come back to this issue and discuss how it affects the bootstrap in section~\ref{sec:signsBelowThreshold}.

\subsection{Regge behavior}
\label{sec:Regge}
The last ingredient that we need before we can start writing down dispersion relations and setting up the bootstrap problem is the Regge growth of our amplitudes. This is fixed by Regge theory.\footnote{See e.g.\ \cite{Gribov:2003nw} for a classic introduction to the subject, \cite[App.\,A]{Albert:2023jtd} for a review, or \cite{Penedones} for pedagogical lectures.} It states that the high-energy behavior of an amplitude $M(s,t)$ where we keep one of the Mandelstam invariants fixed is controlled by the partial wave expansion in the channel that we kept fixed. In detail, one should take the partial waves in that channel, and analytically continue their spin $J$ to the leading Regge trajectory $\alpha_0(t_i)$ of the states exchanged in the $t_i$ channel. Here $t_i$ refers to the Mandelstam invariant that we are keeping fixed: $s$, $t$ or $u$. In the case of scalar scattering, the partial waves $P_J(1+2s/t)$ yield the familiar
\begin{equation}
    M(s,t)\sim s^{\alpha_0(t)}\,, \quad (\text{at large }s,\text{ fixed }t)\,.
\end{equation}
In the case of spinning external states, we can get the Regge growth of the reduced amplitudes $M^{(i)}(s,t)$ by applying this prescription to the corresponding partial waves $\pi_J^{PC}$ discussed in appendix~\ref{app:gluing}.

Following \cite{Albert:2022oes}, the physics input that we will inject is that the leading meson Regge trajectory is that of the rho itself. Since we will work around the forward limit $t_i\sim 0$, we will only need the intercept $\alpha_0(0)$ of this trajectory. This intercept is below 1, as follows from the rho being a massive meson of spin one. This is an improvement compared to finite $N$ QCD, where the leading Regge trajectory is that of the \textit{pomeron}, with intercept between 1 and 2. At large~$N$, the pomeron is interpreted as a closed string and it decouples.

Regge theory naturally applies to the reduced amplitudes $M_i(s,t)$ of the covariant parame\-trization of the amplitude thanks to their simple transformations under crossing. However, the Regge growths that follow from implementing the above program and imposing $\alpha_0(0)<1$ are rather unilluminating. It is much more telling to translate them to the physical helicity amplitudes $\mathcal A_I^{\lambda_1,\lambda_2,\lambda_3,\lambda_4}(s,t)$ using \eqref{eq:AIintermsofMI}. We find simply that\footnote{The same result can be obtained by applying Regge theory directly on the Wigner-$d$'s combined with the nontrivial crossing matrix discussed around \eqref{eq:crossingA}.}
\begin{equation}
\label{eq:ReggeSec4}
    \lim_{|s|\to\infty} \frac{\mathcal A^{\lambda_1\lambda_2\lambda_3\lambda_4}_{I}(s,t)}{s}=0\,,
\end{equation}
for all polarizations and flavor projections $I$! We conclude that four-rho amplitudes must have the same growth as the four-pion amplitude at large~$N$ \cite{Albert:2022oes}: they must grow more slowly than $\sim s^1$.

The growths of these amplitudes are not all independent. One can take linear combinations thereof that cancel the leading $\sim s^1$ term and grow even more slowly. The procedure to systematically build these linear combinations was introduced in \cite{Bertucci:2024qzt}, and it is reviewed in our context in appendix~\ref{app:ReggeCombinations}. It addresses the question of what linear combinations $F(s,t)$ grow more slowly than $\sim s^a$ (at fixed $t$) and $\sim t^b$ (at fixed $s$), with $a,b \in \mathbb Z$. We note that, in practical applications for dispersion relations, we write these linear combinations in terms of reduced amplitudes $M_i(s,t)$ rather than helicity amplitudes $\mathcal A_i(s,t)$, as their crossing properties are more apparent.

\section{Dispersion relations}
\label{sec:dispersion}

\subsection{Overview}

Here we will first introduce the EFT bootstrap, originating from \cite{Caron-Huot:2020cmc}.
Within this program, there are two types of dispersion relations:
\begin{itemize}
    \item Sum rules: in which the low-energy side is generic and retains a Wilson coefficient $g_i$.
    \item Null constraints: carefully chosen dispersion relations such that nothing is retained in the low-energy side.
\end{itemize}
This gives a collection of dispersion relations written as
\begin{align}
    g_i&=\sum_{JPC}\left\langle V^{JPC}_{g_i}(s)\right\rangle, & 0&=\sum_{JPC}\left\langle V^{JPC}_{n_i}(s)\right\rangle\,.
\end{align}
Here the sum is over the discrete quantum numbers $J^{PC}$ of the possible exchange states, and each of the $V^{JPC}_{g_i}(s)$ and $V^{JPC}_{n_i}(s)$ is an explicit matrix whose entries are functions of the integration variable $s$. The angle bracket represents a positive but unknown measure on these matrices and will be described below.

We also distinguish two types of observables:
\begin{itemize}
    \item EFT observables: the coefficients $g_i$ that enter the low-energy side of the sum rules.
    \item On-shell observables: three-point couplings of exchanges in the four-rho amplitude which we separate out from the general consideration. 
\end{itemize}
There is also a third source of observables, namely 
\begin{itemize}
    \item Spectral assumptions: We will use a set of spectral assumptions $\mathscr A$, and by varying some parameters in these spectral assumptions, such as a gap in certain sectors, we will introduce new observables. 
\end{itemize}

In practice, for this work, we will focus on a single EFT observable, an overall normalization that we denote $g_1$. Putting together the sum rule for $g_1$ and an arbitrary number of null constraints into a vector, we get the following equation
\begin{equation}
\label{eq:genericSystem}
    g_1\vec v_{g_1} -\sum_X \lambda^2_X\vec V_X = \sum_{JPC}\left\langle \vec V^{JPC}(s)\right\rangle_{\mathscr A}
\end{equation}
where the sum over $X$ represents a sum over on-shell states that we focus on. In a system with one sum rule for $g_1$ and a number of null constraints, the vector is $\vec v_{g_1}=(1,0,0,\ldots)^\intercal$. 
In this formulation, we are free to move the states $X$ between the left- and right-hand sides. By leaving it in the left-hand side, we can derive bounds on its couplings $\lambda^2_X$ within our system. Moving it to the right-hand side we include the presence of the state $X$ within our assumptions $\mathscr A$ and thus only impose positivity on it. In either situation, we can deal with isolated states and therefore we are able to study the dependence of our bounds on the masses $m_X^2$.

From the equation~\eqref{eq:genericSystem} we can now derive bounds by searching for linear functionals $\alpha$. If we can find a functional $\alpha$ so that
\begin{equation}
    \alpha\cdot \vec V^{JPC}(s) \succcurlyeq 0 \qquad \text{for all $J^{PC}$ and $s$ compatible with assumptions $\mathscr A$}
\end{equation}
then, since $\langle \ \rangle$ represents a positive measure,
\begin{equation}
\label{eq:functionalLHS}
    \alpha\cdot\left(g_1\vec v_{g_1}-\lambda^2_X\vec V_X\right)\geq0\,.
\end{equation}
Here we considered a single state $X$. By using the normalization $\alpha\cdot\vec V_{X}=1$ and the objective $B=-\alpha\cdot \vec v_{g_1}$, to be maximized, the result \eqref{eq:functionalLHS} gives the bound
\begin{equation}
    \frac{\lambda^2_X}{g_1}\leq -B\,.
\end{equation}
We will use this, and similar algorithms, to produce the plots in the results section. In this section, we describe how to produce all ingredients that enter the equations presented. 

\subsection{Dispersion relations}

The starting point of our dispersion relations will be a function $F(s,t)$ that is a linear combination of the reduced amplitudes $M_i(s,t)$, with prefactors that are rational functions in $s$ and $t$, and which satisfies the Regge boundedness condition
\begin{equation}
    \lim_{|s|\to\infty} \frac{F(s,t)}s=0\,.
\end{equation}
As such, any (at least once-subtracted) contour integral of $F(s,t)/s^n$, $n\geq1$, in the complex $s$ plane will have a vanishing contribution from the arc at $|s|=\infty$. We use the algorithmic procedure of \cite{Bertucci:2024qzt}, summarized in appendix~\ref{app:ReggeCombinations}, to determine such functions as combinations of the reduced amplitudes. Using $F(s,t)$, we can then consider a complex $s$ contour around $|s|=\infty$, and deform it to cover two cuts (in the regions $s>0$ and $s<4m_\rho^2-t$), as well as poles at $s=0$ and potentially other locations
\begin{equation}
\label{eq:masterDispRel}
    \res_{s=0}F(s,t)+\res_{s=s_i}F(s,t) = \frac1\pi\int_{\text{RH cut}}ds\, \disc F(s,t) + \frac1\pi\int_{\text{LH cut}}ds \,\disc F(s,t)\,.
\end{equation}
We will now describe how to characterize the two cut contributions. At large $N$ the amplitude is meromorphic (section~\ref{sec:flavor}), and each ``cut'' is a sequence of poles on the real axis: those of the mesons exchanged in the $s$-channel, at $s=m_X^2$, and those of the $u$-channel, at $s=4m_\rho^2-t-m_X^2$. We keep the language of cuts, with the understanding that the discontinuity is a sum of delta functions. We begin with the right-hand cut.

In \eqref{eq:masterDispRel}, $s$ is the integration variable and $t$ is treated as a fixed additional variable. To describe $\int_{\text{RH cut}}ds\, \disc F(s,t)$ it therefore suffices to describe how to compute
\begin{equation}
   \mathcal I[M_i]= \int_{\text{RH cut}}\frac{ds}\pi\, \disc M_i(s,t)
\end{equation}
for a single reduced amplitude $M_i(s,t)$. Following \cite{Bertucci:2024qzt}, we will invert \eqref{eq:AIintermsofMI} to write $M_i=E^{-1}_{ij}\mathcal A_j$ and insert the partial wave decomposition \eqref{eq:helicityPW} of the helicity amplitude $\mathcal A_j\leftrightarrow \mathcal A^{\lambda_1\lambda_2\lambda_3\lambda_4}_{\mathcal R}$ (where $\mathcal R$ here denotes the flavor projections $S$ or $P$)
\begin{equation}\label{eq:IMiPW}
   \mathcal I[M_i]=\sum_j \mathcal I[E^{-1}_{ij}\mathcal A_j] = \sum_j \mathcal I\left[E^{-1}_{ij}\mathcal A^{\lambda_1\lambda_2\lambda_3\lambda_4|_j}_{\mathcal R|_j}\right]\,,
   \end{equation}
   where
   \begin{align}
\mathcal I[f(s,t)\mathcal A^{\lambda_1\lambda_2\lambda_3\lambda_4}_{\mathcal R}]=
   \int \frac{ds}\pi f(s,t)\sum_{JPC}n_J^{PC}\,\tr\Big(\hat\rho_J^{PC}(s)\,\Gamma_{J,\mathcal RPC}^{\lambda_1\lambda_2\lambda_3\lambda_4}\Big)\,d^J_{\lambda_{12},\lambda_{43}}(\theta)\,,
\end{align}
where $\cos\theta=1+\frac{2t}{s-4m_\rho^2}$ and $f(s,t)$ represents an arbitrary (rational) function of $s$ and $t$. We can reorganize this as follows
   \begin{align}
\mathcal I[f(s,t)\mathcal A^{\lambda_1\lambda_2\lambda_3\lambda_4}_{\mathcal R}]&=\sum_{JPC} \, n_J^{PC}
   \int \frac{ds}\pi\,\tr\Big(\hat\rho_J^{PC}(s)\,\Gamma_{J,\mathcal RPC}^{\lambda_1\lambda_2\lambda_3\lambda_4}\Big)\,d^J_{\lambda_{12},\lambda_{43}}(\theta)f(s,t)\,
\nonumber\\&=
\sum_{JPC}\left\langle
f(s,t)\Gamma_{J,\mathcal RPC}^{\lambda_1\lambda_2\lambda_3\lambda_4}\,d^J_{\lambda_{12},\lambda_{43}}(\theta)
\right\rangle\,.
\end{align}
Here we have defined the bracket of a matrix corresponding to quantum numbers $JPC$ as
\begin{equation}
    \left\langle
\cdots 
    \right \rangle =n_J^{PC} \int \frac{ds}\pi\, \tr \big(\hat\rho_J^{PC}(s)\cdots \big)\,.
\end{equation}

For the left-hand cut, we use a change of variables $s\to u=4m_\rho^2-s-t$
\begin{equation}
    \int_{\text{LH cut}}\frac{ds}\pi\, \disc F(s,t)=-\int_{\text{RH cut}}\frac{ds}\pi\, \disc F(4m_\rho^2-s-t,t)\,.
\end{equation}
Now $F(s,t)$ will be a linear combination of terms $f(s,t)M_i(s,t)$, and using the simple crossing \eqref{eq:CsuCst} of the reduced amplitudes we have
\begin{align}
    \int_{\text{LH cut}}\frac{ds}\pi\, \disc\big[f(s,t)M_i(s,t)\big]&=-\int_{\text{RH cut}}\frac{ds}\pi\, f(4m_\rho^2-s-t,t)\,X_{ij}^{su}\disc M_j(s,t)
    \nonumber\\
    &=-X_{ij}^{su}\,\mathcal I[f(4m_\rho^2-s-t,t)M_j(s,t)]\,.
\end{align}
It can then be treated the same way as the right-hand cut.

Finally, explicit sum rules will be given by setting $t=0$ in \eqref{eq:masterDispRel}, or by first taking a number of $t$ derivatives before setting $t=0$. 

\subsection{Signs below threshold}
\label{sec:signsBelowThreshold}

In section~\ref{sec:polesBelowThreshold}, we discussed the problem with poles below threshold, and noted that the unitarity condition changes for parity-odd states with mass $M^2<4m_\rho^2$. 
In the language here, this means that 
\begin{equation}
    \hat\rho_J^{PC}(s)\preccurlyeq 0, \qquad P=-,\, s<4m_\rho^2\,.
\end{equation}
To deal with this, we define a new measure and a new sum rule, so that 
\begin{equation}
    \langle V^{JPC}(s)\rangle_- =  \langle V^{JPC}_-(s)\rangle, \qquad V^{JPC}_-(s)=\begin{cases}
        -V^{JPC}(s), & P=-,\, s<4m_\rho^2
        \\
        V^{JPC}(s) & \text{else}\,.
    \end{cases}
\end{equation}
This additional sign ensures that the average $\langle \cdots\rangle_-$ has positive measure for all states, above and below threshold.
From now on $V$ stands for $V_-$, and the bracket for the positive measure.

These additional signs below threshold spoil positivity of sum rules, and they generally cause numerical instabilities if we allow for a continuum of parity-odd mesons below threshold.\footnote{Adding many parity-odd states below threshold makes it hard to find a functional. Under very conservative assumptions, no functional exists other than the trivial one, in which all the null constraints have vanishing coefficients. This phenomenon is not new: in the conformal bootstrap in two dimensions, too, no bound can be found without a mild gap assumption, as observed most recently in~\cite{Kousvos:2026erp}. Moreover, as discussed in appendix~\ref{app:numerics}, even a continuum that extends only a little below threshold makes the solution numerically unstable, and the spectra extracted from it are unreliable.} The numerics are much more reliable if we only introduce a handful of isolated such mesons below threshold, and keep the continuum above, where their couplings have the canonical sign. Luckily, large $N$ lattice simulations confirm the sharpest version of this setup~\cite{Bali:2013kia,Bonanno:2025hzr} (table~\ref{tab:res-assumptions}): the only parity-odd states below the two-rho threshold are the pion and the rho itself.\footnote{In experimental real-world QCD, the first excitations of the pion and the rho, respectively the $\pi(1300)$ and the $\rho(1450)$, together with their isoscalar partners, are also observed to lie below threshold. This is presumably due to finite-$N$ corrections. Parity-odd states of spin two or higher are all heavier (appendix~\ref{app:mesons}).} For most of our bounds, we therefore include only these two isolated states, and set the parity-odd cutoff at threshold.

Anticipating some of our results, to be discussed in detail in section~\ref{sec:results}, let us make two comments on the implications of this spectral assumption, which is the strongest one we make. First, states of spin zero are harmless. A $0^{-+}$ state has a single coupling to two rhos, and it contributes to none of our null constraints: its only non-vanishing entries are those of the sum rule for $\lambda_\pi^2$, where it stands on the same side as the pion, and of the normalization. (The pion itself does not enter the normalization, because its pole at $s=0$ cancels in the forward limit.) Suppose that such states exist below threshold, and that a normalization $g_1$ (to be introduced below) counts them positively, as it does the rho. From any solution of the constraints we can then remove them, and add to $\lambda_\pi^2$ what they contributed to its sum rule. All the constraints are still satisfied, the couplings of the rho are the same, $\lambda_\pi^2$ is larger and $g_1$ is smaller. The upper bounds on the couplings in units of $g_1$ are therefore exactly the same with and without these states, and the solutions that saturate them do not contain them. The same reasoning applies above threshold, and this is why no excited pion appears in the solutions that saturate our upper bounds.\footnote{Lower bounds require one more step. For a given contribution to the sum rule for $\lambda_\pi^2$, a $0^{-+}$ state of squared mass $s$ adds to $g_1$ an amount proportional to $|s-4m_\rho^2|/s$. For $2m_\rho^2<s<4m_\rho^2$ this is the same as for a state at $s'=2s/(s/m_\rho^2-2)$, above threshold, so that such a state is equivalent to one that our assumptions already allow, and no bound changes. The $\pi(1300)$, at $s=2.81\,m_\rho^2$, corresponds to $s'=6.9\,m_\rho^2$. Only a state with $s<2m_\rho^2$ would be new.}

Second, for spin one we rely on a numerical test, described in section~\ref{sec:results-selection}. When one $1^{--}$ state with free couplings is admitted below threshold, the bound on the magnetic coupling increases by about one part in a thousand, and the state carries less than a thousandth of the normalization. In practice, therefore, the assumption is one on the vector channel, and the solution in which we are most interested is insensitive to it.

\subsection{Null constraints}
\label{sec:nullConstraintsMain}

In general, the sum rules will have a finite low-energy residue in \eqref{eq:masterDispRel}. We will now describe how to systematically generate null constraints, that is sum rules where this low-energy residue vanishes. For massless particles, this can be achieved case by case by cancellation of sum rules, as first shown in \cite{Caron-Huot:2020cmc}, however in the case of massive particles this becomes difficult to do in a systematic way.\footnote{This has to do with the fact that for $m=0$, expanding around $s=t=0$ is around the same point as around $u=t=0$, meaning that cancellation of sum rules can be achieved easily using crossing.} Instead, we will follow the approach introduced in \cite{Albert:2023jtd} and applied to massive vectors in \cite{Bertucci:2024qzt}.

The basic idea is to supplement the $s$ contour integral with a second contour integral in $t$ around $t=0$, and then take the difference of two terms under exchanging $s$ and $t$:
\begin{equation}
\label{eq:NCgenerator}
    0=\oint_\infty\frac{ds}{2\pi i\, s}\oint_0 \frac{dt}{2\pi i\, t}\left(
    \frac{F(s,t)}{s^at^b}-\frac{F(t,s)}{t^as^b}
    \right)\,.
\end{equation}
Here $F(s,t)$ will be a linear combination (with coefficients allowing for $s$ and $t$ powers) of the reduced amplitudes so that 
$F(s,t)<s^a$ for fixed $t$, and $F(s,t)<t^b$ for fixed $s$.\footnote{By these inequalities, we mean that $\lim_{s\to\infty} F(s,t)/s^a=0$ and vice versa.} 
This means that the contribution at $|s|=\infty$ vanishes, just as for the sum rules. Moreover, the pole at $s=0$ vanishes due to symmetry between the two terms. What is left is the right-hand and left-hand cuts of the two terms (four terms in total), which can be evaluated using the method of the previous section. 

To implement this strategy, we first need to tabulate combinations of reduced amplitudes with the properties $<s^a$ and $<t^b$. Each of these combinations will then be fed into \eqref{eq:NCgenerator} to derive a null constraint. And finally, we linearly reduce in the space of null constraints to remove redundant conditions. 

While all of these steps are conceptually straightforward, the actual implementation is rather technical and also requires some choices (for instance in how to build the linear combinations). While these choices will not matter in the limit of infinitely many null constraints, they may affect the list achieved at a finite order. We describe these steps in appendix~\ref{app:nullConstraints}.

In table~\ref{tab:NC-levels-summary} we present the results from the null constraint generation. We organize the null constraints in a hierarchical way introducing a parameter $K$ roughly corresponding to the ``Mandelstam order'' $N_{\mathrm{max}}$ in previous studies. Including null constraints up to higher values of $K$ corresponds to more freedom in finding a functional in the numerical algorithm, producing tighter bounds, and therefore $K$ gives a notion of numerical strength.

\begin{table}[ht]
    \centering
    \caption{Null constraints at cutoff order. The counts are derived in table~\ref{tab:NC-reduction-2} of appendix~\ref{app:NCs}. We have $K=a+b+k+l$ in the notation of the appendix. The $+i$ counts the additional null constraints that derive from the absence of terms in the low-energy expansion (appendix~\ref{app:NCs-lowenergy}).}
    \label{tab:NC-levels-summary}
    \begin{tabular}{ccc}
      \hline
        $K_0$ & \# NCs with $K\leqslant K_0$   & \# new NCs at $K=K_0$
\\\hline
$-2$ & $9$ & $9$
\\
$-1$ & $40+1$ & $31+1$
\\
$0$ & $91+1$ & $51$
\\
$1$ & $167+2$ & $76+1$
\\
$2$ & $269+2$ & $102$
\\
$3$ & $396+2$ & $127$
\\
$4$ & $549+2$ & $153$
\\\hline
    \end{tabular}
\end{table}

We define $K$ in the following way: First we determine combinations of functions which have a Regge behavior better than $s^at^b$. If we use one such combination, with $k$ extra $s$-powers, and $l$ extra $t$-powers (and vice versa) in the denominators of \eqref{eq:NCgenerator}, this contributes to the list with $K=a+b+k+l$. 
We refer to null constraints with $K\leq0$ as ``anti-subtracted''. 

\subsection{Treating the massless pion}

A new ingredient in this work is that we have the exchange of a massless pion. On the level of the reduced amplitudes, this gives rise to poles as
\begin{equation}
    M(s,t)\sim \frac{\lambda_{\pi\rho\rho}^2}s \qquad \text{or} \qquad M(s,t)\sim \frac{\lambda_{\pi\rho\rho}^2}u =\frac{\lambda_{\pi\rho\rho}^2}{4m_\rho^2-s-t} \,,
\end{equation}
see \eqref{eq:pionpole}. 
Although these poles can be seen as the $m_X\to0$ limit of an exchanged massive scalar $X$, these poles interfere with our null constraint algorithm. We find it therefore useful to consider the contribution from the massless pion separately from all other cases. 

This has two consequences. Firstly, it is possible to derive a \emph{sum rule} for the massless pion. In this sense, it appears on par with the coefficients $g_i$ in our abstract discussion above. 
Secondly, the possible $u$ poles introduced by the massless pion give additional residues to our sum rules and null constraints computed using \eqref{eq:masterDispRel}. Specifically, these are poles at $s=4m_\rho^2-t$ and give finite contributions proportional to $\lambda_{\pi\rho\rho}^2$ appearing both in sum rules and null constraints. 

In fact, our strategy to find a sum rule for the pion will follow the latter approach. 
Consider the following combination of reduced amplitudes
\begin{align}
\label{eq:combinationForPionSumRule}
    F(s,t)&=  \frac{2 M_{21}(s,t)}{s}-\frac{2
   M_{26}(s,t)}{s}+M_{32}(s,t)+M_{33}(s,t)
   \nonumber\\
  \quad & =\frac2s    \bar M^{(3)}(u,s)-\frac2s 
   \bar M^{(5)}(s,u) + \bar M^{(10)}(u,s)+M^{(9)}(u,s)\,.
\end{align}
In appendix~\ref{app:ReggeCombinations} we determined that this satisfies constraints
\begin{equation}
    F(s,t)<s^{-2}, \qquad F(s,t)<t^{0} \,,
\end{equation}
and is therefore suitable for the computation of a null constraint with labels $(a,b)=(-2,0)$ according to the master formula \eqref{eq:NCgenerator}. By construction, the poles at $s=0$ and $t=0$ cancel, but the pole at $u=0$ remains. Explicitly, using \eqref{eq:pionpole} we have
\begin{equation}
    F(s,t)\big|_{\text{pion}}=\frac{8(t-2m_\rho^2)}{s(4m_\rho^2-s-t)}\lambda_{\pi\rho\rho}^2\,.
\end{equation}
Considering the combination $F(s,t)/s^2-F(t,s)/t^2$, we find that the residues at $s=0$ and $t=0$ vanish expectedly, while there is a nonzero contribution 
\begin{equation}
    \res_{t=0}\res_{s=4m_\rho^2-t}\left(\frac{F(s,t)}{s^{-1}t}-\frac{F(t,s)}{st^{-1}}\right)= 16m_\rho^2\lambda_{\pi\rho\rho}^2\,.
\end{equation}
The would-be null constraint reads
\begin{equation}
    0=16m_\rho^2\lambda_{\pi\rho\rho}^2+\sum_{JPC}\left\langle V_{\text{null}'_0}^{JPC}(s)\right\rangle\,,
\end{equation}
which we can convert to a sum rule for the pion,
\begin{align}
\label{eq:pionSumRule}
    \lambda_{\pi\rho\rho}^2=\sum_{JPC}\left\langle V_{\pi}^{JPC}(s)\right\rangle\,,
\end{align}
where $V_{\pi}^{JPC}(s)=-V_{\text{null}'_0}^{JPC}(s)/(16m_\rho^2)$. Like all our sum rules, it consists of twelve explicit matrices; we reproduce only the scalar contributions here: 
\begin{equation}
\label{eq:matricesPionRule}
    V_\pi^{0++}=\begin{pmatrix}
        \frac{2m_\rho^2-s}{2s^2(s-4m_\rho^2) } & -\frac1{4s^2} \\ -\frac1{4s^2} & \frac{m_\rho^2}{s^2(s-4m_\rho^2)}
    \end{pmatrix},\quad  \ldots, \quad V_\pi^{0-+}=\frac{-1}{2s(s-4m_\rho^2)},\quad  \ldots\,.
\end{equation}
If instead we impose that there is no massless pion, we get an additional null constraint $0=\sum_{JPC}\left\langle V_{\text{null}'_0}^{JPC}(s)\right\rangle$.

In all other null constraints, we cancel the contribution from the pion by simply subtracting off the rule derived from \eqref{eq:combinationForPionSumRule} in the affected expressions,
\begin{equation}
\label{eq:nullShiftPion}
    V^{JPC}_{\text{null}_i}(s)=V^{JPC}_{\text{null}_i'}(s)-C_\pi(\text{null}'_i) V_\pi^{JPC}(s)
\end{equation}
where $C_\pi(\text{null}'_i)$ denotes the $u$-channel pion pole contribution in the naive $i$th null constraint.

\paragraph{Implications for remaining parity-odd scalars}
An interesting consequence of our consideration of the subtraction~\eqref{eq:nullShiftPion} is that the parity-odd scalars $0^{-+}$ completely decouple from our null constraints. This sector, however, does contribute to the normalization and any other sum rules which retain Wilson coefficients. 

\paragraph{Massive and massless pions}
It is also instructive to check how our pion sum rule would be recovered from considering a massive pion and taking its mass to zero. 

A general parity-odd scalar $\alpha$ has a single coupling to two rho mesons,
\begin{equation}
    \mathcal L\, \ni \,-\,c_\alpha d^{abc}F_{\mu\nu a}\widetilde F^{\mu\nu}_b\alpha_c  \, =
\,    -\,
\frac{c_\alpha}2 d^{abc}\varepsilon^{\mu\nu\rho\sigma }F_{\mu\nu a} F_{\rho\sigma b} \alpha_c \,.
\end{equation}
In appendix~\ref{app:gallery}, we compute the explicit exchange amplitudes and verify that they reproduce the pion exchange amplitude in the limit $M_\alpha\to0$ with $c_\alpha=\lambda_{\pi\rho\rho}$. 
In the appendix, we also determine that the corresponding partial-wave density required to produce the exchange of $\alpha$ is 
\begin{equation}
v_\alpha^2=2c_\alpha^2M_\alpha^2(M_\alpha^2-4m_\rho^2)\,.     
\end{equation}
Note that it is negative in the region $M^2_\alpha<4m_\rho^2$, as expected from a parity-odd state (see sections~\ref{sec:polesBelowThreshold} and \ref{sec:signsBelowThreshold}). Consider now the pion sum rule~\eqref{eq:pionSumRule}, and separate out the contribution from the parity-odd scalar,
\begin{align} 
\label{eq:pionRuleSepAlpha}
    \lambda_{\pi\rho\rho}^2=v_\alpha^2 V^{0-+}_\pi(M_\alpha^2)+\sum_{JPC}{}'\left\langle V_{\pi}^{JPC}(s)\right\rangle
    =-c_\alpha^2+\sum_{JPC}{}'\left\langle V_{\pi}^{JPC}(s)\right\rangle\,,
\end{align}
where we used \eqref{eq:matricesPionRule} for $V_\pi^{0-+}(s)$, and the prime denotes the sum over all states not equal to $\alpha$. Since the parity-odd scalars decouple from all null constraints, we can therefore see that keeping a massless pion is equivalent to having a massive pion, and using the rule \eqref{eq:pionRuleSepAlpha} as a null constraint.

\paragraph{Imposing positivity on the pion} We will also be interested in bounds where we allow for the massless pion, but are not interested in its coupling. In these cases, 
we still add the pion contribution formally to our system
\begin{equation}
    g_i \vec v_{g_i}+\lambda_{\pi\rho\rho}^2 \vec v_\pi = \sum_{JPC}\langle \vec V^{JPC}(s)\rangle\,,
\end{equation}
where $\vec V^{JPC}=(V^{JPC}_{g_i},V^{JPC}_{\pi},V^{JPC}_{n_1},\ldots)$, with $n_i$ denoting null constraints, and $\vec v_{g_i}=(1,0,0,\ldots)$, $\vec v_\pi=(0,1,0,\ldots)$. Following the usual logic, if we find a functional $\alpha$ such that $\alpha[\vec V^{JPC}]$ is positive on the right-hand side, we would conclude that the left-hand side is positive. If in addition, we have that $\alpha[\vec v_\pi]=\vec\alpha\cdot(0,1,0,\ldots)=\alpha_2>0$, then one can safely drop its contribution from the left-hand side, and conclude that
\begin{equation}
    \alpha[g_i \vec v_{g_i}+\lambda_{\pi\rho\rho}^2 \vec v_\pi ]\geq g_i\alpha[\vec v_{g_i}]\geq0\,.
\end{equation}
In practice, this is done by supplementing the list of positive matrices with a new entry. This gives an additional positivity constraint, making it more difficult to find a functional, and thus potentially giving a larger allowed region compared to not having a massless pion.

\subsection{Positive sum rules and normalization}
\label{sec:normalization}

We would like to derive a positive quantity that we can use as a normalization in the studied system. We would like this to be not only non-negative, but to receive strictly positive contributions from all states that can couple to the system. In other words, if $V_{g_i}^{JPC}(s)$ represents this sum rule, we want each of these matrices to be (strictly) positive-definite for all $s$ compatible with our assumptions.

In \cite{Adams:2006sv}, it was noted that twice subtracted dispersion relations of forward amplitudes in EFT give positivity constraints on the corresponding Wilson coefficients, following from unitarity and the optical theorem. This can also be seen from the EFT bootstrap implementation of \cite{Caron-Huot:2020cmc}, where the corresponding such sum rule in the single-scalar case is just $g_2=\langle \frac1{s^2}\rangle$. 
By summing over all forward amplitudes, one can generate a positive quantity that also turns out to have fully positive-definite matrices. This was employed in \cite{Bertucci:2024qzt} for massive (flavorless) vector scattering.

There are two complications for using this strategy here. One is that we also have access to once-subtracted dispersion relations and we would like to build a normalization out of them. The other is that in the arguments of \cite{Adams:2006sv}, there are no poles below threshold, which, as we saw in section~\ref{sec:polesBelowThreshold}, change sign.

For the first effect, it turns out that, even with a single subtraction, thanks to the flavor structure (no cut in the isospin-2, $D$, channel), the following quantity is still superficially positive
\begin{equation}
g_{1}=    \partial_s\sum_{\boldsymbol \lambda\in \text{FW}}\mathcal M(1^{\lambda_1},2^{\lambda_2},3^{\lambda_3},4^{\lambda_4})\bigg|_{s=t=0}\,,
\end{equation}
where $\text{FW}=\{++--,+0-0,+--+,0000\}$ and $\boldsymbol\lambda=(\lambda_1,\lambda_2,\lambda_3,\lambda_4)$. In terms of the amplitudes~\eqref{eq:ASPD}, the disk amplitude is $\mathcal M=\tfrac16\mathcal A_S+\tfrac14\mathcal A_P+\tfrac1{12}\mathcal A_D$, with the same helicities. 
This gives a rule of the form 
\begin{equation}
    g_1=\sum_{JPC}\left\langle \dfrac 1{s^2}\right\rangle\,.
\end{equation}

It still has the issue with signs of parity-odd states below threshold. 
Here we impose a very simple solution to this problem, which is to manually change the signs of these contributions. This gives a sum rule of the form
\begin{equation}
    g_1=\sum_{JPC}\left\langle \dfrac 1{s^2}\right\rangle^+
\end{equation}
where all sectors have a diagonal matrix with entries $\frac1{s^2}$ and of appropriate size, and the superscript $+$ refers to not flipping the sign of the argument in the parity-odd sectors below $4m_\rho^2$.

With our spectral assumption (i.e.\ with no parity-odd states below threshold beyond the pion and the rho), this gives explicitly
\begin{equation}\label{eq:g1final}
    g_1=\left\langle\frac1{s^2}\right\rangle_{P=+}+\left\langle\frac1{s^2}\right\rangle_{P=-,\,s>4}+\left\langle\frac1{s^2}\right\rangle_{\rho}\,,
\end{equation}
where $\frac1{s^2}$ stands for diagonal matrices (of dimensions dictated by table~\ref{tab:sectors} in each sector) with this ratio in all entries. All three terms are positive.

There are also other ways to proceed. For instance, we can take the difference of two forward ``arcs,'' with one and two subtractions,
\begin{equation}\label{eq:g1phys}
    g_1^{\text{phys}}=\left(\partial_s-\frac{m_\rho^2}{2}\partial_s^2\right)\sum_{\boldsymbol\lambda\in\text{FW}}\mathcal M(1^{\lambda_1},2^{\lambda_2},3^{\lambda_3},4^{\lambda_4})\bigg|_{s=t=0}=\sum_{JPC}\left\langle\frac{s-m_\rho^2}{s^3}\right\rangle.
\end{equation}
This combination corresponds to an actual dispersion relation, and as such it could be explicitly evaluated on an amplitude. The factor $s-m_\rho^2$ removes precisely the contribution of the rho, so that no change of sign is needed (as long as there are no other parity-odd states in the interval $(m_\rho^2,4m_\rho^2)$). Unfortunately, it also suppresses all the other states close to $s=1$. When the cutoff on the parity-even states is sent to $1$, such states can be added at almost no cost, and $g_1^{\text{phys}}$ ceases to be a good unit in which to measure the couplings.
In this work we therefore use~\eqref{eq:g1final}, and do not consider further the alternative normalization \eqref{eq:g1phys}. Although it is not a dispersion relation in the strict sense, it differs from one only by a finite shift.

\section{Compatibility with Regge boundedness}
\label{sec:targets}

In pion scattering, the exchange of a scalar obeys the Regge bound by itself. The exchange of the rho violates it marginally, and is cured by states at infinity~\cite{Albert:2022oes}; exchanges of higher spin violate it by powers of $s$, and require Regge trajectories at finite mass~\cite{Albert:2023seb}. In rho scattering the polarizations of the external particles add powers of $s$, and \emph{no single exchange is compatible with the Regge bound}. What distinguishes one exchange from another is what it takes to repair it.

In this section we expand the explicit exchanges at large $s$ and fixed $t$ (section~\ref{sec:growth}), and we formulate what the other exchanged states have to supply, together with the condition under which all of them can be infinitely heavy (section~\ref{sec:repair}). The rho between pions is the model for what follows (section~\ref{sec:rhoPions}). We then examine the three exchanges of our system: the rho with the Yang--Mills coupling, which satisfies the condition and leads to an explicit solution of our constraints, the softened Higgs model (section~\ref{sec:allowed}); the rho with the non-minimal coupling (section~\ref{sec:nonminimal}) and the pion (section~\ref{sec:pionCase}), which do not. The outcome is collected in table~\ref{tab:fourCases}. With the Yang--Mills coupling the rho Reggeizes at infinity, and it can remain the only state of finite mass. With the non-minimal coupling, or in the presence of the pion, trajectories must appear at finite mass. We close with a count of how the normalization is shared between the rho and the states that complete its exchange (section~\ref{sec:rhoAlone}), and with what all this leads us to expect from the numerical bootstrap (section~\ref{sec:expectations}).

\subsection{Regge growth of explicit exchanges}
\label{sec:growth}

We require that all physical (helicity) amplitudes grow more slowly than $s$ at large $s$ and fixed $t$ (section~\ref{sec:Regge}),
\begin{equation}
\label{eq:Regge}
    \lim_{|s|\to\infty} \frac{\mathcal A^{\lambda_1\lambda_2\lambda_3\lambda_4}_{\mathcal R}(s,t)}{s}=0\,.
\end{equation}
In pion scattering at large $N$ the same bound is satisfied by the exchange of a $0^{++}$ scalar, which does not grow with $s$~\cite{Albert:2022oes}, and in vector meson scattering with a Regge bound of order $s^2$ it is satisfied by scalar and vector exchanges~\cite{Bertucci:2024qzt}. Here every exchange violates it, and so does any finite sum of isolated states.

Consider first the exchange of the rho itself. From~\eqref{eq:rhoExchangeMain},
\begin{align}
\label{eq:rhoSelfRegge}
    \mathcal A_{S}^{++++}&=2(\lambda_{\rho\rho\rho}^{(2)})^2s^2+O(s^1)
    , \quad \ldots, &
    \mathcal A_{S}^{0000}&=\frac{(\lambda_{\rho\rho\rho}^{(1)})^2}{2m_\rho^4}s^2+O(s^1)\,,\quad\ldots
\end{align}
Both couplings violate the bound, the Yang--Mills coupling in the longitudinal amplitude and the non-minimal coupling in the transverse ones.

A scalar violates it as well. For a parity-even $0^{++}$ scalar, with two couplings $c_\varphi^{(1)}$ and $c_\varphi^{(2)}$, and a parity-odd $0^{-+}$ scalar, with one coupling $c_\alpha$ (appendix~\ref{app:gallery}), we find for instance
\begin{align}
    \mathcal A_{S}^{++++}&= 8\big(c_\alpha^2-(c_\varphi^{(2)})^2\big)s+O(s^0), \ldots ,\\ \mathcal A_{S}^{0000}&= -\frac{2(c_\varphi^{(1)})^2}{m_\rho^4}s+O(s^0), \ldots ,\\ \mathcal A_{S}^{++--}&=-12\big(c_\alpha^2+(c_\varphi^{(2)})^2\big)s+O(s^0), \ldots , \text{etc.}
\end{align}
The pion is the parity-odd scalar of zero mass. In the same appendix we compute the exchanges of generic vector mesons $1^{PC}$, and they violate~\eqref{eq:Regge} for any coupling.\footnote{We find that $1^{++}$ and $1^{-+}$ type vectors have amplitudes $\sim s^1$ for their single coupling respectively, while $1^{+-}$ and $1^{--}$ vectors have amplitudes $\sim s^2$ for generic couplings and $\sim s$ for a specific single coupling.}

These expansions have a common structure. An exchange is the sum of its poles and of a polynomial in the momenta, and the two behave differently at large $s$. The pole in the $t$-channel of a state of spin $J$ has a residue of order $s^J$: of order $s$ for the rho, with either of its couplings, and constant for a scalar. All the remaining growth is polynomial in $t$. For the rho this includes the terms of order $s^2$ in~\eqref{eq:rhoSelfRegge}; for a scalar, and for the pion in particular, it is the whole growth. The heuristic rule that an exchange of spin $J$ grows as $s^J$ therefore holds for the pole, and the shifts are polynomials.

\subsection{What the other states must supply}
\label{sec:repair}

In the bootstrap the amplitude is fixed by the states that it exchanges, through the dispersion relations of section~\ref{sec:dispersion}. The growth of one exchange can therefore be canceled only by other exchanges. What this takes depends on how fast the growth is.

\emph{Growth faster than $s$.} The coefficient of a term that grows as $s^k$, with $k>1$, is computed by a dispersion relation that converges with room to spare: a state of mass $m_X$ contributes its residue divided by $m_X^{2k+2}$, and states of very large mass drop out. Unless states of finite mass produce it, such growth must therefore be absent, which in a Lagrangian means that it cancels against a contact term. Nothing has to supply the contact term. The growth that it removes comes from continuing the vertices off shell, and it is not there when the exchange is represented by its poles and their residues, as it is in a dispersion relation.

\emph{Growth of order $s$.} This is the marginal case of~\eqref{eq:Regge}, and its coefficient is the one quantity to which states of arbitrarily large mass contribute. Consider the disk amplitude $\mathcal M(1^{\lambda_1},2^{\lambda_2},3^{\lambda_3},4^{\lambda_4})$ of~\eqref{eq:T4rho}, which has poles in $s$ and in $t$, with the overall sign for which its residues in the $s$-channel are positive. It is a linear combination of the physical amplitudes~\eqref{eq:ASPD}, and it obeys the same bound. Suppose that the states that are not kept explicitly are much heavier than the rho. For $m_\rho^2\ll s\ll m_X^2$ the amplitude is then described by the exchanges of the rho and of the pion, in both channels, and by contact terms, and we call $F(t)\,s$ the term of $2\mathcal M$ that is linear in $s$ in this range, at fixed $t$. The coefficient $F(t)$ is a matrix from the helicities $(\lambda_1,\lambda_2)$ of the incoming rhos to the helicities $(\lambda_3,\lambda_4)$ of the outgoing ones. It consists of the pole of the rho in the $t$-channel, whose residue grows as $s$, and of a polynomial in $t$, which depends on the contact terms. The same coefficient can be computed in a second way. Since the amplitude grows more slowly than $s$, it obeys a dispersion relation in $s$ at fixed $t$ with one subtraction. At fixed $t$ its only singularities in $s$ are the poles of the $s$-channel, and the subtraction is a function of $t$ alone. Neither the subtraction nor the poles of the rho and of the pion grow with $s$, while in the same range the pole of each heavier state contributes a term linear in $s$. Therefore
\begin{equation}
\label{eq:marginalSumRule}
    F(t)=\sum_X\frac{R_X(t)}{m_X^4}\,,
\end{equation}
where $X$ runs over the states that are not kept explicitly, and $R_X(t)$ is the residue of the pole of $X$ in $2\mathcal M$, a positive matrix at $t=0$. The pole in the $t$-channel and the polynomial are not further terms on the right-hand side: they are what the sum over the states $X$ has to reproduce. A term that does not grow with $s$, such as a constant or the exchange of a scalar in the $t$-channel, belongs to the subtraction and does not enter.\footnote{The statements about $F(t)$ in the rest of this section were obtained by expanding at large $s$ and fixed $t$ the exchange diagrams that follow from~\eqref{eq:pi-rhoEFT}, in all 81 helicity amplitudes.}

\emph{States at infinity.} Suppose that all these states are infinitely heavy. A state of mass $m$ and spin $J$ scatters at the impact parameter $b=(2J+1)/m$, and when $m\to\infty$ at fixed $b$ its partial wave becomes a Bessel function of $b\sqrt{-t}$. The sum~\eqref{eq:marginalSumRule} then turns into
\begin{equation}
\label{eq:impactPositivity}
    F(t)=\int d^2b\;e^{i\vec q\cdot\vec b}\,w(\vec b)\,,\qquad t=-\vec q^{\,2}\,,\qquad w(\vec b)\succcurlyeq0\,,
\end{equation}
the Fourier transform of a positive matrix. This is a strong condition, and it can be read off term by term. A pole $1/(m^2-t)$ is the transform of $K_0(mb)/2\pi$, which is positive and has the range of the exchanged particle. A pole whose residue changes the helicities by $n$ units carries $n$ powers of $q$, and it is the transform of $K_n(mb)$, which is larger than $K_0$ and more singular at small $b$. A term independent of $t$ is a delta function at $b=0$, that is a state of spin zero at infinity, and its coefficient must be a positive matrix. Any other polynomial in $t$ is a derivative of a delta function, and is excluded.

The condition~\eqref{eq:impactPositivity} decides whether an exchange can be completed without new states of finite mass. It is necessary, and in the two cases below in which it holds we know the amplitude explicitly. When it fails, some of the states $X$ must have finite mass. Their partial waves are not localized in impact parameter, and what is allowed can only be found by solving the bootstrap problem. We now go through the four exchanges that concern us. The outcome is summarized in table~\ref{tab:fourCases}.

\subsection{The rho between pions}
\label{sec:rhoPions}

The simplest example of marginal growth is not part of our system. It is the exchange of the rho in the pion scattering amplitude of~\cite{Albert:2022oes}. By itself this exchange grows as $s$, and the growth is removed by modifying the amplitude to
\begin{equation}
\label{eq:revisitPiRhoMarginal}
    M_{\pi\pi\pi\pi}(s,t)=\frac{m_\rho^2+2t}{m_\rho^2-s}\frac{M_\infty^2}{M_\infty^2-t}+\frac{m_\rho^2+2s}{m_\rho^2-t}\frac{M_\infty^2}{M_\infty^2-s}-2
\end{equation}
where $M_\infty$ is an auxiliary mass. At fixed $t$ this amplitude tends to a constant at large $s$, so that dispersion relations with one subtraction are valid. The mass $M_\infty$ can be taken arbitrarily large, and the poles at $M_\infty^2$ then decouple from any coupling at finite mass: what is left is a spectrum with a single rho.

The states at infinity still contribute to the normalization. In~\cite{Albert:2022oes} this is the sum rule $g_{1,0}=\langle \frac1{s^2}\rangle$, where $g_{1,0}$ is the coefficient of $(s+t)$ in the low-energy expansion of $M_{\pi\pi\pi\pi}(s,t)$. From~\eqref{eq:revisitPiRhoMarginal} we find $g_{1,0}=3/m_\rho^2$, whereas the pole at $s=m_\rho^2$ contributes to the sum rule only $g_{1,0}|_\rho=1/m_\rho^2$. The rest comes from the tower of all spins at $s=M_\infty^2$. Summed over the spins at fixed impact parameter $x=\frac{J+1/2}{M_\infty}$, in the limit $M_\infty\to\infty$ it gives (appendix~\ref{app:infinity-pions})
\begin{equation}
\label{eq:towerPions}
    g_{1,0}\big|_{M_\infty}=8\int_0^\infty dx\,x\,K_0(2m_\rho x)=\frac{2}{m_\rho^2}\,,
\end{equation}
where $K_0$ is a Bessel function, and with $g_{1,0}|_\rho$ we recover $g_{1,0}=3/m_\rho^2$.

In the terms of section~\ref{sec:repair}, this exchange has no growth faster than $s$ and needs no contact term. The coefficient of $s$ is $F(t)=2/(m_\rho^2-t)$, a pole, and its transform is the positive profile $K_0$ of~\eqref{eq:towerPions}, where $b=2x$. All the other states can be at infinity, and there they carry two thirds of the normalization.

\subsection{The Yang--Mills coupling: an allowed point}
\label{sec:allowed}

Since no exchange satisfies the Regge bound by itself, we have no elementary allowed (``primal'') point with which to populate our bounds. The Yang--Mills coupling provides one. We reach it in three steps: a contact term, a scalar, and a tower at infinity. The result is an explicit amplitude that satisfies all our assumptions, with a nonzero value of $\lambda_{\rho\rho\rho}^{(1)}/(m_\rho \sqrt{g_1})$.

\subsubsection{The contact term}

The expansion~\eqref{eq:rhoSelfRegge} was made on the explicit amplitudes~\eqref{eq:rhoExchangeMain}. The rho enters the bootstrap only through its poles, however, and terms polynomial in the Mandelstam variables are four-point contact interactions. We find that the addition of a contact term reduces the growth of the term proportional to $(\lambda_{\rho\rho\rho}^{(1)})^2$ from $s^2$ to $s$. This is not surprising, since it amounts to giving the rho a non-Abelian kinetic term,
\begin{equation}
    \mathcal L_{\mathrm{kin.}}=-\frac14(\de_\mu \rho^a_\nu-\de_\nu\rho^a_\mu+gf^{abc}\rho_{\mu b}\rho_{\nu c})(\de^\mu \rho_a^\nu-\de^\nu\rho_a^\mu+gf_{ade}\rho^{\mu d}\rho^{\nu e})\,,
\end{equation}
that is $\lambda_{\rho\rho\rho}^{(1)}=g$, $\lambda_{\rho\rho\rho}^{(2)}=0$, and the contact term
\begin{equation}
\label{eq:contactGaugeKinetic}
    \mathcal L_{\text{contact}}=C_0f^{abe}f^{cde}\rho_{\mu a}\rho_{\nu b}\rho_c^\mu\rho_d^\nu , \qquad C_0=-\frac{g^2}4\,.
\end{equation}
With a general coefficient $C_0$, the rho exchange and the contact term give
\begin{equation}
\label{eq:rhoStuckelberg}
    \mathcal A^{0000}_S=\frac{ 4 C_0+g^2}{2 m_{\rho }^4}s^2+\frac{8 C_0 (t^2+t m_{\rho }^2-2 m_{\rho }^4)+g^2 (2 t^2+t m_{\rho }^2-m_{\rho }^4)}{2 m_{\rho }^4
   (m_{\rho }^2-t)}s+O(s^0),\, \text{etc.}
\end{equation}
and for $C_0=-\frac{g^2}4$ the term of order $s^2$ vanishes. The same contact term removes the growth faster than $s$ from all the helicity amplitudes, and, as explained in section~\ref{sec:repair}, no state is needed to supply it. With this contact term the Lagrangian is that of a massive Yang--Mills field, whose mass term can be written in a gauge-invariant form with the help of St\"uckelberg fields~\cite{Stueckelberg:1938hvi,Ruegg:2003ps}; what we have written is its unitary gauge.

\subsubsection{The Higgs boson}

The growth can be softened further by a massive parity-even $0^{++}$ scalar, a ``Higgs boson'' of mass $M_\varphi$. Such a scalar has in general two couplings,
\begin{equation}
    \mathcal L_\text{scalar}\supset \,-\,c_\varphi^{(1)}d^{abc}\rho_{\mu a}\rho_b^\mu \varphi_c \, -\, c_\varphi^{(2)}d^{abc}F_{\mu\nu a}F_b^{\mu\nu} \varphi_c   \,.
\end{equation}
The (super)renormalizable coupling $c_\varphi^{(1)}$ contributes at order $s$ to the same helicity amplitudes as the rho, but with a different dependence on $t$. For instance, with $C_0=-\frac{g^2}4$,
\begin{equation}
    \mathcal A^{0000}_S=\left(\frac{g^2 \left(t-3 m_{\rho }^2\right)}{2 m_{\rho }^2 \left(t-m_{\rho }^2\right)}-\frac{2(c_\varphi^{(1)})^2}{m_{\rho }^4}\right)s+O(s^0),\, \text{etc.}
\end{equation}
where the contribution of the scalar does not depend on its mass. At fixed angle, $\cos\theta=1+\frac{2t}{s-4m_\rho^2}$, both orders can be canceled,
\begin{equation}
    \mathcal A^{0000}_S=\frac{( 4 C_0+g^2)(3-\cos^2\theta)}{4 m_{\rho }^4}s^2-\frac{( 16C_0+3g^2)m_\rho^2+4(c_\varphi^{(1)})^2}{2 m_{\rho }^4}s+O(s^0), \, \text{etc.}
\end{equation}
with $C_0=-\frac{g^2}4$ and $(c_\varphi^{(1)})^2=\frac{m_\rho^2g^2}4$: this is the non-Abelian Higgs model. At fixed $t$, it is the value of the coupling for which the scalar removes the part of the term of order $s$ that is constant in $t$. What is left is the pole,
\begin{equation}
\label{eq:purePole}
    \mathcal A^{0000}_S=\frac{g^2\,s}{m_\rho^2-t}+O(s^0)\,,
\end{equation}
the growth of a spin-one exchange in the $t$-channel and nothing else.

The other helicity amplitudes follow the same pattern. For the rho exchange with the contact term, the matrix of section~\ref{sec:repair} is diagonal in the helicities,
\begin{equation}
\label{eq:FYM}
    F(t)=g^2\left[\frac{2\,v_{\lambda_1}v_{\lambda_2}}{m_\rho^2-t}\,\delta_{\lambda_1\lambda_3}\delta_{\lambda_2\lambda_4}+\frac{1}{4m_\rho^2}\,|00\rangle\langle00|\right],\qquad v_\pm=1\,,\quad v_0=\tfrac12\,,
\end{equation}
where $|00\rangle$ is the state of two longitudinal rhos (the amplitudes $\mathcal A_S$ used above are normalized differently). The pole conserves the helicities, with positive coefficients, and the constant sits in the longitudinal amplitude, with a positive coefficient as well. Both terms satisfy~\eqref{eq:impactPositivity}. The pole is the transform of a tower with the profile $K_0$, as for the rho between pions, and the constant is a state of spin zero: this is the role of the Higgs boson, which may have any mass.

\subsubsection{The tower at infinity: the softened Higgs model}

The non-Abelian Higgs model thus removes the growth of order $s$ at fixed angle, but not at fixed $t$, which is what our Regge bound concerns. The rho with $\lambda_{\rho\rho\rho}^{(2)}=0$, the contact term~\eqref{eq:contactGaugeKinetic} and the scalar is marginally excluded. The situation is that of the rho between pions (section~\ref{sec:rhoPions}), and the remedy is the same. We multiply the whole amplitude by a factor symmetric in $s$ and $t$,
\begin{equation}
\label{eq:softened}
\mathcal M_{\text{softened}}(1^{\lambda_1},2^{\lambda_2},3^{\lambda_3},4^{\lambda_4})=\frac{M_\infty^4}{(M_\infty^2-s)(M_\infty^2-t)}\mathcal M(1^{\lambda_1},2^{\lambda_2},3^{\lambda_3},4^{\lambda_4})\bigg|_{\rho,\varphi}\,,
\end{equation}
where $\mathcal M(1^{\lambda_1},2^{\lambda_2},3^{\lambda_3},4^{\lambda_4})|_{\rho,\varphi}$ is the amplitude of the non-Abelian Higgs model above, with $(\lambda_{\rho\rho\rho}^{(1)},\lambda_{\rho\rho\rho}^{(2)})=(g,0)$, $C_0=-\frac{g^2}4$, and a scalar of mass $M_\varphi$ with couplings $(c_\varphi^{(1)},c_\varphi^{(2)})=(m_\rho g/2,0)$. All the physical amplitudes computed from~\eqref{eq:softened} satisfy the Regge bound~\eqref{eq:Regge}.

Positivity has to be checked at each pole in $s$: at $m_\rho^2$, at $M_\varphi^2$ and at $M_\infty^2$. At the first two, the residue of~\eqref{eq:softened} is the residue of $\mathcal M|_{\rho,\varphi}$ multiplied by $M_\infty^4/\big((M_\infty^2-s)(M_\infty^2-t)\big)$, which tends to one when $M_\infty\to\infty$ at fixed $t$. In this limit the two poles are the exchanges of a vector with the couplings $(g,0)$ and of a scalar with the coupling $m_\rho g/2$. Both are admissible, since their couplings are real. At finite $M_\infty$ the factor depends on $t$, and it adds to each pole states of higher spin and of the same mass, with coefficients of order $m_\rho^2/M_\infty^2$. They disappear in the limit, and it is the limit that defines the model, as for~\eqref{eq:revisitPiRhoMarginal}.

The poles at $s=M_\infty^2$ are the tower at infinity. Their residue is given by $R(t)=M_\infty^4\,\mathcal M|_{\rho,\varphi} (M_\infty^2,t)/(M_\infty^2-t)$. In the normalization of~\eqref{eq:marginalSumRule}, $R(t)/M_\infty^4$ tends at fixed $t$ to the pole term of~\eqref{eq:FYM}; the constant term is absent, because the scalar is now one of the explicit states. The dispersion relations with more than one subtraction receive from the tower contributions that vanish as inverse powers of $M_\infty^2$. In the limit, therefore, the tower enters our constraints only through~\eqref{eq:impactPositivity}, with
\begin{equation}
\label{eq:softenedProfile}
    w(\vec b)=\frac{g^2}{\pi}\,v_{\lambda_1}v_{\lambda_2}\,K_0(m_\rho b)\,\delta_{\lambda_1\lambda_3}\delta_{\lambda_2\lambda_4}\,,
\end{equation}
a diagonal matrix with positive entries at every impact parameter. It is invariant under parity and under the exchange of the two rhos, and it is therefore the sum of a positive matrix for each $J^{PC}$. The tower contains states of all quantum numbers, the exotic ones included, with the same profile; appendix~\ref{app:exotics-theorem} shows that the exotic states could not have been left out. The limit of~\eqref{eq:softened} is thus a solution of all our constraints, with the rho, a scalar above the parity-even cutoff, and a positive distribution of states at infinity.

\subsubsection{The normalization}

The normalization $g_1$ of this amplitude cannot be read off its low-energy expansion, because $g_1$ is defined by its sum rule (section~\ref{sec:normalization}). It can be tracked through the sum rule, which receives three contributions,
\begin{align}
g_1\big|_{\text{softened}}&=g_1\big|_{\rho}+g_1\big|_{\varphi}+g_1\big|_{M_\infty}
    \nonumber\\&=\frac{51g^2}{8m_\rho^2}+\frac{M_\varphi^4-4M_\varphi^2m_\rho^2+8m_\rho^4}{8M_{\varphi}^4m_\rho^2}g^2+\frac{11g^2}{4m_\rho^2}=\left(\frac{37}{4m_\rho^2}-\frac{1}{2M_\varphi^2}+\frac{m_\rho^2}{M_\varphi^4}
   \right)g^2 \label{eq:g1softened}
\end{align}
from the pole of the rho, from that of the scalar, and from the tower at infinity (appendix~\ref{app:infinity-softened}). As for the rho between pions, the tower carries what the pole in the crossed channel requires: its contribution is the sum, over the four forward configurations of section~\ref{sec:normalization}, of the pole of the rho in the $t$-channel at $t=0$, $g^2v_{\lambda_1}v_{\lambda_2}/m_\rho^2$ with the $v_\lambda$ of~\eqref{eq:FYM}.

Our bounds are presented in the plane of the normalized couplings $(\lambda_{\rho\rho\rho}^{(1)},\lambda_{\rho\rho\rho}^{(2)})/\sqrt{g_1}$. In this plane the softened Higgs model is the one-parameter family
\begin{equation}
    \left(\frac{\lambda_{\rho\rho\rho}^{(1)}}{m_\rho\sqrt{g_1}},\frac{m_\rho\lambda_{\rho\rho\rho}^{(2)}}{\sqrt{g_1}}\right)=(r(M^2_\varphi/m_\rho^2),0)
\end{equation}
where
\begin{equation}
    r(x)=\frac2{\sqrt{37-2/x+4/x^2}}\in\left(\frac2{\sqrt{39}},\frac4{\sqrt{147}}\right]=(0.320256, 0.329914]
    \label{eq:primalLineSegment}
\end{equation}
with the maximum at $x=4$ and the lower end at $x=1$: a short segment on the axis $\lambda_{\rho\rho\rho}^{(2)}=0$. For comparison, the pole of the rho alone would give
\begin{equation}
    \frac{\lambda_{\rho\rho\rho}^{(1)}}{m_\rho\sqrt{g_1|_\rho}}=\sqrt{\frac8{51}}=0.3960590
\end{equation}
In figure~\ref{fig:res-angle} this value lies outside the allowed region, whereas the segment~\eqref{eq:primalLineSegment} lies inside.

\subsection{The non-minimal coupling}
\label{sec:nonminimal}

The exchange proportional to $\lambda^{(2)}_{\rho\rho\rho}$ follows the Yang--Mills one up to the last step. The growth faster than $s$, in the terms proportional to $(\lambda^{(2)}_{\rho\rho\rho})^2$ and to $\lambda^{(1)}_{\rho\rho\rho}\lambda^{(2)}_{\rho\rho\rho}$, can be removed from the helicity amplitudes by contact terms, which now have up to four derivatives.\footnote{We found them by solving a linear system for the coefficients of the contact terms with up to four derivatives. The solution is not unique. The $t$-channel diagrams grow no faster than $s$ in any helicity amplitude.} What remains at order $s$ is the pole of the rho in the $t$-channel, together with terms polynomial in $t$. The latter are concentrated at zero impact parameter and play no role in what follows. The residue of the pole is no longer diagonal in the helicities. At large $s$ it is the product of one vertex for each rho,
\begin{equation}
\label{eq:flipVertex}
    F(t)\supset\frac{2}{m_\rho^2-t}\;V\otimes V\,,\qquad
    V=\begin{pmatrix}
    \lambda^{(1)}_{\rho\rho\rho} & \tfrac{1}{\sqrt2}m_\rho\lambda^{(2)}_{\rho\rho\rho}\,q_+ & \lambda^{(2)}_{\rho\rho\rho}\,q_+^2\\[3pt]
    -\tfrac{1}{\sqrt2}m_\rho\lambda^{(2)}_{\rho\rho\rho}\,q_- & \tfrac12\lambda^{(1)}_{\rho\rho\rho} & \tfrac{1}{\sqrt2}m_\rho\lambda^{(2)}_{\rho\rho\rho}\,q_+\\[3pt]
    \lambda^{(2)}_{\rho\rho\rho}\,q_-^2 & -\tfrac{1}{\sqrt2}m_\rho\lambda^{(2)}_{\rho\rho\rho}\,q_- & \lambda^{(1)}_{\rho\rho\rho}
    \end{pmatrix},
\end{equation}
where the rows and the columns of $V$ are the helicities $(+,0,-)$ of a rho after and before the scattering, $q_\pm=q_x\pm iq_y$, and in the vertex of the second rho $q_+$ and $q_-$ are exchanged. For $\lambda^{(2)}_{\rho\rho\rho}=0$ this is the pole of~\eqref{eq:FYM}. The non-minimal coupling adds transitions in which a rho changes its helicity by one or by two units, and they are not suppressed at large $s$.

The matrix~\eqref{eq:flipVertex} does not satisfy~\eqref{eq:impactPositivity}. It is enough to look at the two states in which the rhos have opposite helicities, $|{+}{-}\rangle$ and $|{-}{+}\rangle$. Up to phases, the transform of~\eqref{eq:flipVertex} between them is
\begin{equation}
\label{eq:flipMinor}
    \frac1\pi\begin{pmatrix}
    \big(\lambda^{(1)}_{\rho\rho\rho}\big)^2K_0(m_\rho b) & \big(m_\rho^2\lambda^{(2)}_{\rho\rho\rho}\big)^2K_4(m_\rho b)\\[3pt]
    \big(m_\rho^2\lambda^{(2)}_{\rho\rho\rho}\big)^2K_4(m_\rho b) & \big(\lambda^{(1)}_{\rho\rho\rho}\big)^2K_0(m_\rho b)
    \end{pmatrix},
\end{equation}
and since $K_4/K_0$ grows without bound as $b\to0$, this matrix has a negative eigenvalue at small $b$ whenever $\lambda^{(2)}_{\rho\rho\rho}\neq0$. For the full matrix, positivity fails below an impact parameter $b_*$, which vanishes with $\lambda^{(2)}_{\rho\rho\rho}$ and is about $1/m_\rho$ when $m_\rho^2|\lambda^{(2)}_{\rho\rho\rho}|=0.1\,|\lambda^{(1)}_{\rho\rho\rho}|$. A rho with a non-minimal coupling therefore cannot be completed by states at infinity. States of finite mass are required; they must include spins of two and higher, to which $|{+}{-}\rangle$ couples, and they can be heavy only if $\lambda^{(2)}_{\rho\rho\rho}$ is small.

The pole itself gives a necessary condition in closed form. For $0\leq t<m_\rho^2$ the residues of the $s$-channel poles are positive matrices in the helicities, and the pole at $t=m_\rho^2$ is built by the divergence of their sum, so that its residue must be positive. For a single rho this requires $V$ to be a positive matrix at $q_+q_-=-m_\rho^2$, where its eigenvalues are $2\lambda_1$ and two others whose product is $\lambda_1(2\lambda_1+3\lambda_2)$, in the notation of~\eqref{eq:magneticCoupling}. Hence $\lambda_1\geq0$ and $2\lambda_1+3\lambda_2\geq0$, that is $-\tfrac12\leq m_\rho^2\lambda^{(2)}_{\rho\rho\rho}/\lambda^{(1)}_{\rho\rho\rho}\leq1$, or $-26.6^\circ\leq\theta\leq45^\circ$ for the angle defined by $\tan\theta=m_\rho^2\lambda^{(2)}_{\rho\rho\rho}/\lambda^{(1)}_{\rho\rho\rho}$: the residues of the magnetic and quadrupole form factors of the rho~\eqref{eq:rhoFormFactors} have the signs of Yang--Mills theory. The numerical wedge of section~\ref{sec:results-angle} lies inside this interval. It should be possible to make this argument rigorous; we have not attempted to do so here.

\subsection{The pion}
\label{sec:pionCase}

The exchange of the pion differs from that of the rho in two respects. Its pole in the $t$-channel does not grow, so there is no tower to build. And its growth, which is of order $s$ and independent of $t$, cannot be removed by a contact term: among the contact terms with up to four derivatives, none grows as $s$ with a coefficient independent of $t$. The same is true of the constant in~\eqref{eq:FYM}, which is why the Higgs boson cannot be replaced by a contact term. The growth of the pion exchange is confined to the transverse amplitudes, where
\begin{equation}
\label{eq:pionMarginal}
    F(t)\supset-\,4\,\lambda_{\pi\rho\rho}^2\,|o\rangle\langle o|\,,\qquad |o\rangle=|{+}{+}\rangle-|{-}{-}\rangle\,,
\end{equation}
where $\lambda_{\pi\rho\rho}$ is the coupling of~\eqref{eq:pi-rhoEFT}. This is a term independent of $t$, of the kind that a state of spin zero at infinity can supply, but with the opposite sign. The sign has a simple origin. The pion is massless, and what we see at any $s$ is the high-energy side of its pole, whereas a state at infinity is always seen from below. The pion, too, cannot be completed by states at infinity. Its negative constant has to be outweighed by states of finite mass that couple to $|o\rangle$. These are the states of unnatural parity, $1^+$, $2^-$, $3^+$ and so on, the family to which the pion itself and the $b_1$ belong. That the coupling of the pion is fixed by the other states is also the content of the sum rule~\eqref{eq:pionSumRuleFinal}.

\begin{table}[t]
\centering
\renewcommand{\arraystretch}{1.25}
\begin{tabular}{p{3.6cm}p{1.2cm}p{3.1cm}p{5.6cm}}
\hline
exchange & growth & contact term & coefficient of $s$ that remains\\
\hline
rho between pions & $s$ & none needed & pole; positive\\
rho between rhos, $\lambda^{(1)}_{\rho\rho\rho}$ & $s^2$ & Yang--Mills quartic & pole that conserves the helicities, and a constant; both positive\\
rho between rhos, $\lambda^{(2)}_{\rho\rho\rho}$ & $s^2$ & up to four derivatives & pole that changes the helicities, and polynomials in $t$; not positive at small impact parameter\\
pion between rhos & $s$ & none exists & constant; negative\\
\hline
\end{tabular}
\caption{The four exchanges. In the first two the coefficient of $s$ satisfies~\eqref{eq:impactPositivity}, and all the other states can be at infinity. In the last two it does not, and states of finite mass are required.}
\label{tab:fourCases}
\end{table}

The four cases are collected in table~\ref{tab:fourCases}. The numerical bootstrap of section~\ref{sec:results} agrees with them. The softened Higgs model lies inside the allowed region, and whenever $\lambda^{(2)}_{\rho\rho\rho}$ or $\lambda_\pi$ is appreciable the extremal spectra contain towers of states of finite mass.

\subsection{The share of the rho}
\label{sec:rhoAlone}

The softened Higgs model shows how much of the normalization the Regge bound takes away from the rho. If the exchange of the rho were admissible by itself, the rho would account for the whole normalization. In the softened model it accounts for part of it. The cleanest case is the limit $M_\varphi\to\infty$, in which the scalar joins the states at infinity and the rho is the only state of finite mass. From~\eqref{eq:g1softened},
\begin{equation}
\label{eq:rhoShare}
    \frac{g_1|_\rho}{g_1}=\frac{51}{74}\,,\qquad
    \frac{g_1|_\varphi}{g_1}=\frac{1}{74}\,,\qquad
    \frac{g_1|_{M_\infty}}{g_1}=\frac{22}{74}\,.
\end{equation}
The rho carries $69\%$ of the normalization, and the states at infinity the rest. For the rho in pion scattering the corresponding share is one third.

The same count can be made for any solution. Let $\lambda_1$ be the magnetic coupling~\eqref{eq:magneticCoupling} and $r\equiv m_\rho^2\lambda^{(2)}_{\rho\rho\rho}/\lambda_1$. In these variables the matrix that gives $g_1|_\rho$ (appendix~\ref{app:infinity-softened}) reads
\begin{equation}
\label{eq:rhoCost}
    m_\rho^2\,g_1\big|_\rho=c(r)\,\lambda_1^2\,,\qquad
    c(r)=\frac{51}{2}+\frac{27}{2}\,r+\frac{27}{8}\,r^2\,.
\end{equation}
The function $c(r)$ is the ``cost'' of a unit of magnetic coupling, the amount of normalization that the pole of the rho uses up. It is $51/2$ for the Yang--Mills coupling, it decreases when $r$ becomes negative, and it reaches its minimum, $12$, at $r=-2$, where $\lambda^{(1)}_{\rho\rho\rho}=0$. Since
\begin{equation}
\label{eq:shareOverCost}
    \frac{\lambda_1^2}{m_\rho^2\,g_1}=\frac{1}{c(r)}\,\frac{g_1|_\rho}{g_1}\,,
\end{equation}
the magnetic coupling is large, in units of $g_1$, when the rho carries a large share of the normalization and when $c(r)$ is small. A rho can therefore improve on the softened Higgs model in two ways: with a negative $r$, if the growth that comes with $\lambda^{(2)}_{\rho\rho\rho}$ is repaired without spending the gain, and with a repair that takes less of the normalization than the states at infinity do. We will see in section~\ref{sec:results-lambda1} that the solution with the largest magnetic coupling does both, with Regge trajectories in place of the states at infinity.

This count does not say how small the magnetic coupling can be. In pion scattering the rho can be absent, because the exchange of a scalar satisfies the Regge bound by itself. Here no exchange does, and it is not obvious that the rho can be dispensed with. We will find that it cannot: $\lambda_1^2/g_1$ is bounded from below, and the rho must exchange itself.

\subsection{Summary and expectations}
\label{sec:expectations}

An exchange of spin one must Reggeize, and what matters is where. With the Yang--Mills coupling the rho Reggeizes at infinity: no trajectory is visible, and the rho can be the only state of finite mass. This is the softened Higgs model, and it is the only solution of this kind, since a rho that is alone at finite mass must have $\lambda^{(2)}_{\rho\rho\rho}=\lambda_\pi=0$. The non-minimal coupling forces the rho to Reggeize at finite mass. The pion does not Reggeize, because its pole does not grow, but it requires states of unnatural parity at finite mass, and these have spin and must Reggeize in turn.

This informs our expectations for the numerical bootstrap. The allowed region must contain the softened Higgs model, which has no trajectories. Everywhere else the extremal spectra should contain trajectories at finite mass, among them one of unnatural parity whenever the pion couples. The states required by $\lambda^{(2)}_{\rho\rho\rho}$ are the lighter the larger this coupling is, and we expect the same of the pion: the bounds on these two couplings should depend on the gaps, and tighten when the gaps are raised. Finally, nothing ties the largest magnetic coupling to the softened Higgs model. Trajectories at finite mass may complete the rho at a lower price than the states at infinity (section~\ref{sec:rhoAlone}), and whether they do is a question for the numerics.

\section{The bootstrap problem}
\label{sec:BootstrapProblem}

\subsection{Implementation of the bootstrap problem}
\label{sec:implementation}
We can now put all the ingredients together. Among the dispersion relations of section~\ref{sec:dispersion}, two are genuine sum rules, one for the normalization $g_1$ and one for the coupling of the pion, $\lambda_\pi$. All the others are null constraints. Throughout this section we set $m_\rho=1$.

The first sum rule defines our normalization, and we would like every exchanged state to contribute to it with the same sign. As anticipated in section~\ref{sec:normalization}, this is not straightforward, because in a forward dispersion relation the states with $P=-$ contribute negatively below the two-rho threshold, $s<4$ (see section~\ref{sec:polesBelowThreshold}).

The second sum rule is the one for the pion,
\begin{align}
\label{eq:pionSumRuleFinal}
    \lambda^2_{\pi\rho\rho}=-\sum_{J_\pm PC}\langle V^{J_\pm PC}_\pi \rangle\,,
\end{align}
where
\begin{align}
\nonumber 
    V^{0++}_\pi&=\begin{pmatrix}\frac{s-2}{2s^2(s-4)} & \frac1{4s^2}\\\frac 1{4s^2} & \frac{-1}{s^2(s-4)}\end{pmatrix}, & V_\pi^{J_+++}&=
    \begin{pmatrix}
        \frac{s-2}{2s^2(s-4)} & \frac{(s-2)\mathcal Q_J}{s^2(s-4)} & 0 & \frac1{4s^2} \\
        \frac{(s-2)\mathcal Q_J}{s^2(s-4)} & \frac{s+4}{2(s-4)^2} & \frac{(s-1)\widetilde{\mathcal Q}_J}{s(s-4)^2} & \frac{-2\mathcal Q_J}{s(s-4)^2}
        \\
        0 & \frac{(s-1)\widetilde{\mathcal Q}_J}{s(s-4)^2} & -\frac{s^2+s-4}{2s^2(s-4)^2} & 0
        \\
        \frac1{4s^2} & \frac{-2\mathcal Q_J}{s(s-4)^2} & 0 & \frac{-1}{s^2(s-4)}
    \end{pmatrix},
    \\
    V_{\pi}^{1++}&=\frac{s+4}{2s(s-4)^2} & V_{\pi}^{J_-++}&=\begin{pmatrix}
        \frac{s+4}{2s(s-4)^2} & \frac{(s-1)\widetilde{\mathcal Q}_J}{s(s-4)^2} 
        \\
        \frac{(s-1)\widetilde{\mathcal Q}_J}{s(s-4)^2} & -\frac{s^2+s-4}{2s(s-4)^2} 
    \end{pmatrix}, \quad \ldots
\end{align}
where $\mathcal Q_J=\sqrt{\frac{J(J+1)}{2}}$ and $\widetilde{\mathcal Q}_J=\sqrt{\frac{(J-1)(J+2)}{2}}$, and $J_+$ ($J_-$) stands for even (odd) $J$.
The rule \eqref{eq:pionSumRuleFinal} is not manifestly sign-definite. The matrices $V_\pi$ used here are minus those of~\eqref{eq:matricesPionRule}.

Let us now turn to the rho. In every sum rule and null constraint we isolate its contribution from the rest of the spectrum. Since the rho couples to a pair of external rhos through the two couplings $(\lambda_1,\lambda_2)$, this contribution takes the form
\begin{equation}\label{eq:rhoContribution}
    \tr\big(R\,\vec V_\rho\big)\,,\qquad
    R=\begin{pmatrix}\lambda_1^2&\lambda_1\lambda_2\\ \lambda_1\lambda_2&\lambda_2^2\end{pmatrix},\qquad
    \vec V_\rho=\begin{pmatrix}\vec V_\rho^{\,11}&\vec V_\rho^{\,12}\\ \vec V_\rho^{\,12}&\vec V_\rho^{\,22}\end{pmatrix},
\end{equation}
where $\vec V_\rho$ contains one symmetric $2\times2$ matrix of numbers for each equation. These matrices are obtained by evaluating the $1^{--}$ sector of the sum rule or null constraint at $s=1$ and projecting its three vertices onto the two combinations allowed by Bose symmetry (section~\ref{sec:rhoSelfExchange}). In the pion sum rule and in the null constraints the rho enters with its true (negative) sign, and only in $g_1$ has this sign been reversed.

If we only require $R$ to be positive semidefinite, it can always be written as
\begin{equation}\label{eq:rankTwo}
    R=\sum_{i=1,2}v_iv_i^\intercal\,,\qquad v_i=(\lambda_1,\lambda_2)_i\,,
\end{equation}
which in general has rank two. Physically, this describes the exchange of two degenerate $1^{--}$ states of mass $m_\rho$, with different ratios of the couplings. In large $N$ QCD, and more generally in the models of interest, there is instead a single rho. The sum then contains only one term, and we can write
\begin{equation}\label{eq:rankOne}
    R=|\lambda|^2\,\hat e_\theta\hat e_\theta^\intercal\,,\qquad \hat e_\theta=(\cos\theta,\sin\theta)\,.
\end{equation}
The price to pay is a new parameter, the angle $\theta$, over which we have to scan.

With these definitions, the full set of equations takes the form~\eqref{eq:genericSystem},
\begin{equation}\label{eq:systemFinal}
    g_1\,\vec v_{g_1}=\lambda_\pi^2\,\vec V_\pi+\tr\big(R\,\vec V_\rho\big)+\sum_{JPC}\left\langle\vec V^{JPC}(s)\right\rangle_{\mathscr A},
\end{equation}
with
\begin{equation}
\begin{gathered}
    \vec v_{g_1}=(1,0,0,\ldots,0)\,,\qquad \vec V_\pi=(0,1,0,\ldots,0)\,,\\
    \vec V^{JPC}=\big(V_{g_1}^{JPC},\,V_\pi^{JPC},\,V_{n_1}^{JPC},\,V_{n_2}^{JPC},\ldots\big)\,.
\end{gathered}
\end{equation}
The pion appears only in the second component, because its contribution to the null constraints has been eliminated by means of~\eqref{eq:pionSumRuleFinal}. 

As usual, to obtain bounds on the parameters appearing in \eqref{eq:systemFinal}, we look for a linear functional $\alpha$ satisfying different conditions, and we describe here a few representative cases.

To bound the coupling of the pion, without any assumption on the rank of $R$, we look for a functional $\alpha$ such that
\begin{equation}\label{eq:sdpPion}
\begin{aligned}
    &\alpha\cdot\vec v_{g_1}=1\,,\\
    &\alpha\cdot\vec V^{JPC}(s)\succcurlyeq0 &&\text{for all $J^{PC}$ and $s$ compatible with $\mathscr A$,}\\
    &\alpha\cdot\vec V_\rho\succcurlyeq0 &&\text{as a $2\times2$ matrix,}
\end{aligned}
\end{equation}
and we maximize $\alpha\cdot\vec V_\pi$. Acting with $\alpha$ on~\eqref{eq:systemFinal} and dropping the positive terms, we obtain
\begin{equation}
    \frac{\lambda_\pi^2}{g_1}\leq\frac1{\alpha\cdot\vec V_\pi}\,.
\end{equation}
Up to a rescaling of $\alpha$, this is the same problem as in section~\ref{sec:dispersion}, where the normalization and the objective are interchanged.

To bound the self-coupling of a single rho at fixed $\theta$, we impose instead
\begin{equation}\label{eq:sdpRho}
\begin{aligned}
    &\alpha\cdot\vec v_{g_1}=\pm1\,,\\
    &\alpha\cdot\vec V^{JPC}(s)\succcurlyeq0 &&\text{for all $J^{PC}$ and $s$ compatible with $\mathscr A$,}\\
    &\alpha\cdot\vec V_\pi\geq0\,,
\end{aligned}
\end{equation}
and in both cases we maximize the number $b_\theta\equiv\hat e_\theta^\intercal\big(\alpha\cdot\vec V_\rho\big)\hat e_\theta$. The upper sign gives an upper bound on the coupling, and the lower sign, for which $b_\theta$ is negative, a lower bound,
\begin{equation}
    \frac{|\lambda|^2}{g_1}\leq\frac1{b_\theta}\quad(+)\,,\qquad\qquad \frac{|\lambda|^2}{g_1}\geq\frac1{|b_\theta|}\quad(-)\,.
\end{equation}

Finally, we may want to bound the size of the self-couplings without fixing their direction, and without assuming that the residue has rank one. We then define $|\lambda|^2\equiv\tr R=\sum_{i=1,2}|v_i|^2$, which reduces to the coupling of~\eqref{eq:rankOne} for a single rho. To bound it, we add to~\eqref{eq:systemFinal} a new component, in which only the rho appears, with the matrix $-\mathds{1}$. Acting on it, the functional has a new parameter $\mu$, and the conditions become
\begin{equation}\label{eq:sdpTrace}
\begin{aligned}
    &\alpha\cdot\vec V^{JPC}(s)\succcurlyeq0 &&\text{for all $J^{PC}$ and $s$ compatible with $\mathscr A$,}\\
    &\alpha\cdot\vec V_\pi\geq0\,,\\
    &\alpha\cdot\vec V_\rho\succcurlyeq\mu\,\mathds{1} &&\text{as a $2\times2$ matrix.}
\end{aligned}
\end{equation}
We fix the normalization by setting $\mu=1$, and we minimize $\alpha\cdot\vec v_{g_1}$. Since $\tr\big(R\,\alpha\cdot\vec V_\rho\big)\geq\mu\tr R$, we obtain
\begin{equation}
    \frac{|\lambda|^2}{g_1}\leq\alpha\cdot\vec v_{g_1}\,.
\end{equation}
A residue of rank one is a special case of this problem, so this bound is never smaller than the upper bound that follows from~\eqref{eq:sdpRho}, at any value of $\theta$. Replacing $\mathds{1}$ by $\text{diag}(1,0)$ or $\text{diag}(0,1)$ gives instead bounds on $\lambda_1^2$ or $\lambda_2^2$ alone, still with a residue of arbitrary rank. The bound on $\lambda_2$ of section~\ref{sec:results-lambda2} is of this type.

\subsection{Additional observables}
\label{sec:observables}

It is useful to step back and state the problem in its most general form. The unknowns of the bootstrap are the spectral densities $\hat\rho_J^{PC}(s)$, or more precisely the positive semidefinite measures $\hat\rho_J^{PC}(s)\,ds$, one for each sector. At large $N$ each of them is a sum of delta functions, one for every meson with the corresponding quantum numbers, weighted by the matrix of its couplings to two rhos. Every equation in~\eqref{eq:systemFinal} integrates these measures against a specific kernel, and in this sense it defines a moment of the measure. The null constraints impose linear relations among these moments, and the sum rules relate them to the low-energy data. What we are really trying to learn is the shape of the measure. Since we cannot reconstruct it directly, we probe it by slicing it and projecting it onto a variety of observables.

So far, two classes of observables have been used, here and in the literature. The first contains the low-energy coefficients~\cite{Caron-Huot:2020cmc}, such as the normalization $g_1$ of section~\ref{sec:normalization}, or more generally the arcs~\cite{Bellazzini:2020cot}, whose kernels are smooth functions of $s$. The second contains the on-shell residues at a given mass~\cite{Albert:2022oes,Albert:2023seb}, such as the couplings of the rho and of the pion, or of an isolated state inserted by hand, whose kernels are localized at a single value of $s$. But why limit ourselves to these? Any kernel $K^{JPC}(s)$ defines an observable
\begin{equation}\label{eq:obsGeneral}
    \mathcal O_K=\lambda_\pi^2\,K_\pi+\tr\big(R\,K_\rho\big)+\sum_{JPC}\left\langle K^{JPC}(s)\right\rangle_{\mathscr A},
\end{equation}
which is linear in the measures, and positive whenever the kernel is positive semidefinite. It can be bounded with the same strategy that we used for $|\lambda|$ at the end of section~\ref{sec:implementation}. We add $K$ as a new component of the system~\eqref{eq:systemFinal}, fix its coefficient in the functional to one, and require
\begin{equation}\label{eq:obsBound}
    \alpha\cdot\vec V^{JPC}(s)\succcurlyeq K^{JPC}(s)\,,\qquad
    \alpha\cdot\vec V_\rho\succcurlyeq K_\rho\,,\qquad
    \alpha\cdot\vec V_\pi\geq K_\pi\,,
\end{equation}
for all $J^{PC}$ and $s$ compatible with $\mathscr A$. Minimizing $\alpha\cdot\vec v_{g_1}$ then gives $\mathcal O_K/g_1\leq\alpha\cdot\vec v_{g_1}$, and replacing $K$ by $-K$ gives a lower bound. The bound on $|\lambda|^2$ is the special case in which $K_\rho$ is the identity and all other kernels vanish.

The kernels do not even have to be smooth. Simple examples are the integral of the measure over an interval of $s$, or the contribution to $g_1$ of a given spin, of a given sector, or of a given interval in $s$. The kernel is then the one of $g_1$ multiplied by the characteristic function of the corresponding set. In practice, a kernel that jumps at some value of $s$ is implemented by splitting the continuum at that point, and by imposing~\eqref{eq:obsBound} separately on each side.

An observable of this type is the $b_1$ weight of appendix~\ref{sec:results-b1}. Its kernel is the one of $g_1$, in the $1^{+-}$ sector and in the window $2.5\leq s\leq3.5$ only, and it vanishes everywhere else. It measures how much $b_1$ strength the spectrum can accommodate near the physical $b_1$ mass, which neither the low-energy coefficients nor the residues at a fixed mass can do. 

We can therefore cut and slice the measures as we please, and look for bounds on any combination of the resulting observables. Each choice probes a different aspect of the spectral density, and together they give access to its shape well beyond its low moments and its isolated poles.

\subsection{Spectral assumptions}
\label{sec:results-assumptions}

Our spectral assumptions $\mathscr A$ are collected in table~\ref{tab:res-assumptions}. The massless pion and the rho enter as isolated poles, with couplings $\lambda_\pi$ and $(\lambda^{(1)}_{\rho\rho\rho},\lambda^{(2)}_{\rho\rho\rho})$, and above them the spectrum is continuous, starting from a gap. In the parity-even sectors with $J\leq4$ this gap is a free parameter, which we call the \emph{cutoff} $M^2$. Its lowest value is $M^2=1.001$, just above the rho, and we write it as $M^2\simeq1$. All other states, and in particular all the parity-odd ones, lie above $\bar M^2=\max(M^2,4.01)$, that is, above the two-rho threshold. The two parities are treated differently because, below that threshold, parity-odd states contribute to $g_1$ with the wrong sign (section~\ref{sec:polesBelowThreshold}).

How safe are these gaps? As long as $M^2\lesssim2.5$, all the parity-even mesons of the real world satisfy them, with the exception of the scalars $a_0$ and $f_0(980)$. The parity-odd gap excludes the $\pi(1300)$ and the $\rho(1450)$, the first excitations of the pion and of the rho in nature, but at large $N$ the lattice finds both of them above the two-rho threshold~\cite{Bali:2013kia,Bonanno:2025hzr}. Moreover, the first exclusion is immaterial, since states with the quantum numbers of the pion do not affect our bounds (section~\ref{sec:signsBelowThreshold}), and the second has very little effect on the maximal solution (section~\ref{sec:results-selection}). Neither masses nor slopes are ever used as input. The experimental and lattice values in the table serve only as a benchmark for the results.

\begin{table}[htb]
\centering
\small
\renewcommand{\arraystretch}{1.2}
\begin{tabular}{l|l|c|c}
$J^{PC}$ & assumption & nature (PDG) & large $N$ (lattice) \\
\hline\hline
$0^{++}$ & $s\geq M^2$ & $a_0,f_0(980)$: 1.60 & ---,\ 1.43 \\
$1^{++}$ & $s\geq M^2$ & $a_1(1260)$: 2.52 & 3.46,\ 3.19 \\
$1^{+-}$ & $s\geq M^2$ & $b_1(1235)$: 2.52 & 3.56,\ 3.26 \\
$2^{++}$, $4^{++}$ & $s\geq M^2$ & $f_2(1270)$: 2.71 & --- \\
$3^{++}$ & $s\geq M^2$ & $a_3(1875)$: 5.84 & --- \\
$\text{even}^{+-}$ (exotic), $J\le4$ & $s\geq M^2$ & --- & --- \\
$P=+$, $J\geq5$ & $s\geq\bar M^2$ & & \\
\hline
$0^{-+}$ & $\pi$ pole ($\lambda_\pi$), then $s\geq\bar M^2$ & $\pi(1300)$: 2.81 & 4.86,\ 4.12 \\
$1^{--}$ & rho pole ($\lambda^{(1,2)}_{\rho\rho\rho}$), then $s\geq\bar M^2$ & $\rho(1450)$: 3.57 & 5.77,\ 5.81 \\
$2^{-+}$ & $s\geq\bar M^2$ & $\pi_2(1670)$: 4.64 & --- \\
$3^{--}$ & $s\geq\bar M^2$ & $\rho_3(1690)$: 4.75 & --- \\
$2^{--}$ & $s\geq\bar M^2$ & $\rho_2(1940)$: 6.26 & --- \\
$\text{odd}^{-+}$ (exotic) & $s\geq\bar M^2$ & $\pi_1(1600)$: 4.50 & --- \\
other $P=-$ & $s\geq\bar M^2$ & & \\
\end{tabular}
\caption{Spectral assumptions. The cutoff $M^2$ is the gap of the parity-even sectors with $J\leq4$, while all other states lie above $\bar M^2\equiv\max(M^2,4.01)$; for $M^2>4.01$ all gaps are therefore equal to $M^2$. The last two columns give the squared mass of the lightest state in each channel, in units of $m_\rho^2$, from experiment~\cite{ParticleDataGroup:2020ssz} and from large $N$ lattice simulations, namely~\cite{Bali:2013kia} (first number) and the TEK results of~\cite{Bonanno:2025hzr} (second number), as in figure~\ref{fig:ChewFrautschi}.}
\label{tab:res-assumptions}
\end{table}

\section{Results}
\label{sec:results}

The space of large $N$ amplitudes compatible with crossing, unitarity and Regge boundedness is vast, and we cannot explore it as a whole. What we can do is cut through it. The natural directions are the on-shell couplings of the light states, the low-energy coefficients, and the observables of section~\ref{sec:observables}, which measure how much of the spectral density sits in a given channel. We can also change the question, by moving the gaps, by fixing the ratio of the two self-couplings of the rho, or by adding isolated states to the spectrum. Every choice has its own extremal solution, and every extremal solution has its own spectrum.

We present the results in the order of the introduction. The exotic sectors cannot be left out, although they end up almost empty (section~\ref{sec:results-exotics}). A single rho is confined to a region of the plane of its two couplings that does not contain the origin, and whose directions form a wedge around the Yang--Mills one (section~\ref{sec:results-angle}). The magnetic coupling has an upper bound, saturated by a solution with a single rho, a plateau, and Regge trajectories with their first daughters, none of which is imposed (sections~\ref{sec:results-lambda1} and~\ref{sec:results-spectrum}), and we ask how much of this solution is an output of the bootstrap (section~\ref{sec:results-selection}). The other extremal problems that we have studied make an instructive contrast, and we describe them last (section~\ref{sec:results-others}). In section~\ref{sec:exp-angle} we discuss what is known about the angle from experiment.

The appearance of trajectories has a simple origin. The exchange of the pion, and the part of the rho exchange proportional to $\lambda^{(2)}_{\rho\rho\rho}$, cannot be completed by states at infinity (section~\ref{sec:targets}). They require states of finite mass and higher spin, whose own exchanges have to be completed in turn. In~\cite{Albert:2023seb} the same mechanism was set in motion by a spin-two state added to the spectrum by hand, and the bound on its coupling had a kink at the point where the spectral assumptions no longer allowed that state to Reggeize. Here nothing has to be added, because the rho and the pion already play this role.

All the results are obtained with 389 combinations of the null constraints with $K\leq3$ (table~\ref{tab:NC-levels-summary}), are normalized by the positive sum rule $g_1$, and are given in units $m_\rho=1$. We describe the rho by the two couplings $\lambda^{(1)}_{\rho\rho\rho}$ and $\lambda^{(2)}_{\rho\rho\rho}$ of the Lagrangian~\eqref{eq:pi-rhoEFT}. One combination of them will play a special role and deserves its own symbol, the \emph{magnetic coupling}
\begin{equation}\label{eq:res-magnetic}
    \lambda_1\equiv\tfrac12\big(\lambda^{(1)}_{\rho\rho\rho}-m_\rho^2\lambda^{(2)}_{\rho\rho\rho}\big)\,,
\end{equation}
which is the coefficient of the Yang--Mills structure in the on-shell cubic amplitude, and one quarter of the residue of the magnetic form factor of the rho at the rho pole~\eqref{eq:rhoFormFactors} (section~\ref{sec:rhoSelfExchange}). It is the first of the two couplings that appear in~\eqref{eq:rhoContribution}; the second is $\lambda_2=m_\rho^2\lambda^{(2)}_{\rho\rho\rho}$. The spectral assumptions are those of table~\ref{tab:res-assumptions}: $M^2$ is the cutoff of the parity-even sectors with $J\leq4$, and all the other states lie above $\bar M^2=\max(M^2,4.01)$.

The bounds are rigorous. The spectra are not, and we keep the two apart. A spectrum is read off from the extremal functional, and it belongs to the specific solution of each problem.

\subsection{Exotic mesons are required}
\label{sec:results-exotics}

All the results of this section are obtained with the exotic sectors, $\text{even}^{+-}$ and $\text{odd}^{-+}$, included (table~\ref{tab:res-assumptions}). This is not a matter of choice. If these sectors are removed entirely, with the other assumptions of table~\ref{tab:res-assumptions} unchanged, the problem is infeasible. This already happens when exotic states are admitted only at large spin and large impact parameter: at $M^2=1.001$ the upper bound on $\lambda_\pi^2/g_1$ is then $-1/2$, and no solution with a real pion coupling exists. Removing the exotic sectors altogether cannot raise the bound. What matters is where the exotic states sit in impact parameter, not how heavy they are (appendix~\ref{app:exotic-gaps}). As long as exotic states of infinite spin are allowed at every impact parameter, those of finite spin hardly matter: raising the gap of the exotic sectors from the two-rho threshold to $M^2_{\rm ex}=50$ lowers the bound on $\lambda_\pi^2/g_1$ by half a percent with 542 null constraints, and removing the exotic states of finite spin altogether has the same effect with 389. If instead the exotic states are admitted only at impact parameter $b\geq b_{\min}$, where $b=(2J+1)/m$ for a state of spin $J$ and mass $m$ (section~\ref{sec:repair}), the bound is unchanged up to $b_{\min}\simeq6/m_\rho$, then falls, and the problem becomes infeasible for $b_{\min}\geq14.4/m_\rho$, about $3.7$\,fm. More null constraints can only make it infeasible sooner. With our assumptions on the gaps, a spectrum of the quark-model type is therefore inconsistent with crossing, unitarity and the Regge bound in the scattering of rhos. Hybrid mesons, which at large $N$ are as narrow as ordinary ones~\cite{Cohen:1998jb}, cannot be dispensed with.

What makes this result striking is how little the exotic states contribute once they are allowed. In the maximal solution of section~\ref{sec:results-lambda1} they carry less than $4\times10^{-7}$ of $g_1$ at every cutoff of the plateau, and along the slice of appendix~\ref{sec:results-slice} between $10^{-7}$ and $10^{-5}$. Removing the exotic states of low spin alone changes the bounds only marginally (appendix~\ref{sec:results-slice}). It is the exotic sectors as a whole that cannot be removed. They are indispensable and almost invisible.

The reason can be traced to one channel (appendix~\ref{app:exotics-theorem}). Take, in each pair of rhos, one transverse and one longitudinal, in the combination that is odd under $CP$. Only the $\pi$--$b$ family and the exotic states are exchanged in this channel, and they enter its helicity-flip amplitude with opposite signs. The Regge bound requires that together they reproduce the pole of the rho in the crossed channel, as in~\eqref{eq:marginalSumRule}, and at large impact parameter this assigns to the exotic states a positive weight, proportional to $\lambda_1(2\lambda_1+3\lambda_2)$. A rho for which this combination does not vanish is therefore accompanied by exotic states of arbitrarily high spin, and the combination is positive everywhere in the wedge of section~\ref{sec:results-angle}. On the other hand, the condition concerns only the tail of the profile of the rho exchange, $K_0(m_\rho b)$, which is exponentially small: at $b=14.4/m_\rho$, where the problem becomes infeasible, it is $2\times10^{-7}$, the order of magnitude of the weight that the exotic states carry in the solutions.

\subsection{The rho must exchange itself}
\label{sec:results-angle}

\begin{figure}[htb]
\centering
\includegraphics[width=0.48\textwidth]{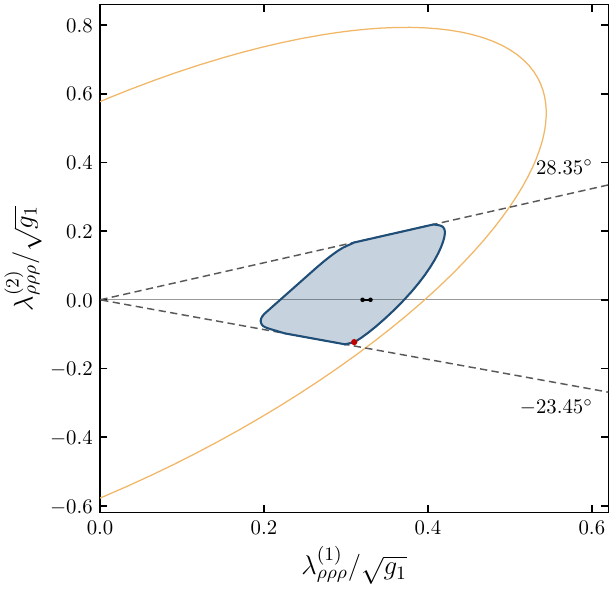}\hfill
\includegraphics[width=0.48\textwidth]{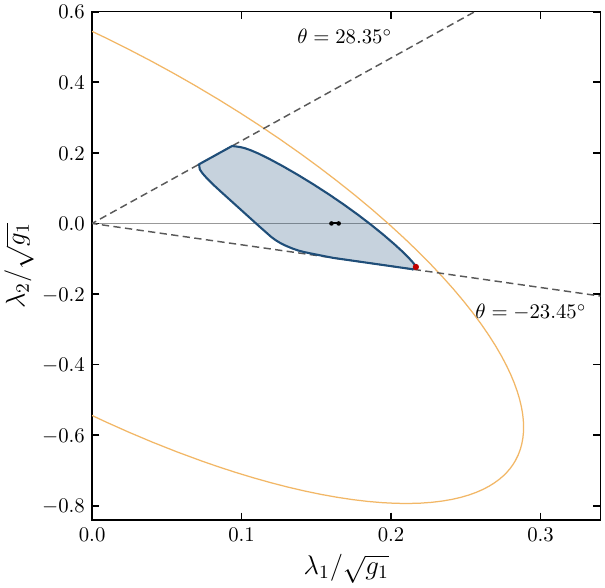}
\caption{Left: the allowed region for a single rho at $M^2=1.001$ of figure~\ref{fig:intro}, in the plane of the couplings of the Lagrangian~\eqref{eq:pi-rhoEFT}. Right: the same region in the plane of the couplings $(\lambda_1,\lambda_2)$ of~\eqref{eq:rhoContribution}, where $\lambda_1$ is the magnetic coupling~\eqref{eq:res-magnetic} and $\lambda_2=m_\rho^2\lambda^{(2)}_{\rho\rho\rho}$. Only one of the two copies of the region in figure~\ref{fig:intro} is shown. The dashed lines are the last allowed directions, $\theta\simeq-23.45^\circ$ and $28.35^\circ$; in both panels they are labeled by the angle $\theta$ of~\eqref{eq:res-theta}. The ellipse is the bound $\tfrac{51}{8}(\lambda^{(1)}_{\rho\rho\rho})^2-6\lambda^{(1)}_{\rho\rho\rho}\lambda^{(2)}_{\rho\rho\rho}+3(\lambda^{(2)}_{\rho\rho\rho})^2\leq g_1$, which follows from the positivity of $g_1$ alone and is saturated when the rho is the only state exchanged. The red dot is the solution with the largest $\lambda_1$ when the residue of the rho is unconstrained; its residue turns out to have rank one. The black segment is the softened Higgs model~\eqref{eq:primalLineSegment}, for all scalar masses $M_\varphi>m_\rho$. In both panels the two axes have different scales.}
\label{fig:res-angle}
\end{figure}

To describe a single rho, we fix the direction of its couplings in the plane of the Lagrangian,
\begin{equation}\label{eq:res-theta}
    \big(\lambda^{(1)}_{\rho\rho\rho},m_\rho^2\lambda^{(2)}_{\rho\rho\rho}\big)=|\lambda|\,(\cos\theta,\sin\theta)\,,\qquad |\lambda|^2=\big(\lambda^{(1)}_{\rho\rho\rho}\big)^2+m_\rho^4\big(\lambda^{(2)}_{\rho\rho\rho}\big)^2\,,
\end{equation}
so that the residue has rank one by construction. This is the parametrization of~\eqref{eq:rankOne}, except that from here on $\theta$ and $|\lambda|$ refer to the couplings of the Lagrangian. We then scan over the angle $\theta$, at $M^2\simeq1$, and for each direction we bound $|\lambda|^2/g_1$ from above and from below. The result is the region of figure~\ref{fig:res-angle}, drawn in the plane of the Lagrangian couplings on the left, and in the plane of $(\lambda_1,\lambda_2)$ on the right.

Three features of this region stand out. First, it does not contain the origin. Whatever the ratio of its two couplings, a rho cannot scatter consistently by exchanging other mesons only: it must exchange itself. The solutions that saturate the lower bound are not candidates for large $N$ QCD, since their pion coupling vanishes, and their largest component after the rho is a scalar that sits on the cutoff. The bound itself does not suffer from this, and it can only become stronger when the cutoff is raised.

Second, not every direction is allowed. A rho with $\lambda^{(2)}_{\rho\rho\rho}=0$ is consistent. This had to be so, because the softened Higgs model of section~\ref{sec:allowed} is an explicit example, and it appears in the figure as the short black segment. A rho without magnetic coupling, $\lambda^{(1)}_{\rho\rho\rho}=m_\rho^2\lambda^{(2)}_{\rho\rho\rho}$, is excluded. The allowed directions form a wedge, $-23.4^\circ\lesssim\theta\lesssim28.4^\circ$, that is $-0.61\lesssim\lambda_2/\lambda_1\lesssim2.3$, around the Yang--Mills direction $\lambda_2=0$. The scattering of the rho with itself thus restricts the ratio of its own couplings, a kind of constraint that was out of reach in pion scattering.

Third, the two edges of the wedge are different in kind. The upper edge depends on what we assume about the parity-odd states: if a light $3^{--}$ state is allowed below threshold, the edge moves outward and the bound rises appreciably. The lower side hardly notices.

\begin{figure}[htb]
\centering
\includegraphics[width=\textwidth]{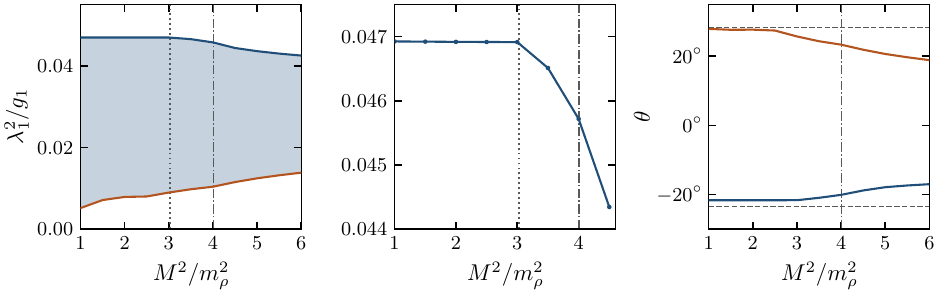}
\caption{Left: upper (blue) and lower (orange) bounds on $\lambda_1^2/g_1$, where $\lambda_1$ is the magnetic coupling~\eqref{eq:res-magnetic} of the rho, as functions of the parity-even cutoff $M^2$, with a free $2\times2$ residue for the rho pole and the assumptions of table~\ref{tab:res-assumptions}. The shaded band is allowed. Center: the upper bound near its plateau; the dots are the computed values of the cutoff. Right: the angle $\theta$, \eqref{eq:res-theta}, of the rho in the solutions that saturate the upper (blue) and the lower (orange) bound. At every cutoff the residue of the rho has rank one, and the dashed lines are the edges of the single-rho region at $M^2=1.001$ (figure~\ref{fig:res-angle}). The dotted line is the mass of the $f_2$ of the maximal solution, $m^2\simeq3.03$, and the dash-dotted line marks $M^2=4.01$, above which all gaps coincide with the cutoff.}
\label{fig:res-lambda1-bounds}
\end{figure}

The magnetic coupling is bounded from below also when the residue of the rho is left free. At $M^2=1.001$ we find $\lambda_1^2/g_1\geq0.0051$, and the bound rises steadily with the cutoff, reaching $0.0138$ at $M^2=6$ (left panel of figure~\ref{fig:res-lambda1-bounds}). The solution that saturates it has a single rho, close to the upper edge of the wedge. Its pion coupling vanishes and it leans on the cutoff, so that it tells us little about large $N$ QCD. The bound, on the other hand, is rigorous, and it shows that the magnetic coupling cannot vanish at any cutoff. The softened Higgs model lies between this bound and the upper one, as it must. 

In the Yang--Mills direction, $\theta=0$, the lower bound is also certified by an explicit functional with rational coefficients, whose positivity is proven in exact arithmetic and which gives $94\%$ of the numerical bound.

We stress that the bounds of this section are rigorous within the assumptions of table~\ref{tab:res-assumptions}. If these assumptions are relaxed, in particular the absence of parity-odd states below the two-rho threshold, $s=4m_\rho^2$, the conclusions can change: the allowed region in the plane $(\lambda_1,\lambda_2)$ could grow, and even come to contain the origin. In this work we keep to the assumptions of table~\ref{tab:res-assumptions}, which are safe for large $N$ QCD, and we leave more general investigations, beyond large $N$ QCD, to future work.

\subsection{The maximum of the magnetic coupling}
\label{sec:results-lambda1}

How large can the magnetic coupling be? We maximize $\lambda_1$, and we leave the residue of the rho free. The exchanges proportional to $\lambda^{(2)}_{\rho\rho\rho}$ and to $\lambda_\pi$ cannot be completed by states at infinity (section~\ref{sec:targets}), and states of finite mass have to line up along trajectories. The magnetic coupling alone does not force them to. When $\lambda^{(2)}_{\rho\rho\rho}$ and $\lambda_\pi$ vanish, the states at infinity are enough: in the softened Higgs model of section~\ref{sec:allowed} only the rho and a scalar are exchanged at finite mass, and there are no trajectories. One might expect the maximum of $\lambda_1$ to be equally simple.

\begin{figure}[htb]
\centering
\includegraphics[width=\textwidth]{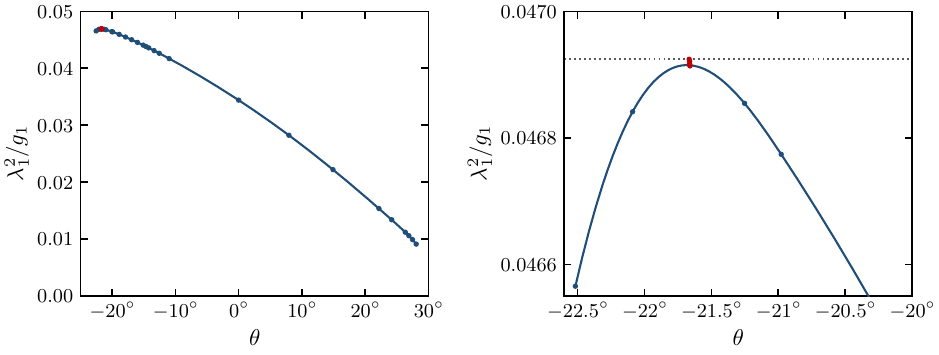}
\caption{The coupling $\lambda_1^2/g_1$ along the upper boundary of the single-rho region of figure~\ref{fig:res-angle}, at $M^2=1.001$, as a function of $\theta$ (left), and near its maximum (right). The curve is a cubic-spline interpolation of the scan angles, shown as dots; unlike in figure~\ref{fig:res-angle}, the solution with the largest $\lambda_1$ is not used. The red dots are the maxima of $\lambda_1^2/g_1$ with a free residue at five values of the cutoff along the plateau, from $M^2=1.001$ to $3.0$, and the dotted line is the one at $M^2=1.001$. The scan angles alone predict this maximum to $0.02\%$: at the resolution of the scan, about $0.4^\circ$, the maximum is smooth.}
\label{fig:res-lambda1-scan}
\end{figure}

It is not. The solution at the maximum switches on both $\lambda^{(2)}_{\rho\rho\rho}$ and $\lambda_\pi$, and a tower of higher spins comes with them. The upper bound is shown in figure~\ref{fig:res-lambda1-bounds}, together with the lower one. It is well above the softened Higgs model, with $\lambda_1^2/g_1\leq0.0467$ against $4/147\simeq0.027$, and it does not depend on the cutoff up to $M^2\simeq3$. (The figure is drawn with 389 null constraints, for which the plateau is at $0.0469$; the value quoted is the one with 542, see section~\ref{sec:results-selection}.) The solution that saturates it contains a single rho, although we have not asked for one: the residue has rank one at every cutoff, to the accuracy of the solver. The direction of the couplings is also constant along the plateau (figure~\ref{fig:res-lambda1-bounds}, right) at $\theta\simeq-21.7^\circ$, that is, $\lambda_2/\lambda_1\simeq-0.57$. This point lies on the upper boundary of the single-rho region of figure~\ref{fig:res-angle}, just inside its lower edge, where it is marked by the red dot. Along the boundary of the single-rho region, $\lambda_1$ is largest at this angle, and there it equals the bound with a free residue (figure~\ref{fig:res-lambda1-scan}).
We refer to this solution as the \emph{maximal solution}. The size $|\lambda|$ would not have served to select it, because it depends on the basis chosen for the couplings, and so does the angle at which it is largest.

The count of section~\ref{sec:rhoAlone} shows where the gain comes from. The bound is $1.72$ times the largest value of the softened Higgs model, and this factor is the product of two. The cost $c(r)$ of~\eqref{eq:rhoCost} falls from $51/2$ to $18.9$, because $r\simeq-0.57$ at the maximum, and the share of the rho in the normalization rises from $69\%$ to $89\%$. The states of finite mass that complete the exchange thus take much less of the normalization than the states at infinity of the softened model, and almost nothing is left far away: the states heavier than $50\,m_\rho^2$ carry about one percent of $g_1$.

The plateau ends where the cutoff meets the $f_2$ of the solution.\footnote{Here and in the following, $f_2$, $\rho_3$, $b_1$ and so on denote the leading state of the corresponding channel in the solution under discussion. The physical mesons are distinguished by their mass, as in $f_2(1270)$.} This kink is unlike the one of section~\ref{sec:results-lambda2}, because it is set by the solution and not by an input. Beyond it the bound decreases, and the rho rotates toward the interior of the wedge.

\subsection{The spectrum at the maximum}
\label{sec:results-spectrum}

\begin{figure}[htbp]
\centering
\includegraphics[width=\textwidth]{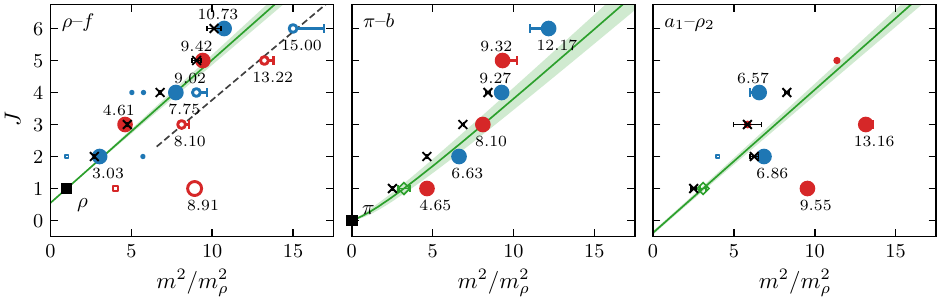}
\caption{Spectrum of the maximal solution at $M^2=1.001$: $\rho$--$f$ family (left), $\pi$--$b$ family (center) and $a_1$--$\rho_2$ family (right). Each dot is a state of spin $J$ and squared mass $m^2$, with states closer than $0.3$ in $m^2$ merged into one; blue and red distinguish even and odd spin. The area of a dot is proportional to the contribution of the state to $g_1$, relative to the strongest state of the same spin, and the labels give $m^2$ for the main states. The horizontal bars show how far a state moves when the cutoff is raised to $M^2=3$; they are not uncertainties. The heavy open rings are the second states of the $\rho$--$f$ family (for $J=1$, the strongest $1^{--}$ state above the rho), and the dashed line is the least-squares line through the second $\rho_3$, $\rho_5$ and $f_6$. Small open squares are states that sit on an input gap, and black squares are the rho and the pion. Crosses: experiment~\cite{ParticleDataGroup:2020ssz}. Green diamonds: the lattice $b_1$ and $a_1$. The green lines are Regge trajectories with asymptotic slope equal to the string value $\alpha'm_\rho^2=0.447(18)$~\cite{Perez:2020vbn}, passing through the rho (left), through the pion and the lattice $b_1$ (center), and through the lattice $a_1$ (right).}
\label{fig:res-lambda1-spectra}
\end{figure}

The masses of the leading states of the maximal solution are collected in table~\ref{tab:res-masses}. The $\rho$--$f$ and $\pi$--$b$ families are essentially the same along the whole plateau, and we show the spectrum at $M^2=1.001$, together with the range over which each state moves along the plateau, in figure~\ref{fig:res-lambda1-spectra}. The $\rho$--$f$ family of the maximal solution forms a single trajectory from the rho up to spin six. The states are not evenly spaced, but the average slope up to spin four, $\Delta J/\Delta m^2\simeq0.45$, agrees with the value set by the string tension of large $N$ QCD, $\alpha'm_\rho^2=0.447(18)$~\cite{Perez:2020vbn}, about which our assumptions know nothing. Including the states of spin five and six makes it slightly steeper. The $\rho_3$ lies close to the physical one, while the $f_2$ is heavier than the physical one, $3.03$ against $2.71$; neither mass has been measured at large $N$.

The $\pi$--$b$ family forms a second trajectory, steeper than the first, but the whole family is displaced toward heavier masses, and its $b_1$ is considerably heavier than on the lattice. The $a_1$--$\rho_2$ family is less orderly. Its states of odd spin are heavier than those of even spin, so that they do not form a single trajectory, and this family still changes with the cutoff. The exotic sectors are practically empty, and at the cutoff of the figure there is no scalar.

The couplings of the maximal solution are outputs as well. It has $\lambda_2/\lambda_1\simeq-0.57$, close to the edge of the wedge. At the rho pole the residue of its quadrupole form factor is small, $G_Q/G_M\simeq-0.07$ against $-1/2$ for the Yang--Mills coupling~\eqref{eq:rhoFormFactors}. Its pion coupling is $\lambda_\pi^2/g_1\simeq0.054$, and it is constant along the plateau.

\paragraph{Daughter trajectories.} The leading trajectory is not alone. At every cutoff of the plateau the $\rho$--$f$ family has a second state at each spin from three to six: a second $\rho_3$ at $m^2\simeq8.1$--$8.6$, a second $f_4$ at $9.0$--$9.7$, a second $\rho_5$ at $13.2$--$13.8$ and a second $f_6$ at $15.0$--$16.9$, with between $5$ and $40$ percent of the strength of the leading states, and there is an excited rho at $m^2\simeq8.9$. The second $\rho_3$, $\rho_5$ and $f_6$ lie on a line almost parallel to the leading trajectory (dashed in figure~\ref{fig:res-lambda1-spectra}), with slope $0.36$--$0.43$ against $0.49$ for the leading states up to spin six, between one and a half and almost three units of spin below it. The second $f_4$ is closer, about one unit below, and the excited rho is almost four units below. There is no second $f_2$, and the $\pi$--$b$ family has no second states of comparable strength.

This is the pattern of daughter trajectories, which a dual amplitude must have~\cite{Eckner:2024pqt}, and it is new: the extremal solutions of pion scattering showed a single trajectory, at least up to $J\sim8$ ~\cite{Albert:2023seb}. The pattern is not yet that of a string spectrum. The spacing is not an integer number of units of spin, and the strengths vary along the plateau more than the masses do: the second $\rho_5$ drops to $5\%$ of the leading one at $M^2=2.0$, and the second $f_6$ rises to $40\%$ at $M^2=3$. What the data say about daughter trajectories is recalled in appendix~\ref{app:mesons}. Nor is the alignment stable under the truncation: with more null constraints the second states remain, but their masses move by up to $32\%$, and a different three of them are aligned (section~\ref{sec:results-selection}).

\begin{table}[htb]
\centering
\renewcommand{\arraystretch}{1.15}
\begin{tabular}{l|c|c|c|c|c}
state & $M^2=1.001$ & $M^2=2.0$ & nature (PDG) & large $N$ (lattice) & second state \\
\hline\hline
$\rho$ & input & input & 1 & 1 & 8.91--8.98 \\
$f_2$ & 3.03 & 3.03 & 2.707(3) & --- & \\
$\rho_3$ & 4.61 & 4.63 & 4.75(1) & --- & 8.10--8.58 \\
$f_4$ & 7.75 & 7.87 & 6.78(7) & --- & 9.02--9.66 \\
$\rho_5$ & 9.42 & 9.49 & 9.03(27) & --- & 13.22--13.78 \\
$f_6$ & 10.73 & 10.68 & 10.11(41) & --- & 15.00--16.89 \\
\hline
$b_1$ & 4.65 & 4.65 & 2.52(1) & 3.56,\ 3.26 & \\
$\pi_2$ & 6.63 & 6.51 & 4.64(2) & --- & \\
$b_3$ & 8.10 & 8.15 & 6.87(8) & --- & \\
$\pi_4$ & 9.27 & 9.33 & 8.42(11) & --- & \\
$b_5$ & 9.32 & 10.09 & & & \\
$\pi_6$ & 12.17 & 11.16 & & & \\
\end{tabular}
\caption{Squared masses of the leading states of the maximal solution, in units of $m_\rho^2$, at two values of the cutoff on the plateau, compared with experiment~\cite{ParticleDataGroup:2020ssz} and with the large $N$ lattice results of table~\ref{tab:res-assumptions}. States closer than $0.3$ in $m^2$ are merged. The last column gives the range of the second state of each spin over the plateau, from $M^2=1.001$ to $3$, where one exists with at least $4\%$ of the strength of the leading state at every cutoff; for the rho it is the strongest $1^{--}$ state above it.}
\label{tab:res-masses}
\end{table}

Maximizing $\lambda_1$ thus delivers, without further input, what none of the other problems does: a single rho, a plateau that ends at a state of the solution itself, two Regge trajectories, the leading one with the slope of the large $N$ string, and the first daughters of the leading one. The second trajectory, that of the $b_1$, lies above the lattice values and is still moving as null constraints are added (section~\ref{sec:results-selection}); the $a_1$--$\rho_2$ family is not yet orderly.

\subsection{How much of it is an output?}
\label{sec:results-selection}

An extremal solution can be a candidate for large $N$ QCD only if its spectrum is produced by the bootstrap, and not by the assumptions of table~\ref{tab:res-assumptions}. A state that sits on a gap, or that moves when the gap is moved, is an input in disguise. The kink of section~\ref{sec:results-lambda2} will show how misleading such an input can be. We therefore raise the gaps, one at a time, and we watch what happens to the bound and to the leading states. The runs are described in appendix~\ref{app:stability}. Most of them are at a neighboring angle of the scan, slightly further inside the wedge, where the solution has the same structure as the maximal solution. Only the dependence on the parity-even cutoff has been computed at the maximal solution itself.

\paragraph{The parity-even cutoff.} The maximal solution is almost blind to it. As the cutoff is raised, the bound and the direction of the couplings do not move, and the masses of the leading states shift by a couple of percent at most. This continues until the cutoff reaches the $f_2$ of the solution itself, and only then does the bound begin to fall. The plateau of $\lambda^{(2)}_{\rho\rho\rho}$ (section~\ref{sec:results-lambda2}) also ends at an $f_2$, but there the $f_2$ is put in its place by a gap. Here none of the leading states sits on one.

Closer to the edge of the wedge the situation is different. There the solutions lean on the cutoff: a spin-two state sits on it with an appreciable weight, and the leading states rearrange themselves as it moves. One might have expected these solutions to disappear when the cutoff is raised, and the edge of the wedge to move to the maximal solution. This does not happen. The solutions survive, by keeping part of their spin-two strength on the cutoff.

\paragraph{The parity-odd gaps.} These, instead, are true inputs. When they are raised together, the bound drops immediately, by about half a percent, the $f_2$ becomes a few percent lighter, and the leading $\rho_3$ ends up on the new gap. Other angles on the lower side of the wedge behave in the same way, so the effect is not special to the maximal solution. Raising one sector at a time shows where it comes from. The effects of the different sectors add up, and most of the drop is due to the $1^{--}$ channel, that is, to where we allow the first excited rho to be. If this gap alone is raised further, the bound soon becomes almost insensitive to it, well before it reaches the mass of the excited rho found on the lattice. There is no exact plateau, however, and the masses of the leading states keep drifting by several percent.

\begin{table}[htb]
\centering
\small
\setlength{\tabcolsep}{4pt}
\renewcommand{\arraystretch}{1.15}
\begin{tabular}{l|c|c|l}
input raised & $\theta$ & $\Delta B$ & leading states \\
\hline\hline
$M^2$ to $2.0$ & $-21.7^\circ$ & $-0.014\%$ & $f_4$ $+1.5\%$, $\rho_3$ $+0.6\%$; $f_2$, $b_1$ fixed \\
$M^2$ to $2.5$ & $-21.7^\circ$ & $-0.019\%$ & $f_4$ $+1.9\%$, $\rho_3$ $+0.9\%$; $f_2$, $b_1$ fixed \\
$M^2$ to $2.0$ & $-21.3^\circ$ & $-0.010\%$ & within $0.5\%$ \\
$M^2$ to $2.8$ & $-21.3^\circ$ & $-0.017\%$ & within $0.7\%$ \\
$M^2$ to $2.0$ & $-22.1^\circ$ & $-0.10\%$ & $\rho_3$ $-3.5\%$; $12\%$ of $2^{++}$ on the cutoff \\
$M^2$ to $2.0$ & $-22.5^\circ$ & $-0.16\%$ & $f_2$ $+6\%$, $f_4$ $-12\%$; $34\%$ of $2^{++}$ on the cutoff \\
$M^2$ to $2.8$ & $-22.1^\circ$ & $-0.12\%$ & $55\%$ of the continuum on the cutoff \\
$M^2$ to $2.8$ & $-22.5^\circ$ & $-3.3\%$ & $f_2$ on the cutoff \\
\hline
parity-odd gaps to $4.25$ & $-21.3^\circ$ & $-0.47\%$ & $f_2$ $-5\%$; $\rho_3$ split, $38\%$ on the gap \\
parity-odd gaps to $4.5$ & $-21.3^\circ$ & $-0.58\%$ & $f_2$ $-4.5\%$; $\rho_3$ on the gap \\
parity-odd gaps to $4.5$ & $-22.5^\circ$ & $-2.5\%$ & $\rho_3$ on the gap \\
parity-odd gaps to $4.5$ & $-22.1^\circ$ & $-0.66\%$ & $\rho_3$ on the gap \\
parity-odd gaps to $4.5$ & $-20.0^\circ$ & $-0.75\%$ & $\rho_3$ on the gap \\
$1^{--}$ gap to $4.5$ & $-21.3^\circ$ & $-0.39\%$ & $f_2$ $-5.1\%$ \\
$J^{--}$, even $J$, to $4.5$ & $-21.3^\circ$ & $-0.14\%$ & $f_4$ $-3.8\%$ \\
$J^{--}$, odd $J\geq3$, to $4.5$ & $-21.3^\circ$ & $-0.06\%$ & $\rho_3$ on the gap \\
$1^{--}$ gap to $5$--$9$ & $-21.3^\circ$ & $-0.42$ to $-0.57\%$ & $f_2$ $-4\%$; $\rho_3$, $f_4$ up to $+6\%$ \\
\end{tabular}
\caption{Dependence of the extremal solutions near the maximal solution on the spectral assumptions. Each row raises one input, at the angle $\theta$ shown, with respect to $M^2=1.001$ and parity-odd gaps at $4.01$. $\Delta B$ is the relative change of the upper bound on $\lambda_1^2/g_1$ at that angle, or equivalently on $|\lambda|^2/g_1$; for the maximal solution, $\theta\simeq-21.7^\circ$, it is the change of the maximum of $\lambda_1^2/g_1$ with an unconstrained residue. The last column gives the changes of the leading states; ``on the gap'' means that the leading state of its channel sits on the raised gap.}
\label{tab:res-stability}
\end{table}

\paragraph{The pion coupling.} So far the solution has been selected by a single criterion, the maximization of the magnetic coupling $\lambda_1$, which has also fixed the angle $\theta$. It is natural to ask whether the same solution extremizes other quantities as well, such as the pion coupling $\lambda_\pi$. It does not. In appendix~\ref{sec:results-slice} we map the allowed region in the plane of $|\lambda|^2$ and $\lambda_\pi^2$ at the angle of the maximal solution. At the maximum of $|\lambda|$ the pion coupling is only weakly determined, and its own maximum lies elsewhere on the boundary. Along the boundary, a tiny loss in the self-coupling buys a sizable increase of the pion coupling (a loss of $0.6\%$ in $|\lambda|^2$ raises $\lambda_\pi^2$ by $17\%$), and the spectrum changes on the way. The heavy excited rho disappears, leaving a $1^{--}$ state on its gap as the strongest one, the $f_2$ becomes lighter and the $b_1$ moves toward the lattice. Further on, the $\rho_3$ moves to much heavier masses, and the $\rho$--$f$ trajectory through the rho is lost. No solution on the boundary has both a light $b_1$ and the trajectory. Solutions with nearly the same self-coupling can thus have quite different pion couplings and spectra, and away from the maximum the leading trajectory, the feature that most resembles large $N$ QCD, is lost. The maximization of the magnetic coupling therefore remains our preferred criterion.

\begin{figure}[htb]
\centering
\includegraphics[width=\textwidth]{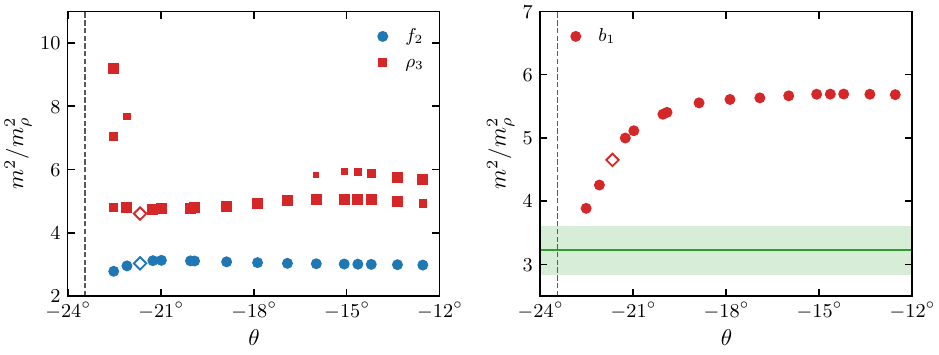}
\caption{Squared masses of the $f_2$ and of the $\rho_3$ (left) and of the $b_1$ (right) in the extremal solutions of the single-rho scan along the lower side of the wedge, at $M^2=1.001$. The main states are shown, with a size that grows with their strength. The open diamonds are the maximal solution, and the dashed line is the edge of the wedge. The green band is the mass of the $b_1$ on the lattice at large $N$~\cite{Perez:2020vbn}.}
\label{fig:res-masses-lower}
\end{figure}

The direction of the couplings matters as well. Between the last angle of the scan before the edge of the wedge, $\theta\simeq-22.5^\circ$, and the neighboring angle on the interior side of the maximum, $\theta\simeq-21.3^\circ$, the $b_1$ moves from $3.9$ to $5.0$, through $4.65$ at the maximum (figure~\ref{fig:res-masses-lower} and appendix~\ref{app:stability}). Further inside it settles at about $5.7$. The cutoff does not move the $b_1$, but the angle does.

\paragraph{A vector meson below threshold.} Our assumptions exclude parity-odd states below the two-rho threshold. For spin zero this is immaterial (section~\ref{sec:signsBelowThreshold}). For spin one we have tested it at the neighboring angle, $\theta\simeq-21.3^\circ$, and at $M^2=1.001$, by admitting one isolated $1^{--}$ state below threshold, with free couplings and with its sign in $g_1$ reversed, as for the rho. With the state at $m^2=2.5$, $3.0$, $3.5$ and $3.9$ the bound increases by $0.12\%$, $0.08\%$, $0.04\%$ and $0.01\%$, and the state carries between $7\times10^{-4}$ and $4\times10^{-5}$ of $g_1$. The leading states move by at most three percent. In the opposite direction, raising the gap of the $1^{--}$ channel from $4.01$ to $9$ lowers the bound by $0.6\%$. The solution does not want a second vector meson below threshold, and it is hardly affected when one is allowed.

\paragraph{The number of null constraints.} The maximal solution has so far been described with 389 null constraints. At $M^2=1.001$ we have repeated the maximization of $\lambda_1$ with 542 (table~\ref{tab:res-nc}). The bound decreases by half a percent, from $0.04692$ to $0.04668$. The residue of the rho again has rank one, its angle moves from $-21.67^\circ$ to $-21.46^\circ$, and $\lambda_\pi^2/g_1$ from $0.0545$ to $0.0538$. The exotic sectors remain almost empty. The leading states of the $\rho$--$f$ family move by one to three percent, and their slope through spin four is $0.44$ instead of $0.45$. In the $\pi$--$b$ family the $b_1$ comes down from $4.65$ to $4.44$, in the direction of the lattice values but by less than a fifth of the distance; the other states up to spin four move by less than five percent, and those of spin five and six by more. The second states are another matter. They are found at the same spins, with between $6$ and $30$ percent of the strength of the leading ones, but their masses change by $6$ to $32$ percent, more than they do along the plateau. Their alignment changes as well: with 389 constraints the second $\rho_3$, $\rho_5$ and $f_6$ lie on a line, while with 542 it is the second $\rho_3$, $f_4$ and $\rho_5$ that do, and the second $f_6$ is far above. The leading trajectories are thus determined to a few percent. The daughters are present in both cases, but their masses are not yet determined well enough to say which of them form a trajectory.

\begin{table}[htb]
\centering
\renewcommand{\arraystretch}{1.15}
\begin{tabular}{l|cc|cc}
 & \multicolumn{2}{c|}{leading state} & \multicolumn{2}{c}{second state} \\
state & 389 & 542 & 389 & 542 \\
\hline\hline
$\rho$ & input & input & 8.91 & 9.43 \\
$f_2$ & 3.03 & 3.00 & & \\
$\rho_3$ & 4.61 & 4.49 & 8.10 & 8.68 \\
$f_4$ & 7.75 & 7.86 & 9.02 & 10.90 \\
$\rho_5$ & 9.42 & 9.57 & 13.22 & 12.46 \\
$f_6$ & 10.73 & 11.05 & 15.00 & 19.77 \\
\hline
$b_1$ & 4.65 & 4.44 & & \\
$\pi_2$ & 6.63 & 6.54 & & \\
$b_3$ & 8.10 & 8.43 & & \\
$\pi_4$ & 9.27 & 9.52 & & \\
$b_5$ & 9.32 & 10.18 & & \\
$\pi_6$ & 12.17 & 10.17 & & \\
\end{tabular}
\caption{Squared masses of the leading and second states of the maximal solution at $M^2=1.001$, in units of $m_\rho^2$, with 389 and with 542 null constraints. The states are defined as in table~\ref{tab:res-masses}, at this cutoff alone.}
\label{tab:res-nc}
\end{table}

Is the maximal solution an output, then? With respect to the parity-even cutoff, the bound and the direction of the couplings certainly are. The masses still drift a little, and at the level of a couple of percent the test is inconclusive. The parity-odd gaps matter more. They move the masses by several percent, and the spectrum should not be trusted beyond this accuracy. To this one must add the error due to the truncation of the null constraints: a few percent for the leading states, and much more for the second ones. If we insisted on strict independence from all the gaps, none of the solutions that we have examined would qualify. This does not mean that large $N$ QCD is far away. We may speculate that a more realistic solution lies close by, slightly inside the allowed region, near the maximal solution.

\subsection{Other extremal solutions}
\label{sec:results-others}

The maximum of the magnetic coupling is one extremal problem among many. We now describe the others that we have studied: a single rho in the other directions of the wedge, and the largest values of the non-minimal coupling and of the pion coupling. None of them shares the properties of the maximal solution, and it is instructive to see why. The solution at the minimum of $\lambda_1$, which leans on the cutoff (section~\ref{sec:results-angle}), belongs with them.

\subsubsection{Across the wedge}
\label{sec:results-wedge}

\begin{figure}[htbp]
\centering
\includegraphics[width=\textwidth]{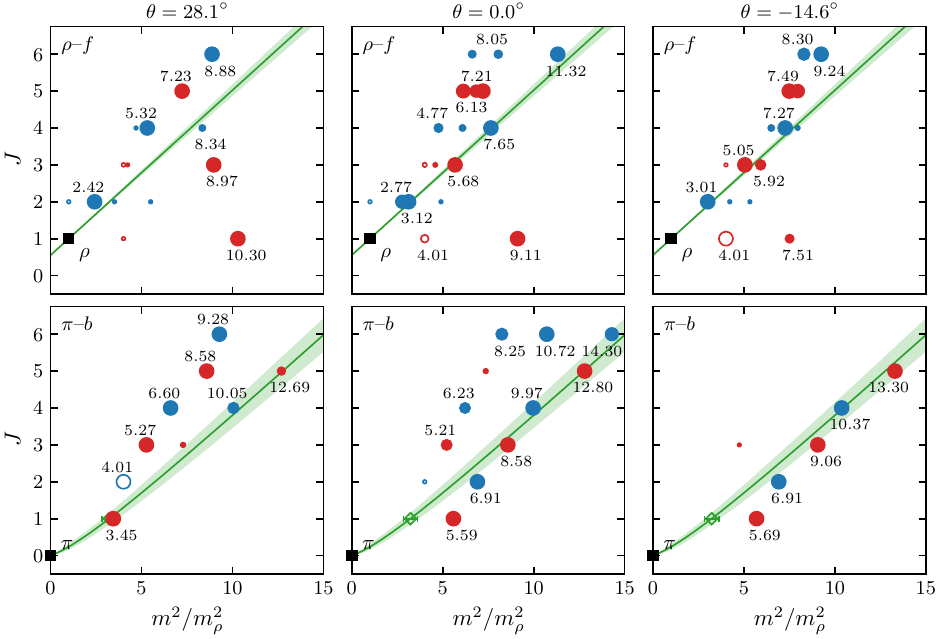}
\caption{Spectra of the extremal solutions of the single-rho scan at $M^2=1.001$, at three angles: close to the upper edge of the wedge, $\theta\simeq28.1^\circ$ (left), in the Yang--Mills direction, $\theta=0$ (center), and on the lower side, $\theta\simeq-14.6^\circ$ (right). Top: $\rho$--$f$ family. Bottom: $\pi$--$b$ family. Each solution has the largest $|\lambda|^2/g_1$ at its angle. The maximal solution, at $\theta\simeq-21.7^\circ$, is shown in figure~\ref{fig:res-lambda1-spectra}, with the same conventions, except that here open circles are states on an input gap.}
\label{fig:res-angle-spectra}
\end{figure}

The spectra confirm that the two sides of the wedge have little in common (figure~\ref{fig:res-angle-spectra}). Near the upper edge the solutions are held in place by the gaps, as they are along the bound on $\lambda^{(2)}_{\rho\rho\rho}$ (section~\ref{sec:results-lambda2}): the $f_2$ sits where it sits there, and other states sit on the gaps of both parities. On the lower side the states on the gaps carry a negligible weight. The spectrum becomes sparse and orderly, and both the $\rho$--$f$ and the $\pi$--$b$ families line up along clear trajectories. If large $N$ QCD is anywhere in this region, this is where we should look for it.

\begin{figure}[htb]
\centering
\includegraphics[width=0.55\textwidth]{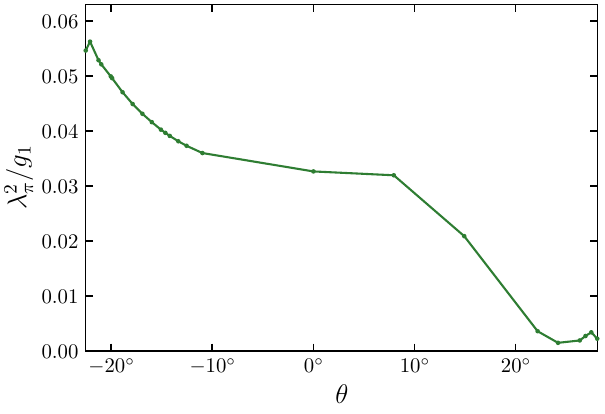}
\caption{The coupling $\lambda_\pi^2/g_1$ in the solutions that maximize $|\lambda|^2/g_1$ at each angle $\theta$, for $M^2\simeq1$. Where we have checked, the maximum of $|\lambda|^2$ is also reached, up to tiny corrections, with all smaller values of $\lambda_\pi^2$, down to zero.
}
\label{fig:res-angle-lambdapi}
\end{figure}

The pion coupling of the extremal solutions varies strongly across the wedge (figure~\ref{fig:res-angle-lambdapi}). It is largest near the lower edge, and it is very small near the upper one, where the rho almost decouples from the pion. The curve should be read with some care, because maximizing $|\lambda|$ does not fix $\lambda_\pi$. Where we have checked, the maximum is reached, up to tiny corrections, for a whole interval of values of $\lambda_\pi^2$ that starts from zero (appendices~\ref{sec:results-slice} and~\ref{app:extra-slices}). What the figure shows is one allowed value, and a lower estimate of the largest one.

\subsubsection{The bound on $\lambda^{(2)}_{\rho\rho\rho}$ and the origin of its kink}
\label{sec:results-lambda2}

\begin{figure}[htb]
\centering
\includegraphics[width=\textwidth]{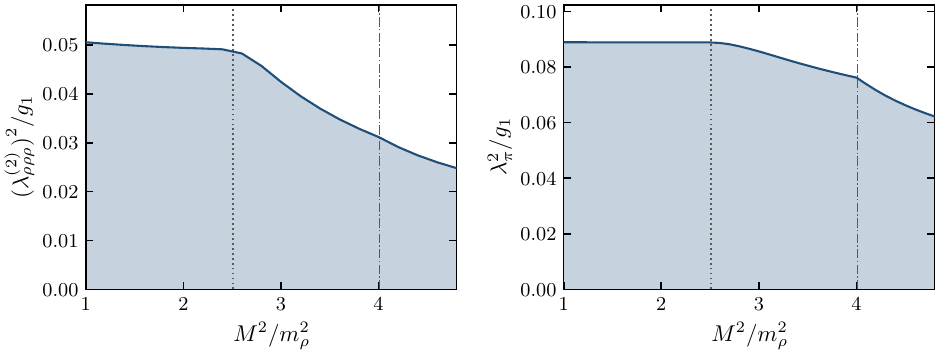}
\caption{Upper bounds on $(\lambda^{(2)}_{\rho\rho\rho})^2/g_1$ (left) and $\lambda_\pi^2/g_1$ (right) as functions of the parity-even cutoff $M^2$, with a free $2\times2$ residue for the rho pole and the assumptions of table~\ref{tab:res-assumptions}. The shaded regions are allowed. The vertical lines mark the midpoint between the rho and the parity-odd gap (dotted), and the value $M^2=4.01$, above which all gaps coincide with the cutoff (dash-dotted).}
\label{fig:res-bounds}
\end{figure}

We consider first the non-minimal coupling, $\lambda^{(2)}_{\rho\rho\rho}$, and ask how large it can be as the cutoff is raised. The rho pole is left unconstrained, and its residue is an arbitrary $2\times2$ positive semidefinite matrix. The answer is shown in the left panel of figure~\ref{fig:res-bounds}. The bound is almost flat up to $M^2\simeq2.4$, where it bends sharply and begins to fall.

The kink lies just below the mass of the physical $f_2(1270)$, and it is tempting to conclude that the bootstrap has found it. The spectra of the extremal solutions say otherwise.

Below the kink the extremal solution does contain a $\rho$--$f$ trajectory (appendix~\ref{app:spectra}), but this trajectory is steeper than the string tension of large $N$ QCD would have it~\cite{Perez:2020vbn}. The reason is that we have allowed no $3^{--}$ state below the two-rho threshold. The steepest trajectory compatible with this assumption goes through the rho and through a spin-three state that sits exactly on the gap, with its spin-two member halfway between them, and this is what we find. When the cutoff reaches the spin-two state, the configuration is no longer available. The $f_2$ is dragged along by the cutoff, the spin-three strength moves to heavier masses, and the trajectory is deformed and eventually destroyed.

\begin{figure}[htb]
\centering
\includegraphics[width=0.77\textwidth]{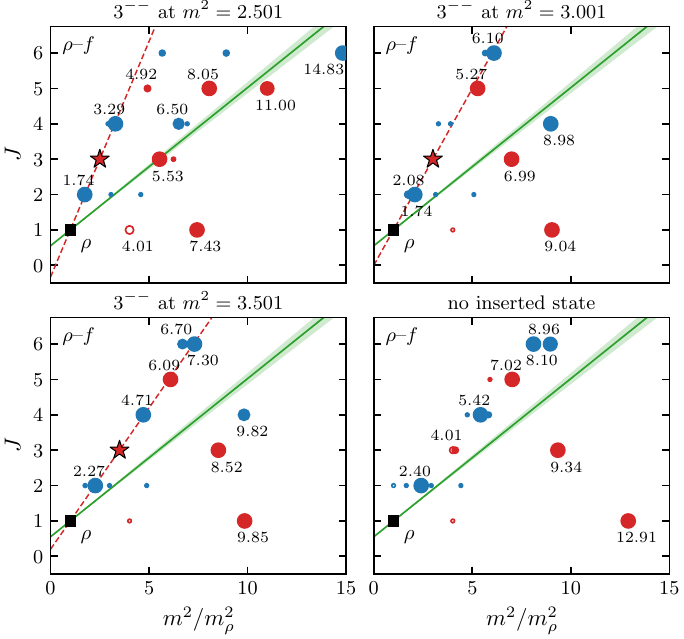}
\caption{The $\rho$--$f$ family of the extremal solutions of table~\ref{tab:res-J3}, with the inserted $3^{--}$ state (red star) at $m^2\simeq2.5$, $3.0$ and $3.5$. The red dashed line passes through the rho and the inserted state. The last panel has no additional state, and its spin-three member sits on the gap $m^2\simeq4$. Conventions are as in figure~\ref{fig:res-lambda2-spectra}.}
\label{fig:res-J3}
\end{figure}

This explanation can be tested. We keep the cutoff at $M^2\simeq1$, and we allow one isolated $3^{--}$ state below threshold, at a mass of our choice. The results are collected in table~\ref{tab:res-J3}, and the spectra in figure~\ref{fig:res-J3}. The $f_2$ follows the inserted state every time, and settles close to the midpoint between it and the rho. The lighter this state, the steeper the trajectory and the higher the bound.

\begin{table}[htb]
\centering
\renewcommand{\arraystretch}{1.2}
\begin{tabular}{c|c|c|c|c}
$m_3^2$ & max $(\lambda^{(2)}_{\rho\rho\rho})^2/g_1$ & leading $f_2$: $m^2$ (share) & $(1+m_3^2)/2$ & $2/(m_3^2-1)$ \\
\hline
2.501 & 0.06670 & 1.75 (78\%) & 1.75 & 1.33 \\
3.001 & 0.06175 & 2.08 (73\%) & 2.00 & 1.00 \\
3.501 & 0.05590 & 2.27 (86\%) & 2.25 & 0.80 \\
4.01 (gap) & 0.05056 & 2.40 (89\%) & 2.505 & 0.66 \\
\end{tabular}
\caption{Bound on $(\lambda^{(2)}_{\rho\rho\rho})^2/g_1$ at $M^2\simeq1$ with an additional isolated $3^{--}$ state at $m_3^2$, below the parity-odd gap. The fourth column is the midpoint between the rho and the spin-three state, and the last one the slope $\Delta J/\Delta m^2$ of the line through them. The last row corresponds to the computation without the additional state, in which the spin-three member of the trajectory sits on the gap.}
\label{tab:res-J3}
\end{table}

The plateau and the kink are thus a record of what we have assumed about the parity-odd states of spin three. A different assumption gives a different bound, with a kink elsewhere. The proximity of ours to the physical $f_2$ is an accident of the choice of the gap, and the kink cannot be used to identify large $N$ QCD. 

\subsubsection{The bound on $\lambda_\pi$}
\label{sec:results-lambdapi}

The bound on the pion coupling, in the right panel of figure~\ref{fig:res-bounds}, tells a similar story. It is flat until the cutoff reaches the $f_2$ of the extremal solution, which sits almost at the same place as before, and then it falls. A second change of slope appears at the two-rho threshold, where all the gaps start to move together. The immediate cause of the kink is thus the same as for $\lambda^{(2)}_{\rho\rho\rho}$. It is natural to blame the parity-odd gap once more, since in these solutions too a weak $3^{--}$ state sits on it, and the $f_2$ is close to the midpoint between this state and the rho. We have not, however, repeated the test of table~\ref{tab:res-J3} for this bound.

The spectra differ in one important respect (appendix~\ref{app:spectra}). Along the bound on $\lambda^{(2)}_{\rho\rho\rho}$ the $\pi$--$b$ family is essentially empty. Along the bound on $\lambda_\pi$ a $b_1$ appears, with a mass close to the one measured on the lattice at large $N$. There is still no $a_1$.

The two bounds also share a defect. At every cutoff, the residue of the rho pole has rank two. As explained in section~\ref{sec:implementation}, this means two degenerate vector mesons at $m^2=m_\rho^2$, with different ratios of the self-couplings. Large $N$ QCD has a single rho, and these solutions do not describe it. Restricting to a single rho costs little, however: the largest values that a single rho can reach lie a few percent below the bound for $\lambda^{(2)}_{\rho\rho\rho}$, and about one percent below it for $\lambda_\pi$.

\subsection{Experimental values of the angle}
\label{sec:exp-angle}

For masses of exchanged mesons, we have compared both with large $N$ lattice studies and with physical $N=3$ experimental data. Ideally, we would like to have an estimate for the physical angle in the space of rho self-couplings to compare with. We know of no large $N$ determination of this constant. 
Phenomenological models based on the rho as a gauge field of hidden local symmetry \cite{Bando:1984ej} include $\lambda_{\rho\rho\rho}^{(1)}$ and relate it to other couplings,\footnote{See \cite{Bando:1985rf,Bando:1987br,Harada:2003jx,Yamawaki:2016qux} for additional literature on the rho as a gauge field of hidden local symmetry.} but this literature does not mention the second coupling $\lambda_{\rho\rho\rho}^{(2)}$. 

The most promising route to an experimental value of their ratio is from vector meson dominance. Consider the process $e^+e^-\to \pi^+\pi^-2\pi^0$. The electron-positron annihilation creates an off-shell photon, which in a vector dominance scenario gets converted into an electrically neutral vector meson, primarily a rho meson. One contributing channel in this process then involves a three-point rho vertex, creating a pair of $\rho^\pm$ states, each of which decays to two pions
\begin{equation}
\label{eq:eetop4piViaV}
e^+e^-\to \gamma^* \to V^* \to \rho^+\rho^-\to \pi^+\pi^0\, \pi^-\pi^0\,,
\end{equation}
where starred states may be significantly off-shell, and $V$ denotes a generic vector meson, which does not necessarily need to be $\rho$. 
In \cite{Rojas:2024tmn} this process was considered in detail. The vertex $V\rho\rho$ is described there by three functions of $q^2$, which for a generic $V$ can be related to the three couplings $c_V^{(i)}$ of appendix~\ref{app:gallery}. At $q^2=0$ they give the charge, the magnetic dipole moment and the electric quadrupole moment, that is, $G_C(0)$, $G_M(0)$ and $G_Q(0)$ in the notation of section~\ref{sec:rhoSelfExchange}.\footnote{In terms of the functions $\alpha$, $\beta$ and $\gamma$ of~\cite{Rojas:2024tmn}, with $\alpha(0)=1$, $G_M(0)=\beta(0)$ and $G_Q(0)=1-\beta(0)+2\gamma(0)$.} The Yang--Mills values, $G_M(0)/G_C(0)=2$ and $G_Q(0)/G_C(0)=-1$, are quoted as a ``reference for vector mesons.'' If the sum over $V$ is truncated to the rho, and its vertex is continued to $q^2=0$, the non-minimal coupling shifts both of them as in~\eqref{eq:gyromagnetic}. If the contribution with $V=\rho$ could be isolated, a deviation from these reference values would therefore measure our ratio $m^2_\rho\lambda_{\rho\rho\rho}^{(2)}/\lambda_{\rho\rho\rho}^{(1)}$.\footnote{The magnetic and quadrupole moments of the rho have been computed on the lattice at $N=3$: $g=2.21(8)$ close to the physical pion mass~\cite{Owen:2015gva}, $G_M(0)=2.17(10)$ at $m_\pi\simeq700$~MeV~\cite{Shultz:2015pfa}, and a quadrupole moment of $-0.73(10)$ in units of $e/m_\rho^2$ close to the physical pion mass~\cite{Owen:2015gva}. As explained in section~\ref{sec:rhoSelfExchange}, they do not determine the angle: the departure of $g$ from two measures the contribution of the excited vector mesons.}

In order to convert this to an actual prediction for the ratio, one needs to isolate the contribution of the process \eqref{eq:eetop4piViaV} to the total experimental cross-section for $e^+e^-\to \pi^+\pi^-2\pi^0$. From \cite{GarciaGudino:2013alv,BaBar:2017zmc}\footnote{See in particular the contribution from channel B in \cite{GarciaGudino:2013alv}, and the red curve in figure~20 of \cite{BaBar:2017zmc}. The latter does not show the theoretical contribution from the subprocess \eqref{eq:eetop4piViaV}, but rather the experimental contribution from a kinematic region where the CM masses of the pion pairs are close to the rho mass.} the process \eqref{eq:eetop4piViaV} does contribute a significant fraction to the total cross-section of $e^+e^-\to \pi^+\pi^-2\pi^0$ for CM energies $ \approx 2m_\rho\approx 1.55$ GeV. An issue with this approach is that in this region, $V^*$ is closer to the subleading rho meson $\rho'=\rho(1450)$ than to the rho itself (with mass 775 MeV). For this reason we do not attempt to extract the angle from these data. A cleaner comparison would come from the lattice at large $N$: the residues of the magnetic and quadrupole form factors of the rho at the rho pole determine its two self-couplings (section~\ref{sec:rhoSelfExchange}).

\section{Discussion}
\label{sec:discussion}

The original bootstrap sought to account for the rho resonance in pion scattering through the exchange of the rho itself in the crossed channel. At large $N$ this mechanism is suppressed, but self-consistency takes a particularly simple form in the scattering of rhos. Under our spectral assumptions the rho must exchange itself, and for a single rho even the ratio of its two self-couplings is confined to a wedge around the Yang--Mills value (section~\ref{sec:results-angle}). These are rigorous bounds. In the Yang--Mills direction we have an exact functional that gives $94\%$ of the numerical lower bound, but an analytic understanding of the origin of the bound is still lacking. For the exotic mesons, by contrast, we do have an analytic argument: it shows why they cannot be left out, and why they nevertheless contribute so little to the normalization (section~\ref{sec:results-exotics} and appendix~\ref{app:exotics-theorem}).

What else must be exchanged depends very much on how the rho couples. In pion scattering the exchange of a scalar satisfies the Regge bound all by itself. In rho scattering no exchange does, but with the Yang--Mills coupling alone we can send all the other mesons to infinity. The softened Higgs model gives an explicit solution of this kind. As soon as we turn on the non-minimal coupling, or the coupling to the pion, we need states of finite mass and higher spin, whose exchanges must in turn be completed. We had every reason, then, to expect that by maximizing either of these two couplings we would find Regge trajectories.

What we did not anticipate was that by far the most interesting solution would emerge on maximizing the magnetic coupling, the one coupling for which we could have done without trajectories. One might have thought that the more mesons we have to exchange, the less of $g_1$ will be left for the rho. In fact the whole tower of mesons at finite mass takes less than the states at infinity did, leaving the rho $89\%$ of $g_1$ against $69\%$ in the softened Higgs model. Moreover, at the ratio of self-couplings selected by the maximization, the rho itself contributes less to $g_1$ for a given magnetic coupling (sections~\ref{sec:rhoAlone} and~\ref{sec:results-lambda1}).

This solution owes very little to our assumptions. In our previous work on pion scattering~\cite{Albert:2023seb} we had to put in the $f_2$, with its mass, to find a single Regge trajectory. Here we put in nothing above the rho. As we raise the parity-even cutoff the bound stays almost perfectly flat until the cutoff reaches the $f_2$ of the solution itself, whose mass is thus an output. Even the fact that we have a single rho is an output, since we left the rank of the residue free. We can follow the leading trajectory up to spin six, and its slope through spin four agrees with the value inferred from the large $N$ string tension. We also find a second trajectory, in the $\pi$--$b$ family, and the first daughters of the leading trajectory (section~\ref{sec:results-spectrum}).

An extremal problem with nothing tuned to QCD thus lands close to it. Could maximizing the magnetic coupling of the rho, in units of $g_1$, be the principle that selects large $N$ QCD, with our truncated four-rho system a first approximation to it? The question is a sharp one, because it can be tested: if the answer is yes, the remaining discrepancies must shrink as the truncations are lifted. At present we do well on the leading trajectory and rather less well on the second. The $b_1$ lies above its lattice value, and in the related family of the $a_1$ we do not yet see an orderly trajectory. Both families carry very little of $g_1$, and it may simply take many more null constraints to resolve them. Going from 389 to 542 already brings the $b_1$ down by $4.5\%$ in mass squared, in the direction of the lattice, while the squared masses on the leading trajectory move by one to three percent. We should also learn a good deal more about the daughters, whose squared masses still move by as much as $32\%$ (section~\ref{sec:results-selection}).

Whether the four-rho system, solved exactly, would by itself put all the families in place, we do not know. There is in any case a good reason to bring the pion in as an external state. In nature we know the $a_1$ and the $b_1$ largely through their decays to $\rho\pi$ and $\omega\pi$, respectively~\cite{ParticleDataGroup:2020ssz}. In the mixed system of pions and rhos these very couplings enter the bootstrap. It will be particularly interesting to see whether, on maximizing the same magnetic coupling in the larger system, we can bring the $b_1$ down to its lattice value without spoiling the leading trajectory. Work on this problem is in progress.

The lattice can test all this quite independently. We know of no determination at large $N$ of the masses of the $f_2$ and the $\rho_3$, the first two states above the rho on the leading trajectory. Our $f_2$ lies twelve percent above the physical one in mass squared, and we would very much like to know how much of the difference is an effect of finite $N$. A rather striking prediction concerns the form factors of the rho. By~\eqref{eq:rhoFormFactors}, the value $\lambda_2/\lambda_1\simeq-0.57$ of the maximal solution implies that the residue of the quadrupole form factor at the rho pole is only about $-0.07$ in units of the residue of the magnetic form factor, against $-1/2$ for the Yang--Mills coupling. The distinction between residues and moments matters here, since the latter receive contributions from all the heavier vector mesons (sections~\ref{sec:rhoSelfExchange} and~\ref{sec:exp-angle}). It would be interesting to extend the bootstrap of the pion form factor~\cite{Albert:2026ff} to the form factors of the rho.

Much the same observation about residues relates our results to the scattering of light by light, which enters the anomalous magnetic moment of the muon~\cite{Aliberti:2025beg}. At large $N$ the four-point function of electromagnetic currents has a rho pole in each of its four virtualities. Taking the residue at all four poles gives the four-rho amplitude, up to the charge factors and one rho decay constant for each current. The couplings of a $C$-even meson to two rhos thus determine the ratios of the residues of its transition form factors to two virtual photons at the double rho pole. This is of particular interest for the tensor mesons, whose contribution depends on form factors that real photons do not probe~\cite{Cappiello:2025fyf}. We leave this application to future work.

There is of course no reason to stop with the rho. Any meson exchanged between two others can in turn be taken as an external state. We have taken just one such step, from the pion to the rho, and what we find is already much richer than what pion scattering could show: a particle that must exchange itself, trajectories in several families with their daughters, and an extremal solution that needs no input from the spectrum. The dream of cornering large $N$ QCD by consistency alone no longer seems far-fetched.

\section*{Acknowledgements}

We thank Nima Arkani-Hamed,
Francesco Bertucci, Hans Bijnens, Simon Caron-Huot,
Gabriel Cuomo, Brian McPeak, Alex Pomarol, Sara Ricossa
and Francesco Riva for discussions. 
We acknowledge the use of Claude (Anthropic) and ChatGPT (OpenAI) as assistive tools for writing code, polishing the manuscript and discussing ideas. The project began in 2022, and all of its preparatory work predates our use of these tools. In the later stages, AI agents ran the large-scale production of bounds and managed the jobs on the clusters, using code written by the authors. The code that extracts the spectra of the extremal solutions, on the other hand, was written entirely by AI and checked extensively. AI agents also audited and cross-checked the whole project, and proposed a few derivations, which the authors then verified and worked through in detail.

JA acknowledges partial
support from Simons Foundation grant 917464 (Simons Collaboration on Confinement and QCD Strings). JH received funding from the European Research Council (ERC) under the European Union's Horizon 2020 research and innovation programme (grant agreement No.~949077). The work
of LR is supported in part by NSF grant PHY-2513893 and
by the Simons Foundation grant 681267 (Simons Investigator
Award). AV is supported by the Italian Ministry of University and Research (MUR) through the Italian Science Fund (FIS~3), Advanced Grant QBOOT (project FIS-2024-05507, CUP I53C25002240001), and through the PRIN~2022 project 20223ANFHR. The computations presented here were conducted on the INFN Pisa HPC cluster Theocluster Zefiro and on the SeaWulf high-performance computing cluster at Stony Brook University, made possible by National Science Foundation grants (awards 1531492 and 2215987) and matching funds from the Empire State Development's Division of Science, Technology and Innovation (NYSTAR) program (contract C210148).

\appendix

\section{Kinematics}
\label{app:kinematics}

\subsection{Center of mass frame}
\label{app:COM}

We use the metric $(-,+,+,+)$, take all particles to be incoming and define the Mandelstam invariants as in~\eqref{eq:mandelstam}. In the center-of-mass frame we use the same reference momenta as~\cite{Bertucci:2024qzt},
\begin{align}
    p_1^\mu&=(\omega,0,0,k)\,, & p_2^\mu&=(\omega,0,0,-k)\,,\nonumber\\
    p_3^\mu&=-(\omega,k\sin\theta,0,k\cos\theta)\,, & p_4^\mu&=-(\omega,-k\sin\theta,0,-k\cos\theta)\,,
\end{align}
with $\omega^2=k^2+m_\rho^2$. Scattering takes place in the $xz$-plane, and the physical outgoing particles carry momenta $-p_3$ and $-p_4$. The energy, the momentum and the scattering angle are related to the Mandelstam invariants by
\begin{equation}
    \omega=\frac{\sqrt s}{2}\,,\qquad k=\frac{\sqrt{s-4m_\rho^2}}{2}\,,\qquad \cos\theta=1+\frac{2t}{s-4m_\rho^2}\,.
\end{equation}
For the polarization vectors $\epsilon_i^{\lambda}$, $\lambda\in\{+1,0,-1\}$, we take
\begin{align}
    (\epsilon_1^\pm)^\mu &= \frac{1}{\sqrt2}(0,1,\mp i,0)\,, & (\epsilon_1^0)^\mu &= \frac{1}{m_\rho}(k,0,0,\omega)\,,\nonumber\\
    (\epsilon_2^\pm)^\mu &= \frac{1}{\sqrt2}(0,-1,\mp i,0)\,, & (\epsilon_2^0)^\mu &= \frac{1}{m_\rho}(k,0,0,-\omega)\,,\nonumber\\
    (\epsilon_3^\pm)^\mu &= -\frac{1}{\sqrt2}(0,\cos\theta,\mp i,-\sin\theta)\,, & (\epsilon_3^0)^\mu &= -\frac{1}{m_\rho}(k,\omega\sin\theta,0,\omega\cos\theta)\,,\nonumber\\
    (\epsilon_4^\pm)^\mu &= -\frac{1}{\sqrt2}(0,-\cos\theta,\mp i,\sin\theta)\,, & (\epsilon_4^0)^\mu &= -\frac{1}{m_\rho}(k,-\omega\sin\theta,0,-\omega\cos\theta)\,.
\end{align}
They satisfy $p_i\cdot\epsilon_i^\lambda=0$ and $\epsilon_i^\lambda\cdot(\epsilon_i^{\lambda'})^*=\delta^{\lambda\lambda'}$. Moreover, the reflection $y\mapsto-y$, which leaves all momenta invariant, maps $\epsilon_i^{\lambda}$ into $\epsilon_i^{-\lambda}$; this is the property used in the counting of section~\ref{sec:spin}.

In the partial wave expansion we use the Wigner-$d$ functions\footnote{This expression, taken from~\cite{Caron-Huot:2022ugt}, agrees with the \texttt{Mathematica} implementation $d^\ell_{\lambda_{12},\lambda_{43}}(\theta)=\texttt{WignerD[}\{\ell,\lambda_{43},\lambda_{12}\},\theta\texttt{]}$.}
\begin{align}
    d_{\lambda_{12},\lambda_{43}}^\ell(\arccos x) &=\frac{1}{\Gamma(\lambda_{43}-\lambda_{12}+1)} \sqrt{\frac{\Gamma(\ell+\lambda_{43}+1)\,\Gamma(\ell-\lambda_{12}+1)}{\Gamma(\ell-\lambda_{43}+1)\,\Gamma(\ell+\lambda_{12}+1)}}
    \left(\frac{1+x}{2}\right)^{\frac{\lambda_{43}+\lambda_{12}}{2}}
    \nonumber\\
    &\quad \times
    \left(\frac{1-x}{2}\right)^{\frac{\lambda_{43}-\lambda_{12}}{2}}
    {}_2F_1\left(\lambda_{43}-\ell,\,\ell+\lambda_{43}+1;\,\lambda_{43}-\lambda_{12}+1;\,\frac{1-x}{2}\right),
    \label{eq:wignerD}
\end{align}
where $\lambda_{12}\equiv\lambda_1-\lambda_2$ and $\lambda_{43}\equiv\lambda_4-\lambda_3$. This expression holds for $\lambda_{43}\geq\lambda_{12}$ and $\lambda_{43}+\lambda_{12}\geq0$. All other cases follow from the identities $d^\ell_{h,h'}(\theta)=(-1)^{h'-h}d^\ell_{h',h}(\theta)=d^\ell_{-h',-h}(\theta)$.

When $\sum_i\lambda_i$ is odd, the exponents in~\eqref{eq:wignerD} are half-integers and $d^\ell_{\lambda_{12},\lambda_{43}}$ contains square roots of $1+x$ and $1-x$, with $x=\cos\theta$. These reflect simple kinematic branch cuts of the corresponding helicity amplitudes. In all our explicit computations, we find that precisely the same square-root terms show up in the corresponding physical amplitudes which have odd $\sum_i\lambda_i$, and it is possible to cancel such kinematic square roots in a systematic way.

\subsection{Tensor structures for the scattering amplitude}
\label{app:structures}

Using the shorthand notation $(ab)\equiv a_\mu b^\mu$, our basis of tensor structures for the disk amplitude reads\footnote{The structure $E_{5,t}$ differs from the definition of~\cite{Bertucci:2024qzt}.}
\begingroup
\allowdisplaybreaks
\begin{subequations}\label{eq:locMod}
\begin{align}
E_{1,s}&=(\epsilon_1\epsilon_2)(\epsilon_3\epsilon_4)\,,\\
E_{1,t}&=(\epsilon_1\epsilon_3)(\epsilon_2\epsilon_4)\,,\\
E_{2,u}&=(\epsilon_1\epsilon_4)(\epsilon_2\epsilon_3)\,,\\[6pt]
E_{3,s}&=(\epsilon_1\epsilon_2)(\epsilon_3p_4)(\epsilon_4p_3)+(\epsilon_3\epsilon_4)(\epsilon_1p_2)(\epsilon_2p_1)\,,\\
E_{3,t}&=(\epsilon_1\epsilon_3)(\epsilon_2p_4)(\epsilon_4p_2)+(\epsilon_2\epsilon_4)(\epsilon_1p_3)(\epsilon_3p_1)\,,\\
E_{4,u}&=(\epsilon_1\epsilon_4)(\epsilon_2p_3)(\epsilon_3p_2)+(\epsilon_2\epsilon_3)(\epsilon_1p_4)(\epsilon_4p_1)\,,\\[6pt]
E_{5,s}&=(\epsilon_1\epsilon_2)(\epsilon_3p_1)(\epsilon_4p_2)+(\epsilon_3\epsilon_4)(\epsilon_1p_3)(\epsilon_2p_4)\,,\\
E_{6,s}&=(\epsilon_1\epsilon_2)(\epsilon_3p_2)(\epsilon_4p_1)+(\epsilon_3\epsilon_4)(\epsilon_1p_4)(\epsilon_2p_3)\,,\\
E_{5,t}&=(\epsilon_1\epsilon_3)(\epsilon_2p_1)(\epsilon_4p_3)+(\epsilon_2\epsilon_4)(\epsilon_1p_2)(\epsilon_3p_4)\,,\\
E_{6,t}&=(\epsilon_1\epsilon_3)(\epsilon_2p_3)(\epsilon_4p_1)+(\epsilon_2\epsilon_4)(\epsilon_1p_4)(\epsilon_3p_2)\,,\\
E_{7,s}&=(\epsilon_1\epsilon_4)(\epsilon_2p_1)(\epsilon_3p_4)+(\epsilon_2\epsilon_3)(\epsilon_1p_2)(\epsilon_4p_3)\,,\\
E_{7,t}&=(\epsilon_1\epsilon_4)(\epsilon_2p_4)(\epsilon_3p_1)+(\epsilon_2\epsilon_3)(\epsilon_1p_3)(\epsilon_4p_2)\,,\\[6pt]
E_{8,s}&=(\epsilon_1p_3)(\epsilon_2p_4)(\epsilon_3p_2)(\epsilon_4p_1)+(\epsilon_1p_4)(\epsilon_2p_3)(\epsilon_3p_1)(\epsilon_4p_2)\,,\\
E_{8,t}&=(\epsilon_1p_2)(\epsilon_2p_3)(\epsilon_3p_4)(\epsilon_4p_1)+(\epsilon_1p_4)(\epsilon_2p_1)(\epsilon_3p_2)(\epsilon_4p_3)\,,\\
E_{9,u}&=(\epsilon_1p_2)(\epsilon_2p_4)(\epsilon_3p_1)(\epsilon_4p_3)+(\epsilon_1p_3)(\epsilon_2p_1)(\epsilon_3p_4)(\epsilon_4p_2)\,,\\[6pt]
E_{10,s}&=(\epsilon_1p_2)(\epsilon_2p_1)(\epsilon_3p_4)(\epsilon_4p_3)\,,\\
E_{10,t}&=(\epsilon_1p_3)(\epsilon_2p_4)(\epsilon_3p_1)(\epsilon_4p_2)\,.
\end{align}
\end{subequations}
\endgroup
All of them are parity even, homogeneous of degree one in each polarization vector and invariant under the double exchanges~\eqref{eq:doubleExch}. In $D>4$ dimensions, there are 43 independent parity-even contractions, of which 19 combinations are invariant under the double exchanges. In $D=4$, where at most four vectors can be linearly independent, two further relations reduce this number to the seventeen structures above~\cite{Bertucci:2024qzt}. Their independence can also be checked directly: evaluated on the 81 helicity configurations of appendix~\ref{app:COM}, they give an $81\times17$ matrix of rank seventeen.

Further structures with the same properties can be written down, but they are linear combinations of those in~\eqref{eq:locMod}. One of them will be useful below, namely
\begin{equation}\label{eq:E10u}
    E_{10,u}\equiv(\epsilon_1p_4)(\epsilon_2p_3)(\epsilon_3p_2)(\epsilon_4p_1)
    =E_{8,s}+E_{8,t}+E_{9,u}-E_{10,s}-E_{10,t}\,.
\end{equation}
Unlike the four-dimensional relations mentioned above, this identity holds in any number of dimensions, since it follows from momentum conservation and transversality alone.\footnote{In~\cite{Bertucci:2024qzt}, $E_{10,s}$ was eliminated in favor of $E_{10,u}$. Our choice keeps the basis closed under the reflection $2\leftrightarrow3$.}

\begin{table}[htb]
\centering
\renewcommand{\arraystretch}{1.15}
\begin{tabular}{c|ccc}
 & $2\leftrightarrow3$ & $3\leftrightarrow4$ & $2\leftrightarrow4$\\
 & $(s\leftrightarrow t)$ & $(t\leftrightarrow u)$ & $(s\leftrightarrow u)$\\\hline
$E_{1,s}$ & $E_{1,t}$ & $E_{1,s}$ & $E_{2,u}$\\
$E_{1,t}$ & $E_{1,s}$ & $E_{2,u}$ & $E_{1,t}$\\
$E_{2,u}$ & $E_{2,u}$ & $E_{1,t}$ & $E_{1,s}$\\\hline
$E_{3,s}$ & $E_{3,t}$ & $E_{3,s}$ & $E_{4,u}$\\
$E_{3,t}$ & $E_{3,s}$ & $E_{4,u}$ & $E_{3,t}$\\
$E_{4,u}$ & $E_{4,u}$ & $E_{3,t}$ & $E_{3,s}$\\\hline
$E_{5,s}$ & $E_{5,t}$ & $E_{6,s}$ & $E_{7,t}$\\
$E_{5,t}$ & $E_{5,s}$ & $E_{7,s}$ & $E_{6,t}$\\
$E_{6,s}$ & $E_{6,t}$ & $E_{5,s}$ & $E_{7,s}$\\
$E_{6,t}$ & $E_{6,s}$ & $E_{7,t}$ & $E_{5,t}$\\
$E_{7,s}$ & $E_{7,t}$ & $E_{5,t}$ & $E_{6,s}$\\
$E_{7,t}$ & $E_{7,s}$ & $E_{6,t}$ & $E_{5,s}$\\\hline
$E_{8,s}$ & $E_{8,t}$ & $E_{8,s}$ & $E_{9,u}$\\
$E_{8,t}$ & $E_{8,s}$ & $E_{9,u}$ & $E_{8,t}$\\
$E_{9,u}$ & $E_{9,u}$ & $E_{8,t}$ & $E_{8,s}$\\\hline
$E_{10,s}$ & $E_{10,t}$ & $E_{10,s}$ & $E_{10,u}$\\
$E_{10,t}$ & $E_{10,s}$ & $E_{10,u}$ & $E_{10,t}$\\
$E_{10,u}$ & $E_{10,u}$ & $E_{10,t}$ & $E_{10,s}$
\end{tabular}
\caption{Action of the transpositions of external particles on the tensor structures~\eqref{eq:locMod} and on the dependent structure $E_{10,u}$ of~\eqref{eq:E10u}. Each transposition exchanges both the momenta and the polarization vectors of the two particles; the induced transformation of the Mandelstam invariants is indicated in parentheses.}
\label{tab:crossingE}
\end{table}

Under a permutation of the external particles, the structures are mapped into one another, as summarized in table~\ref{tab:crossingE}. The transpositions $2\leftrightarrow3$ and $3\leftrightarrow4$ generate the group $\mathrm S_3$ of permutations of the labels $\{2,3,4\}$, which permutes $s$, $t$ and $u$; the labels of the structures follow the same pattern. The structures thus fall into four triplets, $\{E_{1,s},E_{1,t},E_{2,u}\}$, $\{E_{3,s},E_{3,t},E_{4,u}\}$, $\{E_{8,s},E_{8,t},E_{9,u}\}$ and $\{E_{10,s},E_{10,t},E_{10,u}\}$, and one sextet, $\{E_{5,s},E_{5,t},E_{6,s},E_{6,t},E_{7,s},E_{7,t}\}$. Only the reflection $2\leftrightarrow3$ is a symmetry of the disk amplitude, and it maps the basis~\eqref{eq:locMod} into itself. The other permutations relate $\mathcal M(1^{\lambda_1},2^{\lambda_2},3^{\lambda_3},4^{\lambda_4})$ to the disk amplitudes with different orderings that enter~\eqref{eq:T4rho}. For instance, $\mathcal M(1^{\lambda_1},2^{\lambda_2},4^{\lambda_4},3^{\lambda_3})$ is obtained from~\eqref{eq:Mexpansion} by exchanging $t\leftrightarrow u$ in the arguments of the reduced amplitudes and replacing each structure according to the column $3\leftrightarrow4$ of the table, with $E_{10,u}$ eliminated through~\eqref{eq:E10u}.

\section{Large $N$ mesons}
\label{app:mesons}

This appendix collects the meson data with which we compare our results, and recalls which of the states observed in nature are expected at large $N$.

\paragraph{What to expect at large $N$.} At large $N$ the mesons are stable quark-antiquark states, with masses of order one and interactions of order $1/N$~\cite{tHooft:1973alw,Witten:1979kh}. With degenerate light quarks they fill nonets of flavor, and the annihilation of quarks is suppressed, so that the isoscalar and the isovector members of a nonet are degenerate. Glueballs also have masses of order one, but their exchange between mesons is suppressed by a further power of $1/N$, and they do not appear in our amplitude.

Not every state observed in nature is of this kind. The best known examples are the scalar mesons below $1$~GeV. The $f_0(500)$, or $\sigma$, and the $f_0(980)$ are widely regarded as tetraquarks or as states of two mesons~\cite{Jaffe:1976ig}. When the number of colors is increased in unitarized chiral perturbation theory, the poles of the light vector mesons behave as quark-antiquark states, while those of these scalars do not; for the $a_0(980)$ the same analysis is inconclusive~\cite{Pelaez:2003dy}. Whether narrow tetraquarks exist at all at large $N$ is itself debated~\cite{Weinberg:2013cfa}. On the lattice at large $N$, on the other hand, an isovector scalar is found at $m^2\simeq1.43\,m_\rho^2$~\cite{Bonanno:2025hzr}, not far from the $a_0(980)$. The status of the lightest scalar is thus open. Our assumptions do not prejudge it: at $M^2=1.001$ a scalar of this mass is allowed, and the bound on the magnetic coupling differs by $0.02\%$ from the one at the higher cutoffs, up to $M^2\simeq3$, at which it is excluded. The maximal solution does not need a scalar (section~\ref{sec:results-spectrum}).

\paragraph{Data.} Table~\ref{tab:meson-data} lists the non-strange mesons shown in figure~\ref{fig:ChewFrautschi}, arranged in the families of~\eqref{eq:trajectories}, with the isovector and the isoscalar member of each nonet side by side. In the $\rho$--$f$ family the two are degenerate within a few percent in $m^2$, as large $N$ requires, and the family is established up to spin six. In the other families several states are not yet confirmed, and the data stop at spin four. The lattice results at large $N$ exist only for spin zero and one. They place the $a_1$ and the $b_1$ between a quarter and forty percent above their physical values in $m^2$, and the first excitations of the pion and of the rho above the two-rho threshold. We know of no determination at large $N$ of a state of spin two or higher.

\begin{table}[htb]
\centering
\small
\renewcommand{\arraystretch}{1.12}
\begin{tabular}{l|c|lc|lc|c}
family & $J^{PC}$ & $I=1$ & $m^2$ & $I=0$ & $m^2$ & large $N$ (lattice) \\
\hline\hline
$\rho$--$f$ & $1^{--}$ & $\rho(770)$ & 1 & $\omega(782)$ & 1.02 & 1 \\
 & $2^{++}$ & $a_2(1320)$ & 2.89 & $f_2(1270)$ & 2.71 & \\
 & $3^{--}$ & $\rho_3(1690)$ & 4.75 & $\omega_3(1670)$ & 4.62 & \\
 & $4^{++}$ & $a_4(1970)$ & 6.44 & $f_4(2050)$ & 6.78 & \\
 & $5^{--}$ & $\rho_5(2350)$ & 9.03 & $\omega_5(2250)$ & 8.42 & \\
 & $6^{++}$ & $a_6(2450)^*$ & 9.99 & $f_6(2510)$ & 10.11 & \\
\hline
$a_1$--$\rho_2$ & $1^{++}$ & $a_1(1260)$ & 2.52 & $f_1(1285)$ & 2.73 & 3.46(5),\ 3.19 \\
 & $2^{--}$ & $\rho_2(1940)^*$ & 6.26 & $\omega_2(1975)^*$ & 6.49 & \\
 & $3^{++}$ & $a_3(1875)^*$ & 5.84 & $f_3(2050)^*$ & 6.98 & \\
 & $4^{--}$ & $\rho_4(2230)^*$ & 8.27 & & & \\
\hline
$\pi$--$b$ & $0^{-+}$ & $\pi$ & 0.03 & & & 0 \\
 & $1^{+-}$ & $b_1(1235)$ & 2.52 & $h_1(1170)$ & 2.26 & 3.56(6),\ 3.26 \\
 & $2^{-+}$ & $\pi_2(1670)$ & 4.64 & $\eta_2(1870)$ & 5.65 & \\
 & $3^{+-}$ & $b_3(2030)^*$ & 6.87 & $h_3(2025)^*$ & 6.82 & \\
 & $4^{-+}$ & $\pi_4(2250)^*$ & 8.42 & $\eta_4(2330)^*$ & 9.02 & \\
\hline
exotic & $1^{-+}$ & $\pi_1(1600)$ & 4.50 & & & \\
\hline
scalars and & $0^{++}$ & $a_0(980)$ & 1.60 & $f_0(980)$ & 1.63 & ---,\ 1.43 \\
excitations & $0^{-+}$ & $\pi(1300)$ & 2.81 & & & 4.86(16),\ 4.12 \\
 & $1^{--}$ & $\rho(1450)$ & 3.57 & $\omega(1420)$ & 3.31 & 5.77(17),\ 5.81 \\
 & $2^{++}$ & $a_2(1700)$ & 4.84 & & & \\
\end{tabular}
\caption{Squared masses of the non-strange mesons of figure~\ref{fig:ChewFrautschi}, in units of $m_\rho^2$, with $m_\rho=775.26$~MeV. The experimental masses are those of~\cite{ParticleDataGroup:2020ssz}; a star marks the states that are listed there among the further states, outside the summary tables. The last column gives the large $N$ lattice results of~\cite{Bali:2013kia} (first number) and the TEK results of~\cite{Bonanno:2025hzr} (second number), each in units of its own $m_\rho$ in the chiral limit. The second of these also finds second excitations of the pion and of the rho, at $10.9$ and $12.9$.}
\label{tab:meson-data}
\end{table}

\paragraph{Daughters.} The light mesons have recently been analyzed from the point of view of the effective theory of rotating open strings~\cite{Cuomo:2024EFTmesons}. Two observations of that work bear on our results. First, in order to select the states that are mesons at large $N$, the authors require that a state have partners of similar mass in the other isospin channels. Ten states pass this test, and for $J\geq3$ only those of the leading trajectory. There is therefore very little in the data with which the second states of our solution could be compared. Second, the daughters that are observed lie about one unit of the inverse Regge slope above the leading trajectory, that is about $1.8\,m_\rho^2$, whereas a string with no other light mode on its worldsheet would have its first excitations two units above it; the worldsheet axion is discussed there as a possible origin of the lighter states. In our maximal solution the second states typically lie three to four units of $m_\rho^2$ above the leading ones (table~\ref{tab:res-nc}), which is closer to two units of the inverse slope than to one. Their masses are not yet stable under the truncation (section~\ref{sec:results-selection}), and we do not draw conclusions from this. The same work finds the hybrid candidates with $J^{PC}=1^{-+}$ puzzling in the string picture, for lack of isospin partners. Our statement that exotic states are required (appendix~\ref{app:exotics-theorem}) concerns high spin, and says nothing about such light states.

\section{Gallery of exchanges}
\label{app:gallery}

In this appendix, we introduce general mesons of spin 0 and 1, coupled to the external rho meson in the most general way. Using these couplings, we determine the corresponding amplitudes, and verify that the poles in these amplitudes are reproduced correctly in the sum rules by a choice of partial-wave density $vv^\intercal$. 

All exchanges correspond to mesons in the adjoint representation of $U(N_f)$, which couple to the rho through either the $f_{abc}$ or the $d_{abc}$ tensor. 

\subsection{Parity-even scalar}

We consider a scalar $\varphi$ with $J^{PC}=0^{++}$ of mass $M_\varphi$ and the following couplings:
\begin{equation}
    \mathcal L\, \ni \,-\,c_\varphi^{(1)}d^{abc}\rho_{\mu a}\rho_b^\mu \varphi_c \, -\, c_\varphi^{(2)}d^{abc}F_{\mu\nu a}F_b^{\mu\nu} \varphi_c   
\end{equation}
where $F_{\mu\nu a}=\partial_\mu\rho_{\nu a}-\partial_\nu\rho_{\mu a}$. 
The corresponding amplitudes are
\begin{align}
    \bar M^{(1)}(s,t)&=\frac{2(c_\varphi^{(1)}+(s-2m_\rho^2)c_\varphi^{(2)})^2}{M_\varphi^2-s} & 
    M^{(2)}(s,t) &= 0
    \nonumber\\
    \bar M^{(3)}(s,t) &= \frac{4c_\varphi^{(2)}(c_\varphi^{(1)}+(s-2m_\rho^2)c_\varphi^{(2)})}{M_\varphi^2-s}
    \qquad
    &M^{(4)}(s,t) &= 0
    \,,\nonumber\\
    \bar M^{(5)}(s,t) &= 0
    \,,\qquad
    &\bar M^{(6)}(s,t) &=0
    \,,\nonumber\\
    \bar M^{(7)}(s,t) &= 0
    \,,\qquad
    &\bar M^{(8)}(s,t) &= 0
    \,,\nonumber\\
    M^{(9)}(s,t) &=0
    \,,\qquad
    &\bar M^{(10)}(s,t) &= \frac{8(c_\varphi^{(2)})^2}{M^2_\varphi-s}
    \,.
\end{align}
Using these amplitudes, we can check that the corresponding measure needed to reproduce the contribution from the parity-even scalar $\varphi$ in our sum rules is $v_\varphi^\intercal V^{0++}(M_\varphi^2)v_\varphi$, with
\begin{equation}
    v_\varphi^\intercal =\pm \left(\sqrt2(c_\varphi^{(1)}+(M_\varphi^2-2m_\rho^2)c_\varphi^{(2)}),\,\frac{M_\varphi^2-2m_\rho^2}{\sqrt2m_\rho^2}c_\varphi^{(1)}+\sqrt8m_\rho^2c_\varphi^{(2)}\right)
    \label{eq:PEscalarRP}
\end{equation}

\subsection{Parity-odd scalar}

We consider a scalar $\alpha$ with $J^{PC}=0^{-+}$ of mass $M_\alpha$ and the following coupling:
\begin{equation}
    \mathcal L\, \ni \,-\,c_\alpha d^{abc}F_{\mu\nu a}\widetilde F^{\mu\nu}_b\alpha_c  \, =
\,    -\,
\frac{c_\alpha}2 d^{abc}\varepsilon^{\mu\nu\rho\sigma }F_{\mu\nu a} F_{\rho\sigma b} \alpha_c 
\end{equation}
The corresponding amplitudes are
\begin{align}
    \bar M^{(1)}(s,t)&=\frac{2c_\alpha^2t(s-u)}{M_\alpha^2-t}
    & 
    M^{(2)}(s,t) &= \frac{2c_\alpha^2s(u-t)}{M_\alpha^2-s}+ \frac{2c_\alpha^2t(u-s)}{M_\alpha^2-t}
    \nonumber\\
    \bar M^{(3)}(s,t) &= \frac{4c_\alpha^2t}{M_\alpha^2-t}
    \qquad
    &M^{(4)}(s,t) &= \frac{4c_\alpha^2s}{M_\alpha^2-s}+\frac{4c_\alpha^2t}{M_\alpha^2-t}
    \,,\nonumber\\
    \bar M^{(5)}(s,t) &= \frac{2c_\alpha^2(u-s-t)}{M_\alpha^2-t}
    \,,\qquad
    &\bar M^{(6)}(s,t) &=\frac{4c_\alpha^2t}{M_\alpha^2-t}
    \,,\nonumber\\
    \bar M^{(7)}(s,t) &= \frac{2c_\alpha^2(t-s-u)}{M_\alpha^2-s}+\frac{4c_\alpha^2t}{M_\alpha^2-t}
    \,,\qquad
    &\bar M^{(8)}(s,t) &= -\frac{8c_\alpha^2}{M_\alpha^2-t}
    \,,\nonumber\\
    M^{(9)}(s,t) &=-\frac{8c_\alpha^2}{M_\alpha^2-s}-\frac{8c_\alpha^2}{M_\alpha^2-t}
    \,,\qquad
    &\bar M^{(10)}(s,t) &= \frac{8c_\alpha^2}{M_\alpha^2-s}
    \,.
    \label{eq:polesPOscalar}
\end{align}
where $u=4m_\rho^2-s-t$. One can check that when $M_\alpha=0$, it reduces to the pion exchange \eqref{eq:pionpole} for $c_\alpha=\lambda_{\pi\rho\rho}$. In general, the contribution from the poles of \eqref{eq:polesPOscalar} is reproduced in our densities by $v_\alpha^2V^{0-+}(M_\alpha^2)$ with
\begin{equation}\label{eq:polesPOscalarSR}
    v_\alpha^2=2c_\alpha^2M_\alpha^2(M_\alpha^2-4m_\rho^2).
\end{equation}
We can see that it changes sign for $M_\alpha^2<4m_\rho^2$, according to the discussion in sections~\ref{sec:polesBelowThreshold} and \ref{sec:signsBelowThreshold}.

\subsection{A-type vector meson}

We introduce a $J^{PC}=1^{++}$ meson denoted $A$, mass $M_A$ and coupling
\begin{equation}
    \mathcal L\,\ni\, -\, c_A d^{abc} \widetilde F_{\mu\nu a}\rho_b^\mu A_{c}^\nu \,=\,- \, \frac{c_A}{2}d^{abc}\varepsilon^{\mu\nu\rho\sigma}F_{\mu\nu a}\rho_{\rho b}A_{\sigma c}
 \end{equation}
The corresponding amplitudes are
\begin{align}
    \bar M^{(1)}(s,t)&=\frac{c_A^2(u-s)}{2M_A^2}
    & 
    M^{(2)}(s,t) &= \frac{c_A^2(s+t-2u)}{2M_A^2}
    \nonumber\\
    \bar M^{(3)}(s,t) &= - \frac{c_A^2}{M_A^2}
    \qquad
    &M^{(4)}(s,t) &=  -\frac{2c_A^2}{M_A^2}
    \,,\nonumber\\
    \bar M^{(5)}(s,t) &=  \frac{c_A^2(M_A^2-s-t+u)}{2M_A^2(M_A^2-t)}
    \,,\qquad
    &\bar M^{(6)}(s,t) &=- \frac{c_A^2}{M_A^2}
    \,,\nonumber\\
    \bar M^{(7)}(s,t) &= -\frac{c_A^2(M_A^2-s-t+u)}{2M_A^2(M_A^2-s)}
    \,,\qquad
    &\bar M^{(8)}(s,t) &=  -\frac{2c_A^2}{M_A^2(M_A^2-t)}
    \,,\nonumber\\
    M^{(9)}(s,t) &= -\frac{2c_A^2}{M_A^2(M_A^2-s)}-\frac{2c_A^2}{M_A^2(M_A^2-t)}
    \,,\qquad
    &\bar M^{(10)}(s,t) &=  \frac{2c_A^2}{M_A^2(M_A^2-s)}
    \,.
\end{align}
where $u=4m_\rho^2-s-t$. Its contribution is reproduced in our sum rules by $v_A^2V^{1++}(M_A^2)$ with
\begin{equation}
    v_A^2=\frac{c_A^2(M_A^2-4m_\rho^2)^2}{8m_\rho^2}.
\end{equation}

\subsection{B-type vector meson}

We introduce a $J^{PC}=1^{+-}$ meson denoted $B$, mass $M_B$ and couplings
\begin{equation}
    \mathcal L\,\ni\, -\, c_B^{(1)} f^{abc} \frac{\varepsilon^{\mu\nu\rho\sigma}}2\rho_{\mu a}\rho_{\nu b}\partial_\rho B_{\sigma c}\,-\, c_B^{(2)} f^{abc} \frac{\varepsilon^{\mu\nu\rho\sigma}}2F_{\mu\nu a}F_{\rho\sigma b}\partial_\alpha B_{\alpha c} 
 \end{equation}
The corresponding amplitudes are
\begin{align}
    \bar M^{(1)}(s,t)
    & =\frac{(c_B^{(1)})^2t}{2(M_B^2-t)}+\frac{(c_B^{(2)})^2t(s-u)^2}{2(M_B^2-t)}+\frac{c_B^{(1)}c_B^{(2)}t(s^2+u^2+st+tu)}{4m_\rho^2(M_B^2-t)}
  \\  &
\nonumber\vdots
    \\
    \bar M^{(10)}(s,t) &= \frac{2(c_B^{(2)})^2(t-u)}{M_B^2-s}
    \,.
\end{align}
We omit the remaining amplitudes, which are not particularly illuminating. In our sum rules, its contribution is reproduced by $v_B^\intercal V^{1+-}(M_B^2)v_B$ with
\begin{equation}
    v_B^\intercal = \pm \left(
    \frac{M_B(-c_B^{(1)}+(M_B^2-4m_\rho^2)c_B^{(2)})}{\sqrt2},\frac{M_B^2c_B^{(1)}}{\sqrt8m_\rho}
    \right).
\end{equation}

\subsection{Exotic vector mesons}

We introduce a $J^{PC}=1^{-+}$ meson denoted $X$, with mass $M_X$ and coupling
\begin{equation}
    \mathcal L\,\ni\, -\, c_X d^{abc} F_{\mu\nu a}\rho^\mu_{b}X^\nu_{c} 
 \end{equation}
The corresponding amplitudes are
\begin{align}
    \bar M^{(1)}(s,t)
    & =-\frac{c_X^2s}{2M_X^2}
    &M^{(2)}(s,t) &= 0
    \nonumber\\
    \bar M^{(3)}(s,t) &=- \frac{c_X^2}{M_X^2}
    \qquad
    &M^{(4)}(s,t) &= 0
    \,,\nonumber\\
    \bar M^{(5)}(s,t) &= -\frac{c_X^2}{2(M_X^2-t)}
    \,,\qquad
    &\bar M^{(6)}(s,t) &=0
    \,,\\
    \bar M^{(7)}(s,t) &= -\frac{c_X^2}{2(M_X^2-s)}
    \,,\qquad
    &\bar M^{(8)}(s,t) &= 0
    \,,\nonumber\\
    M^{(9)}(s,t) &=0
    \,,\qquad
    &\bar M^{(10)}(s,t) &= \frac{2c_X^2}{M_X^2(M_X^2-s)}
    \,.
\end{align}
Its contribution is reproduced in the sum rules by $v_X^2V^{1-+}(M_X^2)$ with 
\begin{equation}
    v_X^2=\frac{M_X^2(M_X^2-4m_\rho^2)}{8m_\rho^2}c_X^2
\end{equation}
Like \eqref{eq:polesPOscalarSR}, it changes sign for $M_X^2<4m_\rho^2$. 

\subsection{Rho-type vector meson}

We introduce a $J^{PC}=1^{--}$ meson denoted $V$, mass $M_V$ and couplings
\begin{equation}
\label{eq:contrV}
    \mathcal L\,\ni - c_V^{(1)} f^{abc} \rho_{\mu a}\rho_{\nu b}(\partial^\mu V_c^\nu-\partial^\nu V_c^\mu)- c_V^{(2)}f^{abc}F_{\mu\nu a}\rho^\mu_{b}V_c^\nu-c_V^{(3)}f^{abc}F_{\mu\nu a}\tensor{F}{^\nu_\rho_b}(\partial^\rho V_c^\mu-\partial^\mu V_c^\rho)
 \end{equation}
The corresponding amplitudes are
\begin{align}
    \bar M^{(1)}(s,t)
    & =\frac{(c_V^{(2)}-sc_V^{(3)})^2(t-u)}{2(M_V^2-s)}-\frac{(c_V^{(3)})^2stu}{M_V^2-t}+\frac{(2c_V^{(1)}+c_V^{(2)})c_V^{(3)} stu}{2m_\rho^2(M_V^2-t)}
  \\  &
\vdots\nonumber
    \\
    \bar M^{(10)}(s,t) &= \frac{2(c_V^{(3)})^2(t-u)}{M_V^2-s}
    \,.
\end{align}
We omit the remaining amplitudes. 

The rho self-exchange \eqref{eq:rhoExchangeMain} is reproduced upon putting $c_V^{(1)}=\frac{\lambda_{\rho\rho\rho}^{(1)}}2$, $c_V^{(2)}=\lambda_{\rho\rho\rho}^{(1)}$, and $c_V^{(3)}=\lambda_{\rho\rho\rho}^{(2)}$.\footnote{Note that na\"ively this collapses the Lagrangian contribution \eqref{eq:contrV} to three times the third line in \eqref{eq:pi-rhoEFT}; however, this corresponds to an additional Bose symmetry factor $3!/2!=3$ that needs to be compensated for if declaring that $V$ and rho are the same particle.}

The contribution from a general vector $V$ is reproduced in our sum rules by $v_V^\intercal V^{1--}(M_V^2)v_V$, with
\begin{equation}
    v_V^{\intercal} =\pm\sqrt{\frac{M_V^2-4m_\rho^2}2}\left(
-c_V^{(2)}+M_V^2c_V^{(3)}, \, \frac{M_V(2c_V^{(1)}+c_V^{(2)}-2m_\rho^2c_V^{(3)})}{2m_\rho},\frac{M_V^2}{m_\rho^2}c_V^{(1)}+c_V^{(2)}
    \right)
\end{equation}
Using this, the exchange of the rho itself is reproduced by
\begin{equation}
    v_V=i\,G\begin{pmatrix}
        \lambda_{\rho\rho\rho}^{(1)}\\ \lambda_{\rho\rho\rho}^{(2)} 
    \end{pmatrix},\qquad \qquad G=\sqrt{\frac38}\begin{pmatrix}
            2 m_{\rho } & -2 m_{\rho }^3 \\ -2 m_{\rho } & 2 m_{\rho }^3 \\ -3 m_{\rho } & 0
        \end{pmatrix}.
        \label{eq:definitionGmatrix}
\end{equation}

\section{Covariant partial waves}
\label{app:PW}

In this appendix we construct the three-point vertices and the partial waves that enter the expansion~\eqref{eq:PWexp}, following~\cite{Caron-Huot:2022jli,Albert:2023jtd}.

\subsection{Flavor and little-group vertices}
\label{app:vertices}

Consider a vertex between two incoming rho mesons, with momenta $p_1,p_2$, polarizations $\epsilon_1,\epsilon_2$ and flavor indices $a,b$, and a meson $X_c$ of spin $J$. The vertex factorizes into a flavor part and a little-group part. We begin with the former. Since at large $N$ all mesons transform in the adjoint of $U(N_f)$, we need $U(N_f)$-invariant tensors with three adjoint indices. There are two of them, which give the vertices
\begin{equation}\label{eq:flPW}
    \rho_a\rho_b\to X_c:\qquad
    \begin{cases}
        d_{abc}=2\tr\big(T_a\{T_b,T_c\}\big)\,, & C_X=+\,,\\[2pt]
        f_{abc}=\frac{2}{i}\tr\big(T_a[T_b,T_c]\big)\,, & C_X=-\,.
    \end{cases}
\end{equation}
The charge-conjugation eigenvalue of the exchanged state follows from the action of $C$, under which $T_a\mapsto\eta_C T_a^\intercal$ (see section~\ref{sec:flavor}): $d_{abc}$ is even under transposition, $f_{abc}$ is odd, and the two factors $\eta_C=-1$ of the external rhos cancel.

We now turn to the little-group part. For an exchanged state of spin $J$, it is a symmetric traceless tensor of $SO(3)$ with $J$ indices, which must be built out of the data available at the vertex: the momenta $p_1,p_2$ and the polarizations $\epsilon_1,\epsilon_2$. We proceed in two steps. First, we construct $SO(3)$ vectors covariantly, by projecting their $SO(3,1)$ counterparts orthogonally to the total momentum $P_s^\mu\equiv p_1^\mu+p_2^\mu$. Then we classify the symmetric traceless tensors that can be built out of them, taking into account all symmetry requirements.

Using $p_i^2=-m_\rho^2$ and $p_i\cdot\epsilon_i=0$, we can construct three vectors orthogonal to $P_s$,
\begin{equation}\label{eq:defs}
    n^\mu\equiv p_2^\mu-p_1^\mu\,,\qquad
    e_i^\mu\equiv\epsilon_i^\mu+P_s^\mu\,\frac{\epsilon_i\cdot P_s}{s}-n^\mu\,\frac{\epsilon_i\cdot n}{n^2}\,,\qquad i=1,2\,,
\end{equation}
which also satisfy $n\cdot e_i=0$, and $n^2=s-4m_\rho^2$. This generalizes the definitions of~\cite{Caron-Huot:2022jli,Albert:2023jtd} to massive vectors; in the massless limit, $e_i^\mu$ reduces to the one used there for on-shell photons. The vectors $e_i$ capture the two transverse polarizations of each rho, while the scalars $\epsilon_i\cdot n$ capture the longitudinal one. Indeed, in the center-of-mass frame of appendix~\ref{app:COM}, $P_s=(2\omega,0,0,0)$ and $n=(0,0,0,-2k)$: $e_i$ then lies in the $xy$-plane, and it vanishes for $\epsilon_i=\epsilon_i^0$. To build the symmetric traceless tensors, we use the $SO(3)$ metric and Levi-Civita symbol,
\begin{equation}\label{eq:etahat}
    \hat\eta^{\mu\nu}\equiv\eta^{\mu\nu}+\frac{P_s^\mu P_s^\nu}{s}\,,\qquad
    \hat\varepsilon_{\nu\rho\sigma}\equiv\frac{1}{\sqrt s}\,P_s^\mu\,\varepsilon_{\mu\nu\rho\sigma}\,.
\end{equation}
Tracelessness, for instance, is defined with respect to $\hat\eta_{\mu\nu}$ rather than the Minkowski metric. In explicit computations, the identity $\hat\varepsilon_{\mu\nu\rho}\hat\varepsilon^{\alpha\beta\gamma}=\hat\delta_{\mu\nu\rho}^{\alpha\beta\gamma}$, which follows from $P_s^2=-s$ and $\varepsilon_{\mu\nu\rho\sigma}\varepsilon^{\alpha\beta\gamma\delta}=-\delta_{\mu\nu\rho\sigma}^{\alpha\beta\gamma\delta}$, is useful.

We denote by $[\,u_1\cdots u_k\,\bullet\,]_{m}$ the symmetric traceless part of $u_1^{\mu_1}\cdots u_k^{\mu_k}n^{\mu_{k+1}}\cdots n^{\mu_{k+m}}$, so that each bullet stands for $m$ copies of $n$ and the tensor has $J=k+m$ indices; in particular, $[\,\bullet\,]_J=n^{((\mu_1}\cdots n^{\mu_J))}$. Parity-odd structures involve the axial vectors and the pseudoscalar
\begin{equation}
    w_i^\mu\equiv\hat\varepsilon\indices{^\mu_{\nu\rho}}\,e_i^\nu n^\rho\,,\qquad
    (e_1e_2n)\equiv\hat\varepsilon_{\mu\nu\rho}\,e_1^\mu e_2^\nu n^\rho\,.
\end{equation}
In~\cite{Caron-Huot:2022jli,Albert:2023jtd}, the same objects are represented by Young tableaux with antisymmetric columns. In three dimensions every such column can be dualized with $\hat\varepsilon$, so all the vertices can be written as single-row tableaux.

Out of $n$, $e_1$, $e_2$ and the scalars $\epsilon_i\cdot n$, we look for all symmetric traceless tensors that are linear in each polarization, as required by little-group covariance. Four of them involve only the transverse vectors $e_i$; they were classified in~\cite{Albert:2023jtd} and also describe the scattering of massless vectors. Five more involve the longitudinal components. Altogether, we find
\begin{subequations}\label{eq:lgPW}
\begin{alignat}{3}
    v^1&=(e_1\cdot e_2)\,[\,\bullet\,]_J\,, &\qquad& P=(-1)^J\,, &\qquad& \sigma=(-1)^J\,,\\
    v^2&=[\,e_1e_2\,\bullet\,]_{J-2}\,, && P=(-1)^J\,, && \sigma=(-1)^J\,,\\
    v^3&=i\,(e_1e_2n)\,[\,\bullet\,]_J\,, && P=(-1)^{J+1}\,, && \sigma=(-1)^J\,,\\
    v^4&=i\Big([\,w_1e_2\,\bullet\,]_{J-2}+[\,w_2e_1\,\bullet\,]_{J-2}\Big)\,, && P=(-1)^{J+1}\,, && \sigma=-(-1)^J\,,\\
    v^5&=(\epsilon_1\cdot n)(\epsilon_2\cdot n)\,[\,\bullet\,]_J\,, && P=(-1)^J\,, && \sigma=(-1)^J\,,\\
    v^{6\pm}&=(\epsilon_1\cdot n)\,[\,e_2\,\bullet\,]_{J-1}\pm(\epsilon_2\cdot n)\,[\,e_1\,\bullet\,]_{J-1}\,, && P=(-1)^J\,, && \sigma=\pm(-1)^J\,,\\
    v^{7\pm}&=i\Big((\epsilon_1\cdot n)\,[\,w_2\,\bullet\,]_{J-1}\pm(\epsilon_2\cdot n)\,[\,w_1\,\bullet\,]_{J-1}\Big)\,, && P=(-1)^{J+1}\,, && \sigma=\mp(-1)^J\,.
\end{alignat}
\end{subequations}
The structures $v^2$ and $v^4$ exist only for $J\geq2$, and $v^{6\pm}$ and $v^{7\pm}$ only for $J\geq1$. The factors of $i$ in the parity-odd structures ensure compatibility with $CPT$ for real couplings. The total number of structures, nine for $J\geq2$, matches the $3\times3$ polarization states of two massive vectors.

The parity $P$ of the exchanged state is $(-1)^{N_n}$, where $N_n$ is the number of occurrences of $n$ in the vertex, including those inside $\epsilon_i\cdot n$ and $w_i$. Indeed, parity flips the relative momentum $n$, while the intrinsic parities of the two rhos cancel; this is the familiar orbital factor $(-1)^L$. The sign $\sigma$ describes the behavior under the exchange of the two rhos, which acts as $n\mapsto-n$, $e_1\leftrightarrow e_2$ and $\epsilon_1\leftrightarrow\epsilon_2$. Bose symmetry requires the full vertex to be invariant under this exchange combined with $a\leftrightarrow b$. Since $d_{abc}$ is symmetric and $f_{abc}$ antisymmetric in $a,b$, structures with $\sigma=+1$ combine with $d_{abc}$, and hence with $C=+$, while those with $\sigma=-1$ combine with $f_{abc}$, and hence with $C=-$. Sorting the vertices~\eqref{eq:lgPW} according to $J$, $P$ and $\sigma$ yields table~\ref{tab:sectors}.

\subsection{Gluing vertices}
\label{app:gluing}

It remains to glue the vertices of table~\ref{tab:sectors} into the partial waves~\eqref{eq:gluing}. This procedure was discussed in detail in~\cite{Albert:2023jtd} for pion-photon scattering, and we only review it briefly. We denote the combined flavor and little-group inner product by
\begin{equation}
    \big(\pi_J^{\mathcal R}\big)^{ij}=\overline{v^{i,\alpha,A}(3,4)}\,g_{\alpha\beta}\,g_{AB}\,v^{j,\beta,B}(1,2)\equiv\big(v^i(3,4),v^j(1,2)\big)\,,
\end{equation}
where $v^i(3,4)$ is obtained from $v^i(1,2)$ by replacing $1\to4$ and $2\to3$; in particular, $n'\equiv p_3-p_4$. Since all mesons are in the adjoint of $U(N_f)$, the flavor part simply amounts to contracting the adjoint index of the exchanged state, which produces products of traces through standard identities of the $U(N_f)$ generators from footnote~\ref{foot:d-f}. The little-group contraction follows from the identity~\cite{Caron-Huot:2022jli}
\begin{equation}\label{eq:scalarPW}
    \big([\,\bullet'\,]_J,[\,\bullet\,]_J\big)
    =\big(n'_{\mu_1}\cdots n'_{\mu_J}-\text{traces}\big)\,n^{\mu_1}\cdots n^{\mu_J}
    =\frac{J!}{(2J-1)!!}\,|n|^J|n'|^J\,P_J(x)\,,
\end{equation}
where $P_J$ is the Legendre polynomial and $x\equiv n\cdot n'/(|n||n'|)$. With the kinematics of appendix~\ref{app:COM}, $|n|=|n'|=\sqrt{s-4m_\rho^2}$ and $x=\cos\theta=1+2t/(s-4m_\rho^2)$. Vertices that involve vectors other than $n$ and $n'$ are glued by taking derivatives of~\eqref{eq:scalarPW}. For instance,
\begin{equation}
    \big([\,u'\,\bullet'\,]_{J-1},[\,u\,\bullet\,]_{J-1}\big)
    =\frac{u'^\mu}{J}\frac{\partial}{\partial n'^\mu}\,\frac{u^\nu}{J}\frac{\partial}{\partial n^\nu}\,\big([\,\bullet'\,]_J,[\,\bullet\,]_J\big)\,,
\end{equation}
and similarly for more vectors. Since the vectors $w_i$ are themselves built out of $n$, care is needed to differentiate only with respect to the explicit factors of $n$ in~\eqref{eq:scalarPW}, which is achieved by treating $n$ and $u$ as independent vectors before setting $u=w_i$.

The gluing is performed cell by cell in table~\ref{tab:sectors}, so as to preserve $P$ and $C$. This produces one partial wave matrix $\pi_J^{PC}$ for every sector, whose spectral density $\rho_J^{PC}(s)$ must be positive semidefinite on its own. Expanding the entries of $\pi_J^{PC}$ in the tensor structures~\eqref{eq:locMod} and in traces of generators, and comparing with~\eqref{eq:T4rho} and~\eqref{eq:Mexpansion}, we read off the contribution $[\pi_F]_J^{PC}$ of each partial wave to every reduced amplitude. Here $F$ denotes any of the reduced amplitudes $\bar M^{(i)}$, $M^{(j)}$, in any of its crossed versions. This yields the partial wave expansion
\begin{equation}\label{eq:redPW}
    \operatorname{Im}_s F(s,t)=\sum_{J,P,C}n_J^{PC}\,\tr\Big(\rho_J^{PC}(s)\,[\pi_F]_J^{PC}(s,t)\Big)\,.
\end{equation}
The crossed versions associated with the ordering $\mathcal M(1^{\lambda_1},3^{\lambda_3},4^{\lambda_4},2^{\lambda_2})$ have a vanishing $s$-channel imaginary part, since particles $1$ and $2$ are not adjacent on the disk.

\section{Regge combinations and null constraints}
\label{app:ReggeCombinations}

\subsection{Regge growth determination}
\label{app:Regge}

We follow the approach taken in \cite{Bertucci:2024qzt}. Here we give details on how to determine specific combinations $F(s,t)$ that satisfy
\begin{equation}
\label{eq:ReggeGrowthApp}
    F(s,t)<s^a, \qquad F(s,t)<t^b
\end{equation}
The overall logic of this determination is simple: we consider $F(s,t)$ of the following form:\footnote{In principle, the sums over $k$ and $l$ could have arbitrary range. We find that it is enough to truncate them at $3$.}
\begin{equation}
\label{eq:FstAnsatz}
    F(s,t)=\sum_{i=1}^{51}\sum_{k=0}^3\sum_{l=0}^3c_{i,kl}\frac{M_i(s,t)}{s^kt^l}
\end{equation}
where the 816 coefficients $c_{i,kl}$ are so far free. These are constrained to make the function satisfy a set of linear constraints following from \eqref{eq:ReggeGrowthApp}. In practice, we convert these constraints to a matrix form, and compute the null space of this matrix.

Let us give some more details. We put $m_\rho=1$ in this appendix. In the expression \eqref{eq:FstAnsatz}, we replace
\begin{equation}
    M_i(s,t)=\sum_j E^{-1}_{ij}(s,t)\mathcal A_j(s,t)
\end{equation}
and take the coefficients of each of the $\mathcal A_j(s,t)$. Effectively this produces a vector whose entries, indexed by $j$, are
\begin{equation}
  v_{s,j}=   \sum_{i=1}^{51}\sum_{k=0}^3\sum_{l=0}^3c_{i,kl}\frac{E^{-1}_{ij}(s,t)}{s^kt^l}
\end{equation}
This vector is expanded at large $s$, giving
\begin{equation}
    v_{s,j}=0\times s^2+ (v_s^{(1)})_j\, s+ (v_s^{(0)})_j\, s^0+ (v_s^{(-1)})_j\, s^{-1}+ (v_s^{(-2)})_j\, s^{-2}+ \ldots
\end{equation}
where e.g. 
\begin{equation}
v_s^{(1)}=\big(0,0,-(c_{1,00}+c_{1,01}/t+c_{1,02}/t^2+c_{1,03}/t^3)+(c_{3,00}+c_{3,01}/t+c_{3,02}/t^2+c_{3,03}/t^3)+\ldots,\, \ldots \big)
\end{equation}
These vectors will be used to determine the conditions from large $s$. To determine the conditions on $F(s,t)$ at large $t$, we consider equivalently $F(t,s)$ expanded at large $s$. We use the $s\leftrightarrow t$ crossing~\eqref{eq:CsuCst}, $M_i(t,s)=\sum_jX^{st}_{ij}M_j(s,t)$, leading to:
\begin{equation}
    v_{t,j}= \sum_{i=1}^{51} \sum_{m=1}^{51}\sum_{k=0}^3\sum_{l=0}^3c_{i,kl}\frac{X^{st}_{im}E^{-1}_{mj}(s,t)}{t^ks^l}
\end{equation}
which we expand at large $s$: 
\begin{equation}
    v_{t,j}=0\times s^2+ (v_t^{(1)})_j\, s+ (v_t^{(0)})_j\, s^0+ (v_t^{(-1)})_j\, s^{-1}+ (v_t^{(-2)})_j\, s^{-2}+ \ldots
\end{equation}
where, e.g.
\begin{equation}
    v_t^{(1)}=\big(0,0,-(c_{2,00}+c_{2,10}/t+c_{2,20}/t^2+c_{2,30}/t^3)+c_{3,00}+c_{3,10}/t+\ldots,\,\ldots\big)
\end{equation}

We are now ready to construct the matrix whose null space we want to determine. Denote by $\mathcal N_{a,b}$ the null space of functions satisfying \eqref{eq:ReggeGrowthApp} for $(a,b)$. We have then
\begin{equation}
    \mathcal N_{a,b}=B.\mathrm{Filter}(\mathbf N(\mathsf M_{a,b}))
\end{equation}
where $\mathbf N$ denotes the null space, $B$ is a basis of the terms $\frac{M_i(s,t)}{s^kt^l}$, and $\mathrm{Filter}$ denotes a subsequent filtering to be described below.

The matrix $\mathsf M_{a,b}$ has entries
\begin{equation}
    (\mathsf M_{a,b})_{r,n}=\text{coefficient of $c_n$ in the $r$th entry of $V$},
\end{equation}
where
\begin{equation}
V=    [\text{$t$-powers$(v_s^{(1)})$},\text{$t$-powers$(v_s^{(0)})$} \ldots \text{$t$-powers$(v_s^{(a)})$}|\text{$t$-powers$(v_t^{(1)})$},\ldots \text{$t$-powers$(v_t^{(b)})$}]
\end{equation}
where $t$-powers of a vector takes the coefficient of each power in $t$ as an independent entry.

The $c_n$ are all the $816$ coefficients $c_{i,kl}$ entering our ansatz \eqref{eq:FstAnsatz} in a specifically chosen order. This order will determine the precise outcome of the null space algorithm (the basis in the null space), and will be important for the filtering. The $c_n$ are taken in the reverse of the following order:
\begin{align}
    c_{\text{reversed}}&= \{c_{1,00},c_{2,00},\ldots,c_{51,00}|
  \nonumber \\
&\qquad    c_{1,10},c_{2,10},\ldots,c_{51,10}|c_{1,20},\ldots,c_{51,20}|c_{1,30},\ldots,c_{51,30}|
  \nonumber \\
&\qquad    c_{1,01},c_{2,01},\ldots,c_{51,01}|c_{1,02},\ldots,c_{51,02}|c_{1,03},\ldots,c_{51,03}|
  \nonumber \\
&\qquad    c_{1,11},\ldots,c_{51,11}|c_{1,21},\ldots,c_{51,21}|c_{1,12},\ldots,c_{51,12}|c_{1,22},\ldots,c_{51,22}| 
\nonumber \\
&\qquad    c_{1,31},\ldots,c_{51,31}|c_{1,13},\ldots,c_{51,13}|c_{1,32},\ldots,c_{51,32}|c_{1,23},\ldots,c_{51,23}|c_{1,33},\ldots,c_{51,33}\}
\end{align}
so that $c_{1}=c_{51,33}$, $c_{2}=c_{50,33}$, \ldots $c_{816}=c_{1,00}$. The basis $B$ is chosen so that $F(s,t)=B.c$, e.g. $B_1=M_{51}(s,t)/(s^3t^3)$, \ldots. 

The vectors in the null space $\mathbf N(\mathsf M_{a,b})$ will be numerical vectors of length $816$, which when multiplied by $B$ will give linearly independent $F(s,t)$. Our final filtering is the following: 

Filter $=$ keep $v\in \mathbf N(\mathsf M_{a,b})$ if it has a nonzero element in the last 51 entries (corresponding to $c_{i,00}$) \emph{or} (has a nonzero element in the entries 52--204 \emph{and} has a nonzero element in the entries 205--357 (from the end)).

The purpose of this filter is to exclude functions $F(s,t)\in \mathcal N_{a+\delta_a,b+\delta_b}$, which would artificially appear here as divided by overall factors, i.e. $F(s,t)/(s^{\delta_a}t^{\delta_b})$.

\paragraph{Example}
As an example, we consider the case $(a,b)=(-1,-1)$. Here we use six vectors to construct $V$:
\begin{equation}
    V=\text{$t$-powers}[v_s^{(1)},v_s^{(0)},v_s^{(-1)},v_t^{(1)},v_t^{(0)},v_t^{(-1)}]
\end{equation}
we construct $\mathsf M_{a,b}$, and find that its null space is $429$-dimensional. Using the filter, we find $9$ vectors that satisfy the first condition of the filter, and none that satisfy the alternative condition. Multiplying these by $B$, we find
\begin{align}
 F_1&=   -\frac{2 M_7(s,t)}{s}-\frac{2 M_8(s,t)}{s}+\frac{4
   M_8(s,t)}{s t}+M_{13}(s,t),\nonumber\\F_2&=-\frac{2 M_9(s,t)}{t}+\frac{4
   M_{10}(s,t)}{s t}-\frac{2 M_{10}(s,t)}{t}+M_{14}(s,t),\nonumber\\F_3&=\frac{4
   M_3(s,t)}{s t}+\frac{2 M_6(s,t)}{s}+\frac{2 M_6(s,t)}{t}-\frac{4
   M_8(s,t)}{s t}-\frac{4 M_{10}(s,t)}{s t}+\frac{2
   M_{11}(s,t)}{t}+\frac{2 M_{12}(s,t)}{s}\nonumber\\&\quad+M_{15}(s,t),\nonumber\\F_4&=\frac{4
   M_{18}(s,t)}{s t}+\frac{2 M_{21}(s,t)}{s}+\frac{2
   M_{21}(s,t)}{t}+\frac{2 M_{24}(s,t)}{t}+\frac{2
   M_{25}(s,t)}{s}-\frac{4 M_{26}(s,t)}{s t}\nonumber\\&\quad-\frac{4 M_{28}(s,t)}{s
   t}+M_{30}(s,t)+M_{33}(s,t),\nonumber\\F_5&=-\frac{2 M_{26}(s,t)}{s}+\frac{4
   M_{26}(s,t)}{s t}-\frac{2
   M_{27}(s,t)}{s}+M_{31}(s,t)+M_{33}(s,t),\nonumber\\F_6&=\frac{4 M_{28}(s,t)}{s
   t}-\frac{2 M_{28}(s,t)}{t}-\frac{2
   M_{29}(s,t)}{t}+M_{32}(s,t)+M_{33}(s,t),\nonumber\\F_7&=\frac{4 M_{41}(s,t)}{s
   t}-\frac{2 M_{41}(s,t)}{t}-\frac{2
   M_{42}(s,t)}{t}+M_{47}(s,t)+M_{51}(s,t),\nonumber\\F_8&=\frac{4 M_{36}(s,t)}{s
   t}+\frac{2 M_{39}(s,t)}{s}+\frac{2 M_{39}(s,t)}{t}-\frac{4
   M_{41}(s,t)}{s t}+\frac{2 M_{43}(s,t)}{s}+\frac{2
   M_{44}(s,t)}{t}\nonumber\\&\quad-\frac{4 M_{46}(s,t)}{s
   t}+M_{48}(s,t)+M_{51}(s,t),\nonumber\\F_9&=-\frac{2 M_{45}(s,t)}{s}-\frac{2
   M_{46}(s,t)}{s}+\frac{4 M_{46}(s,t)}{s
   t}+M_{49}(s,t)+M_{51}(s,t).
\end{align}
The $m_\rho$ dependence can be recovered by dimensional analysis. 

The number of independent functions found at different values of $(a,b)$ is indicated in table~\ref{tab:ReggeCombinationsApp}.

\begin{table}
    \centering
        \caption{Number of linearly independent combinations $F(s,t)=\sum_i c_i(s,t)M_i(s,t)$ satisfying $F(s,t)<s^a$ and $F(s,t)<t^b$. The number after $+$ denotes the combinations found that satisfy the second condition defined in the text.}
    \label{tab:ReggeCombinationsApp}
    \begin{tabular}{|c||c|c|c|c|c|c|c|}
    \hline
        $a$ \textbackslash\ $b$ &  $\geq2$ &   $1$&  $0$ & $-1$ & $-2$ & $-3$ & $-4$\\\hline\hline
        $\geq2$ & 51  & 48  &  30 & 18+6  &  6    & 3 & 0 \\\hline
        $1$ & 48  & 45 & 30 & 15+6 &  6  & 3& 0 \\\hline
        $0$ & 30  & 30 & 12 & 9+9 &  3  & 0& 0 \\\hline
        $-1$ & 18+18  & 15+18 & 9+9 & 9  &  0  &0 & 0 \\\hline
        $-2$ & 6  & 6 & 3 & 0 &  0  & 0& 0\\\hline
        $-3$ & 3  & 3 & 0 & 0 &  0  &0& 0\\\hline
        $-4$ & 0  & 0 & 0 & 0 &  0  & 0& 0\\\hline
    \end{tabular}
\end{table}

\subsection{Computing null constraints}
\label{app:NCs}
\label{app:nullConstraints}

We organize the computation of null constraints by labels $(a,b)$, corresponding to a combination of functions with Regge behavior determined by $s^a$ and $t^b$, and additional subtraction labels $(k,l)$. The total level of a null constraint computed with labels $(a,b,k,l) $ is $K=a+b+k+l$.

We start by using directly the combinations of functions with certain Regge behavior, as computed in the previous section. Already here, we find that several of the null constraints computed in this way are linearly dependent. We use these dependencies to remove null constraints so that only a linearly independent basis remains. It is also natural to group all null constraints with equal value of $a+b$ together; in particular, those from $(a,b)$ are generically the same as those from $(b,a)$. Within each value of $a+b$, we therefore perform a linear reduction. The result of this procedure is presented in the top row in each block in table~\ref{tab:NC-reduction-2}.

We then add subleading powers, considering functions with labels $(a,b)$ and additional negative powers $s^{-k}$, $t^{-l}$ in the master formula \eqref{eq:NCgenerator}. These 
constitute the remaining rows in table~\ref{tab:NC-reduction-2}. 
We then linearly reduce first the total set of null constraints sharing the value of $K=a+b+k+l$, and finally with all $a+b+k+l\leq K$. This gives the number of null constraints presented in table~\ref{tab:NC-levels-summary} in the main text.

\begin{table}[htbp]
    \centering
    \caption{Number of linearly independent null constraints at each level. Each block corresponds to a value of $a+b+k+l$, where $(k,l)$ denotes the extra subtractions and the subscript is $k+l$. The top line of each block is the number of independent null constraints without extra subtractions. The other columns show how many remain after further linear reductions, first within each level and then with all lower levels included, $a+b+k+l\leq K$. The numbers in the right-most column are the ones that enter table~\ref{tab:NC-levels-summary} in the main text.}
    \label{tab:NC-reduction-2}
    \begin{tabular}{|c|c|c|c|}
      \hline
        $(a+b)_{k+l}$ & \# NCs   & reduced & total reduced 
        \\\hline
        $(-2)_0$ & $9$  & $9$  & $a+b+k+l\leq-2$: $9$
        \\\hline
        $(-1)_0$ & $29$ & &
        \\
        $(-2)_1$ & $21$ & $35$  & $a+b+k+l\leq-1$: $40$
        \\\hline
        $(0)_0$ & $46 $& &
        \\
        $(-1)_1$ & $ 52$ &  & 
        \\
        $(-2)_2$ & $ 31$ & $67$ & $a+b+k+l\leq 0$: $91$
        \\\hline
        $(1)_0$ & $  75$ & &
        \\
        $(0)_1$ & $82 $ &   & 
        \\
        $(-1)_2$ & $ 74 $ &  &
        \\
        $(-2)_3$ & $ 42 $ & $119$ & $a+b+k+l\leq 1$: $167$
        \\\hline
        $(2)_0$ & $  96$ & &
        \\
        $(1)_1$ & $ 126 $ &   & 
        \\
        $(0)_2$ & $  115$ &  &
        \\
        $(-1)_3$ & $97  $ &   &
        \\
        $(-2)_4$ & $52  $ & $171$ & $a+b+k+l\leq 2$: $269$
        \\\hline
        $(3)_0$ & $  123$ & &
        \\
        $(2)_1$ & $ 153$ &   & 
        \\
        $(1)_2$ & $  173$ &  &
        \\
        $(0)_3$ & $ 149 $ & &
        \\
        $(-1)_4$ & $  119$ & &
        \\
        $(-2)_5$ & $63  $ & $227$  & $a+b+k+l\leq 3$: $396$
        \\\hline
        $(4)_0$ & $ 147 $ & &
        \\
        $(3)_1$ & $ 181$ &   & 
        \\
        $(2)_2$ & $ 205 $ &  &
        \\
        $(1)_3$ & $  220$ & &
        \\
        $(0)_4$ & $  182$ & &
        \\
        $(-1)_5$ & $ 146 $ & &
        \\
        $(-2)_6$ & $73  $ & $227$  & $a+b+k+l\leq 4$: $549$
        \\\hline
    \end{tabular}
\end{table}

\subsubsection{Null constraints from empty low-energy expansion}
\label{app:NCs-lowenergy}

A further type of null constraint follows from functions that evaluate to zero in the low-energy expansion. 
We find 18 linearly independent such null constraints. However, some of them can be constructed as linear combinations of the other null constraints, in particular the anti-subtracted ones. When taking this into account, we are left with 12 null constraints of this type. They are not all independent of the null constraints of table~\ref{tab:NC-levels-summary}: only two of them are, and these are the ones counted in that table after the plus sign. With them, the 396 null constraints with $K\leq3$ become the 398 from which the numerics start (appendix~\ref{app:num-largeJ}).

Note that when the pion is absent, there is an additional independent null constraint of this type deriving from the absence of yet another term, changing the number from 12 to 13. 

\clearpage

\section{The normalization of the states at infinity}
\label{app:infinity}

In this appendix we compute the contribution of the states at infinity to the normalization, in the two amplitudes of section~\ref{sec:targets} in which they complete the exchange of the rho.

\subsection{The rho between pions}
\label{app:infinity-pions}

For the amplitude~\eqref{eq:revisitPiRhoMarginal}, the tower of all spins at $s=M_\infty^2$ contributes to the sum rule $g_{1,0}=\langle \frac1{s^2}\rangle$ of~\cite{Albert:2022oes} the amount
\begin{equation}
    g_{1,0}\big|_{M_\infty}=\frac1{M_\infty^4}\sum_{J}\frac{2J+1}{M_\infty^2}\int_{-M_\infty^2}^0dtP_J\left(1+\frac{2t}{M_\infty^2}\right)\frac{M_\infty^2(m_\rho^2+2M_\infty^2)}{m_\rho^2-t}
\end{equation}
where the integral over $t$, with the factor $(2J+1)/M_\infty^2$, projects onto spin $J$. With $t=-q^2$, and with the sum over $J$ replaced by an integral over the impact parameter $x=\frac{J+1/2}{M_\infty}$,
\begin{align}
\nonumber
    g_{1,0}\big|_{M_\infty}&\sim\frac{4M_\infty^2(m_\rho^2+2M_\infty^2)}{M_\infty^4}\int_0^\infty dx\,x\int_0^{M_\infty}dq\,q\frac{P_{M_\infty x-1/2}\left(1-\frac{2q^2}{M_\infty^2}\right)}{m_\rho^2+q^2}
    \\\nonumber
    & \sim 
8\int_0^\infty dx\,x\int_0^{\infty}\frac{dq\,q}{m_\rho^2+q^2}J_0(2q x)= 8\int_0^\infty dx\,x K_0(2m_\rho x)
    \\
    & =\frac{2}{ m_\rho^2}
    \label{eq:MinftyContrPions}
\end{align}
where in the second line we took $M_\infty$ large and used the limit in which the Legendre polynomials become the Bessel function $J_0$. Adding $g_{1,0}|_\rho=1/m_\rho^2$ we recover $g_{1,0}=3/m_\rho^2$.\footnote{The sum over spins can also be done exactly. The partial-wave projections of a function, summed with the weights $P_J(1)=1$, give the function at $t=0$, so that $g_{1,0}|_{M_\infty}=(m_\rho^2+2M_\infty^2)/(m_\rho^2M_\infty^2)$ for any $M_\infty$.}

\subsection{The softened Higgs model}
\label{app:infinity-softened}

The normalization~\eqref{eq:g1softened} of the softened Higgs model~\eqref{eq:softened} receives three contributions. The contribution of the rho is the contraction
\begin{equation}
  g_1\big|_{\rho}= (g,0)G^\intercal\begin{pmatrix}
        s^{-2} & & \\ & s^{-2} & \\ & & s^{-2}
    \end{pmatrix}G\begin{pmatrix}
        g\\0
    \end{pmatrix}=(g,0)\begin{pmatrix}
       \frac{51m_\rho^2}{8s^2} & -\frac{3m_\rho^4}{s^2}\\-\frac{3m_\rho^4}{s^2}&\frac{3m_\rho^6}{s^2}
    \end{pmatrix}\begin{pmatrix}
        g\\0
    \end{pmatrix}=\frac{51g^2}{8m_\rho^2}\,,
\end{equation}
where we set $s=m_\rho^2$, and $G$ is the matrix of~\eqref{eq:definitionGmatrix}. For the scalar, the relation~\eqref{eq:PEscalarRP} between the couplings $c_\varphi^{(i)}$ and the vector $v_\varphi=v_{0^{++}}$ gives, with $c_\varphi^{(2)}=0$,
\begin{equation}
    v_\varphi^\intercal=\left(\sqrt2c_\varphi^{(1)},\, \frac{M_\varphi^2-2m_\rho^2}{\sqrt2 m_\rho^2}c_\varphi^{(1)}\right)
\end{equation}
and
\begin{equation}
    g_1\big|_{\varphi}=v_\varphi^{\intercal }\begin{pmatrix}
        s^{-2}&\\& s^{-2}
    \end{pmatrix}v_\varphi=\frac{M_\varphi^4-4M_\varphi^2m_\rho^2+8m_\rho^4}{2M_\varphi^4m_\rho^4}(c_\varphi^{(1)})^2
\end{equation}
which for $c_\varphi^{(1)}=m_\rho g/2$ is the second term of~\eqref{eq:g1softened}.

The last term comes from the poles at $s=M_\infty^2$. For any exchanged state, the entry of the sum rule is the residue of the disk amplitude in the forward direction, summed over the four configurations in FW of section~\ref{sec:normalization} and divided by the fourth power of its mass; this is how $g_1|_\rho$ and $g_1|_\varphi$ arise above. The residue of~\eqref{eq:softened} at $s=M_\infty^2$ and $t=0$ is $M_\infty^2$ times $\mathcal M|_{\rho,\varphi}$ at that point, so that $g_1|_{M_\infty}$ is the sum over FW of the coefficient of $s$ in $\mathcal M|_{\rho,\varphi}$ at $t=0$. That coefficient is the pole of the rho in the $t$-channel, $g^2v_{\lambda_1}v_{\lambda_2}/m_\rho^2$ with $v_\pm=1$ and $v_0=\tfrac12$ as in~\eqref{eq:FYM}, and
\begin{equation}
    g_1\big|_{M_\infty}=\frac{g^2}{m_\rho^2}\Big(1+\frac12+1+\frac14\Big)=\frac{11g^2}{4m_\rho^2}\,,
\end{equation}
where the four terms belong to the configurations $++--$, $+0-0$, $+--+$ and $0000$. As for the rho between pions (section~\ref{sec:rhoPions}), the tower at infinity carries what the pole in the crossed channel requires.

\section{Exotic states at large spin}
\label{app:exotics-theorem}

In section~\ref{sec:results-exotics} we found numerically that the exotic sectors cannot be removed, and that the solutions nevertheless hardly populate them. Here we show where the exotic states are needed, and why. The result is the following: \emph{a rho with $\lambda_1(2\lambda_1+3\lambda_2)\neq0$ is accompanied by exotic states of arbitrarily high spin}, and at large spin their total weight is fixed by the couplings of the rho. The argument uses the Regge bound, positivity, and the assumption that all states of spin five or more lie above the two-rho threshold, as they do in table~\ref{tab:res-assumptions}. We set $m_\rho=1$.

\subsection{The channel}

A meson of spin $J$, parity $P$ and charge conjugation $C$ couples to two rhos of helicities $h_1$ and $h_2$ through couplings $g_{h_1h_2}$ that obey
\begin{equation}
    g_{-h_1,-h_2}=\xi\,g_{h_1h_2}\,,\qquad g_{h_2h_1}=\eta\,g_{h_1h_2}\,,\qquad \xi=P(-1)^J\,,\quad\eta=C(-1)^J\,.
\end{equation}
For the two states of total helicity $+1$, with one transverse and one longitudinal rho, these relations give $g_{0-}=\xi\eta\,g_{+0}$. One combination of $|{+}0\rangle$ and $|0{-}\rangle$ therefore decouples from every state with $PC=+1$, that is from the families of the rho and of the $a_1$. It couples only to the states with $PC=-1$: the $\pi$--$b$ family, with $(\xi,\eta)=(-,+)$, and the exotic states, with $(\xi,\eta)=(+,-)$. We call this combination $|\mathrm{TL},+1\rangle$, and $|\mathrm{TL},-1\rangle$ its image under parity. By the same two relations an exotic state has $g_{++}=g_{00}=g_{+-}=0$, so that this is the only channel in which exotic states are exchanged between rhos.

We consider the two amplitudes without and with a flip of the helicity,
\begin{equation}
    N(s,t)=\langle\mathrm{TL},+1|\,\mathcal M\,|\mathrm{TL},+1\rangle\,,\qquad F(s,t)=\langle\mathrm{TL},-1|\,\mathcal M\,|\mathrm{TL},+1\rangle\,,
\end{equation}
where $\mathcal M$ is the disk amplitude of section~\ref{sec:repair}. At the pole of a state $X$ of mass $m_X$ and spin $J$,
\begin{equation}
\label{eq:app-ex-res}
    N\simeq\frac{w_X\,d^J_{1,1}(\vartheta_X)}{m_X^2-s}\,,\qquad F\simeq-\xi_X\,\frac{w_X\,d^J_{1,-1}(\vartheta_X)}{m_X^2-s}\,,\qquad \cos\vartheta_X=1+\frac{2t}{m_X^2-4}\,,
\end{equation}
with $w_X\geq0$ for a state above threshold. The two families enter $F$ with opposite signs. The phase of $|\mathrm{TL},-1\rangle$ is chosen so that $-d^J_{1,-1}$ has positive coefficients when it is expanded in $y=t/(m_X^2-4)$:
\begin{equation}
    d^J_{1,1}=\sum_{k=0}^J\Big(1-\frac{k}{J(J+1)}\Big)\pi_{J,k}\,y^k\,,\qquad -d^J_{1,-1}=\sum_{k=1}^J\frac{k}{k+1}\,\pi_{J,k}\,y^k\,,
\end{equation}
with $\pi_{J,k}=\binom Jk\binom{J+k}{k}$.
In the combinations $N\pm F$ every state then enters with positive coefficients,
\begin{equation}
\label{eq:app-ex-ab}
\begin{aligned}
    d^J_{1,1}-d^J_{1,-1}&=\sum_ka_{J,k}\,\pi_{J,k}\,y^k\,,&\qquad a_{J,k}&=\frac{2k+1}{k+1}-\frac{k}{J(J+1)}\,,\\
    d^J_{1,1}+d^J_{1,-1}&=\sum_kb_{J,k}\,\pi_{J,k}\,y^k\,,&\qquad b_{J,k}&=\frac{1}{k+1}-\frac{k}{J(J+1)}\,.
\end{aligned}
\end{equation}
The exotic states enter $N+F$ with $a_{J,k}$ and $N-F$ with $b_{J,k}$, and the $\pi$--$b$ family the other way around. For $J\geq k\geq1$,
\begin{equation}
\label{eq:app-ex-ineq}
    0\leq b_{J,k}\leq\frac{a_{J,k}}{2k}\,.
\end{equation}
The amplitudes $N\pm F$ are those in which the transverse rho is linearly polarized. A state at a given impact parameter $\vec b$ couples to the polarization along $\vec b$ or to the one orthogonal to it, according to its family, and~\eqref{eq:app-ex-ineq} is what remains of this selection rule order by order in $t$.

\subsection{Two sum rules}

Helicity amplitudes of massive particles have kinematic singularities, but in $N$ and $F$ they are mild. With two transverse and two longitudinal rhos only even powers of the energy and of the momentum in the center-of-mass frame survive, and at fixed $t$ both amplitudes are meromorphic in $s$: besides the poles of the exchanged states they have a single kinematic singularity, a simple pole at the threshold $s=4$. We have verified this on all the tensor structures that can appear in~\eqref{eq:T4rho}. The pion and the rho are not exchanged in the $s$-channel, the first because it has no helicity and the second because it has $PC=+1$. Since $\mathcal M$ obeys the Regge bound (section~\ref{sec:repair}), $N$ and $F$ grow more slowly than $s$, and
\begin{equation}
    N(s,t)=c(t)+\frac{\kappa(t)}{s-4}+s\sum_X\frac{R_X(t)}{m_X^2\,(m_X^2-s)}\,,\qquad R_X(t)=w_X\,d^J_{1,1}(\vartheta_X)\,,
\end{equation}
and similarly for $F$. The kinematic pole decays at large $s$ and plays no role in what follows. The term linear in $s$ at small $s$, once the kinematic pole is set aside, has the coefficient $\sum_XR_X(t)/m_X^4$, as in~\eqref{eq:marginalSumRule}. As a function of $t$ this coefficient has the poles of the states exchanged in the $t$-channel. The massless pion gives none, because the product of its two vertices is proportional to $t$. The rho gives a pole at $t=1$, whose residue is the coefficient of $s$ in the residue of the amplitude. From the vertices of~\eqref{eq:pi-rhoEFT} we find, up to a common positive factor,
\begin{equation}
\label{eq:app-ex-nf}
    \res_{t=1}N=n\,s+\ldots\,,\qquad\res_{t=1}F=f\,s+\ldots\,,\qquad n=\lambda_1(\lambda_1+\lambda_2)\,,\quad f=\tfrac12\lambda_1\lambda_2\,,
\end{equation}
where the dots are a constant and the kinematic pole, and there is no term in $\lambda_2^2$. The coefficients of $s$ in $N$ and in $F$ are therefore $n/(1-t)$ and $f\,t/(1-t)$, up to functions that are regular for $|t|<M_t^2$, where $M_t^2>1$ is the squared mass of the next state exchanged in the $t$-channel. Comparing the terms of order $t^k$ on the two sides, for $N+F$ and for $N-F$, we obtain
\begin{align}
\label{eq:app-ex-plus}
    \sum_{\rm exotic}\omega_X^{(k)}\,a_{J,k}+\sum_{\pi\text{--}b}\omega_X^{(k)}\,b_{J,k}&=n+f+O\big(M_t^{-2k}\big)\,,\\
\label{eq:app-ex-minus}
    \sum_{\rm exotic}\omega_X^{(k)}\,b_{J,k}+\sum_{\pi\text{--}b}\omega_X^{(k)}\,a_{J,k}&=n-f+O\big(M_t^{-2k}\big)\,,
\end{align}
with the weights
\begin{equation}
    \omega_X^{(k)}=\frac{w_X}{m_X^4}\,\frac{\pi_{J,k}}{(m_X^2-4)^k}\,.
\end{equation}
Only the states of spin $J\geq k$ contribute at order $k$. For $k\geq5$ they all lie above threshold, and every term on the left-hand sides is positive.

\subsection{The result}

By~\eqref{eq:app-ex-ineq}, the $\pi$--$b$ family contributes to~\eqref{eq:app-ex-plus} at most $1/2k$ of what it contributes to~\eqref{eq:app-ex-minus}, which is bounded. Therefore
\begin{equation}
\label{eq:app-ex-limit}
    \lim_{k\to\infty}\sum_{\rm exotic}\omega_X^{(k)}\,a_{J,k}=n+f=\tfrac12\lambda_1(2\lambda_1+3\lambda_2)\,,
\end{equation}
and in the same way the sum over the $\pi$--$b$ family in~\eqref{eq:app-ex-minus} tends to $n-f=\tfrac12\lambda_1(2\lambda_1+\lambda_2)$. Three consequences follow.

First, $\lambda_1(2\lambda_1+3\lambda_2)\geq0$. For a single rho this is $\lambda_2/\lambda_1\geq-2/3$, that is $\theta\geq-26.6^\circ$ in~\eqref{eq:res-theta}, an analytic counterpart of the lower edge of the wedge, which we find numerically at $-23.45^\circ$. Since $g_1\geq c(r)\lambda_1^2$ with the cost~\eqref{eq:rhoCost}, and $c(r)\geq18$ in this range, it also gives $\lambda_1^2/g_1\leq1/18\simeq0.056$, to be compared with the numerical bound $0.0467$.

Second, if $\lambda_1(2\lambda_1+3\lambda_2)>0$ the sum over the exotic states in~\eqref{eq:app-ex-limit} is positive for every large $k$, and only states of spin $J\geq k$ contribute to it. Exotic states of arbitrarily high spin are exchanged: an exotic trajectory, or exotic states at infinity.

Third, without exotic states, or without exotic states above some spin, $\lambda_1(2\lambda_1+3\lambda_2)=0$. For a single rho, either the magnetic coupling vanishes, which is excluded by the lower bound of section~\ref{sec:results-angle}, or $\theta=-26.6^\circ$, which lies outside the wedge. A single rho cannot do without the exotic sectors. When the residue of the rho is a matrix $R$ of rank two in the space of $(\lambda_1,\lambda_2)$, the combination that must vanish is $2R_{11}+3R_{12}$.

In the tail, the exotic states carry the fraction $(n+f)/2n=(2+3r)/(4+4r)$ of this channel, with $r=\lambda_2/\lambda_1$: one half for the Yang--Mills coupling, and $0.17$ at the maximum of the magnetic coupling.

\subsection{Impact parameter}

The orders in $t$ are moments in the impact parameter, since $\pi_{J,k}/(m_X^2-4)^k\simeq(b/2)^{2k}/(k!)^2$ for a state of large spin with $b=(2J+1)/m_X$. The limit of large $k$ is the limit of large $b$, and this is why the exotic states can be required and yet weigh so little. The picture is explicit when all the states of this channel are at infinity. Their partial waves become $d^J_{1,1}\to J_0(b\sqrt{-t})$ and $d^J_{1,-1}\to J_2(b\sqrt{-t})$, the coefficients of $s$ in $N$ and $F$ are the transforms~\eqref{eq:impactPositivity} of $K_0(b)$ and of $K_2(b)$, and the two families have the densities
\begin{equation}
\label{eq:app-ex-densities}
    w_{\rm exotic}(b)=\frac{1}{4\pi}\big[n\,K_0(b)+f\,K_2(b)\big]\,,\qquad w_{\pi\text{--}b}(b)=\frac{1}{4\pi}\big[n\,K_0(b)-f\,K_2(b)\big]\,.
\end{equation}
Since $K_2$ is larger than $K_0$ and more singular at small $b$, both are positive at every $b$ only for $f=0$. This is how the statement of section~\ref{sec:nonminimal}, that the non-minimal coupling cannot be completed at infinity, appears in this channel. For the Yang--Mills coupling the two densities are equal: in this channel the tower of the softened Higgs model is shared equally between the exotic states and the $\pi$--$b$ family. When $f\neq0$, states of finite mass change the densities at small $b$, but not the tail, where $K_2/K_0\to1$ and the exotic density is $(n+f)\,K_0(b)/4\pi$, in agreement with~\eqref{eq:app-ex-limit}.

The tail is exponentially small, $K_0(b)\simeq\sqrt{\pi/2b}\;e^{-b}$, and so is the weight that the exotic states are required to carry. This agrees with the runs of appendix~\ref{app:exotic-gaps}. Removing the exotic states at small impact parameter costs nothing, and the problem becomes infeasible when they are removed up to $b=14.4/m_\rho$, where $K_0=2\times10^{-7}$, the order of magnitude of their weight in the solutions.

\section{Numerical implementation}
\label{app:numerics}

In this appendix we describe how the problems of section~\ref{sec:implementation} are turned into an input for the semidefinite solver \texttt{SDPB}~\cite{Simmons-Duffin:2015qma,Landry:2019qug}. A direct implementation turned out to be numerically unstable, and three reformulations were necessary to obtain a stable solution. Each of them is an exact rewriting of the positivity conditions, or a restriction that every feasible functional satisfies in any case. They change the matrices that are given to the solver, but not the mathematical problem, and the bounds are therefore unaffected. As in the main text, we set $m_\rho=1$, so that the two-rho threshold is at $s=4$.

\subsection{The semidefinite program}
\label{app:num-sdp}

The functional $\alpha$ is a real vector with one component for each equation of the system~\eqref{eq:systemFinal}, namely the sum rule for $g_1$, the pion sum rule, and 389 combinations of the 398 null constraints with $K\leq3$ of table~\ref{tab:NC-levels-summary}, which we construct in appendix~\ref{app:num-largeJ}. For the bounds of the type~\eqref{eq:sdpTrace}, a further component is added, in which only the rho appears. In each of the twelve non-empty sectors of table~\ref{tab:sectors}, every exchanged state contributes a vector $\vec V^{JPC}(s)$ of real symmetric matrices, whose size is the number of vertices of the sector, between one and four. The functional must satisfy
\begin{equation}\label{eq:app-num-positivity}
    \alpha\cdot\vec V^{JPC}(s)\succcurlyeq0\qquad\text{for all $J\in\mathcal J^{PC}$ and $s\geq s^{JPC}_{\rm gap}$}\,,
\end{equation}
together with the conditions on the rho and on the pion of section~\ref{sec:implementation}, which involve constant matrices. Here $\mathcal J^{PC}$ is the set of spins of the sector, and the gaps are those of table~\ref{tab:res-assumptions}: $s^{JPC}_{\rm gap}=M^2$ for the parity-even states with $J\leq4$, which may lie below threshold, and $s^{JPC}_{\rm gap}=\bar M^2=\max(M^2,4.01)$ for all the others. The reason why $\bar M^2$ lies slightly above threshold is explained in appendix~\ref{app:num-endpoint}.

The set $\mathcal J^{PC}$ contains all the spins of the sector up to $J=50$, then spins in steps of 10 up to 200 and in steps of 100 up to 1000, and a sparser sample up to $J=10^6$, for a total of 60 to 78 spins in each of the eight sectors with infinitely many spins. The limit $J\to\infty$ is imposed separately, at fixed $x=J/\sqrt s$, which at large spin is half the impact parameter $b=(2J+1)/m$ of section~\ref{sec:repair}. Setting $s=J^2/x^2$, all the entries decay at least as $J^{-4}$, and we impose positivity of the leading term,
\begin{equation}\label{eq:app-num-largeJ}
    \vec V^{JPC}_\infty(x)=\lim_{J\to\infty}\frac{J^4}{x^4}\,\vec V^{JPC}\big(J^2/x^2\big)\,,
\end{equation}
whose entries are polynomials in $x$, for all $x\geq0$.

The entries of $\vec V^{JPC}(s)$ are rational functions of $s$, with poles at $s=0$ and at the threshold $s=4$. The latter come from the Wigner $d$-functions, whose argument is $\cos\theta=1+2t/(s-4)$. The entries also contain factors of $\sqrt s$, which we remove by a congruence with a diagonal matrix of powers of $\sqrt s$, real and invertible for $s>0$. The poles are removed by multiplying each block by a factor that is positive wherever the block is imposed,
\begin{equation}\label{eq:app-num-rescaling}
    \widehat V^{JPC}(s)=s^{a}\,(s-4)^{p_J}\,\vec V^{JPC}(s)\,.
\end{equation}
Here $p_J$ is the exact order of the pole at $s=4$, maximized over the components and the entries, and $a$ depends only on the sector. For the parity-even sectors with $J\leq4$, which extend below threshold, $p_J$ is even, so that the factor is positive on both sides of the threshold. For all the other blocks, which are imposed only above threshold, odd powers are allowed as well. The resulting entries are polynomials in $s$. Dropping the label $J^{PC}$, and denoting by $\widehat V_i$ the matrix of the component $i$, every condition~\eqref{eq:app-num-positivity} takes the form required by \texttt{SDPB},
\begin{equation}\label{eq:app-num-Px}
    \mathcal P_\alpha(x)\equiv\sum_i\alpha_i\,\widehat V_i(s_{\rm gap}+x)\succcurlyeq0\,,\qquad x\geq0\,.
\end{equation}
We use the damped-rational prefactor $e^{-x}$, which only affects the choice of the sample points and of the bilinear basis. The input data are computed with 200 decimal digits, and \texttt{SDPB} runs with 2048 bits of working precision and a duality-gap threshold of $10^{-50}$. We have checked that the shift $s=s_{\rm gap}+x$ loses at most about 20 of the 200 digits, at the largest spins, and that the coefficients of a single block span at most about 80 orders of magnitude, well within the working precision. Exact zeros that are computed numerically, i.e.\ rounding noise of relative size $10^{-200}$, are set to zero by an absolute threshold $10^{-100}$, which never removes a genuine coefficient.

\texttt{SDPB} imposes~\eqref{eq:app-num-Px} by requiring the existence of two positive semidefinite matrices $Y_1$ and $Y_2$ such that
\begin{equation}\label{eq:app-num-gram}
    \mathcal P_\alpha(x)=\big(\mathds{1}\otimes q(x)\big)^\intercal Y_1\big(\mathds{1}\otimes q(x)\big)+x\,\big(\mathds{1}\otimes q'(x)\big)^\intercal Y_2\big(\mathds{1}\otimes q'(x)\big)\,,
\end{equation}
where $q$ and $q'$ are vectors of polynomials of degree up to $\lfloor D/2\rfloor$ and $\lfloor(D-1)/2\rfloor$, and $D$ is the degree of the block. The interior-point algorithm follows a path of strictly positive definite matrices $Y_{1,2}$, and it therefore requires the problem to have strictly feasible points (Slater's condition). This condition fails whenever a degeneracy of $\mathcal P_\alpha$ is shared by all feasible functionals. For instance, setting $x=0$ in~\eqref{eq:app-num-gram} shows that the first diagonal block of $Y_1$ equals $\mathcal P_\alpha(0)$. If $\mathcal P_\alpha(0)$ is singular for every feasible $\alpha$, then $Y_1$ is singular at every feasible point. The same is true for $x\to\infty$, where a diagonal block of $Y_1$, if $D$ is even, or of $Y_2$, if $D$ is odd, equals the coefficient of $x^D$, and at any interior point $x_0$ where $\mathcal P_\alpha(x_0)$ is forced to be singular. In such cases we observed the typical symptoms of a problem without interior. The duality gap decreases to $10^{-20}$--$10^{-30}$ and then grows again, while the primal and dual step lengths go to zero. After many iterations the steps recover and the cycle repeats, without ever reaching the requested duality gap.

A forced degeneracy can arise in two ways. In the first, the coefficient matrices of the various components span no positive definite matrix, so that positivity imposes linear conditions on $\alpha$, which the solver can satisfy only approximately. We call this a \emph{cancellation}. In the second, all the components share the same kernel, and the degeneracy is present for every $\alpha$. We call this a \emph{structural zero}. A cancellation is removed by restricting the functionals to the subspace in which the conditions hold exactly, as we do at large spin in appendix~\ref{app:num-largeJ}. A structural zero is removed by a change of basis of the couplings, i.e.\ a congruence of the matrices, as we do at threshold in appendix~\ref{app:num-threshold}.

\subsection{Large spin}
\label{app:num-largeJ}

With the 398 null constraints, the large-spin blocks~\eqref{eq:app-num-largeJ} are polynomials of degree 12 in $x$, and their diagonal entries contain only even powers of $x$. The coefficient of $x^{12}$ appears in only three of the null constraints, and positivity of the diagonal entries at large $x$ forces the corresponding components of $\alpha$ to vanish. The diagonal entries of the remaining 395 null constraints have degree at most 10, while the coefficient of $x^{11}$ appears only off the diagonal. Positivity at large $x$ forces this coefficient to vanish as well, which imposes six independent linear conditions on $\alpha$. Both are cancellations at $x=\infty$. In the numerical solutions the functionals indeed canceled these coefficients, but only approximately, and the iterations were unstable.

We therefore impose the cancellation exactly. We drop the three null constraints that contain $x^{12}$, and among the remaining 395 we keep the 389 combinations whose coefficient of $x^{11}$ vanishes identically. The sum rules for $g_1$ and for the pion do not contribute to these coefficients, so that this amounts to a choice of basis in the space of null constraints, made before the matrices are built. Since every feasible functional satisfies these conditions anyway, the restriction is lossless. After it, all the large-spin blocks have degree 10 in all their diagonal entries, and the coefficient matrices of $x^{10}$ and of $x^0$ admit positive definite combinations. With this choice the instability disappears for gaps above threshold, and the duality gap decreases to $10^{-50}$ and below. The runs with 542 null constraints are obtained in the same way from the 551 null constraints with $K\leq4$ of table~\ref{tab:NC-levels-summary}.

\subsection{The two-rho threshold}
\label{app:num-threshold}

After the rescaling~\eqref{eq:app-num-rescaling}, every block is finite at threshold. Near threshold, the couplings of a state to channels of orbital angular momentum $L$ behave as $(s-4)^{L/2}$, and within one sector the channels have values of $L$ that differ by two or four units. The factor $(s-4)^{p_J}$ compensates only the most singular channel, so that at $s=4$ only that channel survives. For the seventeen blocks
\begin{equation}\label{eq:app-num-group1}
    0^{++};\ 2^{++},4^{++};\ 3^{++},5^{++};\ 1^{+-},3^{+-},5^{+-};\ 2^{-+},4^{-+},6^{-+};\ 2^{--},4^{--},6^{--};\ 1^{--};\ 3^{--},5^{--}
\end{equation}
we find that $\widehat V_i(4)=c_i\,ww^\intercal$ for every component $i$, with one and the same vector $w$. In a basis adapted to $w$, a $2\times2$ block takes the form
\begin{equation}\label{eq:app-num-threshold-form}
    \widehat V_i(s)=\begin{pmatrix}A_i(s)&(s-4)\,B_i(s)\\(s-4)\,B_i(s)&(s-4)^2\,C_i(s)\end{pmatrix}\qquad\text{for every component $i$}\,.
\end{equation}
The positivity conditions can be satisfied on both sides of the threshold, but $\mathcal P_\alpha$ is proportional to $ww^\intercal$ at $s=4$, and it is therefore singular for every functional: a structural zero. When $M^2<4$, the point $s=4$ lies inside the range of the parity-even blocks with $J\leq4$, and the problem has no strictly feasible point. For $M^2>4$ no block reaches $s=4$, which is why the instability appeared only for cutoffs below threshold. Unlike the cancellations of appendix~\ref{app:num-largeJ}, this degeneracy is shared by all the components, and it cannot be removed by taking combinations of the null constraints.

We write instead
\begin{equation}\label{eq:app-num-congruence}
    \widehat V_i(s)=S(s)^\intercal\,\widetilde V_i(s)\,S(s)\qquad\text{for all components $i$}\,,
\end{equation}
with one real polynomial matrix $S(s)$ for each block, such that $\det S\propto(s-4)^n$ and that the new matrices $\widetilde V_i$ are polynomial, with values $\widetilde V_i(4)$ that have no common kernel. For $s\neq4$, $S(s)$ is real and invertible, and Sylvester's law of inertia gives
\begin{equation}
    \sum_i\alpha_i\widehat V_i(s)\succcurlyeq0\quad\Longleftrightarrow\quad\sum_i\alpha_i\widetilde V_i(s)\succcurlyeq0\,,\qquad s\neq4\,,
\end{equation}
on both sides of the threshold, since only integer powers of $s-4$ appear. At $s=4$ both conditions follow from the others by continuity. The set of feasible functionals, and hence the bounds, are unchanged and no null constraint is lost, but $\sum_i\alpha_i\widetilde V_i(4)$ can now be positive definite. For the block~\eqref{eq:app-num-threshold-form}, $S=\text{diag}(1,s-4)\,T$, where $T$ is the constant change of basis adapted to $w$, and
\begin{equation}
    \widetilde V_i=\begin{pmatrix}A_i&B_i\\B_i&C_i\end{pmatrix}.
\end{equation}
Physically, $T$ rotates the couplings to a basis of definite threshold behavior, and the diagonal factor strips the powers $(s-4)^{(L-L_{\min})/2}$, in the same way as the powers of $\sqrt s$ are stripped in appendix~\ref{app:num-sdp}. A simple example is the $0^{++}$ block, for which
\begin{equation}
    S=\frac12\begin{pmatrix}s-4&s-4\\-1&1\end{pmatrix},
\end{equation}
where the channel that survives at threshold is the second element of the basis.

In general, $S$ is constructed iteratively. With $\xi=s-4$, we start from $\widetilde V_i=\widehat V_i$ and $S=\mathds{1}$, and we repeat the following steps. We compute the common kernel $K$ of the matrices $\widetilde V_i(4)$, and we stop if it is trivial. We change basis so that $K$ comes first, and within $K$ we find the common kernel $K'$ of the coefficients of order $\xi$. Finally, we divide the rows and the columns along $K'$ by $\xi$, which keeps every entry polynomial, and we update $S$ accordingly. If $K$ is non-trivial but $K'$ is trivial, the diagonal and off-diagonal entries along $K$ are both of order $\xi$. Such a zero is of ``half-integer'' type, and it cannot be removed by a polynomial $S$ (see appendix~\ref{app:num-endpoint}). All the steps are performed in exact arithmetic, and we checked~\eqref{eq:app-num-congruence} for every component at three rational points, one of them below threshold. For the $2\times2$ blocks of~\eqref{eq:app-num-group1} a single step suffices, with $\det S\propto\xi$. The $3\times3$ block $1^{--}$ requires one step along two directions, with $\det S\propto\xi^2$. The $4\times4$ blocks $2^{++}$, $4^{++}$, $3^{--}$ and $5^{--}$ require two steps, along three directions and then along one more, with $\det S\propto\xi^4$, and in this case $S$ has genuinely polynomial entries. After the congruence, the values at threshold of all seventeen blocks admit positive definite combinations. With the gaps of table~\ref{tab:res-assumptions}, only the parity-even blocks with $J\leq4$ actually reach $s=4$, and for the others the congruence is harmless.

The congruence has a side effect at large $s$. Since $\det S\propto(s-4)^n$, the degree of $\det\widetilde V_i$ is lower by $2n$ than that of $\det\widehat V_i$, while the degrees $d_k$ of the diagonal entries decrease by less. As a consequence, in sixteen of the seventeen blocks, all but $0^{++}$, the limits $\lim_{s\to\infty}D\,\widetilde V_iD$, with $D=\text{diag}(s^{-d_k/2})$, have a common null vector: a structural zero at infinity. We remove it with a second congruence, $\widetilde V_i=(W^{-1})^\intercal\,\overline V_i\,W^{-1}$, where $W(s)$ is a polynomial matrix with unit determinant, which lowers the degrees along the common null vector until the leading terms are balanced. Since $W(4)$ is invertible, the behavior at threshold is preserved, and the positivity conditions and the bounds are again unchanged. Both congruences have been checked in exact arithmetic for all the components.

A milder degeneracy at $s\to\infty$ remains in all the matrix blocks. Their diagonal entries do not all have the same degree, reflecting the different growth of the channels at high energy, so that the coefficient of the highest power of $x$ is never positive definite, and the corresponding block of $Y_1$ or $Y_2$ in~\eqref{eq:app-num-gram} is singular for every functional. This degeneracy is present for all gaps, including those above threshold for which \texttt{SDPB} converges without difficulty, and in practice it is harmless. It could be removed by the change of variable $s-s_{\rm gap}=y^2$.

\subsection{Endpoint degeneracies and the gap \texorpdfstring{$\bar M^2$}{M2}}
\label{app:num-endpoint}

Five more blocks, all with $J>4$, are degenerate at $s=4$ for every feasible functional,
\begin{equation}\label{eq:app-num-group2}
    6^{++},\ 8^{++},\ 7^{++},\ 7^{+-},\ 7^{--}\,.
\end{equation}
These are the first spins at which the order of the pole at threshold reaches the value at which it saturates at large spin, a value fixed by the truncation of the set of null constraints. At these spins, the factor $(s-4)^{p_J}$ leaves a value at threshold that is not generic. In $6^{++}$ and $7^{+-}$ the zero is of half-integer type,
\begin{equation}
    \widehat V_i(s)\simeq\begin{pmatrix}A_i&(s-4)\,B_i\\(s-4)\,B_i&(s-4)\,C_i\end{pmatrix},
\end{equation}
and its removal would require a factor $\sqrt{s-4}$ in $S$. In $8^{++}$, $7^{++}$ and $7^{--}$ the values at threshold have no common kernel, but they span no positive definite matrix, so that positivity at $s=4$ imposes linear conditions on the coefficients of the null constraints, as in appendix~\ref{app:num-largeJ}. At higher spins of the same sectors, the values at threshold are generic again.

These blocks make the problem degenerate whenever they are imposed down to $s=4$. In all our runs, the states other than the parity-even ones with $J\leq4$ are therefore required to lie above $\bar M^2=\max(M^2,4.01)$, i.e.\ we assume that there are no such states in the interval $4\leq s<4.01$. At $s=4.01$ the matrices are generic and strictly feasible functionals exist. With this choice and the reformulations above, the runs converge to a duality gap of $10^{-50}$, also for cutoffs $M^2$ well below threshold. These cutoffs concern the parity-even states. For the parity-odd states the situation is different: if their continuum extends below threshold, even only a little, the runs become numerically unstable and the spectra read off from the extremal functional are unreliable. In all our runs the parity-odd continuum therefore starts above threshold (section~\ref{sec:signsBelowThreshold}).

The assumption could be avoided by two exact reformulations. For the blocks $8^{++}$, $7^{++}$ and $7^{--}$, one can restrict to the combinations of null constraints that satisfy the forced conditions identically, as in appendix~\ref{app:num-largeJ}. The values of these blocks at threshold involve only null constraints, and the number of conditions is small. After this step, the blocks have a common kernel at threshold and can be treated with the congruence of appendix~\ref{app:num-threshold}. For the two half-integer blocks, one can change variable to $s=4+y^2$, with $y\geq0$. Then $\sqrt{s-4}=y$ is polynomial and the congruence $S=\text{diag}(1,y)\,T$ applies, at the price of doubling the degree of these blocks.

\section{Extremal spectra}
\label{app:spectra}

In this appendix we collect the spectra of the extremal solutions along the bounds on $\lambda_2$ and $\lambda_\pi$ of sections~\ref{sec:results-lambda2} and~\ref{sec:results-lambdapi}.

\begin{figure}[htbp]
\centering
\includegraphics[width=0.77\textwidth]{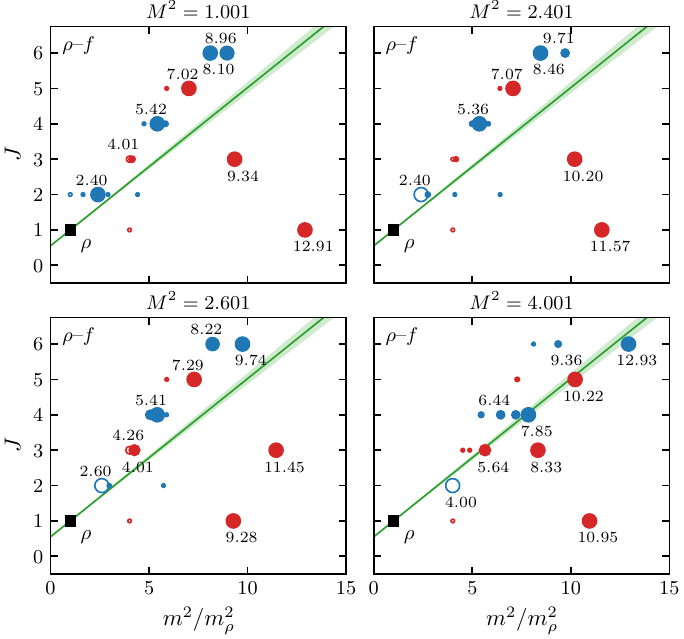}
\caption{Spectra of the extremal solutions along the $\lambda_2$ bound, for $M^2=1.001$, $2.401$, $2.601$ and $4.001$: the $\rho$--$f$ family ($\rho$, $f_2$, $\rho_3$, \dots). Each dot represents a state of spin $J$ and squared mass $m^2$. Its area is proportional to the contribution of the state to $g_1$, relative to the strongest state with the same spin, and the labels give $m^2$ for the main states. Open circles denote states sitting on an input gap, and black squares the rho and the pion. The green lines are Regge trajectories with asymptotic slope equal to the string value $\alpha'm_\rho^2=0.447(18)$~\cite{Perez:2020vbn}; here the line passes through the rho.}
\label{fig:res-lambda2-spectra}
\end{figure}

\begin{figure}[htbp]
\centering
\includegraphics[width=0.77\textwidth]{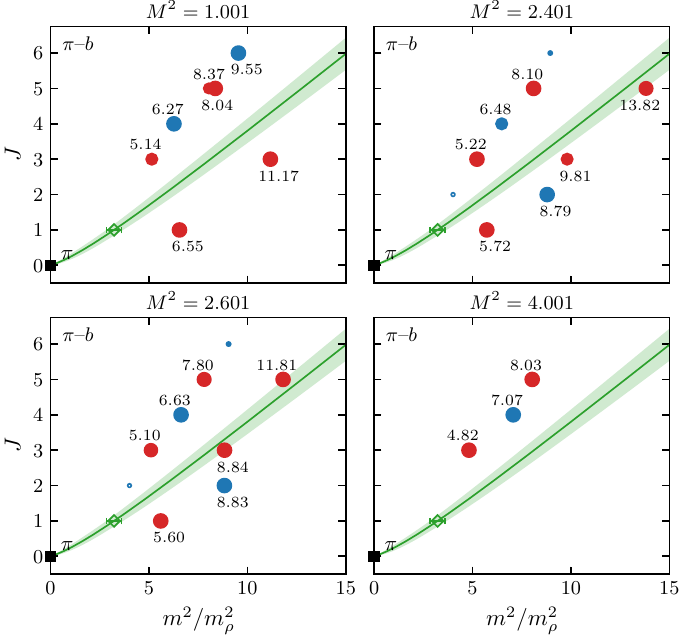}
\caption{As in figure~\ref{fig:res-lambda2-spectra}, for the $\pi$--$b$ family ($\pi$, $b_1$, $\pi_2$, \dots). The green line passes through the pion and the lattice $b_1$.}
\label{fig:res-lambda2-spectra-pib}
\end{figure}

\begin{figure}[htbp]
\centering
\includegraphics[width=0.77\textwidth]{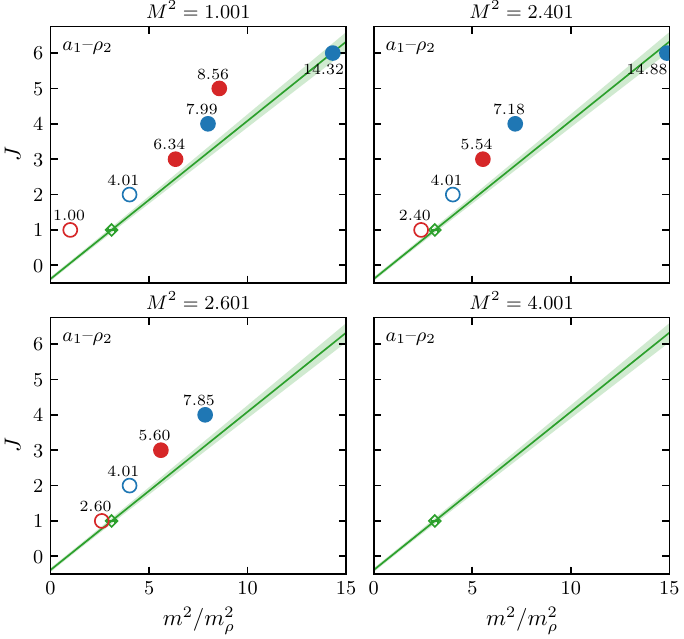}
\caption{As in figure~\ref{fig:res-lambda2-spectra}, for the $a_1$--$\rho_2$ family ($a_1$, $\rho_2$, $a_3$, \dots). The green line passes through the lattice $a_1$. At $M^2=4.001$ no state of this family carries more than $2\times10^{-5}$ of $g_1$, and the panel is empty.}
\label{fig:res-lambda2-spectra-a1}
\end{figure}

The spectra along the $\lambda_2$ bound are shown in figures~\ref{fig:res-lambda2-spectra}--\ref{fig:res-lambda2-spectra-a1} for four values of the cutoff, with a separate figure for each of the three non-exotic families of~\eqref{eq:trajectories}. Below the kink, the extremal solution contains the steepest $\rho$--$f$ trajectory allowed by the assumptions. A dominant $f_2$ sits at $m^2\simeq2.4$, a $3^{--}$ state sits on the parity-odd gap, and the heavier $f_4$, $\rho_5$ and $f_6$ states continue along the same line. Other spin-3 states lie far above this line, but the $3^{--}$ channel as a whole carries a negligible fraction of $g_1$.

The slope of this line, $\Delta J/\Delta m^2\simeq2/3$, is larger than the value $\alpha'm_\rho^2=0.447(18)$ expected from the large $N$ string tension~\cite{Perez:2020vbn}, which is shown by the green lines in figure~\ref{fig:res-lambda2-spectra}. Above the kink, the $f_2$ is pushed onto the cutoff, as shown by the open circles.

Two further features of these spectra deserve a comment. First, up to $M^2\simeq2.6$ a $3^{--}$ state is always present on the gap. Its contribution to $g_1$ is tiny, because states at threshold are suppressed in $g_1$. Nevertheless, as shown in section~\ref{sec:results-lambda2}, it is precisely this state that fixes the trajectory.

Second, the extremal solutions contain no $b_1$. The $1^{+-}$ channel carries a negligible fraction of $g_1$, and the $\pi$--$b$ family is essentially empty. The only parity-even contribution at $J=1$ comes from a $1^{++}$ state sitting on the parity-even gap. Since this state disappears as the cutoff is raised, it is an artifact of the cutoff rather than an $a_1$.

The spectra of the extremal solutions of table~\ref{tab:res-J3}, with an additional $3^{--}$ state below the parity-odd gap, are shown in figure~\ref{fig:res-J3}.

\begin{figure}[htbp]
\centering
\includegraphics[width=0.77\textwidth]{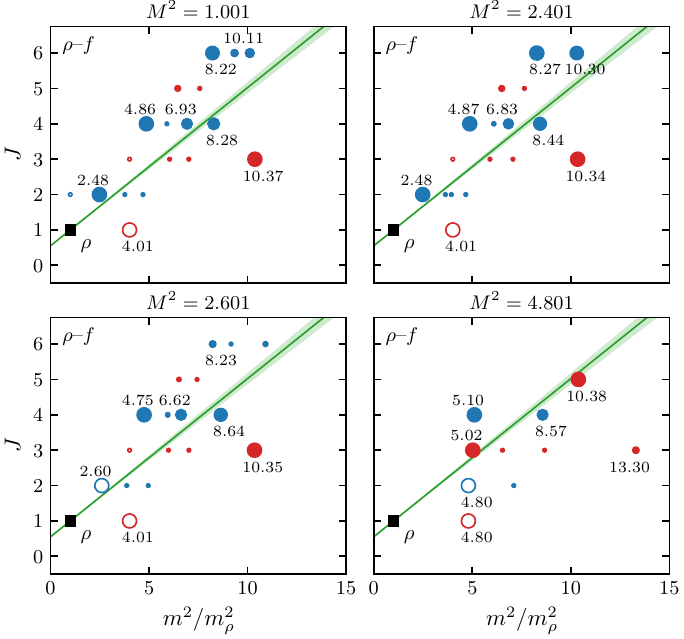}
\caption{Spectra of the extremal solutions along the $\lambda_\pi$ bound, for $M^2=1.001$, $2.401$, $2.601$ and $4.801$: $\rho$--$f$ family. Conventions are as in figure~\ref{fig:res-lambda2-spectra}.}
\label{fig:res-lambdapi-spectra}
\end{figure}

\begin{figure}[htbp]
\centering
\includegraphics[width=0.77\textwidth]{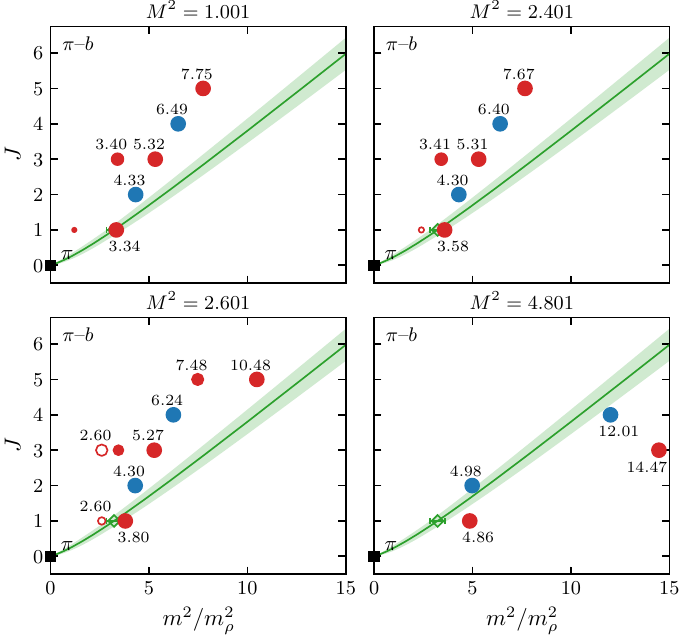}
\caption{As in figure~\ref{fig:res-lambdapi-spectra}, for the $\pi$--$b$ family.}
\label{fig:res-lambdapi-spectra-pib}
\end{figure}

The spectra along the $\lambda_\pi$ bound are shown in figures~\ref{fig:res-lambdapi-spectra} and~\ref{fig:res-lambdapi-spectra-pib}. In contrast with the $\lambda_2$ bound, they contain a $b_1$, accompanied by a much weaker and lighter companion. The mass of the $b_1$ lies close to the large $N$ lattice determinations~\cite{Bali:2013kia,Bonanno:2025hzr}, well above the physical $b_1(1235)$, and it remains close to them as the cutoff is raised up to the kink. The $b_1$ is followed by a $\pi_2$ and by states of spin three and four, which together form a sequence steeper than the string line. On the other hand, the $1^{++}$ channel is empty, so there is no $a_1$.

\clearpage
\section{Additional results}
\label{app:extra}

This appendix collects six sets of results that complement those of section~\ref{sec:results}. In appendix~\ref{app:exotic-gaps} we raise the gaps of the exotic sectors, in mass and in impact parameter, and follow the bound on $\lambda_\pi$ that supports section~\ref{sec:results-exotics}. In appendix~\ref{sec:results-slice} we fix $\theta$ at the angle of the maximal solution, $\theta\simeq-21.7^\circ$, and map the allowed region in the plane of $|\lambda|^2$ and $\lambda_\pi^2$, together with the spectra along its boundary. In appendix~\ref{app:extra-slices} we map the same plane at two further values of the angle $\theta$, in order to see which features of the slice at $\theta\simeq-21.7^\circ$ survive at other angles. In appendix~\ref{sec:results-b1} we move to $\theta\simeq-17.9^\circ$, the direction of the residue along the $\lambda_\pi$ bound, map the same plane there, and then replace $\lambda_\pi^2$ with the weight of the $1^{+-}$ states near the physical $b_1$ mass. In appendix~\ref{app:extra-f2} we fix the mass of the $f_2$ by hand and bound its coupling to two rhos. Finally, in appendix~\ref{app:stability} we collect the runs that test how the maximal solution depends on the spectral assumptions. The setup is the same as in section~\ref{sec:results}: we use 389 combinations of the null constraints, normalize by $g_1$ and work in units of $m_\rho=1$.

\subsection{Gaps in the exotic sectors}
\label{app:exotic-gaps}

\begin{figure}[htb]
\centering
\includegraphics[width=\textwidth]{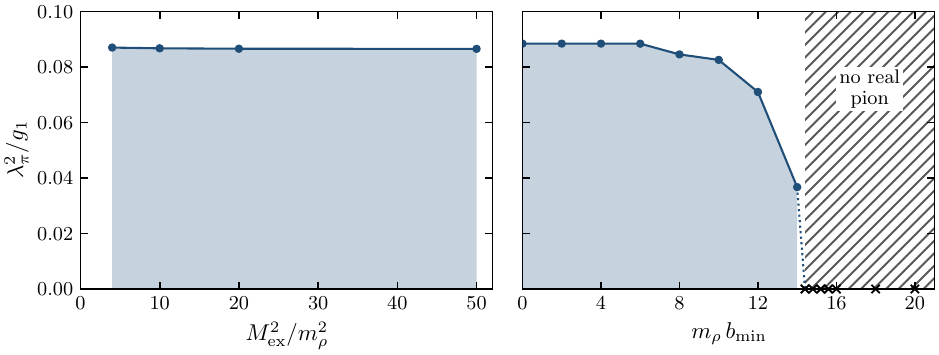}
\caption{Upper bound on $\lambda_\pi^2/g_1$ for a free rho residue at $M^2=1.001$, when only the exotic sectors $\text{even}^{+-}$ and $\text{odd}^{-+}$ are restricted. The shaded region is allowed. Left: the exotic states of finite spin lie above $M^2_{\rm ex}$, and those of infinite spin are allowed at every impact parameter (542 null constraints). Right: there is no exotic state of finite spin, and those of infinite spin are allowed only at impact parameter $b\geq b_{\min}$, with $b=(2J+1)/m$ (389 null constraints). The dots are the runs, joined by straight lines. From $m_\rho b_{\min}=14.4$ on, the bound goes to $\lambda_\pi^2/g_1=-1/2$, below the range of the plot: these runs are the black crosses on the horizontal axis, and the same value is found at $m_\rho b_{\min}=40$ and $100$. In the hatched region there is therefore no solution with a real pion coupling. The dotted segment spans the interval between the last feasible run and the first infeasible one, which we have not resolved.}
\label{fig:exotic-gaps}
\end{figure}

In this appendix we collect the runs behind section~\ref{sec:results-exotics}. In all of them we maximize $\lambda_\pi^2/g_1$ with a free $2\times2$ residue for the rho, at $M^2=1.001$, and we change only the assumptions on the exotic sectors $\text{even}^{+-}$ and $\text{odd}^{-+}$. The results are shown in figure~\ref{fig:exotic-gaps}.

We first raise the gap of the exotic sectors, so that their states of finite spin lie above $M^2_{\rm ex}$, while everything else is as in table~\ref{tab:res-assumptions}. The large-spin limit of appendix~\ref{app:num-largeJ} is kept, so that exotic states of infinite spin remain allowed at every impact parameter. These runs use 542 null constraints. The bound is almost insensitive to the gap. From $M^2_{\rm ex}=4.001$, essentially the gap of table~\ref{tab:res-assumptions}, to $M^2_{\rm ex}=50$, it decreases by $0.5\%$, from $0.0870$ to $0.0865$. The limit of an infinite gap can be taken directly, by removing all the exotic states of finite spin. With 389 null constraints this lowers the bound by $0.6\%$, from $0.0889$ to $0.0884$.

We then restrict the exotic states in impact parameter. A state of spin $J$ and mass $m$ scatters at $b=(2J+1)/m$ (section~\ref{sec:repair}), which at large spin is $2J/m$. We remove all the exotic states of finite spin, and we admit those of infinite spin only at $b\geq b_{\min}$. In the large-spin blocks~\eqref{eq:app-num-largeJ}, written in terms of $x=J/\sqrt s=b/2$, this means $x\geq b_{\min}/2$. These runs use 389 null constraints, and the sign of $\lambda_\pi^2$ is left free, so that a pion that cannot be accommodated shows up as a negative bound. Up to $b_{\min}\simeq6/m_\rho$, about $1.5$\,fm, nothing happens: the bound is the one without exotic states of finite spin. Beyond this point it decreases, slowly at first, and then rapidly becomes negative. From $b_{\min}=14.4/m_\rho$ on, and up to the largest value that we have tried, $b_{\min}=100/m_\rho$, the bound is $\lambda_\pi^2/g_1=-1/2$ to the precision of the solver: no amplitude with a real pion coupling exists. Thus, exotic states are necessary at impact parameters below $14.4/m_\rho$.

\subsection{$\lambda_\pi$ versus the rho self-coupling at fixed $\theta$}
\label{sec:results-slice}

In section~\ref{sec:results} we have maximized one coupling at a time. A more complete picture is obtained by mapping the allowed region in the plane of two couplings. We fix $\theta$ in~\eqref{eq:res-theta} at the angle of the maximal solution of section~\ref{sec:results-lambda1}, $\theta\simeq-21.7^\circ$, on the lower side of the wedge. At $M^2\simeq1$, we then determine the allowed region in the plane
\begin{equation}\label{eq:res-GP}
    (G,P)\equiv\left(\frac{|\lambda|^2}{g_1},\,\frac{\lambda_\pi^2}{g_1}\right).
\end{equation}
At fixed $\theta$, both self-couplings are proportional to $|\lambda|$, with $\lambda^{(1)}_{\rho\rho\rho}=\cos\theta\,|\lambda|$ and $m_\rho^2\lambda^{(2)}_{\rho\rho\rho}=\sin\theta\,|\lambda|$. Up to a rescaling of the horizontal axis, this is therefore also the plane of $\lambda_1^2$, or of $\lambda_2^2$, and $\lambda_\pi^2$. The region will turn out not to reach $G=0$: at fixed $\theta$ the coupling of a single rho is bounded from below as well as from above (section~\ref{sec:results-angle}).

\begin{figure}[htb]
\centering
\includegraphics[width=0.6\textwidth]{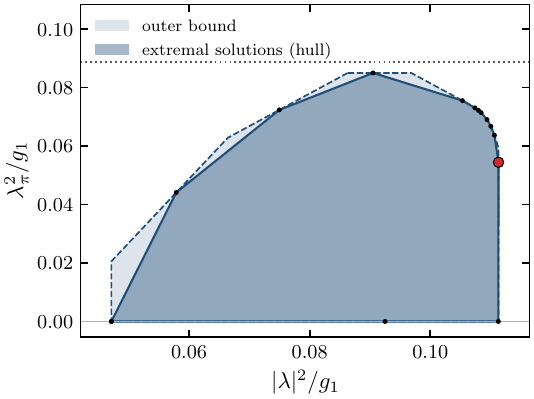}
\caption{Allowed region in the plane~\eqref{eq:res-GP} for a single rho at the angle of the maximal solution, $\theta\simeq-21.7^\circ$, and $M^2\simeq1$. The dots are the extremal points, one for each direction $\varphi$ along which the region has been maximized. The light region is the outer bound, given by the intersection of the half-planes~\eqref{eq:res-halfplane}, while the dark region is the inner bound, given by the convex hull of the extremal points. At fixed $\theta$, $\lambda_2^2/g_1=\sin^2\theta\,G$. The dotted line is the bound $\lambda_\pi^2/g_1\leq 0.0889$ obtained in section~\ref{sec:results-lambdapi}. The red dot is the maximal solution, which gives the largest value of $|\lambda|^2/g_1$.
}
\label{fig:res-slice}
\end{figure}

Since the allowed region is convex, it can be reconstructed direction by direction. For a given angle $\varphi$, we maximize $\cos\varphi\,G+\sin\varphi\,P$.\footnote{The directions $\varphi$ are those of the runs, which normalize the two couplings differently: there $G$ and $P$ are smaller by factors of $1.79$ and $2$. At this angle the two factors are close, so that $\varphi$ is also the direction in the plane~\eqref{eq:res-GP}, to within about three degrees. At the angles of appendix~\ref{app:extra-slices} the factors on $G$ are $4$ and $3.79$, and $\varphi$ only labels the runs.} The maximum $h(\varphi)$ defines a rigorous half-plane,
\begin{equation}\label{eq:res-halfplane}
    \cos\varphi\,G+\sin\varphi\,P\leq h(\varphi)\,,
\end{equation}
which contains the whole region, while the extremal solution provides an allowed point on its boundary. The intersection of these half-planes is thus an outer bound on the region, and the convex hull of the extremal points an inner bound. The result is shown in figure~\ref{fig:res-slice}.

The right edge looks vertical, but in reality it bends slightly: the maximum value of $G$, which coincides with the single-rho bound at this angle (figure~\ref{fig:res-angle}), is reached at the red dot, the maximal solution, which has a non-vanishing pion coupling. With $\lambda_\pi=0$, the largest value of $G$ is smaller by only $0.03\%$. The maximum of $P$, on the other hand, is reached at a value of $G$ about $20\%$ smaller, and it lies $4\%$ below the corresponding bound obtained by not imposing a single rho exchange (hence not fixing the angle $\theta$). It comes closer to this bound at $\theta\simeq-17.9^\circ$ (appendix~\ref{sec:results-b1}).

As the rho self-coupling cannot vanish, the region ends at a nonzero value of $G$, which is reached for $\lambda_\pi=0$. This lower bound, however, appears to be determined by the cutoff. Near this corner, more than half of the continuum contribution to $g_1$ sits on the input gaps, and it is carried mainly by a $0^{++}$ state on the parity-even cutoff, accompanied by a $b_1$ just above it.

Finally, the whole lower edge of the region lies at $\lambda_\pi=0$. At this angle, the rho may therefore decouple from the pion for any allowed value of its self-coupling.

\begin{figure}[htbp]
\centering
\includegraphics[width=0.85\textwidth]{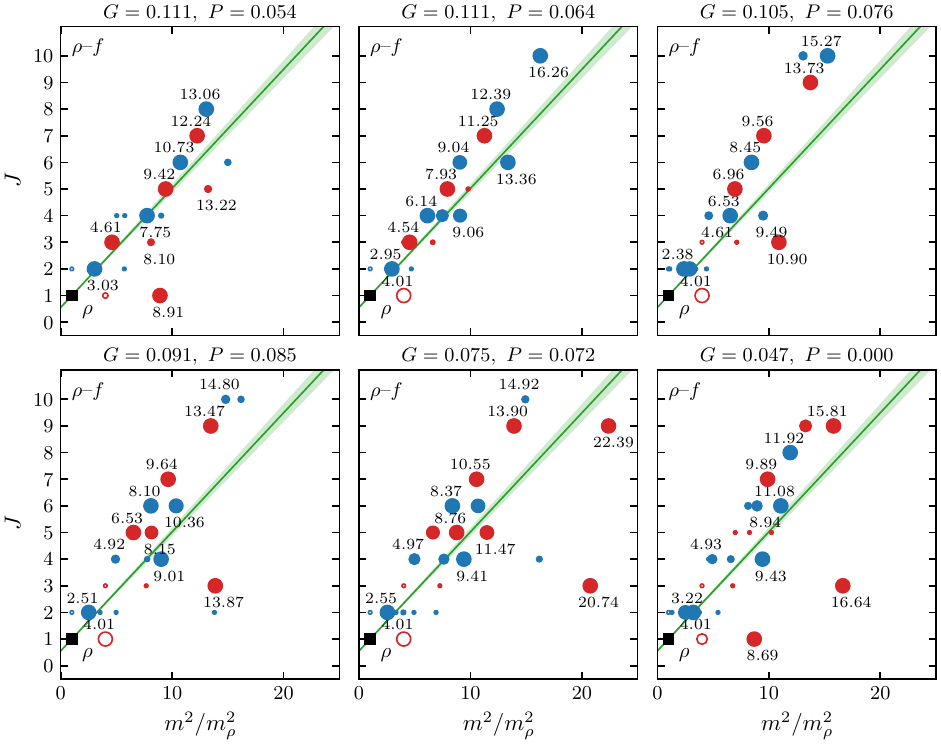}\\[2mm]
\includegraphics[width=0.85\textwidth]{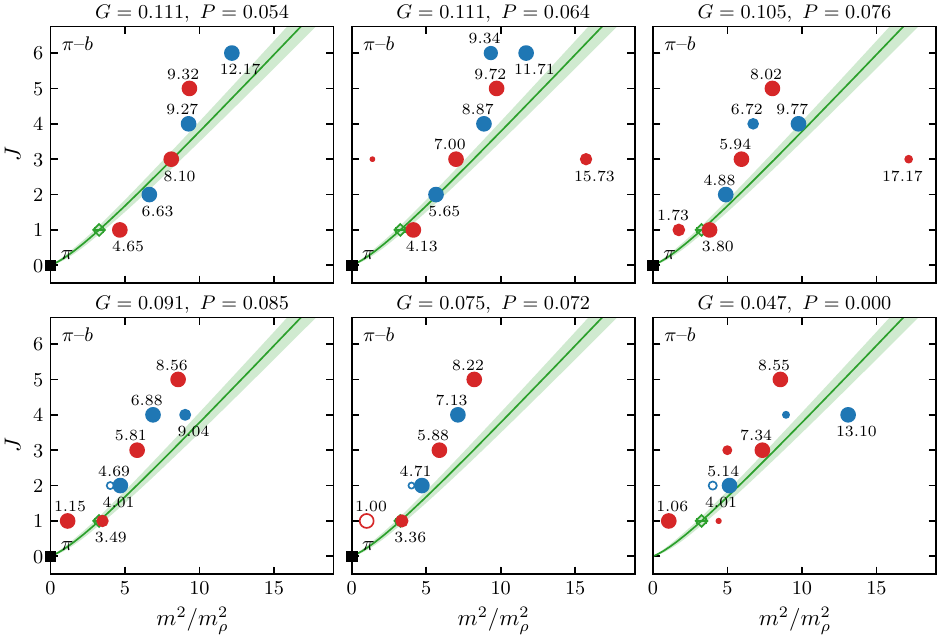}
\caption{Spectra of the extremal solutions along the boundary of the region of figure~\ref{fig:res-slice}, for $\varphi=0^\circ$ (maximum of $|\lambda|$, the maximal solution), $10^\circ$, $45^\circ$, $90^\circ$ (maximum of $\lambda_\pi$), $135^\circ$ and $180^\circ$ (minimum of $|\lambda|$): $\rho$--$f$ family up to $J=10$ (top) and $\pi$--$b$ family up to $J=6$ (bottom). The panel titles give the values of $(G,P)$. Conventions are as in figure~\ref{fig:res-lambda2-spectra}.}
\label{fig:res-slice-spectra}
\end{figure}

The spectra of the extremal solutions along the boundary are shown in figure~\ref{fig:res-slice-spectra}, for selected points along the boundary, starting from the red dot (maximum of $|\lambda|$) and proceeding counterclockwise. They reveal a competition between the two families.

At the maximum of $|\lambda|$, we recover the maximal solution of section~\ref{sec:results-lambda1} (figure~\ref{fig:res-lambda1-spectra}). The $\rho$--$f$ family forms a trajectory through the rho, with masses ordered up to $J=8$, while the $\pi$--$b$ family consists of a single heavy sequence, which starts from a $b_1$ at $m^2\simeq4.65$. The states sitting on the gaps carry a negligible weight, and the strongest excited state of the $1^{--}$ channel is a heavy one, at $m^2\simeq8.9$.

Away from the maximum, this heavy state disappears, and from $\varphi=10^\circ$ to $135^\circ$ the $1^{--}$ channel is dominated by a state sitting on its gap, at $m^2=4.01$, which is prominent in the corresponding panels of figure~\ref{fig:res-slice-spectra}. Its weight, about $4\times10^{-4}$ of $g_1$, is similar to the one it has at the maximum, where it is outweighed by the heavy state. Moving a bit toward the maximum of $\lambda_\pi$, at $\varphi=10^\circ$, $|\lambda|^2$ decreases by $0.6\%$ and $\lambda_\pi^2$ grows by $17\%$. The $f_2$ becomes slightly lighter, $m^2\simeq2.95$ against $3.03$, and the $b_1$ moves closer to the expected value, from $4.65$ to $4.13$, while the $\rho$--$f$ trajectory survives. However, the $1^{--}$ state on the gap should not be there: it lies below the first excited rho found on the lattice, at $m^2\simeq5.8$ (table~\ref{tab:res-assumptions}), and its position is set by our gap rather than by the dynamics.

Moving even further, the $\rho_3$ becomes very heavy, with $m^2\simeq10.9$ at $\varphi=45^\circ$ and $13.9$ at the maximum of $\lambda_\pi$, and the $\rho$--$f$ trajectory through the rho is destroyed. The states of higher spin, however, still lie close to a line, which is steeper than the string one.

At the same time, the $b_1$ becomes lighter. At the maximum of $\lambda_\pi$ a $b_1$ lies at $m^2\simeq3.5$, within the range of the large $N$ lattice values~\cite{Bali:2013kia,Bonanno:2025hzr}, together with a stronger and much lighter $1^{+-}$ state, at $m^2\simeq1.15$. It is followed by $\pi_2$, $b_3$, $\pi_4$ and $b_5$ states, which form a sequence steeper than the string line. This spectrum is close to the one found in appendix~\ref{app:spectra} along the $\lambda_\pi$ bound with a free residue.

Toward the minimum of $|\lambda|$, for $\varphi=135^\circ$--$180^\circ$, the solutions are pinned by the gaps. The $0^{++}$ state sits on the parity-even cutoff, the $b_1$ on it or just above it, and a weak $\rho_3$ sits on the parity-odd gap.

Along this slice, therefore, no extremal solution contains both a clean $\rho$--$f$ trajectory and a light $b_1$, and the solutions that come closest, just off the maximum of $|\lambda|$, have an excited rho on its gap. A more direct study of this competition is given in appendix~\ref{sec:results-b1}, where $\lambda_\pi^2$ is replaced by the weight of the $b_1$ near its physical mass.

The maximum of $|\lambda|$ nevertheless stands out. There, the extremal solution almost reproduces two Regge trajectories at the same time: the $\rho$--$f$ trajectory through the rho, with a slope comparable to the experimental one, and a $\pi$--$b$ trajectory, which is displaced toward heavier masses but has a similar slope. We therefore still select the maximum of $|\lambda|$, that is, the maximal solution, as our preferred solution, since it depends only mildly on the gap of the $1^{--}$ channel (section~\ref{sec:results-selection} and appendix~\ref{app:stability}), and we leave a further investigation of its neighborhood to future work.

\begin{figure}[htb]
\centering
\includegraphics[width=\textwidth]{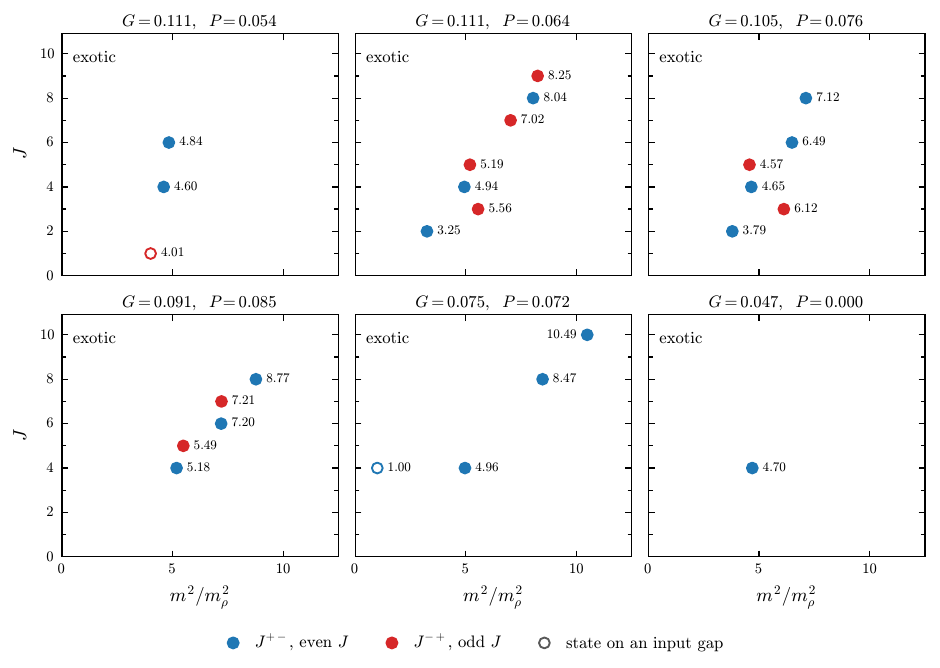}
\caption{Exotic states along the boundary of the region of figure~\ref{fig:res-slice}, for the same directions as in figure~\ref{fig:res-slice-spectra}: $J^{+-}$ with even $J$ (blue) and $J^{-+}$ with odd $J$ (red), up to $J=10$. Unlike in the other spectral figures, all states carrying at least $10^{-10}$ of $g_1$ are shown, and no reference trajectory is drawn. The panel titles give the values of $(G,P)$.}
\label{fig:res-slice-exotic}
\end{figure}

Let us finally turn to the exotic sectors, namely $J^{+-}$ with even $J$ and $J^{-+}$ with odd $J$, which at large $N$ would be populated by hybrid mesons~\cite{Cohen:1998jb}. These sectors carry only a tiny fraction of $g_1$, at most a few times $10^{-6}$, hence they do not appear in figure~\ref{fig:res-slice-spectra}, which only shows states above a certain threshold. We show them separately in figure~\ref{fig:res-slice-exotic}. A $0^{+-}$ state cannot be exchanged at all, since it has no vertex with two rhos (table~\ref{tab:sectors}).

At the maximum of $|\lambda|$ the exotic sectors are practically empty, as already noted in section~\ref{sec:results-exotics}: together, their states carry $4\times10^{-7}$ of $g_1$, and those up to $J=10$ only $8\times10^{-8}$. The strongest of them is a $1^{-+}$ state sitting on its gap, the would-be analog of the $\pi_1(1600)$, followed by a $4^{+-}$ and a $6^{+-}$ state just above it.

It is intriguing that, as soon as one moves away from the maximum, a trajectory emerges in the exotic sectors. Already at $\varphi=10^\circ$ the exotic states form an almost complete tower, with states of all spins from $J=2$ to $J=9$ except $J=6$, whose masses grow roughly with the spin. The tower persists up to $\varphi=45^\circ$, with a total weight of $2$--$5\times10^{-6}$ of $g_1$. Toward the maximum of $\lambda_\pi$ its low-spin members disappear, and toward the minimum of $|\lambda|$ the exotic states disappear almost altogether. There are, however, two problems with this tower. The first is that its states carry very little weight, and removing the low-spin exotic states from the spectrum affects the bound only marginally. Their positions are therefore only weakly determined by our constraints.

The second, and more important, problem is that the tower is too steep. Its slope, $\Delta J/\Delta m^2\simeq1.4$, is much larger than that of the ordinary trajectories, whereas hybrid trajectories are expected to run (almost) parallel to them. This expectation follows from the string picture of large $N$ mesons, in which the slope is universal.

In spite of these problems, the emergence of a trajectory also in the exotic sectors is one more feature that the solutions on this side of the wedge share with large $N$ QCD. The position of the exotic states, however, should not be considered final.

\subsection{$\lambda_\pi$ versus the rho self-coupling at $\theta=0^\circ$ and $\theta\simeq28.1^\circ$}
\label{app:extra-slices}

\begin{figure}[htb]
\centering
\includegraphics[width=0.49\textwidth]{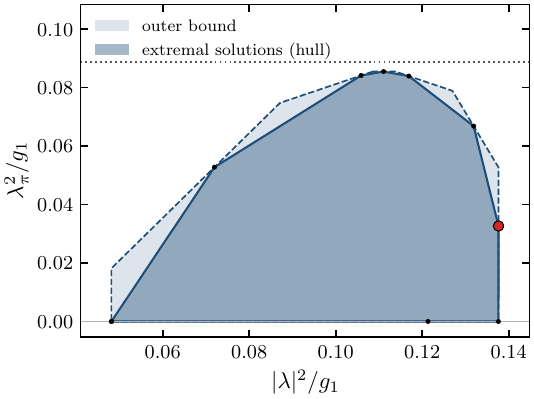}\hfill
\includegraphics[width=0.49\textwidth]{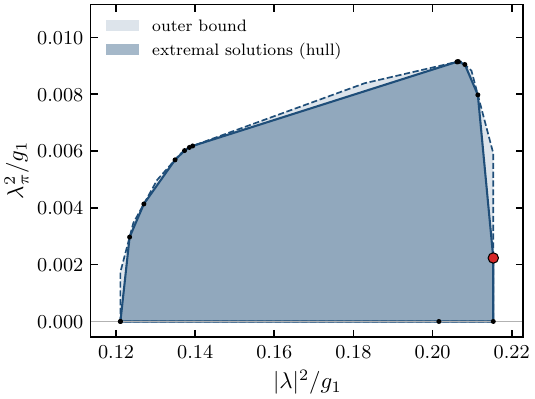}
\caption{Allowed region in the plane~\eqref{eq:res-GP} for a single rho at $\theta=0^\circ$ (left) and $\theta\simeq28.1^\circ$ (right), with $M^2\simeq1$. Conventions are as in figure~\ref{fig:res-slice}. The two vertical axes have different scales.}
\label{fig:extra-slices}
\end{figure}

We repeat the construction of appendix~\ref{sec:results-slice} at two more angles, again at $M^2\simeq1$. The first is $\theta=0^\circ$, where the rho has only the Yang--Mills coupling $\lambda^{(1)}_{\rho\rho\rho}$. The second, $\theta\simeq28.1^\circ$, lies close to the upper edge of the wedge of figure~\ref{fig:res-angle}. The allowed regions in the plane~\eqref{eq:res-GP}, obtained from ten and sixteen directions $\varphi$ respectively, are shown in figure~\ref{fig:extra-slices}.

Both regions share the main features of the one at $\theta\simeq-21.7^\circ$. In both cases the maximum of $|\lambda|^2$, given by the single-rho bound of figure~\ref{fig:res-angle}, is reached, up to tiny corrections, for a whole range of values of $\lambda_\pi^2$ starting from zero, so that the right edge of the region is almost vertical. Also, the rho self-coupling cannot vanish. The region ends on the left at a nonzero value of $|\lambda|^2$, which is again reached for $\lambda_\pi=0$.

The two angles differ, however, in the coupling to the pion. At $\theta=0^\circ$, the maximum of $\lambda_\pi^2$ is about as large as at $\theta\simeq-21.7^\circ$, $0.085$ against the bound $0.089$ obtained with a free residue at the same cutoff (right panel of figure~\ref{fig:res-bounds}), at a value of $|\lambda|^2$ somewhat below its maximum.
At $\theta\simeq28.1^\circ$ the coupling to the pion is much smaller. Here $\lambda_\pi^2$ stays about an order of magnitude below the same bound everywhere in the region, and the rho is almost decoupled from the pion, in agreement with the behavior of figure~\ref{fig:res-angle-lambdapi} near the upper edge of the wedge.
At this angle the upper edge of the region is also almost straight over a wide range of $|\lambda|^2$. 

At the respective maxima of $|\lambda|$ the problem reduces to the single-rho bound, whose extremal spectra at these two angles are shown in figure~\ref{fig:res-angle-spectra}. We do not show the spectra along these boundaries as they are not particularly interesting.

\subsection{The $b_1$ weight versus the rho self-coupling at fixed $\theta$}
\label{sec:results-b1}

In this appendix we move to $\theta\simeq-17.9^\circ$. This is the direction of the dominant eigenvector of the $2\times2$ residue of the rho, in the basis $(\lambda_1,\lambda_2)$ of~\eqref{eq:rhoContribution}, in the extremal solutions that maximize $\lambda_\pi$ with a free residue, and it stays at this value all along the plateau of that bound (right panel of figure~\ref{fig:res-bounds}). The allowed region in the plane~\eqref{eq:res-GP} at this angle, obtained as in appendix~\ref{sec:results-slice}, is shown in figure~\ref{fig:res-slice-theta17}. It has the same features as the region of figure~\ref{fig:res-slice}, with one difference: this is the only slice in which the maximum of $\lambda_\pi^2$ comes up to the dotted line, the bound with a free residue, $0.0879$ against $0.0889$. At $\theta\simeq-21.7^\circ$ and at $\theta=0^\circ$ it stops at $0.085$.

\begin{figure}[htb]
\centering
\includegraphics[width=0.6\textwidth]{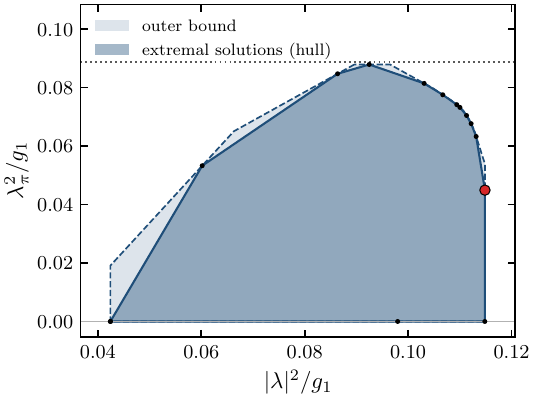}
\caption{Allowed region in the plane~\eqref{eq:res-GP} for a single rho at $\theta\simeq-17.9^\circ$, the direction of the residue along the $\lambda_\pi$ bound, and $M^2\simeq1$. Conventions are as in figure~\ref{fig:res-slice}; the red dot corresponds to the largest value of $|\lambda|^2/g_1$ at this angle.}
\label{fig:res-slice-theta17}
\end{figure}

Along the boundary of figure~\ref{fig:res-slice}, the $b_1$ becomes lighter as $\lambda_\pi$ grows, and its mass approaches the lattice values when the $\rho$--$f$ trajectory through the rho is lost. The same happens along the boundary of figure~\ref{fig:res-slice-theta17}. In order to study the competition between the $b_1$ and the rho self-coupling more directly, we keep $\theta\simeq-17.9^\circ$ and $M^2\simeq1$, and we replace $\lambda_\pi^2$ by an observable that measures how much $b_1$ strength the spectrum contains in a given mass range.

Let $\rho_{b_1}(s)\,ds$ be the contribution to $g_1$ of the $1^{+-}$ states with squared mass between $s$ and $s+ds$. We define the $b_1$ weight in the window $2.5\leq s\leq3.5$ as
\begin{equation}\label{eq:res-B}
    B_{b_1}\equiv\frac1{g_1}\int_{2.5}^{3.5}\frac{ds}{s}\,\rho_{b_1}(s)\,.
\end{equation}
For a discrete spectrum, $B_{b_1}$ is the sum, over the $b_1$ states in the window, of the fraction of $g_1$ carried by each state divided by its squared mass, so that the factor $1/s$ favors the lighter states. 
The window contains the physical $b_1(1235)$ and the large $N$ lattice value of~\cite{Bonanno:2025hzr}, while the value of~\cite{Bali:2013kia} lies just above it (table~\ref{tab:res-assumptions}).

Since $B_{b_1}$ is linear in the spectral densities, the allowed region in the plane $(G,B_{b_1})$ is again convex, and we determine it as in appendix~\ref{sec:results-slice}, by maximizing $\cos\varphi\,G+\sin\varphi\,B_{b_1}$ for a set of directions $\varphi$. The ends of the window in \eqref{eq:res-B} therefore act as additional input thresholds. 

\begin{figure}[htb]
\centering
\includegraphics[width=0.6\textwidth]{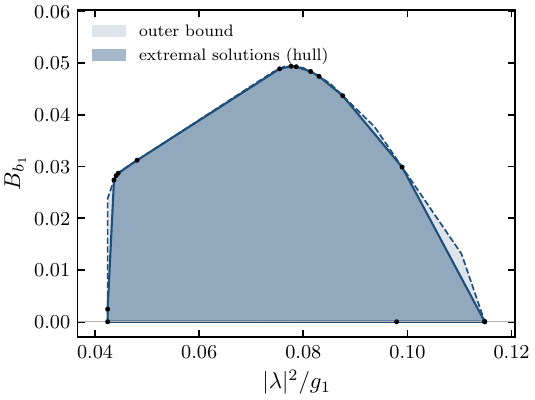}
\caption{Allowed region in the plane $(G,B_{b_1})$, with $G=|\lambda|^2/g_1$ and $B_{b_1}$ the $b_1$ weight~\eqref{eq:res-B}, for a single rho at $\theta\simeq-17.9^\circ$ and $M^2\simeq1$. Conventions are as in figure~\ref{fig:res-slice}; the point at $\varphi=270^\circ$ is the trivial bound $B_{b_1}\geq0$.}
\label{fig:res-b1-slice}
\end{figure}

The result is shown in figure~\ref{fig:res-b1-slice}. The maximum of $G$ is again the single-rho bound, and the corresponding solution has no $b_1$ in the window, since its $b_1$ is much heavier. Moving away from this corner, $B_{b_1}$ can be increased only at the expense of $|\lambda|$, along an almost straight edge. The maximum of $B_{b_1}$ is reached on a flat top of the region, at a value of $|\lambda|^2$ appreciably smaller than its maximum. On the left, the region ends at essentially the same minimum of $G$ as in figure~\ref{fig:res-slice-theta17}, along an almost vertical edge, while its lower edge is the trivial bound $B_{b_1}\geq0$.

In all the solutions with an appreciable $b_1$ weight, this weight sits at the ends of the window, mostly at its lower end, as favored by the factor $1/s$, where it can carry a sizable fraction of $g_1$. The position of these states is thus set by the window rather than by the dynamics.  Because of this we draw  states sitting exactly at $s=2.5$ or $s=3.5$ as open circles, like the states sitting on the gaps. The extremal solutions therefore tell us how much $b_1$ strength can be accommodated near the physical $b_1$ mass.

\begin{figure}[p]
\centering
\includegraphics[width=\textwidth]{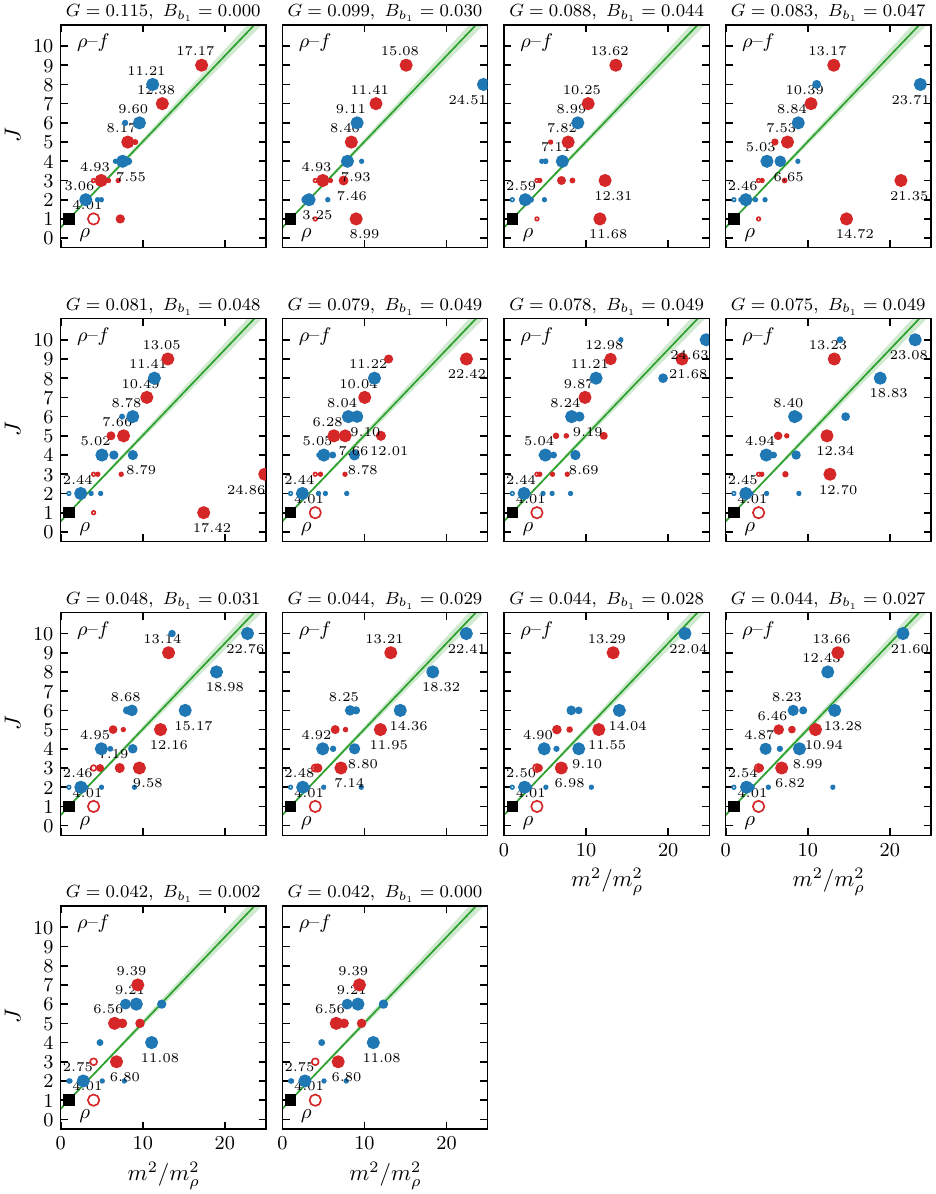}
\caption{Spectra of the extremal solutions for all the directions $\varphi$ of figure~\ref{fig:res-b1-slice}, except the trivial $\varphi=270^\circ$: $\rho$--$f$ family up to $J=10$. The panel titles give the values of $(G,B_{b_1})$. Open circles also include the states at the ends of the $b_1$ window. Conventions are as in figure~\ref{fig:res-lambda2-spectra}.}
\label{fig:res-b1-all-f}
\end{figure}

\begin{figure}[p]
\centering
\includegraphics[width=\textwidth]{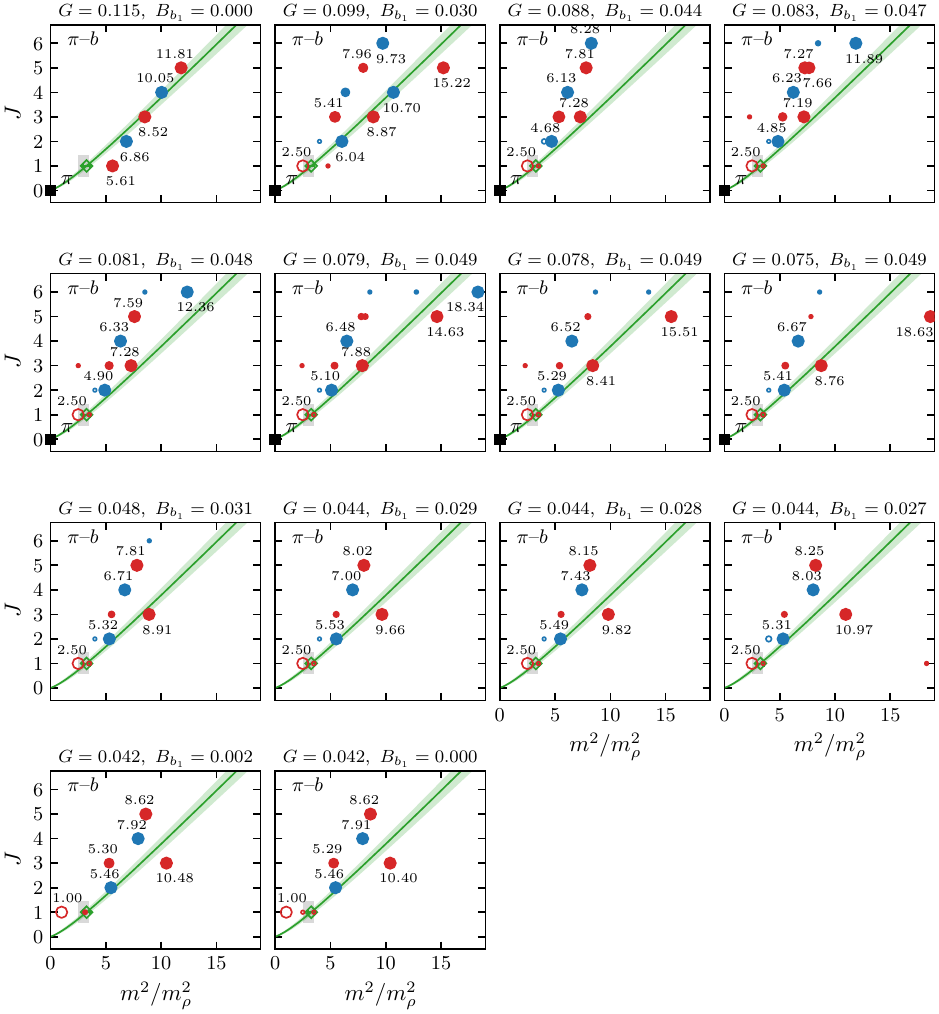}
\caption{As in figure~\ref{fig:res-b1-all-f}, for the $\pi$--$b$ family up to $J=6$. The gray box marks the window of $B_{b_1}$ at $J=1$.}
\label{fig:res-b1-all-pib}
\end{figure}

The spectra along the boundary are shown in figures~\ref{fig:res-b1-all-f} and~\ref{fig:res-b1-all-pib}. The maximum of $|\lambda|$ occurs at $B_{b_1}=0$: it reproduces the familiar spectrum without any $b_1$ state in the window. The spectrum at the extremal point in the middle of the right edge of the region, approximately $|\lambda|^2/g_1 \simeq 0.1, B_{b_1} \simeq 0.03$, is interesting. The $\rho_3$ remains close to its position at the maximum of $|\lambda|$, and together with the states of the first few spins forms a $\rho$--$f$ trajectory with the expected slope. In addition, there is a sizable $b_1$ weight at the lower end of the window. The presence of a $b_1$ state creates  a second tower of states, lighter than the tower observed in previous spectra. It is tempting to interpret them as the leading $\pi$--$b$ trajectory and its first daughter.

Toward the maximum of $B_{b_1}$, instead, the $\rho_3$ moves to heavier masses and the $\rho$--$f$ trajectory through the rho is lost, as in the direction of $\lambda_\pi$ in figure~\ref{fig:res-slice-spectra}. In the $\pi$--$b$ family, the states above the window do not form a clear trajectory.

In conclusion, the observable $B_{b_1}$ of~\eqref{eq:res-B} gives access to solutions with low-lying states, such as a $b_1$ near its physical mass together with the $\rho$--$f$ trajectory through the rho, which do not appear when one maximizes only the rho self-coupling or the pion coupling. These solutions have further features, such as the second tower of states in the $\pi$--$b$ family, that are worth exploring. We leave a systematic investigation of this direction to future work.

\clearpage

\subsection{An isolated $f_2$ on a trajectory through the $\rho$}
\label{app:extra-f2}

Along the $\lambda_2$ bound, the $f_2$ sits close to the midpoint between the rho and the lightest $3^{--}$ state (table~\ref{tab:res-J3}). Here we turn the question around. We fix the mass of the $f_2$ by hand and ask how strongly it can couple to two rhos. To this end, we add to the spectrum an isolated $2^{++}$ state of mass $m_{f_2}$, together with an isolated $3^{--}$ state on the straight line through the rho and the $f_2$ in the Chew--Frautschi plane, i.e.\ at
\begin{equation}\label{eq:extra-rho3}
    m_3^2=2m_{f_2}^2-1\,.
\end{equation}
Apart from the isolated state, the $2^{++}$ channel is empty below $m^2\simeq4$, while all other gaps are those of table~\ref{tab:res-assumptions} with $M^2\simeq1$. As in section~\ref{sec:results-lambda2}, the residue of the rho pole is a free $2\times2$ matrix. For each value of $m_{f_2}^2$ between $2$ and $4$, we then maximize $\tr R_{f_2}/g_1$, where $R_{f_2}=\sum_iv_iv_i^\intercal$ is the residue matrix of the $f_2$, built out of its couplings $v_i$ to two rhos and normalized so that the $f_2$ contributes $\tr R_{f_2}/m_{f_2}^4$ to $g_1$.

\begin{figure}[htb]
\centering
\includegraphics[width=0.62\textwidth]{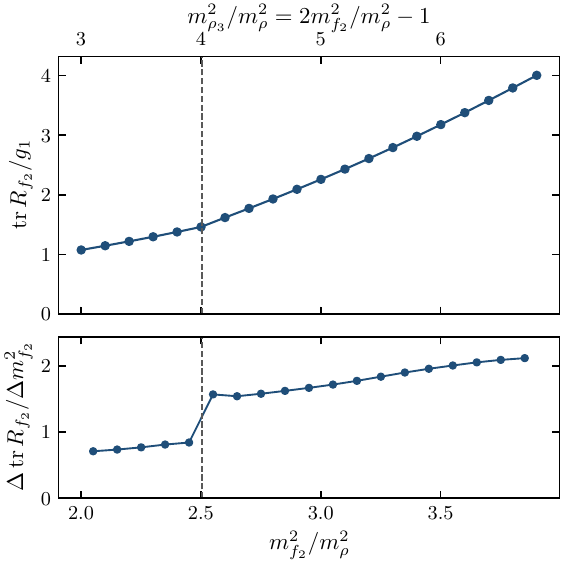}
\caption{Upper bound on $\tr R_{f_2}/g_1$ for an isolated $f_2$ of mass $m_{f_2}$, with a $3^{--}$ state at $m^2=2m_{f_2}^2-1$ and $M^2\simeq1$. The top axis gives the mass of the $3^{--}$ state, and the dashed line marks the point where it reaches the parity-odd gap. Bottom: slope of the bound between neighboring points.}
\label{fig:extra-f2-bound}
\end{figure}

The bound is shown in figure~\ref{fig:extra-f2-bound}. It grows steadily with the mass of the $f_2$, and it has a kink at $m_{f_2}^2\simeq2.5$, where its slope roughly doubles.
The kink lies where the $3^{--}$ state reaches the parity-odd gap.

The purpose of this scan was to check whether a particular mass of the $f_2$, and hence a particular slope of the trajectory through the rho, is singled out by the bound. We find no special point other than the kink, where the inserted $3^{--}$ state stops being isolated and becomes part of the continuum allowed by our assumptions. In the extremal spectra, which we do not show, the leading $\rho$--$f$ trajectory at first follows the slope set by the $f_2$ and the inserted $3^{--}$ state. Above the kink, however, this trajectory is less structured and gradually disappears. It would be interesting to understand why this happens.

\subsection{Dependence of the maximal solution on the spectral assumptions}
\label{app:stability}

Here we collect the runs behind section~\ref{sec:results-selection}. Each of them raises one of the inputs of table~\ref{tab:res-assumptions}, starting from $M^2=1.001$ and parity-odd gaps at $4.01$. The result is compared with the solution at the same angle and with the original gaps. In this appendix $\theta$ is the angle~\eqref{eq:res-theta} of the Lagrangian couplings. At fixed angle all the couplings of the rho are proportional to each other, so that the relative change $\Delta B$ of the bound does not depend on which of them is maximized.

The leading state of a channel is its strongest one, after merging states closer than $0.3$ in $m^2$. Before the runs, we called a solution \emph{unchanged} if the bound decreases by at most $0.1\%$ and the masses of the leading $f_2$, $\rho_3$ and $f_4$ move by at most $1\%$ and remain leading, \emph{changed} if the bound decreases by $1\%$ or more, or one of the masses moves by more than $3\%$ or loses the lead, and \emph{inconclusive} otherwise. For comparison, an additional $3^{--}$ state at $m^2\simeq2$ changes the bound by $0.02$--$0.05\%$ inside the lower side of the wedge, by $0.25\%$ at its edge, and by $4.9\%$ at the upper edge.

The maximal solution is at $\theta\simeq-21.7^\circ$. Most runs are at $\theta\simeq-21.3^\circ$, the neighboring angle of the scan on the interior side. The two solutions have the same structure and the same weight on the cutoff, and their leading masses agree within $3\%$, except the $\rho_3$, $4.75$ against $4.61$, and the $b_1$, $5.00$ against $4.65$. The results are collected in table~\ref{tab:res-stability}.

As far as the parity-even cutoff is concerned, at the maximal solution the bound is unchanged and the spectrum inconclusive, because of the $f_4$. The angle at which the maximum is reached stays at $-21.66^\circ$ within $0.01^\circ$ up to $M^2=3.0$, where the cutoff meets the $f_2$. At $M^2=3.5$ the bound has decreased by $0.9\%$. The solutions between the maximal solution and the edge of the wedge behave differently because they rely on a $2^{++}$ state that sits on the cutoff. This state is present at every angle, but it carries $6\times10^{-4}$ of the continuum at the maximal solution, against $2.5\times10^{-2}$ at $\theta\simeq-22.1^\circ$ and $3.4\times10^{-2}$ at the last angle of the scan before the edge, $\theta\simeq-22.5^\circ$. Over the same interval the $f_2$ splits, a light $2^{++}$ state appears at $m^2\simeq1.4$, the $\rho_3$ strength moves from $4.6$ to $9.2$, and the $b_1$ drops from $4.65$ to $3.9$.

Among the parity-odd gaps, the one in the $1^{--}$ channel, those of the even-spin $J^{--}$ states and those of the odd-spin $J^{--}$ states with $J\geq3$ account for $68\%$, $24\%$ and $10\%$ of the decrease of the bound at $4.5$. Their sum, $102\%$, shows that they act independently. The shift of the $f_2$ comes with the $1^{--}$ gap, and the $\rho_3$ on the gap with the odd-spin sector. When the $1^{--}$ gap alone is raised up to $m^2=9$, the bound decreases by $0.39\%$ between $4.01$ and $4.5$, and by only $0.18\%$ more between $4.5$ and $9$. The change of slope therefore occurs at or below $4.5$, while the first excited rho lies at $m^2\simeq5.8$ on the lattice (table~\ref{tab:res-assumptions}). The gap carries part of the $1^{--}$ channel at every value, and all of it from $m^2=6$ on, where the heavy $1^{--}$ state of the solution, at $8.8$, has merged into it. Along the whole scan the $f_2$ stays at $2.96$--$2.99$, $4$--$5\%$ below its value at the original gap.

Finally, at $\theta\simeq-21.3^\circ$ we have followed the boundary of the allowed region in the plane of $|\lambda|^2$ and $\lambda_\pi^2$ away from the maximum of $|\lambda|$. A step that lowers $|\lambda|^2$ by $0.2\%$ raises $\lambda_\pi^2$ by $10\%$ and moves the $f_4$ by $6\%$.

\let\oldbibliography\thebibliography
\renewcommand{\thebibliography}[1]{%
\oldbibliography{#1}%
\setlength{\itemsep}{1pt}%
}

\bibliographystyle{JHEP}
\bibliography{references}

\end{document}